\documentclass[final,reqno]{amsart}

\usepackage[colorlinks=true,allcolors=blue]{hyperref}
\hypersetup{hypertexnames=false}

\usepackage{amsaddr}
\usepackage{amssymb,amsfonts,amsmath}
\usepackage{amsthm}
\usepackage{thmtools}
\usepackage[capitalise]{cleveref}

\usepackage[square,numbers,sort]{natbib}
\usepackage{bm}
\usepackage{bbold}
\usepackage{mathrsfs}
\usepackage{tikz}

\crefname{equation}{}{}

\newtheorem{theorem}{Theorem}[section]
\newtheorem{lemma}[theorem]{Lemma}
\crefname{lemma}{Lemma}{Lemmas}
\Crefname{lemma}{Lemma}{Lemmas}
\newtheorem{corollary}[theorem]{Corollary}
\crefname{corollary}{Corollary}{Corollaries}
\Crefname{corollary}{Corollary}{Corollaries}
\newtheorem{proposition}[theorem]{Proposition}
\crefname{proposition}{Proposition}{Propositions}
\Crefname{proposition}{Proposition}{Propositions}
\newtheorem*{claim}{Claim}

\theoremstyle{remark}
\newtheorem{remark}{Remark}
\crefname{remark}{Remark}{Remarks}
\Crefname{remark}{Remark}{Remarks}
\newtheorem{example}{Example}
\crefname{example}{Example}{Examples}
\Crefname{example}{Example}{Examples}
\newcommand{\R}{\mathbb{R}}

\newcommand{\C}{\mathbb{C}}
\newcommand{\N}{\mathbb{N}}
\newcommand{\bP}{\mathbb{P}}
\newcommand{\bQ}{\mathbb{Q}}

\newcommand{\bS}{\mathbb{S}}
\newcommand{\bG}{\mathbb{G}}
\newcommand{\dps}{\displaystyle}
\newcommand{\ii}{\infty}
\newcommand\1{{\ensuremath{\mathbb{1}}}}
\renewcommand\phi{\varphi}
\newcommand{\gS}{\mathfrak{S}}
\newcommand{\gh}{\mathfrak{h}}
\newcommand{\fg}{\mathfrak{g}}
\newcommand{\gX}{\mathfrak{X}}

\newcommand{\cS}{\mathcal{S}}
\newcommand{\cP}{\mathcal{P}}
\newcommand{\cT}{\mathcal{T}}
\newcommand{\cQ}{\mathcal{Q}}
\newcommand{\cV}{\mathcal{V}}
\newcommand{\cC}{\mathcal{C}}
\newcommand{\cE}{\mathcal{E}}
\newcommand{\cF}{\mathcal{F}}
\newcommand{\cN}{\mathcal{N}}
\newcommand{\cD}{\mathcal{D}}
\newcommand{\cH}{\mathcal{H}}
\newcommand{\cI}{\mathcal{I}}
\newcommand{\cJ}{\mathcal{J}}
\newcommand{\cU}{\mathcal{U}}
\newcommand{\cO}{\mathcal{O}}
\newcommand{\bc}{\mathbf{c}}
\newcommand{\PiGC}{\Pi_{\rm GC}}
\newcommand{\SGC}{\cS_{\rm GC}}
\newcommand\pscal[1]{{\ensuremath{\left\langle #1 \right\rangle}}}
\newcommand{\norm}[1]{ \left\| #1 \right\|}
\newcommand{\tr}{{\rm Tr}\,}
\renewcommand{\Re}{\operatorname{Re}}
\renewcommand{\Im}{\operatorname{Im}}
\newcommand{\supp}{{\rm Supp}}
\renewcommand{\geq}{\geqslant}
\renewcommand{\leq}{\leqslant}
\renewcommand{\hat}{\widehat}
\renewcommand{\tilde}{\widetilde}
\newcommand{\eps}{\varepsilon}
\newcommand{\nn}{\nonumber}
\newcommand{\rd}{{\rm d}}
\newcommand{\lapl}{\bm{\Delta}}
\newcommand{\grad}{\bm{\nabla}}
\newcommand{\bGamma}{\bm{\Gamma}} 
\title{Quantum Grand-Canonical Optimal Transport}

\author[M.\,A. Csirik]{Mih\'aly~A.~Csirik}
\address{Department of Mathematical Sciences, Chalmers University of
Technology and the University of Gothenburg, G\"oteborg, Sweden}
\thanks{Email: \href{mailto:csirik@gmail.com}{\texttt{csirik@gmail.com}}}

\begin{document}

\begin{abstract}
We study the quantum analogue of the grand-canonical optimal transport problem of Di Marino, Lewin and Nenna, in which the sum of the kinetic and interaction energies is minimized over all quantum states with a given one-particle density $\rho$ and a variable number of particles.
We prove that for Coulomb repulsion in $\R^3$ every bosonic or fermionic minimizer occupies only finitely many particle-number sectors. For spinless fermions, this answers an open question about the grand-canonical universal functional of density functional theory. We use a quantum version of $\bc$-monotonicity to bound the gap between any two occupied sectors of a minimizer and show that the quantum correction to the classical bound has optimal order. Even with two particles on average, a minimizer can have support $\{1,N\}$ for arbitrarily large~$N$.
By transferring one particle between sectors, we extend the finite support result to Riesz interactions $|x|^{-s}$ with $0<s\leq2$. We also prove that, in each occupied $n$-particle sector of a minimizer, the average interaction of one particle with all the others is bounded by a constant $C$ independent of $n$. In addition, the sum of the interaction energy and the kinetic excess is at most $Cn$. The kinetic excess is the difference between the kinetic energy and the von Weizs\"acker energy of the density.
For Coulomb repulsion and continuous $\rho$, we derive a local lower bound on the kinetic excess of any minimizer, which is proportional to the expected number of pairs.
\end{abstract}

\maketitle

\newpage
\tableofcontents
\newpage

\section{Introduction}

The Grand-Canonical Optimal Transport (GC-OT) problem introduced in~\cite{MarLewNen-25} is a generalization of the multi-marginal optimal transport problem where the number of marginals is not fixed. In the Kantorovich form it reads
\begin{equation}
\cC(\rho):=\inf\left\{\sum_{n=0}^\ii \int_{\Omega^n}c_n\,{\rm d}\bP_n\  :\ \sum_{n=0}^\ii \bP_n(\Omega^n)=1,\quad \sum_{n=1}^\ii n\, \bP_n(\cdot,\Omega^{n-1})=\rho\right\}
\label{eq:GC-OT_intro}
\end{equation}
where $\bP_n$ is a symmetric non-negative measure on $\Omega^n$ and $c_n$ is a symmetric cost. We assume that $\rho$ has finite mass and that the costs are stable (\cref{sec:problem}). The number of particles (\emph{agents} in~\cite{MarLewNen-25}) fluctuates under $\bP=(\bP_n)_{n\geq0}$, while their \emph{average} density $\rho$ is fixed. This model has its roots in Statistical Physics~\cite{Ruelle}. For the Coulomb cost
\begin{equation}
c_0=c_1=0,\qquad c_n(x_1,...,x_n)=\sum_{1\leq j<k\leq n}\frac{1}{|x_j-x_k|}
 \label{eq:Coulomb_intro}
\end{equation}
it appears in the semi-classical approximation of Density Functional Theory (DFT)~\cite{LewLieSei-18,LewLieSei-20,LewLieSei-23_DFT}, where it is the grand-canonical version of the \emph{Strictly Correlated Electron} functional~\cite{Seidl-99,SeiPerLev-99,SeiGorSav-07,ButPasGor-12,CotFriKlu-13}.

Throughout the paper we work in the physical space $\Omega=\R^3$. Most of our results hold in $\R^d$ with the same proofs and different constants. Reinstating the quantum kinetic energy in~\eqref{eq:GC-OT_intro} leads to the problem
\begin{equation}
F^\hbar(\rho):=\inf_{\substack{\sum_{n\geq0}\tr\Gamma_n=1\\ \sum_{n\geq1}\rho_{\Gamma_n}=\rho}}\;\sum_{n=0}^\ii \tr\bigg[\Big(-\hbar^2\sum_{j=1}^n\lapl_{x_j}+c_n\Big)\Gamma_n\bigg]
\label{eq:QGC-OT_intro}
\end{equation}
where each $\Gamma_n$ is now a non-negative operator acting on the space of $n$ spinless particles (bosons or fermions), $\rho_{\Gamma_n}$ is its density and $\hbar>0$ is a parameter playing the role of Planck's constant. For fermions with $\hbar^2=1/2$ and the Coulomb cost~\eqref{eq:Coulomb_intro}, this is the \emph{grand-canonical universal functional} of DFT~\cite{PerParLevBal-82,LewLieSei-23_DFT}, whereas for $\hbar=0$ we formally recover the GC-OT problem~\eqref{eq:GC-OT_intro}. The kinetic energy is to~\eqref{eq:QGC-OT_intro} what the entropy is to the regularized problem studied in~\cite[Section~6]{MarLewNen-25}: it penalizes the concentration of the probabilities $\bP_n$. The major difference is that the entropy only depends on these probabilities, whereas the kinetic energy also depends on the phases of the wave functions. These are constrained by the statistics of the particles: the wave functions are symmetric for bosons and anti-symmetric for fermions.

In DFT the particles are electrons, which are fermions. We nevertheless consider both fermions and bosons throughout. The problem for bosons is the closest to the classical one, and comparing the two cases shows which properties rely on the Pauli principle. Most of our results hold for both statistics. An exception is the existence of minimizers, which for fermions holds under weaker assumptions on the cost.

We use the same notation for a density $\rho\in L^1(\R^3)$ and for the associated measure, so that $\rho(B)=\int_B\rho(x)\,\rd x$ for every Borel set $B\subset\R^3$. In particular, $\rho(\R^3)=\int_{\R^3}\rho$ is the average number of particles.

Our goal is to extend the results of~\cite{MarLewNen-25} to the quantum problem~\eqref{eq:QGC-OT_intro}. The kernel diagonals of the $\Gamma_n$'s form a classical grand-canonical probability $\bP_{\bGamma}$ which determines the density, cost and support of $\bGamma$. The classical value $\cC(\rho)$ plus $\hbar^2\int_{\R^3}|\grad\sqrt\rho|^2$ bounds $F^\hbar(\rho)$ from below (see~\cite{Hof-77} and \cref{lem:HO}). We call a state or probability a minimizer only if it attains a finite infimum. For $F^\hbar(\rho)<\ii$, minimizers exist under super-stability for bosons and stability for fermions (\cref{thm:existence}). Their normalized components solve the corresponding canonical problems (\cref{cor:convex_hull}).

A central question in this work is the size of the \emph{support} of an optimal state $\bGamma^*=(\Gamma^*_n)_{n\geq0}$, that is, of the set of the $n$'s for which $\Gamma^*_n\neq0$. In the classical case, it was shown in~\cite[Theorem~3.15]{MarLewNen-25} that for the Coulomb cost~\eqref{eq:Coulomb_intro} in $\R^3$ any minimizer $\bP^*$ for $\cC(\rho)$ satisfies
\begin{equation}
\bP^*_N\neq0\ \text{ and }\ \bP^*_K\neq0\quad\Longrightarrow\quad (N-K)^2\leq N+K.
\label{eq:classical_NK_intro}
\end{equation}
Consequently, the support of $\bP^*$ is contained in an interval of length of order $\sqrt{\rho(\R^3)}$ around the average number $\rho(\R^3)$.

One of our main results, \cref{thm:support_Coulomb_quantum} below, is a quantum counterpart to~\eqref{eq:classical_NK_intro}.
Let $\hbar>0$ and let $\bc$ be the Coulomb cost~\eqref{eq:Coulomb_intro}. Consider bosons or fermions. Let $\rho\geq0$ be such that $\sqrt\rho\in H^1(\R^3)$ and let $\bGamma^*=(\Gamma^*_n)_{n\geq0}$ be any minimizer for $F^\hbar(\rho)$. If $\Gamma^*_N\neq0$ and $\Gamma_K^*\neq0$, then
\begin{equation}
 (N-K)^2\leq N+K+8\hbar\sqrt{(N+K)\,D(\rho_N,\rho_K)}
 \label{eq:quantum_NK_intro}
\end{equation}
where $\rho_n:=\rho_{\Gamma_n^*}/\tr(\Gamma^*_n)$ is the density of the $n$-particle component of $\bGamma^*$ and
$$D(f,g):=\frac12\iint_{\R^3\times\R^3}\frac{f(x)g(y)}{|x-y|}\,\rd x\,\rd y,\qquad D(f):=D(f,f).$$
Thus $D(f)$ is the classical Coulomb energy of $f$ and $2D(f,g)$ is the mutual Coulomb energy of $f$ and $g$. By averaging~\eqref{eq:quantum_NK_intro} over $K$ with the weights $\tr(\Gamma^*_K)$, we obtain
$$\big(N-\rho(\R^3)\big)^2\leq \Big(1+4\sqrt2\,\hbar\,\norm{\rho\ast|\cdot|^{-1}}_{L^\ii(\R^3)}^{1/2}\Big)\big(N+\rho(\R^3)\big)$$
for every $N$ such that $\Gamma^*_N\neq0$. This bounds $N$ from above and from below in terms of $\rho$ alone. In particular, $\bGamma^*$ has finite support. Moreover, the variance of the number of particles satisfies
$$\sum_{n\geq0}\tr(\Gamma^*_n)\big(n-\rho(\R^3)\big)^2\leq \rho(\R^3)+4\sqrt2\,\hbar\sqrt{\rho(\R^3)\,D(\rho)}.$$

Lewin, Lieb and Seiringer~\cite[Section~2.3]{LewLieSei-23_DFT} asked whether an optimal state for the grand-canonical universal functional always has bounded support in the particle number. For spinless fermions with Coulomb repulsion, \cref{thm:support_Coulomb_quantum} shows that this is the case and gives a bound on the particle number which is valid for every minimizer at the given density $\rho$. The same bound holds for bosons.

In the classical problem, the bound on the particle number only depends on its average $\rho(\R^3)$. This is no longer true in the quantum case. Di Marino, Lewin and Nenna~\cite[Theorem~5 and the subsequent discussion]{MarLewNen-24} constructed a Coulomb system in which an equal mixture of two- and four-electron states has lower energy than any three-electron state. They also explained how the gap can grow with the mean. In \cref{thm:necessity} the mean can stay equal to two. For arbitrarily large $N$, we construct a density for which one minimizer has support $\{1,N\}$ and every minimizer occupies sector $1$ and some sector $n\geq N$. The construction works for both statistics and shows that the quantum correction in~\eqref{eq:quantum_NK_intro} has optimal order.

The support in the particle number is also bounded for interactions which are bounded above and below by positive constants (\cref{thm:support_bounded_quantum}) and for the Riesz interactions $|x|^{-s}$ with $0<s\leq2$ (\cref{thm:support_asymp_doubling}). These results are quantum counterparts of~\cite[Theorems~3.7 and~3.11]{MarLewNen-25}. For general non-negative interactions the support in the particle number can be unbounded, even for a density of bounded support. In \cref{thm:unb_example} we construct a bounded continuous $w\geq0$ and a smooth density of compact support for which all minimizers have the same particle-number distribution, with positive weight at every $n\geq1$.

For more general interactions we use a second tool, the transfer of a single particle from one component of an optimal state to another (\cref{thm:transfer,thm:transfer_fermions}). In the classical case, \cite[Theorem~3.11]{MarLewNen-25} is proved by moving one particle into a configuration of the other component which has no point in its vicinity. By optimality, the interaction of this particle with its former companions cannot be larger than the one with its new companions, which is under control. In the quantum case, selecting the configurations which avoid a neighborhood of the particle has a kinetic energy cost. For fermions the cost is higher, since the particle must also be localized away from its new companions before the wave function can be anti-symmetrized.

The outcome is \cref{thm:support_asymp_doubling}, which covers a large class of pairwise costs. Here we state it for the Riesz interaction $w(x)=|x|^{-s}$ with $s>0$. Consider bosons or fermions and let $\bGamma^*$ be any minimizer for $F^\hbar(\rho)<\ii$. Let $r>0$ be small enough so that $\rho(B_{2r}(x))\leq1/2$ for all $x\in\R^3$. Then, for every $N\geq2$ such that $\Gamma^*_N\neq0$, we have the \emph{one-particle interaction bound}
$$\frac1N\iint_{\R^3\times\R^3}\frac{\rho^{(2)}_N(x,y)}{|x-y|^s}\,\rd x\,\rd y\leq \frac{2\,\rho(\R^3)}{r^s}+\frac{C\hbar^2}{r^2}$$
where $\rho^{(2)}_N$ is the pair density of the normalized $N$-particle component of $\bGamma^*$, with $\iint_{\R^3\times\R^3}\rho^{(2)}_N=N(N-1)$. The constant is $C=2$ for bosons and $C=2+4\pi^2$ for fermions. If in addition $s\leq2$, then
$$\Gamma^*_N\neq0\quad\Longrightarrow\quad N\leq 1+A\,\rho(\R^3)+A'\hbar^2$$
where $A$ and $A'$ only depend on $s$, $r$ and on the radius of a ball outside of which there is at most half a particle on average. If $\rho$ has bounded support, \cref{prop:unb_positive} gives an explicit bound on $N$ for every $s>0$.

The one-particle interaction bound says that the average interaction of one particle with its $N-1$ companions is bounded independently of $N$. This prevents the particles from being too close to each other on average, similarly to the diagonal estimates of~\cite{MarGerNen-23}. In the classical case $\hbar=0$, the corresponding estimate~\cite[Lemma~3.14]{MarLewNen-25} holds pointwise. For any minimizer $\bP^*$ for $\cC(\rho)$ and $N\geq2$, it gives
\begin{equation}
\sum_{\substack{1\leq j\leq N\\ j\neq i}}\frac{1}{|x_i-x_j|^s}\leq\frac{2\,\rho(\R^3)}{r^s},\qquad i=1,...,N,
\label{eq:classical_diagonal_intro}
\end{equation}
for $\bP^*_N$--almost every $(x_1,...,x_N)$. Since all the terms are positive, each of them satisfies the same bound, and therefore any two particles are at a distance at least $r\,(2\rho(\R^3))^{-1/s}$ from each other. In the quantum case, even two fermions with Coulomb repulsion can be arbitrarily close with positive probability (\cref{ex:coulomb_diagonal}).

For small $\hbar$, close pairs are exponentially unlikely (\cref{cor:exponential_diagonal}). For the Coulomb cost, with $r$ and $C$ as above, every bosonic or fermionic minimizer satisfies
$$\bP_{\bGamma^*}\Big(|x_i-x_j|\leq a\ \text{ for some }i\neq j\Big)\leq\rho(\R^3)\,e^{-\sqrt a/(2\hbar)}$$
for all $a>0$ such that $4a\,(2\rho(\R^3)/r+C\hbar^2/r^2)\leq1$. For fixed $a<r/(8\rho(\R^3))$ this holds for all sufficiently small $\hbar$. Di Marino, Gerolin and Nenna~\cite[Theorems~1.1 and~1.2]{MarGerNen-23} proved exponential decay for canonical bosonic minimizers. By exchanging one particle between two copies of the system, we obtain a canonical estimate for both statistics (\cref{thm:canonical_diagonal} and~\eqref{eq:canonical_exponential}).

In \cref{sec:structure} we study the optimizers. For bosons the problem is the classical one regularized by the Fisher information relative to a Poisson state (\cref{thm:str_Poisson}). Under~\eqref{eq:str_H}, if $\{\rho>0\}$ is connected, all bosonic minimizers occupying a given sector share the same positive normalized wave function there (\cref{thm:str_unique}). For both statistics we bound the energy excess at fixed density in terms of a truncated relative Fisher information (\cref{thm:fer_stability}). For two real wave functions $\Phi,\Phi'$ occupied by minimizers, this quantity is exactly linear in the truncation parameter. In particular, if $\Phi$ is continuous and $\Phi\Phi'\geq0$ almost everywhere, then $\Phi'$ is proportional to $\Phi$ on each nodal domain of $\Phi$ (\cref{thm:fer_nodes}$(i)$).

In \cref{sec:excess} we study the \emph{kinetic excess}, defined as the difference between the kinetic energy density and the von Weizs\"acker term $|\grad\sqrt\rho|^2$. We show that its integral per particle is bounded uniformly over the components of an optimal state (\cref{thm:exc_diagonal}). For Coulomb repulsion and a continuous density, its integral over a ball $B$ with $\overline B\subset\{\rho>0\}$ is bounded below by a positive constant times the expected number of pairs in $B$ (\cref{thm:exc_linear}). Thus the kinetic excess cannot vanish throughout $B$ if there is a positive probability of finding two particles there, even when $\rho(B)<1$ (see also \cref{thm:exc_vanishing}). For spinless fermions with bounded particle number, the bound follows from local exclusion and holds for arbitrary states (\cref{thm:exc_exclusion}). For bosons it is a consequence of the interaction and optimality.

We collect the preliminaries in \cref{sec:prelim} and state the main results in \cref{sec:results}. The proofs are in \cref{sec:proofs}, with the construction for \cref{thm:necessity,cor:necessity} in Appendix~\ref{sec:proof_necessity}. Appendix~\ref{sec:unbounded} treats densities of bounded spatial support, including the example with unbounded particle number. In Appendix~\ref{sec:swaps} we derive Euler-Lagrange equations without an external potential, used for \cref{thm:exc_linear}.

\subsection*{Acknowledgments}
The author has received funding from the ERC-2021-STG under grant agreement No.~101041487 REGAL.

\subsection*{AI disclosure}
The author made substantial use of the LLMs GPT-6.3 Astra (OpenAI) and Claude Fable 5.2, Opus 5.5 and Opus 5.6 (Anthropic) in the preparation of this work, including the development of the proofs, the writing and making the figures. The author has checked all the proofs and takes full responsibility for the content of the article.

\subsection*{Lean formalization}
The accompanying directory \texttt{lean}\footnote{\url{https://github.com/xyzw/qgc_ot}} contains a formalization of the theorems, propositions and corollaries of this paper in Lean~4 with Mathlib, prepared with the help of the same AI tools. The formal proofs use only the standard axioms of Lean and assume non-negative costs.

\newpage
\section{Preliminary notions}\label{sec:prelim}

\subsection{Grand-canonical quantum states}\label{sec:states}

We work in $\R^3$ with one-particle Hilbert space $\gh:=L^2(\R^3,\C)$. For $n\geq1$, the $n$-particle space $\gh^n$ is the subspace of $\gh^{\otimes n}=L^2((\R^3)^n,\C)$ consisting of wave functions $\Psi(x_1,\ldots,x_n)$ which are symmetric under permutations for \emph{bosons} and anti-symmetric for \emph{fermions}. We use scalar wave functions throughout, except in \cref{thm:exc_exclusion}. Unless stated otherwise, our results hold for both statistics.

In this paper, a \emph{grand-canonical (GC) quantum state} is a family $\bGamma=(\Gamma_n)_{n\geq0}$ with $\Gamma_0\in[0,1]$ and $\Gamma_n$ a non-negative self-adjoint trace-class operator on $\gh^n$ for $n\geq1$, such that
$$\Gamma_0+\sum_{n\geq1}\tr(\Gamma_n)=1.$$
In other words, $\bGamma$ is a state on the Fock space $\C\oplus\bigoplus_{n\geq1}\gh^n$ which commutes with the particle number operator. We write GC states in bold, to distinguish them from their components and from $N$-particle states. A general state on the Fock space can also have off-diagonal blocks, mapping $\gh^n$ to $\gh^m$ with $m\neq n$. Removing them gives a state which has the same density, kinetic energy and average cost, since these are all expectations of operators commuting with the particle number. Our definition is therefore no loss of generality for the problem studied here. The number $\tr(\Gamma_n)$ is the probability that there are $n$ particles in the system. The link with the classical theory is as follows. If we diagonalize $\Gamma_n=\sum_{j\geq1}\mu_j|\Psi_j\rangle\langle\Psi_j|$ with $\mu_j\geq0$ and $(\Psi_j)_{j\geq1}$ an orthonormal system in $\gh^n$, then the non-negative symmetric function
$$\bP_{\Gamma_n}(x_1,...,x_n):=\sum_{j\geq1}\mu_j|\Psi_j(x_1,...,x_n)|^2,\qquad\int_{\R^{3n}}\bP_{\Gamma_n}=\tr(\Gamma_n),$$
is the diagonal of the kernel of $\Gamma_n$. It is the density of probability that the $n$ particles are located at $x_1,...,x_n$. Thus
$$\bP_{\bGamma}:=\big(\Gamma_0\,,\,\bP_{\Gamma_1}\,,\,\bP_{\Gamma_2}\,,...\big)$$
is a GC probability in the sense of~\cite{MarLewNen-25}, which we call the \emph{classical probability of $\bGamma$}. We denote by $\mathbb E_{\bGamma}$ the expectation with respect to $\bP_{\bGamma}$. All the classical concepts are transferred to $\bGamma$ through $\bP_{\bGamma}$. For instance, the \emph{density} of $\bGamma$ is defined by
\begin{gather*}
\rho_{\bGamma}(x):=\rho_{\bP_{\bGamma}}(x)=\sum_{n\geq1}\rho_{\Gamma_n}(x),\\
\rho_{\Gamma_n}(x):=n\int_{\R^{3(n-1)}}\bP_{\Gamma_n}(x,x_2,...,x_n)\,\rd x_2\cdots\rd x_n.
\end{gather*}
Throughout we consider GC states and classical GC probabilities with finite mean particle number. For a quantum state this amounts to
$$\int_{\R^3}\rho_{\bGamma}=\sum_{n\geq1}n\,\tr(\Gamma_n)<\ii.$$
The classical probability $\bP_{\bGamma}$ does not determine $\bGamma$, since it only retains the diagonal of the kernels. In particular, the \emph{kinetic energy}
\begin{equation}
\cT(\bGamma):=\sum_{n\geq1}\tr\big(-\lapl_{\R^{3n}}\Gamma_n\big)=\sum_{n\geq1}\sum_{j\geq1}\mu_j\int_{\R^{3n}}|\grad\Psi_j|^2\ \in[0,+\ii]
\label{eq:def_kinetic}
\end{equation}
cannot be expressed in terms of $\bP_{\bGamma}$ alone. For any non-negative $\rho\in L^1(\R^3)$ we denote by
\begin{equation}
\SGC(\rho):=\Big\{\bGamma=(\Gamma_n)_{n\geq0}\ \text{GC quantum state}\ :\ \rho_{\bGamma}=\rho,\ \cT(\bGamma)<\ii\Big\}
\label{eq:QGC_set}
\end{equation}
the set of GC quantum states with density $\rho$ and a finite kinetic energy. It is well known that $\SGC(\rho)$ is empty unless $\sqrt\rho\in H^1(\R^3)$ (see \cref{lem:HO} below). The following examples show that this is the only constraint.

\begin{example}[Canonical states]\label{ex:usual}
If $\rho(\R^3)=N$ is a non-negative integer and $\sqrt\rho\in H^1(\R^3)$ there always exists a $\bGamma\in\SGC(\rho)$ with $\Gamma_n=0$ for all $n\neq N$, called a \emph{canonical state}. For $N=0$ this is the vacuum. For $N\geq1$ and bosons we can take $\Gamma_N=|\Psi\rangle\langle\Psi|$ with $\Psi=(\rho/N)^{1/2}\otimes\cdots\otimes(\rho/N)^{1/2}$, which is the equivalent of independent classical particles. For fermions it was proved in~\cite{Lieb-83b} that one can take a Slater determinant. If $\rho(\R^3)=N+t$ with $t\in(0,1)$ we can write $\rho$ as the convex combination
$$\rho=(1-t)\,\frac{N}{N+t}\rho+t\,\frac{N+1}{N+t}\rho$$
of two densities with masses $N$ and $N+1$ and use the corresponding canonical states with the weights $1-t$ and $t$, as in~\cite[Example~2.1]{MarLewNen-25}.
\end{example}

\begin{example}[Coherent states and Poisson states]\label{ex:Poisson}
For bosons, the quantum analogue of the Poisson state $\bG_\rho$ of~\cite[Example~2.2]{MarLewNen-25} is the GC quantum state $\bGamma_\rho=(\Gamma_{\rho,n})_{n\geq0}$ with
$$\Gamma_{\rho,0}=e^{-\rho(\R^3)},\qquad \Gamma_{\rho,n}=\frac{e^{-\rho(\R^3)}}{n!}\,\big|(\sqrt\rho)^{\otimes n}\big\rangle\big\langle(\sqrt\rho)^{\otimes n}\big|,$$
which is the part commuting with the particle number of the \emph{coherent state} built on $\sqrt\rho$. Its classical probability is exactly the Poisson state, $\bP_{\bGamma_\rho}=\bG_\rho$, and a calculation shows that $\cT(\bGamma_\rho)=\int_{\R^3}|\grad\sqrt\rho|^2$.
\end{example}

\subsection{Localization}\label{sec:localization}

Subsystems of a classical system with a well-defined number of particles are naturally grand-canonical~\cite[Section~2.1]{MarLewNen-25}. The same holds in the quantum case, where the corresponding construction is called \emph{geometric localization}~\cite{Lewin-11}. Consider an $N$-particle quantum state $\Gamma$, that is, a non-negative self-adjoint operator of trace one on $\gh^N$. Let $\chi,\eta:\R^3\to\R$ be two functions such that $\chi^2+\eta^2=1$. The \emph{localization of $\Gamma$ by $\chi$} is the GC quantum state $\bGamma_{|\chi}$ defined by $(\bGamma_{|\chi})_n=0$ for $n>N$ and
\begin{equation}
(\bGamma_{|\chi})_n:=\binom{N}{n}\tr_{n+1\to N}\Big[\big(\chi^{\otimes n}\otimes\eta^{\otimes(N-n)}\big)\,\Gamma\,\big(\chi^{\otimes n}\otimes\eta^{\otimes (N-n)}\big)\Big]
 \label{eq:geometric}
\end{equation}
where $\tr_{n+1\to N}$ denotes the partial trace with respect to the $N-n$ last variables. This amounts to splitting the system in two parts. A particle located at $x$ is placed in the first part with probability $\chi(x)^2$ and in the second with probability $\eta(x)^2$, independently of the other particles. The operator $(\bGamma_{|\chi})_n$ describes what the particles of the first part are doing, when there are exactly $n$ of them. From the symmetry of $\Gamma$ we find
$$\tr(\bGamma_{|\chi})=\sum_{n=0}^N\tr\big[(\bGamma_{|\chi})_n\big]=\tr\Big[(\chi^2+\eta^2)^{\otimes N}\Gamma\Big]=1$$
and
$$\rho_{\bGamma_{|\chi}}=\chi^2\rho_{\Gamma}.$$
The second part is described by the state $\bGamma_{|\eta}$ obtained by exchanging $\chi$ and $\eta$, which has the density $\eta^2\rho_\Gamma$. The definition~\eqref{eq:geometric} extends to GC quantum states by linearity. Another way to look at the localization is to see it as the partial trace associated with the isometry $u\mapsto(\chi u,\eta u)$ from $\gh$ into $\gh\oplus\gh$ and with the factorization of the Fock space of $\gh\oplus\gh$ into the tensor product of two copies of the Fock space of $\gh$, see~\cite[Appendix~A.1]{HaiLewSol-09} and~\cite[Section~3.1]{Lewin-11}.

Let $\gamma:=N\,\tr_{2\to N}(\Gamma)$ be the one-particle density matrix of $\Gamma$. Using again $\chi^2+\eta^2=1$ for the variables which are traced out, we find that the one-particle density matrix of $\bGamma_{|\chi}$ is $\chi\gamma\chi$, and that its pair density is the one of $\Gamma$ multiplied by $\chi(x)^2\chi(y)^2$. In particular, $\cT(\bGamma_{|\chi})=\tr\big[(-\lapl)(\chi\gamma\chi)\big]$.

The classical localization to a Borel set $A$ in~\cite[Eq.~(3)]{MarLewNen-25} corresponds to the sharp cut-offs $\chi=\1_A$ and $\eta=\1_{\R^3\setminus A}$, which usually produce an infinite kinetic energy in the quantum case. If $\chi$ and $\eta$ are Lipschitz, then adding the same formula for $\bGamma_{|\eta}$ gives the IMS formula
\begin{equation}
\cT(\bGamma_{|\chi})+\cT(\bGamma_{|\eta})=\tr(-\lapl\Gamma)+\int_{\R^3}\big(|\grad\chi|^2+|\grad\eta|^2\big)\rho_{\Gamma}.
\label{eq:IMS}
\end{equation}
The last term is the price to pay for splitting a quantum system in two parts. It has no classical equivalent and it will play a central role in our study of the support.

\subsection{The quantum Grand-Canonical Optimal Transport problem}\label{sec:problem}

As in~\cite{MarLewNen-25}, we consider a family of costs $\bc=(c_n)_{n\geq0}$ with
$$c_0\in\R\qquad\text{and}\qquad c_n:(\R^3)^n\to\R\cup\{+\ii\}\quad\text{for all $n\geq1$,}$$
where the functions $c_n$ are symmetric and lower semi-continuous. We assume that $\bc$ is \emph{stable}, i.e., for some $A,B\geq0$,
$$c_n(x_1,\ldots,x_n)\geq -A-Bn\qquad\text{for all $n\geq0$.}$$
The average cost of a GC quantum state $\bGamma$ is that of its classical probability,
$$\bGamma(\bc):=\bP_{\bGamma}(\bc)=c_0\Gamma_0+\sum_{n\geq1}\int_{\R^{3n}}c_n\,\rd\bP_{\Gamma_n}.$$
For any classical GC probability of density $\rho$, the negative part of the cost has expectation at most $A+B\rho(\R^3)$. The average cost is therefore well defined, possibly equal to $+\ii$. For $n\geq1$ the integral in the sum equals $\tr(c_n\Gamma_n)$, defined by monotone truncation of the multiplication operator at height $L\to\ii$. The quantum grand-canonical problem reads
\begin{equation}
\boxed{F^\hbar(\rho):=\inf_{\bGamma\in\SGC(\rho)}\Big\{\hbar^2\,\cT(\bGamma)+\bGamma(\bc)\Big\}}
\label{eq:QGC_OT}
\end{equation}
where $\hbar>0$ is a fixed parameter. The definition is the same for bosons and for fermions. Only the set $\SGC(\rho)$ depends on the statistics, through the $n$-particle spaces $\gh^n$. The internal energy is affine under convex combinations of states, so $\rho\mapsto F^\hbar(\rho)$ is convex. As in~\cite{MarLewNen-25}, a large part of the paper is devoted to costs of the form
\begin{equation}
 c_0=c_1=0,\qquad c_n(x_1,...,x_n)=\sum_{1\leq j<k\leq n}w(x_j-x_k)
 \label{eq:pairwise}
\end{equation}
where $w$ is always assumed to be even and lower semi-continuous. We call such a family $\bc$ the \emph{translation-invariant pairwise cost} with \emph{interaction potential} $w$. In this case $F^\hbar(\rho)$ is the grand-canonical universal functional $F_{\rm GC}(\rho)$ studied in~\cite[Section~2.3]{LewLieSei-23_DFT} (for spinless fermions and $\hbar^2=1/2$).

For $\hbar=0$ we formally obtain the classical problem of~\cite{MarLewNen-25}. We denote by $\PiGC(\rho)$ the set of the classical GC probabilities $\bP=(\bP_n)_{n\geq0}$ on $\R^3$ which have the density $\rho_\bP=\rho$, and by
\begin{equation}
\cC(\rho):=\inf_{\bP\in\PiGC(\rho)}\bP(\bc)
\label{eq:GC_OT}
\end{equation}
the GC-OT functional~\eqref{eq:GC-OT_intro} with $\Omega=\R^3$.

The $n$-particle (canonical) problem corresponds to restricting the infimum in~\eqref{eq:QGC_OT} to states of the form $(0,...,0,\Gamma_n,0,...)$. It is Lieb's functional~\cite{Lieb-83b}, which we denote by $F^\hbar_n(\rho)$ when $\rho(\R^3)=n$. For the vacuum we set $F^\hbar_0(0)=c_0$.

\subsection{Comparison with the classical problem}\label{sec:classical}

The first important fact is that the quantum problem is bounded from below by the classical one, plus a universal kinetic term.

\begin{lemma}[Hoffmann-Ostenhof inequality~\cite{Hof-77}]\label{lem:HO}
We set $\int_{\R^{3n}}|\grad\sqrt f|^2=+\ii$ unless $f$ has a density with square root in $H^1$. For every GC quantum state $\bGamma$ we have
\begin{equation}
 \cT(\bGamma)\geq \sum_{n\geq1}\int_{\R^{3n}}\big|\grad\sqrt{\bP_{\Gamma_n}}\big|^2\geq \int_{\R^3}\big|\grad\sqrt{\rho_{\bGamma}}\big|^2.
 \label{eq:HO}
\end{equation}
In particular,
\begin{equation}
 F^\hbar(\rho)\geq \cC(\rho)+\hbar^2\int_{\R^3}\big|\grad\sqrt{\rho}\big|^2
 \label{eq:lower_bound_classical}
\end{equation}
where $\cC(\rho)$ is the classical GC-OT functional~\eqref{eq:GC_OT}.
\end{lemma}

For GC quantum states the inequality $\cT(\bGamma)\geq\int_{\R^3}|\grad\sqrt{\rho_{\bGamma}}|^2$ is stated in~\cite[Theorem~11]{LewLieSei-23_DFT}. The \emph{Fisher information} $\int_{\R^{3n}}|\grad\sqrt{f}|^2$ appearing in~\eqref{eq:HO} is a convex function of $f\geq0$~\cite[Theorem~7.8]{LieLos-01}. Since it is in addition homogeneous of degree one, it is also sub-additive. Its relation to the quantum kinetic energy was pointed out in~\cite{SeaParDin-80}. For bosons the first inequality in~\eqref{eq:HO} is optimal and the quantum problem can be entirely rephrased in terms of classical GC probabilities.

\begin{proposition}[Bosons and the Fisher information]\label{prop:bosons}
For bosons, we have for every non-negative $\rho\in L^1(\R^3)$
\begin{equation}
F^\hbar(\rho)=\inf_{\bP\in\PiGC(\rho)}\left\{\bP(\bc)+\hbar^2\sum_{n\geq1}\int_{\R^{3n}}\big|\grad\sqrt{\bP_n}\big|^2\right\},
\label{eq:bosons_Fisher}
\end{equation}
where the infimum is restricted to the $\bP=(\bP_n)_{n\geq0}$ such that $\sqrt{\bP_n}\in H^1(\R^{3n})$ for all $n\geq1$. If $\bGamma^*$ is a minimizer for $F^\hbar(\rho)$ then $\bP_{\bGamma^*}$ is a minimizer for the right side of~\eqref{eq:bosons_Fisher}. Conversely, if $\bP^*$ is a minimizer for the right side, then the pure states $\Gamma_n^*:=|\sqrt{\bP^*_n}\rangle\langle\sqrt{\bP^*_n}|$ form a minimizer for $F^\hbar(\rho)$.
\end{proposition}

The right side of~\eqref{eq:bosons_Fisher} is a classical GC-OT problem with a convex regularization, in the same spirit as the entropic problem $\cF_T(\rho)$ of~\cite[Section~6]{MarLewNen-25}. For a fixed number of bosons, the interpretation of the Levy--Lieb functional as a multi-marginal optimal transport problem regularized by the Fisher information already appears in~\cite{MarGerNen-23}. No such reformulation exists for fermions, for which~\eqref{eq:bosons_Fisher} is only a lower bound.

The regularization can be expressed with the Poisson state $\bG_\rho$ of \cref{ex:Poisson}, whose components are $\bG_{\rho,n}=e^{-\rho(\R^3)}\rho^{\otimes n}/n!$. For two GC probabilities $\bP$ and $\bQ$ with $\sqrt{\bP_n},\sqrt{\bQ_n}\in H^1(\R^{3n})$, we introduce the \emph{relative Fisher information}
$$\cI(\bQ|\bP):=\sum_{n\geq1}\int_{\{\bP_n>0\}}\bQ_n\left|\grad\log\frac{\bQ_n}{\bP_n}\right|^2 .$$
By convention the integrand is $4\big|\grad\sqrt{\bQ_n}-\sqrt{\bQ_n/\bP_n}\,\grad\sqrt{\bP_n}\big|^2$, which vanishes almost everywhere on $\{\bQ_n=0\}$. We use the same notation for a single sector, in which case we retain just the corresponding integral and allow arbitrary masses.

\begin{proposition}[Fisher information relative to the Poisson state]\label{thm:str_Poisson}
Let $\rho\geq0$ be such that $\sqrt\rho\in H^1(\R^3)$. For every $\bP\in\PiGC(\rho)$ such that $\sqrt{\bP_n}\in H^1(\R^{3n})$ for all $n\geq1$, we have
\begin{equation}
\sum_{n\geq1}\int_{\R^{3n}}\big|\grad\sqrt{\bP_n}\big|^2=\int_{\R^3}\big|\grad\sqrt\rho\big|^2+\frac14\,\cI(\bP|\bG_\rho).
\label{eq:str_identity}
\end{equation}
The identity holds also when both sides are infinite. Consequently, for bosons,
\begin{equation}
F^\hbar(\rho)=\hbar^2\int_{\R^3}\big|\grad\sqrt\rho\big|^2+\inf_{\bP\in\PiGC(\rho)}\left\{\bP(\bc)+\frac{\hbar^2}4\,\cI(\bP|\bG_\rho)\right\},
\label{eq:str_relative}
\end{equation}
where the infimum is taken over the same probabilities as in~\eqref{eq:bosons_Fisher}.
\end{proposition}

The entropic GC-OT problem~\cite[Section~6]{MarLewNen-25} uses the relative entropy with respect to a Poisson state. Erbar, Huesmann, Jalowy and M\"uller~\cite[Eq.~(5.8)]{ErbHueJalMul-25} decompose the relative Fisher information by particle number for a homogeneous Poisson reference in a box. In~\eqref{eq:str_identity} the reference has intensity $\rho$ and the term we subtract is exactly the von Weizs\"acker energy.

\begin{example}[The case of at most one particle]\label{ex:one_particle}
Let $\bc$ be the translation-invariant pairwise cost~\eqref{eq:pairwise} with interaction potential $w\geq0$. If $\rho(\R^3)\leq1$ and $\sqrt\rho\in H^1(\R^3)$, then for bosons and for fermions
$$F^\hbar(\rho)=\hbar^2\int_{\R^3}\big|\grad\sqrt\rho\big|^2$$
and a minimizer is given by
\begin{equation}
 \bGamma^*=\big(1-\rho(\R^3)\,,\, |\sqrt\rho\rangle\langle\sqrt\rho|\,,\,0\,,...\big).
 \label{eq:Nleq1}
\end{equation}
This is the quantum version of~\cite[Eq.~(30)]{MarLewNen-25}. Indeed, $\bGamma^*$ has the density $\rho$ and no interaction, hence its energy is $\hbar^2\int_{\R^3}|\grad\sqrt\rho|^2$, and this is optimal by~\eqref{eq:lower_bound_classical} since $\cC(\rho)\geq0$. If $w>0$ almost everywhere, any other minimizer must also satisfy $\Gamma_n=0$ for all $n\geq2$, since it has no interaction energy. Contrary to the classical case, the minimizer need not be unique when the set $\{\rho>0\}$ is not connected.
\end{example}

The classical problem is recovered in the limit $\hbar\to0$. For the Riesz costs $w(x)=|x|^{-s}$ with $0<s<2$, which include the Coulomb cost, it is indeed known that
$$\lim_{\hbar\to0}F^\hbar(\rho)=\cC(\rho)$$
for every $\rho$ such that $\sqrt\rho\in H^1(\R^3)$, see~\cite[Theorem~18]{LewLieSei-23_DFT} where the limit is expressed in terms of a dilation of the density, which is equivalent by scaling. The canonical case is due to~\cite{CotFriKlu-13,BinPas-17,Lewin-18,CotFriKlu-18}. For fermions and the Coulomb cost, it is also proved in~\cite[Theorem~2]{Lewin-18} that
$$\cC_N(\rho)\leq F^\hbar_N(\rho)\leq\cC_N(\rho)+C(\hbar+\hbar^2)$$
when $\rho(\R^3)=N\geq2$, where $\cC_N(\rho)$ is the $N$-marginal optimal transport functional and $C$ is a constant depending on $N$ and $\rho$.

\subsection{Well-posedness and existence of optimizers}\label{sec:existence}

We return to general costs $\bc=(c_n)_{n\geq0}$. A stable family is called \emph{super-stable} if for every compact set $K\subset\R^3$ there exist $\eps_K>0$ and $n_K\in\N$ such that
\begin{equation}
 c_n(x_1,...,x_n)\geq -\frac{n}{\eps_K}+\eps_K\bigg(\sum_{j=1}^n\1_{K}(x_j)\bigg)^2\quad\text{for all $n\geq n_K$,}
 \label{eq:superstable}
\end{equation}
see~\cite[Definitions~2.8 and~2.12]{MarLewNen-25}. Stability implies $F^\hbar(\rho)\geq\cC(\rho)\geq -A-B\rho(\R^3)$. In the classical case super-stability was used to prevent that a positive fraction of the density be carried by a diverging number of particles with a vanishing probability. For fermions this is already prevented by the bound on the kinetic energy. Indeed, due to the Pauli principle, the kinetic energy of $n$ fermions in a compact set is at least of order $n^{5/3}\gg n$, as follows from the Lieb-Thirring inequality~\cite{LieThi-75,LieSei-09}. For bosons it can be of order $n$ only, and a bound on the kinetic energy is not sufficient, as we now illustrate.

\begin{example}[Too small costs]\label{ex:artificial2}
Consider bosons with $c_0=0$ and $c_n>0$ such that $\norm{c_n}_{L^\ii}=o(n)$, as in~\cite[Example~2.11]{MarLewNen-25}. Fix $\rho\neq0$ with $\sqrt\rho\in H^1(\R^3)$. For $N\geq\rho(\R^3)$ consider the trial state
$$\Gamma_0=1-\frac{\rho(\R^3)}{N},\qquad \Gamma_N=\frac{\rho(\R^3)}{N}\,\big|u^{\otimes N}\big\rangle\big\langle u^{\otimes N}\big|,\qquad u=\sqrt{\frac{\rho}{\rho(\R^3)}},$$
and $\Gamma_n=0$ otherwise. It has the density $\rho$, the kinetic energy $\int_{\R^3}|\grad\sqrt\rho|^2$ independent of $N$, and the cost $\bGamma(\bc)\leq \rho(\R^3)\norm{c_N}_{L^\ii}/N\to0$. From~\eqref{eq:lower_bound_classical} of \cref{lem:HO} we deduce that $F^\hbar(\rho)=\hbar^2\int_{\R^3}|\grad\sqrt\rho|^2$. This is never attained for $\rho\neq0$ since any $\bGamma\in\SGC(\rho)$ has a positive cost.
\end{example}

\begin{theorem}[Existence of optimizers]\label{thm:existence}
Let $\bc=(c_n)_{n\geq0}$ be a stable family of lower semi-continuous costs. For bosons we assume in addition that $\bc$ is super-stable.
Then, for every $\rho$ such that $F^\hbar(\rho)<\ii$, there exists a minimizer $\bGamma^*\in\SGC(\rho)$ for $F^\hbar(\rho)$. Moreover, $\rho\mapsto F^\hbar(\rho)$ is convex.
\end{theorem}

For fermions and pairwise costs the result is stated in~\cite[Theorem~4]{LewLieSei-23_DFT}.

The following relation with the canonical problems appears in~\cite{LewLieSei-23_DFT}. Its proof is the same as for~\cite[Corollary~2.17]{MarLewNen-25}.

\begin{corollary}[Convex hull]\label{cor:convex_hull}
Under the assumptions of \cref{thm:existence}, we have for every $\rho$ such that $F^\hbar(\rho)<\ii$
\begin{equation}
 F^\hbar(\rho)=\min_{\substack{\alpha_n\geq0,\ \sum_{n\geq0}\alpha_n=1\\ \rho_n\geq0,\ \rho_n(\R^3)=n\\ \rho=\sum_{n\geq1}\alpha_n\rho_n}}\;\sum_{n\geq0}\alpha_n\,F^\hbar_n(\rho_n).
 \label{eq:convex_hull}
\end{equation}
Here $\rho_0=0$, $F^\hbar_0(0)=c_0$ and terms with $\alpha_n=0$ are omitted. If $\bGamma^*$ minimizes $F^\hbar(\rho)$, an optimal decomposition is given by $\alpha_n=\tr(\Gamma_n^*)$ and $\rho_n=\rho_{\Gamma_n^*}/\alpha_n$ for $n\geq1$ with $\alpha_n>0$. Whenever $\alpha_n>0$, the state $\Gamma_n^*/\alpha_n$ minimizes $F^\hbar_n(\rho_n)$.
\end{corollary}

The densities $\rho_n$ of the components of an optimal state will play an important role in the sequel.

\subsection{Support and components of a state}\label{sec:support_def}

Let $\bGamma^*$ be a minimizer for $F^\hbar(\rho)<\ii$, which exists under the assumptions of \cref{thm:existence}. We ask how many of the $\Gamma^*_n$'s are non-zero. Following~\cite[Definition~3.1]{MarLewNen-25}, we call
$$\boxed{\supp(\bGamma):=\left\{n\geq0\ :\ \Gamma_n\neq0\right\}}$$
the \emph{support} in $n$ of the GC quantum state $\bGamma=(\Gamma_n)_{n\geq0}$. We say that $\bGamma$ has \emph{compact support} if this set is bounded. Clearly $\supp(\bGamma)=\supp(\bP_{\bGamma})$. For fermions, a single minimizer of finite support improves the approximation by canonical problems~\cite[discussion after Theorem~5]{LewLieSei-23_DFT}. If the supports of all the minimizers are contained in $[0,N]$, then $F^\hbar(\rho)$ has the same value and the same minimizers as the truncated problem
\begin{equation}
\label{pb:truncated}
F^\hbar_{\leq N}(\rho):=\inf_{\substack{\bGamma\in\SGC(\rho)\\ {\rm Supp}(\bGamma)\subset[0,N]}}\Big\{\hbar^2\,\cT(\bGamma)+\bGamma(\bc)\Big\}.
\end{equation}

We introduce some notation for the components of the minimizer $\bGamma^*$. For $n\in{\rm Supp}(\bGamma^*)$ we denote by
$$\boxed{\hat\Gamma_n:=\frac{\Gamma_n^*}{\tr(\Gamma_n^*)}}$$
the normalized $n$-particle component of $\bGamma^*$ and by
\begin{align*}
\rho_n(x)&:=n\int_{\R^{3(n-1)}}\bP_{\hat\Gamma_n}(x,x_2,...,x_n)\,\rd x_2\cdots\rd x_n,\\
\rho^{(2)}_n(x,y)&:=n(n-1)\int_{\R^{3(n-2)}}\bP_{\hat\Gamma_n}(x,y,x_3,...,x_n)\,\rd x_3\cdots\rd x_n,\\
\gamma_n&:=n\tr_{2\to n}\big(\hat\Gamma_n\big)
\end{align*}
its density, pair density and one-particle density matrix, respectively. The latter is an operator on $\gh$ with kernel $\gamma_n(x,y)$ satisfying $\gamma_n(x,x)=\rho_n(x)$. We have $\int_{\R^3}\rho_n=n$ and $\iint_{\R^3\times\R^3}\rho_n^{(2)}=n(n-1)$. We use the convention that $\rho_0=0$, $\rho_0^{(2)}=\rho_1^{(2)}=0$ and $\gamma_0=0$. Note that $\rho=\sum_{n\geq1}\tr(\Gamma^*_n)\rho_n$. To lighten the notation we do not put a star on $\hat\Gamma_n$, $\rho_n$, $\rho^{(2)}_n$ and $\gamma_n$, although they depend on $\bGamma^*$. They refer to the normalized components, whereas $\Gamma^*_n$ is not normalized.

For a minimizer, every finite convex combination of the normalized components is itself optimal at its own density. We identify $\hat\Gamma_n$ with the GC state supported in the $n$-particle sector, with $\hat\Gamma_0$ denoting the vacuum.

\begin{proposition}[The components are optimal, jointly and separately]\label{prop:str_face}
Let $\bGamma^*$ be a minimizer for $F^\hbar(\rho)<\ii$. Let $(\alpha_n)_{n\geq0}$ be non-negative numbers with $\sum_{n\geq0}\alpha_n=1$, only finitely many of which are non-zero, all for $n\in{\rm Supp}(\bGamma^*)$. Then $\sum_{n\geq0}\alpha_n\hat\Gamma_n$ is a minimizer for $F^\hbar\big(\sum_{n\geq0}\alpha_n\rho_n\big)$ and
$$F^\hbar\Big(\sum_{n\geq0}\alpha_n\rho_n\Big)=\sum_{n\geq0}\alpha_n\,F^\hbar_n(\rho_n).$$
In particular, $F^\hbar(\rho_n)=F_n^\hbar(\rho_n)$ for every $n\in{\rm Supp}(\bGamma^*)$.
\end{proposition}

Thus $F^\hbar$ is affine on the convex hull of the densities $\rho_n$ of the occupied sectors. In particular, if $\rho(\R^3)=N\in\N$ and $F^\hbar(\rho)<\ii$ is attained, then $F^\hbar(\rho)=F^\hbar_N(\rho)$ if and only if $\rho$ is the density of the normalized $N$-particle component of some grand-canonical minimizer.

\subsection{Classes of pairwise costs}\label{sec:costs}

For the translation-invariant pairwise cost~\eqref{eq:pairwise} with interaction potential $w$, we introduce
$$D_w(f,g):=\frac12\iint_{\R^3\times\R^3}w(x-y)f(x)g(y)\,\rd x\,\rd y,\qquad D_w(f):=D_w(f,f).$$
We say that $w\geq0$ is \emph{of positive type} when
$$\iint_{\R^3\times\R^3} w(x-y)f(x)\overline{f(y)}\,\rd x\,\rd y\geq0$$
for every $f\in L^1(\R^3,\C)$ such that $D_w(|f|)<\ii$. This is the case of the Coulomb potential $w(x)=|x|^{-1}$.

We also introduce like in~\cite[Definition~3.10]{MarLewNen-25}
\begin{equation}
 \left\{\begin{aligned}
 m(r)&:=\inf \{ w(x) \; : \; |x| \leq  r\},\\
 M(r)&:= \sup \{ w(x) \; : \; |x| \geq r \}.
 \end{aligned}\right.
 \label{eq:def_m_M}
\end{equation}
These two functions are non-increasing and satisfy $m\leq M$. We recall that $w$ is called \emph{asymptotically doubling} if there exist $C>0$ and $R\geq0$ such that
\begin{equation}
m(2r) \geq C\,  M(r)\qquad\text{for all $r\geq R$.}
\label{eq:asymp_doubling}
\end{equation}
Roughly speaking, the interaction decreases at most by a constant factor when the distance is doubled, which excludes for instance exponentially decaying costs. If $w\geq0$ satisfies~\eqref{eq:asymp_doubling}, we can take $0<C\leq1$ by decreasing $C$ if necessary. For a Riesz cost $w(x)=|x|^{-s}$ with $s>0$ we have $m(r)=M(r)=r^{-s}$ and~\eqref{eq:asymp_doubling} holds with $C=2^{-s}$ and $R=0$.

For the Coulomb cost~\eqref{eq:Coulomb_intro} we write $D$ for $D_w$ as in the introduction.

\subsection{Exchange arguments in the classical case}\label{sec:classical_exchange}

In this paper we use quantum versions of two arguments from the classical case, which we recall here. The main tool for studying the support of an optimizer is the $\bc$-monotonicity~\cite[Lemma~3.5]{MarLewNen-25}. For the translation-invariant pairwise cost~\eqref{eq:pairwise} with interaction potential $w$, it states that if $\bP^*$ is a minimizer for $\cC(\rho)<\ii$ with $\bP^*_N\neq0$ and $\bP^*_K\neq0$, then
\begin{multline}
 \sum_{i\in I}\sum_{k\in J}w(x_i-y_k)+\sum_{i\in I^c}\sum_{k\in J^c}w(x_i-y_k)\\
 \geq \sum_{i\in I}\sum_{j\in I^c}w(x_i-x_j)+\sum_{k\in J}\sum_{\ell\in J^c}w(y_k-y_\ell)
 \label{eq:cmonot_c2}
\end{multline}
for every $I\subset\{1,...,N\}$ and $J\subset\{1,...,K\}$, $\bP^*_N\otimes \bP^*_K$--almost everywhere. In other words, consider two independent copies $X=(x_1,...,x_N)$ and $Y=(y_1,...,y_K)$ of the system and exchange the particles $X_{I^c}=(x_i)_{i\in I^c}$ of the first with the particles $Y_J=(y_k)_{k\in J}$ of the second. Then the total cost of the two new systems $(X_I,Y_J)$ and $(X_{I^c},Y_{J^c})$ cannot be smaller than that of $X$ and $Y$. Together they contain the same points as $X$ and $Y$, so that the exchange does not change the total density and provides a competitor for $\cC(\rho)$.

It is important here that $N$ and $K$ can be different. Only the total density is prescribed, so that particles can be moved from one component to another. Since the average number of particles is $\rho(\R^3)$, there is always an occupied component with $K\leq\rho(\R^3)$ particles. When $N$ is much larger than $K$, one expects a particle to interact less with the $K$-particle component than with its $N-1$ companions, so that moving it would lower the cost. This is how $N$ can be bounded in terms of $\rho(\R^3)$.

The second argument, on which the proof of~\cite[Theorem~3.11]{MarLewNen-25} for asymptotically doubling costs relies, is the special case where \emph{a single particle} is moved from one component $\bP_N^*$ of the minimizer to another component $\bP^*_K$. This corresponds to taking $I=\{1,...,N\}\setminus\{i\}$ and $J=\emptyset$ in~\eqref{eq:cmonot_c2}, which gives
\begin{equation}
\sum_{\substack{1\leq j\leq N\\ j\neq i}}w(x_i-x_j)\leq\sum_{k=1}^Kw(x_i-y_k)
\label{eq:move_one}
\end{equation}
for every $i\in\{1,...,N\}$, $\bP_N^*\otimes\bP^*_K$--almost everywhere. The left side is the interaction of the particle $i$ with its $N-1$ companions. The right side is its interaction with the system it is moved to, and it can be made small by choosing a favorable configuration $Y=(y_1,...,y_K)$ which has no point close to $x_i$. That such configurations exist follows from a kind of law of large numbers~\cite[Lemmas~3.12--3.14]{MarLewNen-25}.

\section{Main results}\label{sec:results}

We now present our main results. The proofs may be found in \cref{sec:proofs}, except for those of \cref{thm:necessity} and \cref{cor:necessity}, which are given in Appendix~\ref{sec:proof_necessity}.

\subsection{Quantum exchange monotonicity}\label{sec:monotonicity}

In the quantum case $\bP_{\bGamma^*}$ is always absolutely continuous, and one cannot expect a pointwise property such as the classical $\bc$-monotonicity~\eqref{eq:cmonot_c2}. Moreover, selecting which particles are exchanged depending on their positions requires localizing them. By the uncertainty principle this has a kinetic energy cost, as we have seen in~\eqref{eq:IMS}.

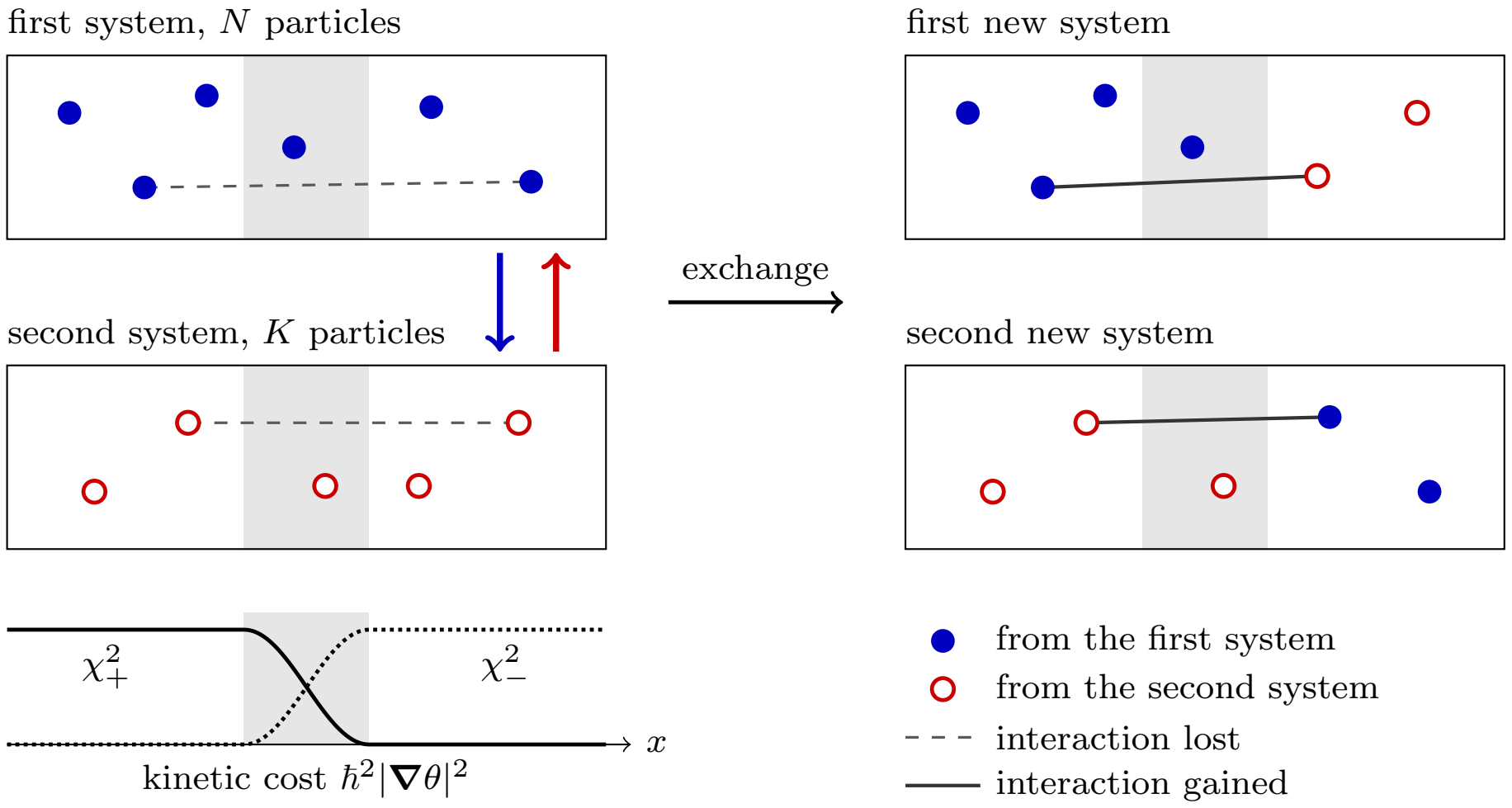
\begin{figure}[ht]
\centering
\begin{tikzpicture}[y=0.92cm,
  first/.style={circle,fill=blue!75!black,draw=blue!75!black,inner sep=0pt,minimum size=5pt},
  second/.style={circle,fill=white,draw=red!80!black,line width=0.9pt,inner sep=0pt,minimum size=5pt},
  lost/.style={dashed,line width=0.6pt,black!65},
  gained/.style={line width=0.8pt,black!80},
  lab/.style={font=\footnotesize}]
\foreach \a in {0,7.2}{
  \fill[black!10] (\a+1.9,0) rectangle (\a+2.9,1.6);
  \fill[black!10] (\a+1.9,-2.7) rectangle (\a+2.9,-1.1);
  \draw (\a,0) rectangle (\a+4.8,1.6);
  \draw (\a,-2.7) rectangle (\a+4.8,-1.1);
}
\node[lab,above right,inner xsep=0pt] at (0,1.6) {first system, $N$ particles};
\node[lab,above right,inner xsep=0pt] at (0,-1.1) {second system, $K$ particles};
\node[lab,above right,inner xsep=0pt] at (7.2,1.6) {first new system};
\node[lab,above right,inner xsep=0pt] at (7.2,-1.1) {second new system};
\draw[->,line width=0.9pt] (5.3,-0.55) -- node[lab,above] {exchange} (6.7,-0.55);
\draw[->,line width=1.4pt,blue!75!black] (3.95,-0.12) -- (3.95,-0.98);
\draw[->,line width=1.4pt,red!80!black] (4.4,-0.98) -- (4.4,-0.12);
\draw[lost] (1.1,0.45) -- (4.2,0.5);
\draw[lost] (1.45,-1.6) -- (4.1,-1.6);
\draw[gained] (8.3,0.45) -- (10.5,0.55);
\draw[gained] (8.65,-1.6) -- (10.6,-1.55);
\foreach \x/\y in {0.5/1.1,1.1/0.45,1.6/1.25,2.3/0.8,3.4/1.15,4.2/0.5} \node[first] at (\x,\y) {};
\foreach \x/\y in {0.7/0.5,1.45/1.1,2.55/0.55,3.3/0.55,4.1/1.1} \node[second] at (\x,\y-2.7) {};
\foreach \x/\y in {0.5/1.1,1.1/0.45,1.6/1.25,2.3/0.8} \node[first] at (\x+7.2,\y) {};
\foreach \x/\y in {3.3/0.55,4.1/1.1} \node[second] at (\x+7.2,\y) {};
\foreach \x/\y in {0.7/0.5,1.45/1.1,2.55/0.55} \node[second] at (\x+7.2,\y-2.7) {};
\foreach \x/\y in {3.4/1.15,4.2/0.5} \node[first] at (\x+7.2,\y-2.7) {};
\begin{scope}[yshift=-4.05cm]
  \fill[black!10] (1.9,0) rectangle (2.9,1.15);
  \draw[->] (0,0) -- (5,0) node[lab,right] {$x$};
  \draw[line width=0.9pt] (0,1) -- plot[domain=1.9:2.9,samples=40] (\x,{cos(90*(\x-1.9))^2}) -- (4.8,0);
  \draw[line width=0.9pt,densely dotted] (0,0) -- plot[domain=1.9:2.9,samples=40] (\x,{sin(90*(\x-1.9))^2}) -- (4.8,1);
  \node[lab,below] at (0.8,1) {$\chi_+^2$};
  \node[lab,below] at (4.0,1) {$\chi_-^2$};
  \node[lab,below] at (2.4,0) {kinetic cost $\hbar^2|\grad\theta|^2$};
\end{scope}
\begin{scope}[shift={(7.2,-3.5)}]
  \node[first] at (0.3,0) {}; \node[lab,right] at (0.6,0) {from the first system};
  \node[second] at (0.3,-0.42) {}; \node[lab,right] at (0.6,-0.42) {from the second system};
  \draw[lost] (0,-0.84) -- (0.6,-0.84); \node[lab,right] at (0.6,-0.84) {interaction lost};
  \draw[gained] (0,-1.26) -- (0.6,-1.26); \node[lab,right] at (0.6,-1.26) {interaction gained};
\end{scope}
\end{tikzpicture}
\caption{One outcome of the independent assignments used for bosons in \cref{thm:qmonot}. The function $\theta$ increases from $0$ to $\pi/2$ across the gray layer. The particles to the left of the layer stay in their original system and those to the right change systems (vertical arrows). Inside the layer, each particle changes systems with probability $\chi_-^2$. In each system we show one pair that is separated (dashed) and one that is put together (solid). For fermions the picture describes only the direct contribution to the interaction energy.}
\label{fig:exchange}
\end{figure}

For this reason we use a \emph{soft} exchange which depends continuously on the positions of the particles. Let $\theta:\R^3\to[0,\pi/2]$ be a Lipschitz function and
$$\boxed{\chi_+(x):=\cos\theta(x),\qquad \chi_-(x):=\sin\theta(x),}$$
so that
$$\chi_+(x)^2+\chi_-(x)^2=1.$$
For bosons we assign the particles to the two new systems independently, given their positions (see \cref{fig:exchange}). A particle of the first system located at $x$ goes to the first new system with probability $\chi_+(x)^2$ and to the second with probability $\chi_-(x)^2$. For the particles of the second system we interchange the two probabilities. Then
\begin{equation}
 \boxed{m_\theta(x,y):=\chi_+(x)^2\chi_-(y)^2+\chi_-(x)^2\chi_+(y)^2}
 \label{eq:def_m_theta}
\end{equation}
is the probability that two particles located at $x$ and $y$ and belonging to the same system get separated. It is also the probability that two particles from different systems are put together.

For fermions such a random assignment is not possible, since particles from different systems must have an anti-symmetric wave function when they are put together. Instead, we give each particle a label, called its \emph{species}, which indicates the system to which it belongs. The exchange is then a rotation of the label of a particle at $x$ by the angle $\theta(x)$, so that the particle changes system with the same probability $\chi_-(x)^2$ as for bosons. When two particles from different systems end up in the same one, we cannot tell which of them has changed system. The interference between these two possibilities gives rise to the exchange term in~\eqref{eq:qmonot}, see \cref{sec:proof_qmonot}.

We use the notation $\hat\Gamma_n$, $\rho_n$, $\rho^{(2)}_n$ and $\gamma_n$ of \cref{sec:support_def} for the components of a minimizer $\bGamma^*$, and $D_w$ as in \cref{sec:costs}.

For $w\geq0$ and $N,K\in\supp(\bGamma^*)$ with $D_w(\rho_N,\rho_K)<\ii$, we define the \emph{exchange term} by $\gX_{N,K}(\theta):=0$ for bosons and
\begin{equation}
\boxed{\gX_{N,K}(\theta):=\frac12\iint_{\R^3\times\R^3} w(x-y)\sin2\theta(x)\sin2\theta(y)\gamma_N(x,y)\gamma_K(y,x)\,\rd x\,\rd y}
 \label{eq:def_exchange}
\end{equation}
for fermions. The integral converges absolutely since $|\gamma_N(x,y)|^2\leq\rho_N(x)\rho_N(y)$, so that $|\gX_{N,K}(\theta)|\leq D_w(\rho_N,\rho_K)$. If $w$ is of positive type, then $\gX_{N,K}(\theta)\geq0$, as we will see in \cref{sec:proof_qmonot}.

\begin{theorem}[Quantum exchange monotonicity]\label{thm:qmonot}
\label{lem:qmonot}
Let $\bc=(c_n)_{n\geq0}$ be the translation-invariant pairwise cost~\eqref{eq:pairwise} with interaction potential $w\geq0$. Assume that $F^\hbar(\rho)<\ii$ admits a minimizer $\bGamma^*$ which satisfies $\Gamma^*_N\neq0$ and $\Gamma^*_K\neq0$ for some $N,K\geq0$, with $D_w(\rho_N,\rho_K)<\ii$. Then for every Lipschitz function $\theta:\R^3\to[0,\pi/2]$ we have
\begin{multline}
\frac12\iint_{\R^3\times\R^3}w(x-y)\,m_\theta(x,y)\,\big(\rho^{(2)}_N(x,y)+\rho^{(2)}_K(x,y)\big)\,\rd x\,\rd y\\
\leq \iint_{\R^3\times\R^3}w(x-y)\,m_\theta(x,y)\,\rho_N(x)\rho_K(y)\,\rd x\,\rd y\\
+\hbar^2\int_{\R^3}|\grad\theta|^2(\rho_N+\rho_K)-\gX_{N,K}(\theta).
\label{eq:qmonot}
\end{multline}
\end{theorem}

Since $\bGamma^*$ is optimal, exchanging particles as above cannot lower the total energy, and this is what~\eqref{eq:qmonot} expresses. The left side is the interaction energy lost when particles of the same system get separated. On the right side, the first integral is the interaction energy gained when particles from different systems are put together, and the second one is the kinetic energy cost of the soft exchange. For fermions, the interaction gained is corrected by the exchange term $\gX_{N,K}(\theta)$, which lowers it when $w$ is of positive type.

\begin{example}[Sharp exchanges in the classical case]\label{ex:sharp_exchange}
Let $A\subset\R^3$ be a Borel set. Formally set $\hbar=0$ and $\theta=\frac\pi2\1_{A^c}$ in~\eqref{eq:qmonot}. Then
$$m_\theta(x,y)=\1_A(x)\1_{A^c}(y)+\1_{A^c}(x)\1_A(y),\qquad \gX_{N,K}(\theta)=0.$$
For a classical minimizer $\bP^*$ we obtain the same inequality by taking
$$I=\{i\,:\,x_i\in A\},\qquad J=\{k\,:\,y_k\notin A\}$$
in the classical $\bc$-monotonicity inequality~\eqref{eq:cmonot_c2}, integrating against $\bP_N^*\otimes\bP_K^*$ and dividing by its total mass. This choice of $I$ and $J$ is used for the Coulomb cost in~\cite{MarLewNen-25}. For $\hbar>0$, the Lipschitz condition in \cref{thm:qmonot} rules out such sharp exchanges for nontrivial $A$.
\end{example}

In \cref{sec:uniform,sec:Coulomb} we apply \cref{thm:qmonot} with two different choices of $\theta$. We first take $\theta$ constant, which has no kinetic energy cost, and then a smooth version of the half spaces used in the classical case, which is adapted to the Coulomb cost.

\subsection{Uniform exchanges and bounded costs}\label{sec:uniform}

The simplest choice in \cref{thm:qmonot} is to take $\theta$ \emph{constant}. The exchange then has no kinetic energy cost. For $\theta\equiv\pi/4$ each boson changes systems with probability $1/2$, independently of the others. For both statistics we have $m_\theta\equiv1/2$ and the exchange term in~\eqref{eq:qmonot} is $\gX_{N,K}(\pi/4)=X_w(\gamma_N,\gamma_K)$, where the \emph{exchange energy} $X_w(\gamma_N,\gamma_K)$ of $\gamma_N$ and $\gamma_K$ vanishes for bosons and is given by
$$X_w(\gamma_N,\gamma_K):=\frac12\iint_{\R^3\times\R^3}w(x-y)\gamma_N(x,y)\gamma_K(y,x)\rd x\,\rd y$$
for fermions. We obtain the following result, which does not depend on $\hbar$.

\begin{corollary}[Uniform exchange]\label{cor:uniform}
Let $\bc=(c_n)_{n\geq0}$ be the translation-invariant pairwise cost~\eqref{eq:pairwise} with interaction potential $w\geq0$. Assume that $F^\hbar(\rho)<\ii$ admits a minimizer $\bGamma^*$ which satisfies $\Gamma^*_N\neq0$ and $\Gamma^*_K\neq0$ for some $N,K\geq0$, with $D_w(\rho_N,\rho_K)<\ii$. Then we have
\begin{multline}
\frac12\iint_{\R^3\times\R^3}w(x-y)\big(\rho^{(2)}_N(x,y)+\rho^{(2)}_K(x,y)\big)\,\rd x\,\rd y\\
\leq 2D_w(\rho_N,\rho_K)-2X_w(\gamma_N,\gamma_K).
\label{eq:uniform_exchange}
\end{multline}
\end{corollary}

Note that the right side of~\eqref{eq:uniform_exchange} is always bounded by $4D_w(\rho_N,\rho_K)$, and by $2D_w(\rho_N,\rho_K)$ when $w$ is of positive type.

The left side of~\eqref{eq:uniform_exchange} is the sum of the interaction energies of the two components $\hat\Gamma_N$ and $\hat\Gamma_K$. The right side is their mutual interaction in a mean-field picture, with the exchange correction for fermions. The two sides of~\eqref{eq:uniform_exchange} would coincide for $N=K$ and $\hat\Gamma_N$ a Slater determinant. Taking $K=N$ we obtain an upper bound on the interaction energy of each component of an optimizer. Averaging over $N$ and $K$ gives a similar bound for the optimizer itself.

\begin{corollary}[Indirect energy]\label{cor:indirect}
Let $\bc=(c_n)_{n\geq0}$ be the translation-invariant pairwise cost~\eqref{eq:pairwise} with interaction potential $w\geq0$. Let $\bGamma^*$ be a minimizer for $F^\hbar(\rho)<\ii$.
\begin{itemize}
\item[(i)] \emph{(Components)}. If $\Gamma^*_N\neq0$ for some $N\geq1$, with $D_w(\rho_N)<\ii$, then
\begin{equation}
\frac12\iint_{\R^3\times\R^3}w(x-y)\rho^{(2)}_N(x,y)\,\rd x\,\rd y\leq D_w(\rho_N)-X_w(\gamma_N),
\label{eq:indirect}
\end{equation}
where $X_w(\gamma_N):=X_w(\gamma_N,\gamma_N)\geq0$.
\item[(ii)] \emph{(Optimizer)}. If $D_w(\rho)<\ii$, then
\begin{equation}
\bGamma^*(\bc)\leq D_w(\rho)-X_w(\gamma),\qquad \gamma:=\sum_{n\geq1}\tr(\Gamma^*_n)\,\gamma_n,
\label{eq:indirect_total}
\end{equation}
where $X_w(\gamma):=X_w(\gamma,\gamma)\geq0$.
\end{itemize}
\end{corollary}

In particular, the indirect energies of $\hat\Gamma_N$ and of $\bGamma^*$, which are the differences between the interaction energy and $D_w(\rho_N)$ or $D_w(\rho)$, respectively, are non-positive for bosons and for fermions.

There is also a direct way to obtain \cref{cor:indirect}. For fermions, the quasi-free state with one-particle density matrix $\gamma$ has the same density and kinetic energy as $\bGamma^*$, and its interaction energy is $D_w(\rho)-X_w(\gamma)$ by Wick's formula~\cite[Section~3.3]{LewLieSei-20}. For bosons one can use the Poisson state of \cref{ex:Poisson} and the Hoffmann-Ostenhof inequality. The same comparisons apply to $\hat\Gamma_N$ by \cref{prop:str_face}. The exchange argument gives in addition~\eqref{eq:uniform_exchange} for two distinct sectors.

When the vacuum is occupied, taking $K=0$ in~\eqref{eq:uniform_exchange} gives a strong restriction on the support.

\begin{corollary}[Occupied vacuum]\label{cor:vacuum}
Let $\bc=(c_n)_{n\geq0}$ be the translation-invariant pairwise cost~\eqref{eq:pairwise} with interaction potential $w\geq0$ such that $w>0$ almost everywhere. Let $\bGamma^*$ be a minimizer for $F^\hbar(\rho)<\ii$ with $\Gamma^*_0\neq0$. Then
$$\supp(\bGamma^*)\subset\{0,1\}\qquad\text{and}\qquad\rho(\R^3)=1-\Gamma^*_0<1.$$
\end{corollary}

This is the quantum version of~\cite[Lemma~3.6]{MarLewNen-25}. For the converse, see \cref{ex:one_particle}.

Our next application is the quantum analogue of~\cite[Theorem~3.7]{MarLewNen-25}, for an interaction potential such that $0<m\leq w\leq M<\ii$ on $\R^3$. It is well known that $F^\hbar(\rho)<\ii$ if and only if $\sqrt\rho\in H^1(\R^3)$ in this case (see \cref{ex:usual} and \cref{lem:HO}), and minimizers then exist by \cref{thm:existence} since the cost is super-stable.

\begin{theorem}[Support for bounded repulsive costs]\label{thm:support_bounded_quantum}
Let $\bc=(c_n)_{n\geq0}$ be the translation-invariant pairwise cost~\eqref{eq:pairwise} with an interaction potential $w$ such that
$0<m\leq w\leq M<\ii$
on $\R^3$. Let $\rho\geq0$ be such that $\sqrt\rho\in H^1(\R^3)$ and $\rho(\R^3)>1$. Then any minimizer $\bGamma^*$ for $F^\hbar(\rho)$ has a compact support, with
\begin{equation}
 {\rm Supp}(\bGamma^*)\subset
\left[\frac{\lfloor\rho(\R^3)\rfloor}{r}\;,\; 1+r\big(\lceil\rho(\R^3)\rceil-1\big)\right],\quad
r=\begin{cases}
\dps\frac{2M}{m}&\text{for bosons,}\\[0.3cm]
\dps\frac{4M}{m}&\text{for fermions.}
\end{cases}
 \label{eq:support_bounded_cost}
\end{equation}
For fermions one can take $r=2M/m$ if $w$ is of positive type.
\end{theorem}

The estimate~\eqref{eq:support_bounded_cost} is independent of $\hbar$. In the classical case the same holds with $r=M/m$~\cite[Theorem~3.7]{MarLewNen-25}, by moving a single particle from one system to the other. \cref{sec:asymp_doubling} gives the same constant for bosons.

\subsection{Exchanges across hyperplanes: the Coulomb cost}\label{sec:Coulomb}

We now turn to the Coulomb cost~\eqref{eq:Coulomb_intro}, our main case of interest. As for bounded costs, $F^\hbar(\rho)<\ii$ if and only if $\sqrt\rho\in H^1(\R^3)$, and minimizers then exist since the Coulomb cost is super-stable~\cite[Section~3.3]{MarLewNen-25}.

Recall from~\cite[Theorem~3.15]{MarLewNen-25} that in the classical case any minimizer $\bP^*$ for $\cC(\rho)$ with $\rho(\R^3)>1$ satisfies
\begin{multline}
{\rm Supp}(\bP^*)\subset\\
\left[\lfloor\rho(\R^3)\rfloor-\frac12\sqrt{8\lfloor\rho(\R^3)\rfloor+9}+\frac32\;,\;
\lceil\rho(\R^3)\rceil+\frac12\sqrt{8\lceil\rho(\R^3)\rceil-7}-\frac12\right].
 \label{eq:support_Coulomb}
\end{multline}
The proof of~\eqref{eq:classical_NK_intro} in~\cite{MarLewNen-25} combines $\bc$-monotonicity~\eqref{eq:cmonot_c2} with the hyperplane argument of~\cite{FraKilNam-16,FraNamBos-18}. One exchanges all particles on one side of a hyperplane between two configurations. Averaging over the position and orientation of the hyperplane produces a factor proportional to $|x-y|$ for each separated pair. This cancels the Coulomb potential, leaving only the particle numbers.

In the quantum problem we smooth the transition across the hyperplane over a distance $\ell$, at a kinetic energy cost of order $\hbar^2/\ell^2$ per particle in the transition region. For bosons, \cref{prop:bosons} allows us to make the exchange directly on the classical probabilities. For fermions the merged system must satisfy the Pauli principle. We regard the two systems as two species and rotate them through a position-dependent angle (see the proof of \cref{thm:qmonot}). The resulting exchange term~\eqref{eq:def_exchange} has a favorable sign for interactions of positive type, including Coulomb repulsion.

The following is the quantum version of~\cite[Theorem~3.15]{MarLewNen-25}, that is, of~\eqref{eq:classical_NK_intro} and~\eqref{eq:support_Coulomb}.

\begin{theorem}[Support for Coulomb cost: the quantum case]\label{thm:support_Coulomb_quantum}
Let $\hbar>0$ and let $\bc$ be the Coulomb cost~\eqref{eq:Coulomb_intro}. Consider bosons or fermions. Let $\rho\geq0$ be such that $\sqrt\rho\in H^1(\R^3)$ and let $\bGamma^*$ be any minimizer for $F^\hbar(\rho)$. Let $\rho_n$ be the density of the normalized $n$-particle component of $\bGamma^*$, as defined in \cref{sec:support_def}.

\begin{itemize}
\item[(i)] \emph{(Pairs)}. For all $N,K\in{\rm Supp}(\bGamma^*)$ we have
\begin{equation}
(N-K)^2\leq N+K+8\hbar\sqrt{(N+K)\,D(\rho_N,\rho_K)}.
\label{eq:quantum_NK}
\end{equation}

\item[(ii)] \emph{(Support)}. The minimizer $\bGamma^*$ has a compact support. More precisely, for every $K\in{\rm Supp}(\bGamma^*)$ we have
\begin{equation}
{\rm Supp}(\bGamma^*)\subset
\left[K+\frac{a_K}2-\frac12\sqrt{a_K^2+8a_KK}\;,\;
K+\frac{a_K}2+\frac12\sqrt{a_K^2+8a_KK}\right]
 \label{eq:support_Coulomb_quantum}
\end{equation}
where
\begin{equation}
a_K:=1+4\sqrt2\,\hbar\,\norm{\rho_K\ast|\cdot|^{-1}}_{L^\ii(\R^3)}^{1/2}<\ii.
\label{eq:def_a_K}
\end{equation}
For every $N\in{\rm Supp}(\bGamma^*)$ we also have the bound
\begin{equation}
 \big(N-\rho(\R^3)\big)^2\leq a\big(N+\rho(\R^3)\big),\qquad
 a:=1+4\sqrt2\,\hbar\,\norm{\rho\ast|\cdot|^{-1}}_{L^\ii(\R^3)}^{1/2}.
 \label{eq:support_rho}
\end{equation}
Thus~\eqref{eq:support_Coulomb_quantum} holds with $K$ and $a_K$ replaced by $\rho(\R^3)$ and $a$, giving an interval that depends only on the prescribed density.

\item[(iii)] \emph{(Variance)}. The variance of the number of particles satisfies
\begin{equation}
 \sum_{n\geq0}\tr(\Gamma^*_n)\big(n-\rho(\R^3)\big)^2\leq \rho(\R^3)+4\sqrt2\,\hbar\sqrt{\rho(\R^3)\,D(\rho)}.
 \label{eq:variance}
\end{equation}
It is also bounded by
\begin{equation}
 \rho(\R^3)+3\left(\frac{\pi^2}{6}\right)^{\frac13}\big(\hbar^2\rho(\R^3)\big)^{\frac23}
 \left(\iint_{\R^3\times\R^3}\frac{\rho(x)\rho(y)}{|x-y|^2}\,\rd x\,\rd y\right)^{\frac13}.
 \label{eq:variance_3D}
\end{equation}
\end{itemize}
\end{theorem}

For $\hbar=0$ the inequality~\eqref{eq:quantum_NK} is the classical bound $(N-K)^2\leq N+K$ of~\cite{MarLewNen-25}. We have then $a_K=1$ in~\eqref{eq:support_Coulomb_quantum} and we recover exactly the classical estimate~\eqref{eq:support_Coulomb}, after choosing for $K$ the smallest and the largest elements of the support as in the proof of \cref{thm:support_bounded_quantum}. For $K=0$ we have $a_0=1$ and~\eqref{eq:support_Coulomb_quantum} gives ${\rm Supp}(\bGamma^*)\subset\{0,1\}$, in agreement with \cref{cor:vacuum}.

\begin{remark}[Comparison of the two variance bounds]\label{rmk:variance_bounds}
Neither of the two variance bounds is always better than the other: \eqref{eq:variance_3D} is better for a large number of particles. Both involve only the prescribed density $\rho$. The integral in~\eqref{eq:variance_3D} is finite by Hardy's inequality. To compare the two bounds, take a density of the form $\rho=\rho(\R^3)\,\ell^{-3}f(\cdot/\ell)$ with a fixed profile $f$ of mass one. The correction in~\eqref{eq:variance} is of order $\hbar\rho(\R^3)^{3/2}\ell^{-1/2}$, whereas the one in~\eqref{eq:variance_3D} is of order $\hbar^{4/3}\rho(\R^3)^{4/3}\ell^{-2/3}$. Thus~\eqref{eq:variance_3D} gives the better bound when $\rho(\R^3)\gg\hbar^2/\ell$. In either case the standard deviation is $o(\rho(\R^3))$ as $\rho(\R^3)\to\ii$ at fixed $\ell$ and $\hbar$.
\end{remark}

The size of the gap is related to the convexity of the ground state energy in the particle number. Write $E_v(n)$ for the ground state energy of $n$ particles in an external potential $v$. Suppose two different values of $n$ minimize $E_v(n)-\mu n$ for the same chemical potential $\mu$ and both ground states exist. Every mixture of the two ground states then minimizes~\eqref{eq:QGC_OT} at its own density $\rho$, since the term $\int_{\R^3}(v-\mu)\rho$ is the same for all competitors at this density.

Di Marino, Lewin and Nenna~\cite[discussion after Theorem~5]{MarLewNen-24} describe how to obtain large quantum gaps from their classical example with mean $6^k/2$ and gap $2^k$~\cite[Theorem~3.16]{MarLewNen-25}. In a recent preprint, Goel~\cite[Theorems~1--3]{Goel-26} reports the stronger classical bound $(N-K)^2\leq N+K-2$ for mean particle number larger than one. The preprint also describes systems of spin-$1/2$ electrons in the field of fixed protons for which the two minimizing particle numbers have midpoint $M$ and gap asymptotic to $\sqrt{2M}$ as $M\to\ii$.

In our construction the two sectors are $1$ and $N$, with $N$ arbitrarily large. The gap $N-1$ forces a correction of order $(N-1)^2$ in~\eqref{eq:quantum_NK}, and the mixing weights allow us to keep the mean fixed.

\begin{theorem}[Necessity of the quantum correction]\label{thm:necessity}
Let $\hbar>0$ and let $\bc$ be the Coulomb cost~\eqref{eq:Coulomb_intro}. Consider bosons or fermions. For every integer $N_0\geq2$ there exist an integer $N\geq N_0$ and normalized states $\hat\Gamma_1$ on $\gh$ and $\hat\Gamma_N$ on $\gh^N$, of densities $\rho_1$ and $\rho_N$, such that the following holds for every $t\in(0,1)$, with $\rho_t:=t\rho_1+(1-t)\rho_N$.
\begin{itemize}
\item[(i)] We have $\sqrt{\rho_t}\in H^1(\R^3)$, and the state whose only non-zero components are $t\hat\Gamma_1$ and $(1-t)\hat\Gamma_N$ is a minimizer for $F^\hbar(\rho_t)$. Its support is $\{1,N\}$.
\item[(ii)] Let $\bGamma^*$ be any minimizer for $F^\hbar(\rho_t)$. Then $\tr(\Gamma^*_1)=t$, the support of $\bGamma^*$ contains $1$ and at least one $n\geq N$, and
$$\sum_{n\geq0}\tr(\Gamma^*_n)\big(n-\rho_t(\R^3)\big)^2\geq t(1-t)(N-1)^2.$$
\item[(iii)] We have $\hbar\sqrt{(N+1)\,D(\rho_N,\rho_1)}\leq C_0\,(N-1)^2$, for a universal constant $C_0$.
\end{itemize}
\end{theorem}

For instance, take $N>2$ and $t=(N-2)/(N-1)$. The mixture in $(i)$ has mean two and variance $N-2$. By $(ii)$ every minimizer at the same density has variance at least $N-2$. Thus even the smallest variance among all minimizers can be arbitrarily large at fixed mean.

\begin{corollary}\label{cor:necessity}
Let $\hbar>0$ and consider bosons or fermions with the Coulomb cost.
\begin{itemize}
\item[(a)] For every $\eps<1/C_0$ and every $a>0$, there are minimizers for which the inequality
$$(N-K)^2\leq a(N+K)+\eps\,\hbar\sqrt{(N+K)\,D(\rho_N,\rho_K)}$$
fails for some $N,K$ in the support. In particular, the inequality $(N-K)^2\leq a(N+K)$ is not valid in general, for any $a$.
\item[(b)] There are densities $\rho$ of arbitrarily large mass $\rho(\R^3)$ such that every minimizer $\bGamma^*$ for $F^\hbar(\rho)$ satisfies
$$\sum_{n\geq0}\tr(\Gamma^*_n)\big(n-\rho(\R^3)\big)^2\geq\big(\rho(\R^3)-1\big)^2.$$
\item[(c)] For every $n_0$ there is a density with $\rho(\R^3)=2$ such that every minimizer has $1$ and some $n\geq n_0$ in its support. In particular, no minimizer is canonical.
\end{itemize}
\end{corollary}

Together with \cref{thm:support_Coulomb_quantum}, part $(a)$ means that the quantum correction in~\eqref{eq:quantum_NK} has the right order and that only its constant can be improved. For any constant $a\geq1$ in front of $N+K$, the best possible constant in front of the quantum correction is between $1/C_0$ and $8$. By $(b)$, the quantum term cannot be dropped in either~\eqref{eq:variance} or~\eqref{eq:variance_3D}, even if $\rho(\R^3)$ is multiplied by a constant. By $(c)$, the support is not controlled by the mass $\rho(\R^3)$ alone. This is in contrast with the classical case, where~\eqref{eq:support_Coulomb} holds and where a minimizer of mass $2$ is always canonical~\cite[Theorem~3.15]{MarLewNen-25}.

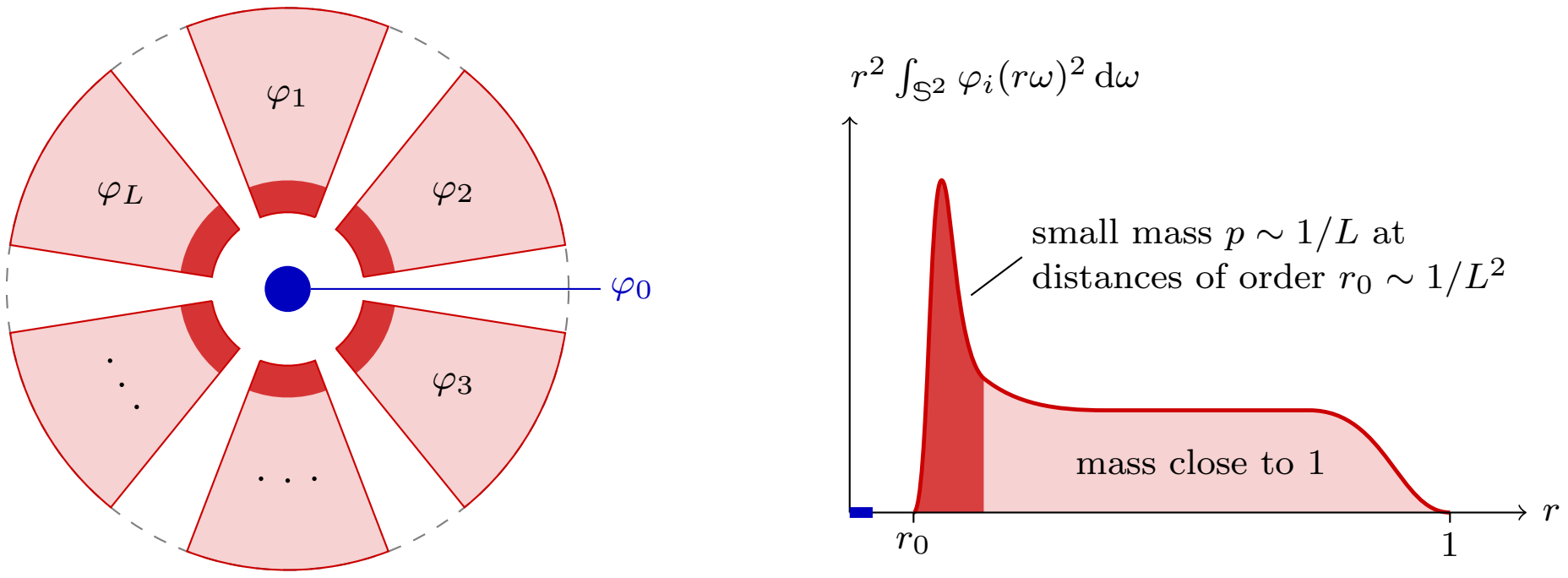
\begin{figure}[ht]
\centering
\begin{tikzpicture}[
  lab/.style={font=\footnotesize},
  one/.style={fill=red!80!black,fill opacity=0.18},
  tip/.style={fill=red!80!black,fill opacity=0.75},
  zero/.style={fill=blue!75!black}]
\draw[dashed,black!50] (0,0) circle (2.2);
\foreach \a in {30,90,150,210,270,330}{
  \fill[one] (\a-21:0.6) -- (\a-21:2.2) arc (\a-21:\a+21:2.2) -- (\a+21:0.6) arc (\a+21:\a-21:0.6);
  \fill[tip] (\a-21:0.6) -- (\a-21:0.85) arc (\a-21:\a+21:0.85) -- (\a+21:0.6) arc (\a+21:\a-21:0.6);
  \draw[red!80!black] (\a-21:0.6) -- (\a-21:2.2) arc (\a-21:\a+21:2.2) -- (\a+21:0.6) arc (\a+21:\a-21:0.6);
}
\fill[zero] (0,0) circle (0.18);
\draw[blue!75!black,line width=0.4pt] (0:0.18) -- (0:2.45) node[lab,right,inner xsep=2pt] {$\phi_0$};
\node[lab] at (90:1.5) {$\phi_1$};
\node[lab] at (30:1.5) {$\phi_2$};
\node[lab] at (330:1.5) {$\phi_3$};
\node[lab] at (150:1.5) {$\phi_L$};
\foreach \a in {262,270,278} \fill (\a:1.5) circle (0.5pt);
\foreach \a in {202,210,218} \fill (\a:1.5) circle (0.5pt);
\begin{scope}[shift={(4.4,-1.75)}]
  \fill[one] (1.05,0) -- (1.05,1.05) .. controls (1.3,0.85) and (1.6,0.8) .. (2.0,0.8) -- (3.6,0.8) .. controls (4.2,0.8) and (4.3,0) .. (4.7,0) -- cycle;
  \fill[tip] (0.5,0) .. controls (0.62,0) and (0.62,2.6) .. (0.72,2.6) .. controls (0.8,2.6) and (0.82,1.25) .. (1.05,1.05) -- (1.05,0) -- cycle;
  \draw[red!80!black,line width=0.9pt] (0.5,0) .. controls (0.62,0) and (0.62,2.6) .. (0.72,2.6) .. controls (0.8,2.6) and (0.82,1.25) .. (1.05,1.05) .. controls (1.3,0.85) and (1.6,0.8) .. (2.0,0.8) -- (3.6,0.8) .. controls (4.2,0.8) and (4.3,0) .. (4.7,0);
  \draw[->] (0,0) -- (5.3,0) node[lab,right] {$r$};
  \draw[->] (0,0) -- (0,3.1) node[lab,above right,inner xsep=0pt] {$r^2\int_{\bS^2}\phi_i(r\omega)^2\,\rd\omega$};
  \draw[blue!75!black,line width=2.4pt] (0,0) -- (0.18,0);
  \draw (0.5,0) -- (0.5,-0.08) node[lab,below,inner ysep=2pt] {$r_0$};
  \draw (4.7,0) -- (4.7,-0.08) node[lab,below,inner ysep=2pt] {$1$};
  \draw[line width=0.4pt] (0.95,1.7) -- (1.35,2.0) node[lab,right,inner xsep=2pt,align=left] {small mass $p\sim1/L$ at\\ distances of order $r_0\sim1/L^2$};
  \node[lab] at (2.75,0.4) {mass close to $1$};
\end{scope}
\end{tikzpicture}
\caption{The construction behind \cref{thm:necessity} (not to scale). Left: section of the unit ball. The state $\phi_0$ (blue) is confined very close to the origin, whereas the states $\phi_1,...,\phi_L$ (red) are supported in disjoint truncated cones. Right: distribution of the distance $r$ to the origin in the state $\phi_i$ with $i\geq1$. The blue segment is the support of $\phi_0$. The small mass $p$ close to the origin (dark red) suffices for $\phi_0$ to repel $\phi_i$ with a strength at least of order $p/r_0\sim L$.}
\label{fig:construction}
\end{figure}

The construction in \cref{thm:necessity} is illustrated in \cref{fig:construction}. We confine one particle in the state $\phi_0$ very close to the origin. In the rest of the unit ball we choose $L$ orbitals $\phi_1,\ldots,\phi_L$ supported in disjoint truncated cones. Most of the mass of each $\phi_i$ lies at distances of order one from the origin, but a small mass $p\sim1/L$ lies at distances of order $r_0\sim1/L^2$. Thus the interaction of $\phi_0$ with each $\phi_i$ is at least of order $p/r_0\sim L$. On the other hand, the trial state obtained by symmetrizing or anti-symmetrizing $\phi_1\otimes\cdots\otimes\phi_L$ and normalizing it has total interaction energy $O(L^2)$ by~\eqref{eq:nec_mutual}. Its average interaction per pair therefore stays bounded.

We choose an external potential in the cones and compare the energy of this trial state with a lower bound in each particle-number sector. We find that the minimum energy for particles confined to the cones is attained for some $N$ comparable to $L$. We then adjust the central well so that $\phi_0$ alone has the same energy. A particle in a cone could reduce its interaction with the central particle by avoiding the tip of the cone, but this costs kinetic energy. For $\hbar^2$ of order $L$, the estimate~\eqref{eq:nec_cone_a} rules out simultaneous occupation of the central well and the cones in a ground state. This gives the two ground states needed for \cref{thm:necessity}, in the regime where~\eqref{eq:quantum_NK} allows $N-K$ to be of order $L$.

\subsection{One-particle transfer: asymptotically doubling costs}\label{sec:asymp_doubling}

The classical bound on the particle number in~\cite[Theorem~3.11]{MarLewNen-25} uses local control of $\rho$ and asymptotic doubling of the cost. All Riesz costs satisfy~\eqref{eq:asymp_doubling}. We use the notation $m$ and $M$ of~\eqref{eq:def_m_M}.

The classical proof transfers one particle at $x_i$ to a configuration $Y$ with no point near $x_i$ (see \cref{sec:classical_exchange}). In the quantum problem, selecting such configurations requires localization in configuration space and incurs a kinetic energy cost.

\begin{theorem}[One-particle transfer for bosons]\label{thm:transfer}
Consider bosons. Let $\bc=(c_n)_{n\geq0}$ be the translation-invariant pairwise cost~\eqref{eq:pairwise} with interaction potential $w\geq0$. Assume that $F^\hbar(\rho)<\ii$ admits a minimizer $\bGamma^*$ which satisfies $\Gamma^*_N\neq0$ and $\Gamma^*_K\neq0$ for some $N\geq1$ and $K\geq0$. Let $\bP_N:=\bP_{\hat\Gamma_N}$ and $\bP_K:=\bP_{\hat\Gamma_K}$ be the classical probabilities of the corresponding normalized components. Then we have
\begin{multline}
\iint_{\R^{3N}\times\R^{3K}}\alpha(X,Y)^2\bigg(\sum_{j=2}^Nw(x_1-x_j)-\sum_{k=1}^Kw(x_1-y_k)\bigg)\rd\bP_N(X)\,\rd\bP_K(Y)\\
\leq \hbar^2\iint_{\R^{3N}\times\R^{3K}}\big|\grad_{X,Y}\alpha(X,Y)\big|^2\,\rd\bP_N(X)\,\rd\bP_K(Y)
\label{eq:transfer}
\end{multline}
for every bounded Lipschitz function $\alpha:(\R^3)^N\times(\R^3)^K\to\R$ which is symmetric separately in $x_2,\ldots,x_N$ and in $y_1,\ldots,y_K$.
\end{theorem}

In~\eqref{eq:transfer} the first sum is integrable because $\hat\Gamma_N$ has a finite energy. If the second sum weighted by $\alpha^2$ is not integrable, then the left side equals $-\ii$. The number $\alpha(X,Y)^2$ is the transfer rate for the particle at $x_1$, given the configurations of both systems.

For $\hbar=0$ we can take $\alpha$ concentrated close to any given configuration, up to permutations of $x_2,\ldots,x_N$ and of $y_1,\ldots,y_K$, and we recover the classical inequality~\eqref{eq:move_one} for $i=1$. The other values of $i$ follow from the symmetry of $\bP_N$. For $\hbar>0$ the inequality~\eqref{eq:transfer} is only a smeared version of~\eqref{eq:move_one}, since the right side is of order $\hbar^2/\eps^2$ when $\alpha$ is concentrated at scale $\eps$. The pointwise inequality~\eqref{eq:move_one} is wrong in general, for instance for the minimizers of \cref{thm:necessity} with $N$ large.

The right side of~\eqref{eq:transfer} is the kinetic energy needed to make the transfer depend on the positions. It vanishes for $\alpha\equiv1$, where we obtain
$$\iint_{\R^3\times\R^3}w(x-y)\rho^{(2)}_N(x,y)\,\rd x\,\rd y\leq 2D_w(\rho_N,\rho_K).$$
For bosons this is more precise than \cref{cor:uniform}, which is the average of this inequality and of the one with $N$ and $K$ exchanged. For instance, for a bounded cost $0<m\leq w\leq M$ we obtain $m(N-1)\leq MK$ for all $N,K\in{\rm Supp}(\bGamma^*)$. Hence, for bosons, the estimate~\eqref{eq:support_bounded_cost} of \cref{thm:support_bounded_quantum} holds with $r=M/m$, exactly as in the classical case.

For fermions there is a further constraint. After the transfer the wave function must be anti-symmetric in $x_1,y_1,\ldots,y_K$. We enforce this by first localizing $x_1$ in a region containing none of the $y_k$. The kinetic cost of this additional localization is the last term in~\eqref{eq:fermion_transfer_error} below, and it will also appear in the constant~\eqref{eq:def_diag_constant} of the one-particle interaction bound.

\begin{theorem}[One-particle transfer for fermions]\label{thm:transfer_fermions}
Consider fermions. Let $\bc=(c_n)_{n\geq0}$ be the translation-invariant pairwise cost~\eqref{eq:pairwise} with interaction potential $w\geq0$. Assume that $F^\hbar(\rho)<\ii$ admits a minimizer $\bGamma^*$ which satisfies $\Gamma^*_N\neq0$ and $\Gamma^*_K\neq0$ for some $N\geq1$ and $K\geq0$. Let $\bP_N:=\bP_{\hat\Gamma_N}$ and $\bP_K:=\bP_{\hat\Gamma_K}$ be the classical probabilities of the corresponding normalized components. Let $\ell:\R^3\to(0,\ii)$ be a Lipschitz function with $\inf\ell>0$ and set $C_{\rm loc}:=4\pi^2\big(1+\norm{\grad\ell}_{L^\ii(\R^3)}\big)^2$. Then we have
\begin{multline}
\iint_{\R^{3N}\times\R^{3K}}\alpha(X,Y)^2\bigg(\sum_{j=2}^Nw(x_1-x_j)-\sum_{k=1}^Kw(x_1-y_k)\bigg)\rd\bP_N(X)\,\rd\bP_K(Y)\\
\leq \hbar^2\iint_{\R^{3N}\times\R^{3K}}\bigg(\big|\grad_{X,Y}\alpha(X,Y)\big|^2+C_{\rm loc}\,\frac{\alpha(X,Y)^2}{\ell(x_1)^2}\bigg)\rd\bP_N(X)\,\rd\bP_K(Y)
 \label{eq:fermion_transfer_error}
\end{multline}
for every bounded Lipschitz function $\alpha:(\R^3)^N\times(\R^3)^K\to\R$ which is symmetric separately in $x_2,\ldots,x_N$ and in $y_1,\ldots,y_K$, and which vanishes whenever $|x_1-y_k|<\ell(x_1)$ for some $k$.
\end{theorem}

The constant $C_{\rm loc}$ comes from the localization of $x_1$. Assume first that $\ell\equiv r$ is constant, so that $C_{\rm loc}=4\pi^2$. Let $\chi:\R^3\to\R$ be a smooth function supported in the ball $B_{r/2}(0)$ with $\int_{\R^3}\chi^2=1$, and let $\chi_z(x):=\chi(x-z)$ be its translation to the ball $B_{r/2}(z)$. We replace $\alpha(X,Y)$ by $\chi_z(x_1)\alpha(X,Y)$ and then integrate over $z$, using that $\int_{\R^3}\chi_z(x_1)^2\,\rd z=1$. If $x_1$ is in $B_{r/2}(z)$ and $\alpha(X,Y)\neq0$, then none of the $y_k$ is in the ball, since two points of the ball are at a distance less than $r$. The cost of the localization is the kinetic energy $\int_{\R^3}|\grad\chi|^2$. The smallest possible value is the first Dirichlet eigenvalue of $-\lapl$ on a ball of radius $r/2$, which equals $4\pi^2/r^2=C_{\rm loc}/r^2$. For a general $\ell$ the radius of the ball depends on the position, and this is responsible for the additional factor $(1+\norm{\grad\ell}_{L^\ii(\R^3)})^2$.

Let $\bGamma^*$ be a minimizer for $F^\hbar(\rho)$. For $N\geq2$ in ${\rm Supp}(\bGamma^*)$ we denote by $\mathbb E_N$ the expectation under $\bP_N:=\bP_{\hat\Gamma_N}$ and by
$$W_1(X):=\sum_{j=2}^N w(x_1-x_j),\qquad X=(x_1,...,x_N),$$
the interaction of the first particle with its companions. The following is our quantum version of~\cite[Theorem~3.11]{MarLewNen-25}.

\begin{theorem}[One-particle interaction bound and particle-number support]\label{thm:support_asymp_doubling}
Consider bosons or fermions. Let $\bc=(c_n)_{n\geq0}$ be the translation-invariant pairwise cost~\eqref{eq:pairwise} with interaction potential $w\geq0$. Let $\rho$ be such that $F^\hbar(\rho)<\ii$ and assume that there exists $r>0$ with
$$M(r)<\ii\qquad\text{and}\qquad \kappa:=\sup_{x\in\R^3}\rho\big(B_{2r}(x)\big)<1.$$
Let $\bGamma^*$ be any minimizer for $F^\hbar(\rho)$.

\begin{itemize}
\item[(i)] \emph{(Weighted one-particle interaction bound)}. Let
\begin{equation}\label{eq:def_diag_constant}
C_{\rho,r}:=\frac{\rho(\R^3)\,M(r)+2\kappa\,\hbar^2/r^2}{1-\kappa}+\frac{b\,\hbar^2}{r^2}
\end{equation}
with $b=0$ for bosons and $b=4\pi^2$ for fermions. For all $N\in{\rm Supp}(\bGamma^*)$ with $N\geq2$ and every bounded Lipschitz function $G:(\R^3)^N\to\R$, we have
\begin{equation}\label{eq:weighted_diagonal_estimate}
 \mathbb E_N\big[(W_1-C_{\rho,r})G^2\big]
 \leq \hbar^2\,\mathbb E_N\big[|\grad G|^2\big].
\end{equation}

\item[(ii)] \emph{(Support)}. Assume in addition that $w$ is asymptotically doubling as in~\eqref{eq:asymp_doubling} and let $R_0$ be such that
$$\rho\big(\R^3\setminus B_{R_0/2}\big)\leq\frac12\qquad\text{and}\qquad R_0\geq\max(16R,4r).$$
If
\begin{equation}
\Lambda:=\inf_{t\geq 2R_0}t^2m(2t)>0,
\label{eq:long_range}
\end{equation}
then $\bGamma^*$ has compact support, with
\begin{equation}
{\rm Supp}(\bGamma^*)\subset\left[0\,,\, 1+\frac{2}{\min\big(1-\kappa,\frac12\big)}\Big(\rho(\R^3)\,A_1+\hbar^2A_2\Big)\right]
\label{eq:support_asymp_doubling}
\end{equation}
where $A_1$ is the same for both statistics and the bosonic value of $A_2$ is given by
$$A_1:=\max\left(\frac1{C^7}\,,\,\frac{M(r)}{m(8R_0)}\right),\qquad A_2:=\max\left(\frac{5}{C^2r^2\,m(8R_0)}\,,\,\frac{4098}{C^3\Lambda}\right).$$
For fermions multiply $A_2$ by $1+5\pi^2/4$.
\end{itemize}
\end{theorem}

Taking $G\equiv1$ in~\eqref{eq:weighted_diagonal_estimate} and multiplying by $N$ we obtain the \emph{one-particle interaction bound}
\begin{equation}\label{eq:diagonal_estimate}
\iint_{\R^3\times\R^3} w(x-y)\,\rho^{(2)}_N(x,y)\,\rd x\,\rd y\leq C_{\rho,r}\,N.
\end{equation}
In other words, the average interaction of one particle with its $N-1$ companions in $\hat\Gamma_N$ is at most $C_{\rho,r}$. In the classical case the corresponding estimate is pointwise, see~\eqref{eq:classical_diagonal_intro} for the Riesz costs and~\cite[Lemma~3.14]{MarLewNen-25} for the general case. If $m(\eps)\to\ii$ as $\eps\downarrow0$, the average number of companions within distance $\eps$ satisfies
$$\frac1N\iint_{|x-y|\leq\eps}\rho^{(2)}_N(x,y)\,\rd x\,\rd y
 \leq \frac{C_{\rho,r}}{m(\eps)}\underset{\eps\to0}{\longrightarrow}0$$
uniformly over the occupied sectors $N\geq2$. For a Riesz cost $w(x)=|x|^{-s}$ the bound is $C_{\rho,r}\eps^s$. If $G$ only depends on $x_1$, we will see in \cref{thm:exc_diagonal} that a part of the kinetic energy of $\hat\Gamma_N$ can be added to the left side of~\eqref{eq:weighted_diagonal_estimate}, with the same constant.

The condition $\kappa<1$ is always satisfied for $r$ small enough. When $F^\hbar(\rho)<\ii$, \cref{thm:existence} gives a bosonic minimizer if the cost is super-stable, which is the case if $w$ is strictly positive. For fermions stability is sufficient, and it follows from $w\geq0$.

The condition~\eqref{eq:long_range} ensures that the interaction at large distances controls the kinetic energy needed to localize a particle there. It is not needed in the classical case~\cite[Theorem~3.11]{MarLewNen-25}. For $w(x)=|x|^{-s}$ with $0<s\leq2$, we have $C=2^{-s}$, $R=0$ and $\Lambda=2^{-s}(2R_0)^{2-s}>0$. Thus $(ii)$ gives compact support in particle number for both statistics. For $s>2$ we have $\Lambda=0$ and $(ii)$ does not apply.

\begin{remark}[Densities of bounded support]\label{rmk:bounded_support}
Suppose that the support of $\rho$ has diameter at most $L>0$ and that $m(L)>0$. Then the one-particle interaction bound~\eqref{eq:diagonal_estimate} alone gives a bound on the particle number. Indeed, any two particles are at a distance at most $L$, so that the interaction of one particle with its $N-1$ companions is at least $(N-1)m(L)$ for $N\geq2$. Its average is at most $C_{\rho,r}$. Thus $N\leq1+C_{\rho,r}/m(L)$ if $m(L)<\ii$, and at most one particle is present if $m(L)=\ii$. For instance, for $w(x)=|x|^{-s}$ with any $s>0$ we obtain the explicit bound
$$N\leq1+C_{\rho,r}L^s\qquad\text{for all $N\in{\rm Supp}(\bGamma^*)$.}$$
In \cref{prop:unb_positive} of Appendix~\ref{sec:unbounded} we extend this argument to all the costs which are bounded from below by a positive constant close to the origin, by covering the support of $\rho$ with small sets.
\end{remark}

\begin{example}[Two fermions in a harmonic trap]\label{ex:coulomb_diagonal}
For the Coulomb cost the classical estimate of~\cite[Theorem~3.11]{MarLewNen-25} gives a positive minimum distance between particles. For fermions, anti-symmetry forces a continuous wave function to vanish on the diagonal, but the particles can still be arbitrarily close. Take $\hbar=1/2$ and consider the normalized wave function
\begin{equation}\label{eq:fer_oscillator}
 \Psi(x,y)=C\big(x^1-y^1+\mathrm i(x^2-y^2)\big)\left(1+\frac{|x-y|}2\right)e^{-(|x|^2+|y|^2)/2}
\end{equation}
where $x=(x^1,x^2,x^3)$ and $y=(y^1,y^2,y^3)$. The function $\Psi$ solves the Schr\"odinger equation
$$\left(-\lapl_x-\lapl_y+|x|^2+|y|^2+\frac4{|x-y|}\right)\Psi=10\,\Psi$$
of two particles in a harmonic trap with Coulomb repulsion, of the type studied in~\cite{Taut-93}. The factor $4=\hbar^{-2}$ appears because we have divided the Hamiltonian by $\hbar^2$. We show in \cref{sec:proof_transfer} that the state $\bGamma^*$ with sole component $\Gamma^*_2=|\Psi\rangle\langle\Psi|$ is a minimizer for $F^\hbar(\rho_{\bGamma^*})$. Since $\Psi$ vanishes only when $x-y$ is parallel to the third axis, we have
$$\bP_{\bGamma^*}\big(|x-y|<\eps\big)=\iint_{|x-y|<\eps}|\Psi(x,y)|^2\,\rd x\,\rd y>0\qquad\text{for every $\eps>0$.}$$
Thus, even for fermions, there is no minimal distance between the particles in the quantum case, and the pointwise estimate~\eqref{eq:classical_diagonal_intro} has to be replaced by an average such as~\eqref{eq:diagonal_estimate}.
\end{example}

We now fix the distance to the diagonal and let $\hbar\to0$. Di Marino, Gerolin and Nenna obtained exponential decay in this limit for canonical bosonic minimizers~\cite[Theorems~1.1 and~1.2]{MarGerNen-23}. Using~\eqref{eq:weighted_diagonal_estimate} of \cref{thm:support_asymp_doubling} we obtain a grand-canonical bound for bosons and fermions. For $a>0$ we denote by
$$D_a:=\bigcup_{n\geq2}\Big\{(x_1,...,x_n)\in(\R^3)^n\ :\ \min_{1\leq i<j\leq n}|x_i-x_j|\leq a\Big\}$$
the event that at least one pair of particles is at distance at most $a$. It contains no configuration with fewer than two particles.

\begin{corollary}[Exponential suppression of close pairs]\label{cor:exponential_diagonal}
Consider bosons or fermions. Let $\bc=(c_n)_{n\geq0}$ be the translation-invariant pairwise cost~\eqref{eq:pairwise} with interaction potential $w\geq0$, and let $m$ and $M$ be as in~\eqref{eq:def_m_M}. Let $\rho$ be such that $F^\hbar(\rho)<\ii$ and assume that there exists $r>0$ with
$$M(r)<\ii\qquad\text{and}\qquad \kappa:=\sup_{x\in\R^3}\rho\big(B_{2r}(x)\big)<1.$$
Let $C_{\rho,r}$ be the constant in~\eqref{eq:def_diag_constant} of \cref{thm:support_asymp_doubling}. Let $\bGamma^*$ be any minimizer for $F^\hbar(\rho)$ and let $\bP_N:=\bP_{\hat\Gamma_N}$ be the classical probability of its normalized $N$-particle component. If $a,\delta>0$ satisfy $m(2a)\geq C_{\rho,r}+\delta$, then
\begin{align}
 \bP_N(D_a)&\leq \frac{N C_{\rho,r}}{\delta}\,e^{-a\sqrt\delta/\hbar}
 \qquad\text{for every $N\geq2$ in ${\rm Supp}(\bGamma^*)$,}\nonumber\\
 \bP_{\bGamma^*}(D_a)&\leq \frac{\rho(\R^3)C_{\rho,r}}{\delta}\,e^{-a\sqrt\delta/\hbar}.
 \label{eq:exponential_diagonal}
\end{align}
For fixed $\rho,r,a$ with $m(2a)>\rho(\R^3)M(r)/(1-\kappa)$, the probability $\bP_{\bGamma^*}(D_a)$ is $O(e^{-c/\hbar})$ as $\hbar\to0$, uniformly over the minimizers $\bGamma^*$, for some $c>0$.
\end{corollary}

For the Coulomb cost, $m(2a)=1/(2a)$. When $4aC_{\rho,r}\leq1$, taking $\delta=1/(4a)$ in~\eqref{eq:exponential_diagonal} gives $\bP_{\bGamma^*}(D_a)\leq\rho(\R^3)e^{-\sqrt a/(2\hbar)}$.

The next estimate applies even when $F_N^\hbar(\rho)>F^\hbar(\rho)$. With $K=N$ the transfer in \cref{thm:transfer,thm:transfer_fermions} gives $N-1$ and $N+1$ particles. To keep $N$ fixed we exchange the first particles of two copies of a canonical minimizer. Keeping \emph{both} particles away from their new companions accounts for the factor two in the concentration condition below.

Let $\Gamma_N$ be a minimizer for $F_N^\hbar(\rho)$ with $N\geq2$. We denote by $\mathbb E_N$ the expectation under $\bP_N:=\bP_{\Gamma_N}$ and by
$$W_1(X):=\sum_{j=2}^Nw(x_1-x_j),\qquad X=(x_1,...,x_N),$$
as before, the interaction of the first particle with its companions.

\begin{theorem}[Canonical one-particle interaction bound]\label{thm:canonical_diagonal}
Consider bosons or fermions. Let $\bc$ be the translation-invariant pairwise cost~\eqref{eq:pairwise} with interaction potential $w\geq0$. Let $N\geq2$, $\rho(\R^3)=N$ and let $\Gamma_N$ be any minimizer for $F_N^\hbar(\rho)<\ii$. Let $0<r<R$ satisfy
$$M(r)<\ii,\qquad p:=\frac{N-1}{N}\sup_{z\in\R^3}\rho(B_R(z))<\frac12,$$
and set, with $b=0$ for bosons and $b=4\pi^2$ for fermions,
\begin{equation}\label{eq:canonical_constant}
C_{\rm can}:=2(N-1)M(r)+\hbar^2\left(\frac{4p}{(1-2p)(R-r)^2}+\frac{2b}{r^2}\right).
\end{equation}
For every bounded Lipschitz function $G:(\R^3)^N\to\R$, we have
\begin{equation}\label{eq:canonical_diagonal}
 \mathbb E_N\big[(W_1-C_{\rm can})G^2\big]\leq\hbar^2\mathbb E_N|\grad_X G|^2.
\end{equation}
\end{theorem}

Taking $G\equiv1$ in~\eqref{eq:canonical_diagonal} and multiplying by $N$ we obtain
$$\iint_{\R^3\times\R^3} w(x-y)\,\rho_N^{(2)}(x,y)\,\rd x\,\rd y\leq C_{\rm can}\,N,$$
where $\rho_N^{(2)}$ is the pair density of $\Gamma_N$. Taking an exponential weight $G$ as for \cref{cor:exponential_diagonal}, we also obtain the exponential suppression bound
\begin{equation}\label{eq:canonical_exponential}
 \bP_N(D_a)\leq\frac{N C_{\rm can}}{\delta}\,e^{-(s-a)\sqrt\delta/\hbar}
\end{equation}
for all $0<a<s$ and $\delta>0$ such that $m(s)\geq C_{\rm can}+\delta$.

For the Coulomb cost, fix $R$ as in \cref{thm:canonical_diagonal}. For every $0<a<R/(2(N-1))$ we can choose $r<R$ and $s$ such that $a<s<r/(2(N-1))$. Then $1/s>2(N-1)/r$, so that~\eqref{eq:canonical_exponential} gives $\bP_N(D_a)=O(e^{-c/\hbar})$ as $\hbar\to0$ for some $c>0$, uniformly over minimizers.

For the probability marginal $\rho/N$, the condition $p<1/2$ and the range $a<R/(2(N-1))$ agree with the classical exclusion estimate of Colombo, Di Marino and Stra~\cite[Theorem~1.3(i)]{ColMarStr-19}. Part $(ii)$ of their theorem gives an alternative exclusion radius under the condition $p<(N-1)/N$. For canonical bosons, Di Marino, Gerolin and Nenna~\cite[Theorem~1.1 and discussion after Theorem~1.2]{MarGerNen-23} state their exponential bound under $p\leq1/4$ to simplify the estimates. Here~\eqref{eq:canonical_diagonal} gives exponential decay for both statistics in the range of part $(i)$. For fermions we use Lieb's mixed-state functional since the exchange produces a mixed trial state.

\subsection{Structure of the optimizers}\label{sec:structure}

For bosons, the convexity of the Fisher information in the classical probability allows us to describe the optimizers more precisely (see \cref{prop:bosons}). We consider the translation-invariant pairwise cost~\eqref{eq:pairwise} with interaction potential $w\geq0$, and we assume that
\begin{equation}
\rho\text{ is continuous},\qquad \sqrt\rho\in H^1(\R^3),\qquad D_w(\rho)<\ii,\qquad \rho\neq0,
\label{eq:str_H}
\end{equation}
and let $U:=\{\rho>0\}$. When $U$ is connected, each occupied sector of an optimal bosonic state is described by a unique positive normalized wave function.

\begin{theorem}[Positivity, uniqueness and purity for bosons]\label{thm:str_unique}
Consider bosons and a translation-invariant pairwise cost as above. Assume~\eqref{eq:str_H} and that $U=\{\rho>0\}$ is connected.
\begin{itemize}
\item[(i)] \emph{(Positivity)}. If $\bGamma^*$ is a bosonic minimizer for $F^\hbar(\rho)$ and $n\geq1$ is in its support, then $\bP_{\Gamma^*_n}>0$ almost everywhere on $U^n$. More precisely $\log(\bP_{\Gamma_n^*}/\rho^{\otimes n})\in H^1_{\rm loc}(U^n)$. In particular, $\rho_n>0$ almost everywhere on $U$.
\item[(ii)] \emph{(Purity and uniqueness)}. For every $n\geq1$ occupied by at least one minimizer, there is a unique normalized function $\Psi_n\geq0$ such that
$$\Gamma_n^*=\tr(\Gamma_n^*)\,|\Psi_n\rangle\langle\Psi_n|$$
for every minimizer $\bGamma^*$. Only the weights $\tr(\Gamma_n^*)$ can differ between minimizers.
\end{itemize}
\end{theorem}

For the classical problem with entropy regularization, strict convexity gives a unique minimizer at positive temperature whenever the value is finite~\cite[Theorem~6.3(i)]{MarLewNen-25}. In~\eqref{eq:bosons_Fisher}, the Fisher information of each component is homogeneous of degree one. For fixed normalized components the energy is therefore linear in the sector weights. The uniqueness in \cref{thm:str_unique} concerns the normalized components.

If $U$ is not connected, the same proof applies separately in each set of configurations having a given number of particles in each connected component of $U$. There $\bP^*$ is either zero or positive almost everywhere, and it is unique up to a multiplicative constant. The proof relies on a stability inequality for bosons, stated in \cref{thm:str_stability} of \cref{sec:proof_structure}, which follows from the convexity of the Fisher information.

We now turn to properties common to both statistics. We consider the translation-invariant pairwise cost~\eqref{eq:pairwise} with interaction potential $w\geq0$, and a density $\rho$ such that $F^\hbar(\rho)<\ii$.

Multiplying the wave functions of a minimizer by symmetric functions can change the interaction energy even when the density is preserved. The following proposition gives the exact change in the total energy. We say that $\bGamma^*$ is \emph{real} if the kernels of all the $\Gamma_n^*$'s are real. Averaging a minimizer with its complex conjugate always gives a real minimizer.

\begin{proposition}[Multiplication by symmetric functions]\label{thm:fer_multipliers}
Let $\bGamma^*$ be a bosonic or fermionic minimizer for $F^\hbar(\rho)$. Let $f_{n,a}:(\R^3)^n\to\C$, for $n\geq0$ and $1\leq a\leq J$, be symmetric functions which are bounded and Lipschitz, uniformly in $n$. Assume that
$$\Gamma_n:=\sum_{a=1}^Jf_{n,a}\,\Gamma_n^*\,\overline{f_{n,a}},\qquad n\geq0,$$
defines a state $\bGamma$ with the same density $\rho_{\bGamma}=\rho_{\bGamma^*}=\rho$. If $\bGamma^*$ is real, or if all the $f_{n,a}$'s are real, then
\begin{equation}
\hbar^2\cT(\bGamma)+\bGamma(\bc)=F^\hbar(\rho)+\hbar^2\sum_{n\geq1}\sum_{a=1}^J\int_{\R^{3n}}|\grad f_{n,a}|^2\,\rd\bP_{\Gamma^*_n}.
\label{eq:fer_multipliers}
\end{equation}
\end{proposition}

If $\bGamma^*$ is a grand-canonical ground state in an external potential $v$, the usual ground state substitution gives~\eqref{eq:fer_multipliers}, since $\int_{\R^3}v\rho$ is the same for both states. For a version of this substitution based on a positive weak solution, see Lenz, Stollmann and Veseli\'c~\cite[Theorem~2.3]{LenStoVes-09}. Here we obtain the identity directly from the density constraint and optimality, without assuming that $\rho$ is $v$-representable. We use it in the proof of \cref{thm:exc_vanishing}.

For one real function $f_n$ in each sector we have $\bP_{\Gamma_n}=f_n^2\,\bP_{\Gamma_n^*}$, and the last term in~\eqref{eq:fer_multipliers} equals $\frac{\hbar^2}4\cI(\bP_{\bGamma}|\bP_{\bGamma^*})$. For an arbitrary competitor we do not have such an identity, but we can prove a lower bound of a similar form. We compare its classical probability in each sector with the square of a single real wave function of an optimizer. For $n\geq1$ we introduce the set
\begin{align*}
\cO_n:=\Big\{\Phi\in\gh^n\ :{}\ &\Phi\text{ is real},\quad \norm{\Phi}=1,\quad \Gamma_n^*\geq\eps|\Phi\rangle\langle\Phi|\\
&\text{for some minimizer $\bGamma^*$ for $F^\hbar(\rho)$ and some $\eps>0$}\Big\}.
\end{align*}
In other words, $\cO_n$ contains the real wave functions which are occupied in some minimizer. By averaging with the complex conjugate, $\cO_n$ is non-empty whenever some minimizer occupies sector $n$.

For $\Phi\in\cO_n$, $Q\geq0$ with $\sqrt Q\in H^1(\R^{3n})$ and $R>0$, we define the \emph{truncated relative Fisher information} by
\begin{equation}
\cI_R(Q|\Phi^2):=4\int_{\{\sqrt Q<R|\Phi|\}}
\left|\grad\sqrt Q-\frac{\sqrt Q}{|\Phi|}\grad|\Phi|\right|^2.
\label{eq:fer_truncated}
\end{equation}
On the domain of integration, $|\Phi|>0$ and $\sqrt Q/|\Phi|<R$, so the integral is finite. As $R\to\ii$ it increases to $\cI(Q|\Phi^2)$, which may be infinite.

\begin{theorem}[Stability for arbitrary competitors]\label{thm:fer_stability}
For bosons and fermions, let $\bGamma\in\SGC(\rho)$ have finite kinetic energy. Then
\begin{equation}
\hbar^2\cT(\bGamma)+\bGamma(\bc)-F^\hbar(\rho)
\geq\frac{\hbar^2}4\sum_{n\geq1}
\sup_{\substack{\Phi\in\cO_n\\ R>0}}
\frac{\big(2\cI_R(\bP_{\Gamma_n}|\Phi^2)-\cI_{2R}(\bP_{\Gamma_n}|\Phi^2)\big)_+^2}
{\cI_{2R}(\bP_{\Gamma_n}|\Phi^2)}.
\label{eq:fer_stability}
\end{equation}
We take $0/0=0$ and the contribution of an empty $\cO_n$ to be zero.
\end{theorem}

This is a stability result in the sense of functional inequalities: the energy excess of $\bGamma$ on the left side is bounded from below by a quantity which measures how far $\bP_{\Gamma_n}$ is from $\Phi^2$, for the wave functions $\Phi$ occupied in some minimizer. The following remark explains what this means for $\delta$-almost minimizers, whose energy is at most $\delta$ above the minimum.

\begin{remark}[$\delta$-almost minimizers]\label{rmk:nearly_minimal}
Let $n\geq1$, let $\Phi\in\cO_n$ be a wave function occupied in some minimizer, and let $\bGamma\in\SGC(\rho)$ be any other state, which need not be a minimizer. We write $Q=\bP_{\Gamma_n}$ and assume that $\cI(Q|\Phi^2)<\ii$. The quotient in~\eqref{eq:fer_stability} is bounded above by $\cI_R(Q|\Phi^2)$ and converges to $\cI(Q|\Phi^2)$ as $R\to\ii$. Hence
$$\hbar^2\cT(\bGamma)+\bGamma(\bc)-F^\hbar(\rho)\geq\frac{\hbar^2}4\,\cI(Q|\Phi^2),$$
with the same coefficient as in~\eqref{eq:str_stability} of \cref{thm:str_stability}.

Suppose now that $\bGamma$ is a \emph{$\delta$-almost minimizer} for some $\delta\geq0$, that is,
$$\hbar^2\cT(\bGamma)+\bGamma(\bc)\leq F^\hbar(\rho)+\delta.$$
Then we have $\cI(Q|\Phi^2)\leq4\delta/\hbar^2$. Let $B\subset\R^{3n}$ be a ball with $\inf_B|\Phi|>0$ (essential infimum). Then $g:=\sqrt Q/|\Phi|$ belongs to $H^1(B)$. Indeed, the product rule gives the weak gradient of $\sqrt Q\,|\Phi|^{-1}$ in $L^1(B)$, and
$$\int_B|\grad g|^2\leq\frac1{\inf_B\Phi^2}\int_B\Phi^2|\grad g|^2\leq\frac{\cI(Q|\Phi^2)}{4\inf_B\Phi^2}.$$
Let $g_B$ be the mean of $g$ on $B$. The Poincar\'e inequality gives
$$\int_B|g-g_B|^2\leq C_B\int_B|\grad g|^2\leq\frac{C_B\,\delta}{\hbar^2\inf_B\Phi^2}.$$
If $\Phi$ is continuous, we can take for $B$ any ball whose closure lies in a nodal domain of $\Phi$. Since $\sqrt Q-g_B|\Phi|=(g-g_B)|\Phi|$ on $B$, we conclude that
\begin{equation}
\int_B\Big|\sqrt{\bP_{\Gamma_n}}-g_B|\Phi|\Big|^2\leq\frac{C\,\delta}{\hbar^2},\qquad C:=C_B\,\frac{\sup_B\Phi^2}{\inf_B\Phi^2}.
\label{eq:almost_minimizer}
\end{equation}
In other words, if $\bGamma$ is a $\delta$-almost minimizer with $\delta$ small and $\cI(\bP_{\Gamma_n}|\Phi^2)$ is finite, then $\bGamma$ resembles the minimizer: $\bP_{\Gamma_n}$ is almost proportional to $\Phi^2$ on $B$. The finiteness assumption is necessary. In \cref{ex:coulomb_diagonal} the minimizer has $\bP_{\Gamma_2}=|\Psi|^2$, which is not proportional to $\Phi^2$ for $\Phi=\sqrt2\,\Re\Psi\in\cO_2$. An estimate of the form~\eqref{eq:almost_minimizer} on the whole nodal domain instead of $B$ would follow from a Poincar\'e inequality with weight $\Phi^2$. The estimate concerns the classical probability of the competitor. In a mixed sector, even the reference $\Phi^2$ can differ from the normalized classical probability of the optimizer.
\end{remark}

For two real wave functions occupied by minimizers, the truncated relative Fisher information is exactly linear in $R$, as we show next. This explains why the numerator in~\eqref{eq:fer_stability} vanishes in this case.

\begin{theorem}[Nodes of the optimizers]\label{thm:fer_nodes}
Let $\bGamma$ and $\bGamma'$ be two bosonic or two fermionic minimizers for $F^\hbar(\rho)$, which can be equal. Let $\Phi,\Phi'\in\gh^n$ be real normalized functions such that $\Gamma_n\geq\eps|\Phi\rangle\langle\Phi|$ and $\Gamma_n'\geq\eps|\Phi'\rangle\langle\Phi'|$ for some $\eps>0$.
\begin{itemize}
\item[(i)] There exists a constant $c\geq0$ such that, for all $R>0$,
\begin{equation}
\cI_R\big((\Phi')^2|\Phi^2\big)=cR.
\label{eq:fer_linear}
\end{equation}
If $\Phi\Phi'\geq0$ almost everywhere, then $c=0$ and $\Phi\grad\Phi'=\Phi'\grad\Phi$ almost everywhere. Hence $\Phi'$ is proportional to $\Phi$ on every connected open set where $\Phi$ is continuous and does not vanish.
\item[(ii)] Assume that $\Phi$ is continuous. Let $E$ be a union of nodal domains of $\Phi$, that is, of connected components of $\{\Phi\neq0\}$, which is invariant under the permutations of the particles. Then
$$\Phi=\Phi_1+\Phi_2,\qquad \Phi_1:=\1_E\Phi,\qquad \Phi_2:=\1_{E^c}\Phi,$$
with $\Phi_1,\Phi_2\in H^1(\R^{3n})$, and the state obtained by replacing the component $\Gamma_n$ of $\bGamma$ by
$$\Gamma_n-\eps|\Phi\rangle\langle\Phi|+\eps|\Phi_1\rangle\langle\Phi_1|+\eps|\Phi_2\rangle\langle\Phi_2|$$
is also a minimizer for $F^\hbar(\rho)$. Moreover, if $\Phi_j\neq0$, then the pure state given by $\Phi_j/\norm{\Phi_j}$ is a minimizer for its own density.
\end{itemize}
\end{theorem}

By~\eqref{eq:fer_linear}, the region $a\leq|\Phi'/\Phi|<b$ contributes $c(b-a)$ to~\eqref{eq:fer_truncated} when $0<a<b\leq R$. In the proof of~\cite[Lemma~9.2]{DevFraPin-14}, Devyver, Fraas and Pinchover obtain a constant flux across the level sets of the ratio of a positive Green function to a positive solution. Here $\Phi$ and $\Phi'$ may change sign and come from different minimizers, without an assumed common potential.

The case $c>0$ occurs in \cref{ex:coulomb_diagonal}. Averaging the state of~\eqref{eq:fer_oscillator} with its complex conjugate gives a minimizer with the two normalized wave functions $\Phi=\sqrt2\Re\Psi$ and $\Phi'=\sqrt2\Im\Psi$, each with weight $1/2$. Since $\Phi'/\Phi=(x^2-y^2)/(x^1-y^1)$ has a non-zero gradient wherever $x^1\neq y^1$, we have $c>0$ in~\eqref{eq:fer_linear}.

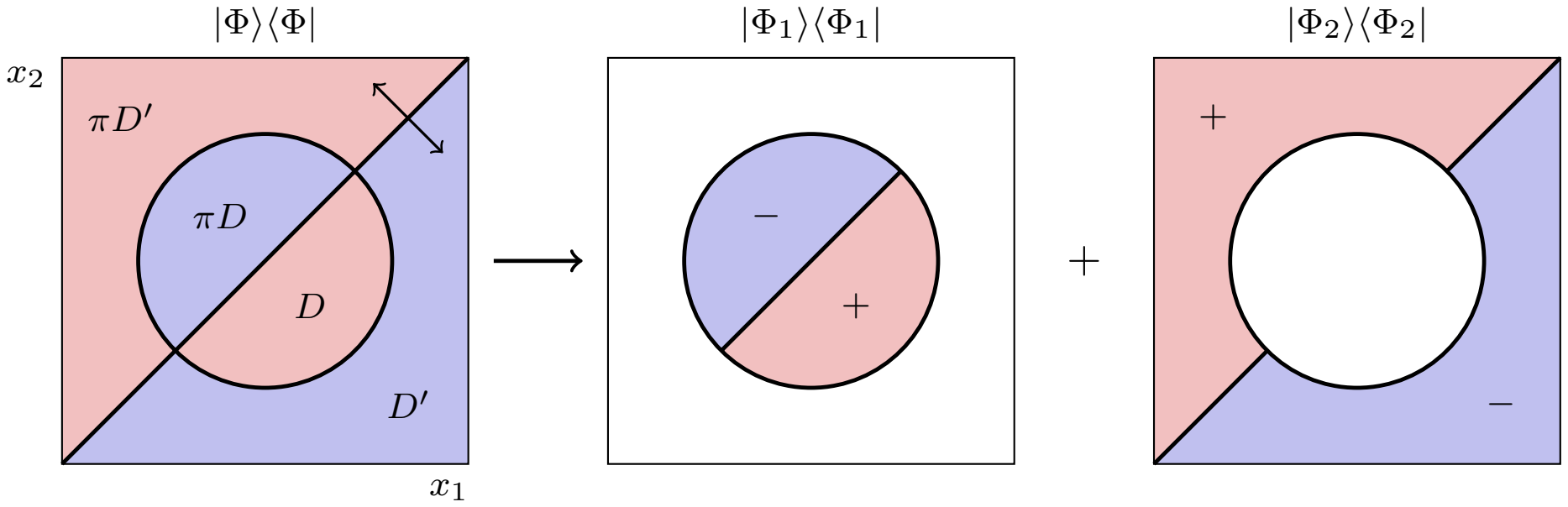
\begin{figure}[ht]
\centering
\begin{tikzpicture}[
  lab/.style={font=\footnotesize},
  plus/.style={fill=red!80!black,fill opacity=0.25},
  minus/.style={fill=blue!75!black,fill opacity=0.25},
  node line/.style={line width=0.9pt}]
\fill[plus] (45:1) arc (45:225:1) -- (-1.6,-1.6) -- (-1.6,1.6) -- (1.6,1.6) -- cycle;
\fill[minus] (45:1) arc (45:-135:1) -- (-1.6,-1.6) -- (1.6,-1.6) -- (1.6,1.6) -- cycle;
\fill[plus] (45:1) arc (45:-135:1) -- cycle;
\fill[minus] (45:1) arc (45:225:1) -- cycle;
\draw[node line] (-1.6,-1.6) -- (1.6,1.6) (0,0) circle (1);
\node[lab] at (-45:0.5) {$D$};
\node[lab] at (135:0.5) {$\pi D$};
\node[lab] at (-45:1.6) {$D'$};
\node[lab] at (135:1.6) {$\pi D'$};
\draw[<->,line width=0.6pt] (1.4,0.85) -- (0.85,1.4);
\begin{scope}[xshift=4.3cm]
  \fill[plus] (45:1) arc (45:-135:1) -- cycle;
  \fill[minus] (45:1) arc (45:225:1) -- cycle;
  \draw[node line] (225:1) -- (45:1) (0,0) circle (1);
  \node[lab] at (-45:0.5) {$+$};
  \node[lab] at (135:0.5) {$-$};
\end{scope}
\begin{scope}[xshift=8.6cm]
  \fill[plus] (45:1) arc (45:225:1) -- (-1.6,-1.6) -- (-1.6,1.6) -- (1.6,1.6) -- cycle;
  \fill[minus] (45:1) arc (45:-135:1) -- (-1.6,-1.6) -- (1.6,-1.6) -- (1.6,1.6) -- cycle;
  \draw[node line] (-1.6,-1.6) -- (225:1) (45:1) -- (1.6,1.6) (0,0) circle (1);
  \node[lab] at (-45:1.6) {$-$};
  \node[lab] at (135:1.6) {$+$};
\end{scope}
\foreach \a/\t in {0/{|\Phi\rangle\langle\Phi|},4.3/{|\Phi_1\rangle\langle\Phi_1|},8.6/{|\Phi_2\rangle\langle\Phi_2|}}{
  \draw[line width=0.4pt] (\a-1.6,-1.6) rectangle (\a+1.6,1.6);
  \node[lab,above] at (\a,1.6) {$\t$};
}
\node[lab,below] at (1.45,-1.6) {$x_1$};
\node[lab,left] at (-1.6,1.45) {$x_2$};
\draw[->,line width=0.9pt] (1.8,0) -- (2.5,0);
\node at (6.45,0) {$+$};
\end{tikzpicture}
\caption{Cutting a wave function along its nodes, for two fermions in one dimension. The function $\Phi$ is positive in the red domains and negative in the blue ones. The permutation $\pi$ of the two particles is the reflection across the diagonal $x_1=x_2$. Here $E=D\cup\pi D$ is the disk, without its diagonal.}
\label{fig:nodes}
\end{figure}

Part $(ii)$ allows us to replace the superposition $\Phi_1+\Phi_2$ by a mixture of $\Phi_1$ and $\Phi_2$ at the same density and energy (see \cref{fig:nodes}). For a related use of restrictions of fermionic eigenfunctions to disjoint open sets in one dimension, see Carvalho Corso~\cite[Lemma~4.9]{CarCor-26}. Here the continuity of $\Phi$ ensures that cutting along its nodes gives $H^1$ functions. For instance, we can take for $E$ the union of the images of a nodal domain of $\Phi$ under the permutations. Hence, if the minimizer $\bGamma^*$ is \emph{unique} and $\Gamma^*_n$ has rank one with a continuous wave function, then any two nodal domains of this function are mapped onto each other by a permutation of the particles, since otherwise $\Phi_1$ and $\Phi_2$ would both be non-zero and $(ii)$ would give a second minimizer. This is the analogue of the tiling property of~\cite{Ceperley-91} for non-degenerate ground states in an external potential.

\subsection{Kinetic excess of the optimizers}\label{sec:excess}

By the Hoffmann-Ostenhof inequality~\eqref{eq:HO} of \cref{lem:HO}, the von Weizs\"acker energy $\int_{\R^3}|\grad\sqrt\rho|^2$ is always a lower bound for the full kinetic energy $\cT(\bGamma)$ of a state $\bGamma$ with density $\rho$. This part is fixed by the density. We now study how the rest of the kinetic energy of an optimizer is distributed in space. The results hold for bosons and fermions unless stated otherwise.

Let $\bGamma=(\Gamma_n)_{n\geq0}$ be a GC quantum state with density $\rho$ and $\cT(\bGamma)<\ii$, and write $\Gamma_n=\sum_{j\geq1}\mu_{n,j}|\Psi_{n,j}\rangle\langle\Psi_{n,j}|$. With $X'=(x_2,...,x_n)$, the \emph{kinetic energy density} of $\bGamma$ is
$$\tau_{\bGamma}(x):=\sum_{n\geq1}n\sum_{j\geq1}\mu_{n,j}\int_{\R^{3(n-1)}}\big|\grad_x\Psi_{n,j}(x,X')\big|^2\rd X'.$$
We have $\int_{\R^3}\tau_{\bGamma}=\cT(\bGamma)$. We define the \emph{kinetic excess} of $\bGamma$ by
$$\boxed{\Theta_{\bGamma}(x):=\tau_{\bGamma}(x)-\big|\grad\sqrt{\rho(x)}\big|^2.}$$
It is non-negative almost everywhere (see \cref{prop:exc_theta} in \cref{sec:proof_excess}). For a bosonic minimizer $\bGamma^*$ with $\bP:=\bP_{\bGamma^*}$ we have $\int_{\R^3}\Theta_{\bGamma^*}=\frac14\,\cI(\bP|\bG_\rho)$, so that the total kinetic excess is given by the relative Fisher information in~\eqref{eq:str_identity} of \cref{thm:str_Poisson}. The interpretation of the kinetic excess in terms of Fisher information goes back to~\cite{SeaParDin-80}.

Let $\bGamma^*$ be a minimizer for $F^\hbar(\rho)$. Recall from \cref{sec:support_def} that $\rho_N$ and $\rho_N^{(2)}$ are the density and the pair density of its normalized $N$-particle component $\hat\Gamma_N$. We denote by $\Theta_N$ the kinetic excess of $\hat\Gamma_N$ and by $\rho^{(2)}:=\sum_{n\geq1}\tr(\Gamma_n^*)\,\rho_n^{(2)}$ the pair density of $\bGamma^*$. We begin with an upper bound, which is a stronger version of the one-particle interaction bound~\eqref{eq:diagonal_estimate}.

\begin{theorem}[Upper bound on the kinetic excess]\label{thm:exc_diagonal}
Consider bosons or fermions. Let $\bc=(c_n)_{n\geq0}$ be the translation-invariant pairwise cost~\eqref{eq:pairwise} with interaction potential $w\geq0$, and let $M$ be as in~\eqref{eq:def_m_M}. Let $\rho$ be such that $F^\hbar(\rho)<\ii$ and assume that there exists $r>0$ with
$$M(r)<\ii\qquad\text{and}\qquad \sup_{x\in\R^3}\rho\big(B_{2r}(x)\big)<1.$$
Let $C_{\rho,r}$ be the constant in~\eqref{eq:def_diag_constant} of \cref{thm:support_asymp_doubling}. Let $\bGamma^*$ be any minimizer for $F^\hbar(\rho)$. Then, for every $N\geq1$ in ${\rm Supp}(\bGamma^*)$ and every bounded Lipschitz $\chi:\R^3\to\R$,
\begin{multline}
\hbar^2\int_{\R^3}\chi^2\Theta_N+\iint_{\R^3\times\R^3}\chi(x)^2w(x-y)\rho_N^{(2)}(x,y)\,\rd x\,\rd y\\
\leq\int_{\R^3}\big(C_{\rho,r}\,\chi^2+\hbar^2|\grad\chi|^2\big)\rho_N
\label{eq:exc_diagonal}
\end{multline}
and the same holds with $(\Theta_{\bGamma^*},\rho^{(2)},\rho)$ in place of $(\Theta_N,\rho_N^{(2)},\rho_N)$.
\end{theorem}

In particular, taking $\chi\equiv1$ we obtain
\begin{equation}
\hbar^2\int_{\R^3}\Theta_N+\iint_{\R^3\times\R^3} w(x-y)\rho^{(2)}_N(x,y)\,\rd x\,\rd y\leq C_{\rho,r}\,N.
\label{eq:exc_per_particle}
\end{equation}
The integrated kinetic excess per particle is therefore bounded uniformly over the occupied sectors. The new term in~\eqref{eq:exc_diagonal} comes at no cost in the constant, but the estimate~\eqref{eq:weighted_diagonal_estimate} of \cref{thm:support_asymp_doubling} remains more general in another direction, since it allows a weight depending on all the particles. Taking $\chi=1$ on a ball $B_R(z)$, $\chi=0$ outside of $B_{2R}(z)$ and $|\grad\chi|\leq1/R$, we obtain
\begin{equation}
\int_{B_R(z)}\Theta_{\bGamma^*}\leq\left(\frac{C_{\rho,r}}{\hbar^2}+\frac1{R^2}\right)\rho\big(B_{2R}(z)\big).
\label{eq:exc_speed}
\end{equation}

In the rest of this section we consider the translation-invariant pairwise cost~\eqref{eq:pairwise} with interaction potential $w\geq0$, and a minimizer $\bGamma^*$ for $F^\hbar(\rho)<\ii$ with the pair density $\rho^{(2)}$ as above. We next ask where the kinetic excess of $\bGamma^*$ can vanish. For a Borel set $B\subset\R^3$ let $n_B$ be the random number of particles in $B$ under $\bP_{\bGamma}$. On the $n$-particle sector,
$$n_B(x_1,\ldots,x_n):=\sum_{i=1}^n\1_B(x_i).$$
Thus $\mathbb E_{\bGamma}[n_B]=\int_B\rho_{\bGamma}(x)\,\rd x=\rho_{\bGamma}(B)$. We also denote by $n_B$ the corresponding multiplication operator on Fock space.

\begin{theorem}[Vanishing of the kinetic excess]\label{thm:exc_vanishing}
Assume that $\rho$ is continuous. Let $B\subset\{\rho>0\}$ be a connected open set such that $w$ is not almost everywhere equal to a constant on $B-B=\{x-y\,:\,x,y\in B\}$. If $\Theta_{\bGamma^*}=0$ almost everywhere on $B$, then $n_B\leq1$ almost surely under $\bP_{\bGamma^*}$. In particular $\rho(B)\leq1$.
\end{theorem}

Thus $\int_B\Theta_{\bGamma^*}>0$ whenever $\bP_{\bGamma^*}(n_B\geq2)>0$, in particular when $\rho(B)>1$. For the Riesz costs the assumption on $w$ is satisfied for every $B$. The kinetic energy density of an optimizer can thus only be equal to the von Weizs\"acker term $|\grad\sqrt\rho|^2$ in a region where there is never more than one particle, as in \cref{ex:one_particle}. For bosons, if $\rho$ satisfies~\eqref{eq:str_H}, $\{\rho>0\}$ is connected and some sector $n\geq2$ is occupied, then \cref{thm:str_unique}$(i)$ gives $\bP_{\bGamma^*}(n_B\geq2)>0$ and hence $\int_B\Theta_{\bGamma^*}>0$ for every ball $B$ as in \cref{thm:exc_vanishing}.

To quantify \cref{thm:exc_vanishing} we count pairs of particles in $B$. Since $n_B(n_B-1)$ is the number of ordered pairs in $B$,
$$\mathbb E_{\bGamma^*}\big[n_B(n_B-1)\big]=\iint_{B\times B}\rho^{(2)}(x,y)\,\rd x\,\rd y$$
is twice the expected number of unordered pairs in $B$. The two estimates that follow use the same weighted Poincar\'e inequality. For $\rho$ continuous and an open connected set $B\subset\{\rho>0\}$, let
$$\gamma_B(\rho):=\inf_{\substack{f\in H^1_{\rm loc}(B)\setminus\{0\}\\ \int_B\rho|f|^2<\ii,\ \int_B\rho f=0}}\frac{\int_B\rho\,|\grad f|^2}{\int_B\rho\,|f|^2}$$
be the spectral gap of $-\rho^{-1}{\rm div}(\rho\grad\,\cdot)$ in $B$ with Neumann boundary conditions.

The first estimate follows from the Pauli principle and holds for all fermionic states. Here we allow $q\geq1$ spin states. We take $\gh=L^2(\R^3,\C^q)$, impose anti-symmetry in the pairs $(x_i,\sigma_i)$ and sum over spins in the densities.

\begin{theorem}[Local exclusion for the kinetic excess]\label{thm:exc_exclusion}
Consider fermions with $q\geq1$ spin states. Let $\bGamma$ be a GC quantum state with continuous density $\rho$ and $\cT(\bGamma)<\ii$, and let $B\subset\{\rho>0\}$ be a connected open set. Then we have
\begin{equation}
\int_B\Theta_{\bGamma}\geq\gamma_B(\rho)\,\mathbb E_{\bGamma}\big[(n_B-q)_+\big]\geq\gamma_B(\rho)\,\big(\rho(B)-q\big)_+.
\label{eq:exc_exclusion}
\end{equation}
\end{theorem}

This is a weighted form of local exclusion~\cite{DysLen-67,LunSol-14}. For the full kinetic energy on a cube, the proof of~\cite[Lemma~5.7]{Lundholm-18} already gives the expectation of $(n_B-q)_+$ before applying Jensen's inequality. In~\eqref{eq:exc_exclusion} the spectral gap for the weight $\rho$ allows us to subtract the von Weizs\"acker term.

For $q=1$ and a state with at most $N\geq1$ particles, $n_B(n_B-1)\leq N(n_B-1)_+$. Hence~\eqref{eq:exc_exclusion} gives
$$\int_B\Theta_{\bGamma}\geq\frac{\gamma_B(\rho)}N\,\mathbb E_{\bGamma}\big[n_B(n_B-1)\big].$$
For $q\geq2$ the right side of~\eqref{eq:exc_exclusion} can vanish even when $n_B=2$ almost surely. Two electrons of opposite spin in the same real orbital have zero kinetic excess. For minimizers, \cref{thm:exc_linear} below still applies to arbitrary $q$ if the swaps in \cref{lem:exc_swaps} exchange positions and leave the spins in place.

For an open set $B\subset\{\rho>0\}$ we introduce
$$\omega_\rho:=\sup_{z\in\R^3}\left(\int_B\rho(x)\,w(x-z)^2\,\rd x\right)^{\frac12}.$$
For spinless fermions, \cref{thm:exc_exclusion} already gives the following bound with $c_B=\gamma_B(\rho)/N$, even for states which are not minimizers. This is wrong for bosons, since the kinetic excess vanishes if all the particles are in the state $\sqrt{\rho/N}$. For minimizers we can use optimality and the interaction instead of the Pauli principle.

\begin{theorem}[Linear lower bound on the kinetic excess]\label{thm:exc_linear}
Assume that $\rho$ is continuous, $D_w(\rho)<\ii$ and $N:=\max{\rm Supp}(\bGamma^*)$ is finite, with $N\geq2$. Let $B\subset\{\rho>0\}$ be a connected open set with $\gamma_B(\rho)>0$. Assume that $w$ is not almost everywhere constant on $B-B$ and that $\omega_\rho<\ii$. Then there is a constant $c_B>0$, depending only on $B$, $\rho$ in $B$, $w$, $\hbar$ and $N$, such that
\begin{equation}
\int_B\Theta_{\bGamma^*}\geq c_B\iint_{B\times B}\rho^{(2)}(x,y)\,\rd x\,\rd y.
\label{eq:exc_linear}
\end{equation}
\end{theorem}

For interacting bosons, Lundholm, Portmann and Solovej~\cite[Theorem~2]{LunPorSol-15} bound the sum of the local kinetic and interaction energies on a cube $Q$ from below by a multiple of $(\rho(Q)-1)_+$ for arbitrary wave functions with fixed particle number. For minimizers, \eqref{eq:exc_linear} bounds the kinetic excess alone in terms of the expected number of ordered pairs. Its right side is positive whenever two particles can be found in $B$ with positive probability, even if $\rho(B)<1$.

For the Coulomb cost and a continuous density $\rho$, the bound~\eqref{eq:exc_linear} holds on every ball $B$ with $\overline B\subset\{\rho>0\}$. If $N\leq1$ there are no pairs and~\eqref{eq:exc_linear} is automatic. Otherwise we check the assumptions of \cref{thm:exc_linear}. We have $D(\rho)<\ii$ by~\eqref{eq:Hardy} and $N<\ii$ by \cref{thm:support_Coulomb_quantum}. By continuity $0<\inf_B\rho\leq\sup_B\rho<\ii$, so $\gamma_B(\rho)>0$ by the usual Poincar\'e inequality. Finally, $\omega_\rho$ is finite by Hardy's inequality, since
$$\omega_\rho^2\leq\sup_{z\in\R^3}\int_{\R^3}\frac{\rho(x)}{|x-z|^2}\,\rd x\leq4\int_{\R^3}|\grad\sqrt\rho|^2.$$
For the Riesz costs $w(x)=|x|^{-s}$, $\omega_\rho$ is finite when $0<s<3/2$ and $\rho$ is bounded on $B$.

\begin{remark}[Explicit constant]\label{rmk:exc_constant}
An explicit choice of $c_B$ is obtained as follows. Let $\psi,\chi:\R^3\to\R$ be Lipschitz functions with compact support in $B$ such that
$$\int_B\psi\rho=0,\qquad D_w(\psi\rho)\neq0,\qquad 0\leq\chi\leq1,\qquad\chi\not\equiv0.$$
We can take
$$c_B=\left(\frac{4\big(\int_B\chi\rho\big)\,|D_w(\psi\rho)|}{\rho(B)^2\,C_{\psi,\chi}}\right)^2$$
with
\begin{multline*}
C_{\psi,\chi}:=4\hbar^2\rho(B)\sqrt{N-1}\,\norm{\psi}_{L^\ii}\big(2\norm{\grad\psi}_{L^\ii}+\norm{\psi}_{L^\ii}\norm{\grad\chi}_{L^\ii}\big)\\
+25\,(N-1)^{\frac32}\,\omega_\rho\,\norm{\psi}_{L^\ii}^2\,\sqrt{\frac{\rho(B)}{\gamma_B(\rho)}}.
\end{multline*}
Such a $\psi$ exists by the polarization argument in the proof of \cref{thm:exc_vanishing}. Otherwise $w$ would be almost everywhere constant on $B-B$. For the Coulomb cost, $D(\psi\rho)>0$ whenever $\psi\rho\neq0$. One can optimize over $\psi,\chi$, and rescaling $\psi$ by a non-zero constant leaves $c_B$ unchanged. If $\gamma_B(\rho)=0$ or $D_w(\psi\rho)=0$, the bound with $c_B=0$ follows from \cref{prop:exc_theta}.

For fixed test functions and $N$, the above choice of $c_B$ is of order $\hbar^{-4}$ for large $\hbar$. It tends to zero when the interaction is scaled to zero, as it must since $\Theta_{\bGamma^*}=0$ for non-interacting bosons.
\end{remark}

The kinetic excess cannot be bounded from above in the same way, that is, an inequality of the form
$$\int_B\Theta_{\bGamma^*}\leq C\iint_{B\times B}\rho^{(2)}(x,y)\,\rd x\,\rd y$$
does not hold in general. Indeed, the right side vanishes if there are never two particles in $B$. By~\eqref{eq:exc_Upsilon} of \cref{prop:exc_theta} the left side can only vanish if all the ratios $\rho_n/\rho$ are constant in $B$, and this can fail even if there are never two particles in $B$.

Our proof of \cref{thm:exc_linear} works for both statistics and relies on Euler-Lagrange equations which involve no potential (\cref{lem:exc_swaps} in Appendix~\ref{sec:swaps}). These are obtained by exchanging the positions of two particles which belong to two components of $\bGamma^*$, with an angle depending on the positions of the other particles. The same proof applies to minimizers of the canonical problem (\cref{rmk:exc_swaps_canonical}).

We summarize our results on the kinetic excess. Let $B=B_R(z)$ be a ball satisfying the assumptions of \cref{thm:exc_linear}, and let $r$ be as in \cref{thm:exc_diagonal}. Since $n_B(n_B-1)\geq2\1_{\{n_B\geq2\}}$ and $\mathbb E_{\bGamma^*}[n_B]=\rho(B)$, we obtain from~\eqref{eq:exc_linear}, Jensen's inequality and~\eqref{eq:exc_speed} that
$$c_B\max\Big\{2\,\bP_{\bGamma^*}(n_B\geq2),\,\rho(B)\big(\rho(B)-1\big)\Big\}\leq\int_B\Theta_{\bGamma^*}\leq\left(\frac{C_{\rho,r}}{\hbar^2}+\frac1{R^2}\right)\rho\big(B_{2R}(z)\big).$$
The kinetic excess in $B$ is thus controlled from above by the average number of particles in a larger ball. It is positive as soon as $B$ contains two particles with a positive probability, in particular when $\rho(B)>1$, which quantifies \cref{thm:exc_vanishing}. For spinless fermions the lower bound is a consequence of the Pauli principle, whereas for bosons it is due to the interaction.

\section{Proofs}\label{sec:proofs}

This section contains the proofs of the results stated in \cref{sec:prelim,sec:results}, in the same order, with one subsection for each subsection of \cref{sec:results}. Only \cref{thm:necessity} and \cref{cor:necessity} are proved separately, in Appendix~\ref{sec:proof_necessity}. We denote by
$$\cE_\hbar(\bGamma):=\hbar^2\cT(\bGamma)+\bGamma(\bc)$$
the internal energy of a GC quantum state $\bGamma$, which is the functional minimized in~\eqref{eq:QGC_OT}.

\subsection{Proofs for the preliminary notions}\label{sec:proof_prelim}

\begin{proof}[Proof of \cref{lem:HO}]
We use the argument of~\cite{Hof-77}. For an $H^1$ function $v$ with values in a Hilbert space, $|\grad\norm{v}|^2\leq\norm{\grad v}^2$ almost everywhere, by the Cauchy--Schwarz inequality. If $\cT(\bGamma)<\ii$, apply this to $v=(\sqrt{\mu_j}\Psi_j)_{j\geq1}$ in each sector, with the notation of \cref{sec:states}. Since $\norm{v}^2=\bP_{\Gamma_n}$, integration and summation give the first inequality in~\eqref{eq:HO}.

For the second inequality we may assume that the middle term of~\eqref{eq:HO} is finite. Apply the same argument to
$$v(x)=\Big(\sqrt{n\,\bP_{\Gamma_n}(x,\cdot)}\Big)_{n\geq1}\in\bigoplus_{n\geq1}L^2(\R^{3(n-1)}).$$
Indeed, $\norm{v(x)}^2=\rho_{\bGamma}(x)$ is integrable by the finite mean particle number assumption, and $\int_{\R^3}\norm{\grad v}^2$ equals the middle term by symmetry. Finally,~\eqref{eq:lower_bound_classical} follows since $\bP_{\bGamma}\in\PiGC(\rho)$ for every $\bGamma\in\SGC(\rho)$.
\end{proof}

\begin{proof}[Proof of \cref{prop:bosons}]
For a symmetric $\bP_n\geq0$ with $\sqrt{\bP_n}\in H^1(\R^{3n})$, the function $\sqrt{\bP_n}$ belongs to the bosonic space $\gh^n$ and $\Gamma_n=|\sqrt{\bP_n}\rangle\langle\sqrt{\bP_n}|$ satisfies $\bP_{\Gamma_n}=\bP_n$ and $\tr(-\lapl\Gamma_n)=\int_{\R^{3n}}|\grad\sqrt{\bP_n}|^2$. If the objective in~\eqref{eq:bosons_Fisher} is finite, the sum of these kinetic energies is finite by stability. The resulting state belongs to $\SGC(\rho)$ and has the same energy, which proves the upper bound on $F^\hbar(\rho)$. The converse inequality follows from~\eqref{eq:HO} of \cref{lem:HO}. The statements about minimizers are a consequence of the same arguments.
\end{proof}

\begin{proof}[Proof of \cref{thm:str_Poisson}]
Set $b=\grad\sqrt\rho/\sqrt\rho$ on $\{\rho>0\}$ and $b=0$ elsewhere. For $n\geq1$ and $1\leq j\leq n$, let
$$A_{n,j}:=\grad_j\sqrt{\bP_n},\qquad B_{n,j}:=\sqrt{\bP_n}\,b(x_j).$$
By the marginal constraint and Tonelli's theorem,
$$\sum_{n,j}\norm{B_{n,j}}_2^2=\int_{\R^3}\rho\,|b|^2=\int_{\R^3}|\grad\sqrt\rho|^2<\ii.$$
The same constraint implies that $\bP_n$ vanishes almost everywhere where $\rho^{\otimes n}=0$. Since the gradient of a Sobolev function vanishes almost everywhere on its zero set, the definition of the relative Fisher information gives
$$\frac14\,\cI(\bP|\bG_\rho)=\sum_{n,j}\norm{A_{n,j}-B_{n,j}}_2^2.$$
If $\sum_{n,j}\norm{A_{n,j}}_2^2=\ii$, the square summability of the $B_{n,j}$ implies that $\cI(\bP|\bG_\rho)=\ii$. This proves~\eqref{eq:str_identity} in this case.

Otherwise the cross terms are absolutely summable by Cauchy--Schwarz. Moreover, by symmetry,
$$\sum_{n\geq1}n\,\norm{\grad_1\bP_n}_1\leq 2\rho(\R^3)^{1/2}\Big(\sum_{n,j}\norm{A_{n,j}}_2^2\Big)^{1/2}<\ii.$$
We may thus differentiate the marginal sum term by term in $L^1$. Using symmetry once more, we obtain
$$\sum_{n,j}\int_{\R^{3n}}A_{n,j}\cdot B_{n,j}
=\frac12\int_{\R^3} b\cdot\grad\rho=\int_{\R^3}|\grad\sqrt\rho|^2.$$
Expanding the square proves~\eqref{eq:str_identity}, and~\eqref{eq:str_relative} follows from \cref{prop:bosons}.
\end{proof}

\begin{proof}[Proof of \cref{thm:existence}]
Let $\bGamma^k=(\Gamma^k_n)_{n\geq0}$ be a minimizing sequence. From the stability we obtain that $\hbar^2\cT(\bGamma^k)\leq F^\hbar(\rho)+1+A+B\rho(\R^3)$ for $k$ large enough. Hence, for every $n\geq1$, $(1-\lapl)^{1/2}\Gamma_n^k(1-\lapl)^{1/2}$ is bounded in the trace class. Since in addition $\rho_{\Gamma_n^k}\leq\rho$ is tight, we may assume after extracting a subsequence that $\Gamma^k_n\to\Gamma^*_n$ strongly in the trace class for every $n\geq0$, see~\cite{Lieb-83b}. Then $\bP_{\Gamma^k_n}\to\bP_{\Gamma^*_n}$ strongly in $L^1(\R^{3n})$. Since $\sum_{n\geq N_0}\tr(\Gamma_n^k)\leq\rho(\R^3)/N_0$ uniformly in $k$, we have $\Gamma^*_0+\sum_{n\geq1}\tr(\Gamma_n^*)=1$. For each fixed $n$ we have $\rho_{\Gamma_n^k}\to\rho_{\Gamma_n^*}$ in $L^1(\R^3)$. Summing first over finitely many sectors gives $\rho_{\bGamma^*}\leq\rho$. To recover the full density it therefore suffices, as in~\cite[Theorem~2.13]{MarLewNen-25}, to show that for every compact set $K\subset\R^3$
\begin{equation}
\lim_{N_0\to\ii}\limsup_{k\to\ii}\sum_{n\geq N_0}\rho_{\Gamma_n^k}(K)=0.
\label{eq:tail}
\end{equation}
For bosons this follows from the super-stability applied to the classical probabilities $\bP_{\bGamma^k}$, exactly as in~\cite[Eq.~(18)]{MarLewNen-25}. For fermions we use the Lieb-Thirring inequality~\cite{LieThi-75,LieSei-09} which gives, for $\tr\Gamma_n^k>0$,
$$\tr(-\lapl\Gamma_n^k)\geq \frac{c_{\rm LT}}{\big(\tr\Gamma_n^k\big)^{2/3}}\int_{\R^3}\big(\rho_{\Gamma_n^k}\big)^{5/3}$$
for a universal constant $c_{\rm LT}>0$. By H\"older's inequality we deduce that
\begin{align*}
\sum_{n\geq N_0}\rho_{\Gamma_n^k}(K)&\leq |K|^{2/5}\sum_{n\geq N_0}\left(\int_{\R^3}\big(\rho_{\Gamma_n^k}\big)^{5/3}\right)^{3/5}\\
&\leq C_K\sum_{n\geq N_0}\big(\tr\Gamma_n^k\big)^{2/5}\big(\tr(-\lapl\Gamma_n^k)\big)^{3/5}\\
&\leq C_K\bigg(\sum_{n\geq N_0}\tr\Gamma_n^k\bigg)^{2/5}\cT(\bGamma^k)^{3/5}\leq C_K\left(\frac{\rho(\R^3)}{N_0}\right)^{2/5}\cT(\bGamma^k)^{3/5}.
\end{align*}
Since $\cT(\bGamma^k)$ is bounded, we obtain~\eqref{eq:tail}. Finally, the kinetic energy is lower semi-continuous by Fatou's lemma for operators and the cost is treated as in~\cite{MarLewNen-25}, hence $\cE_\hbar(\bGamma^*)\leq\liminf_{k\to\ii}\cE_\hbar(\bGamma^k)=F^\hbar(\rho)$.
\end{proof}

\begin{proof}[Proof of \cref{cor:convex_hull}]
Consider a decomposition giving a finite sum in~\eqref{eq:convex_hull}. For $\alpha_n>0$, choose a canonical state of density $\rho_n$ and energy at most $F^\hbar_n(\rho_n)+\eps$. Mix these states with weights $\alpha_n$. The mixture has density $\rho$ and finite kinetic energy by stability, since $\sum_n n\alpha_n=\rho(\R^3)$. Letting $\eps\to0$ gives the upper bound.

Conversely, each normalized component of a minimizer from \cref{thm:existence} has energy at least $F^\hbar_n(\rho_n)$. Summing with weights $\alpha_n$ gives the reverse bound, hence equality in every occupied sector.
\end{proof}

\begin{proof}[Proof of \cref{prop:str_face}]
Let $\bGamma^\alpha:=\sum_{n\geq0}\alpha_n\hat\Gamma_n$ and let $\bGamma'$ be any state with the same density and a finite energy. Since only finitely many $\alpha_n$ are positive and the corresponding sectors are occupied, we can choose $\eps>0$ so that $\eps\alpha_n\leq\tr(\Gamma^*_n)$ for all $n$. Then $\bGamma^*+\eps(\bGamma'-\bGamma^\alpha)$ is a state of density $\rho$. Since the energy is linear and $\bGamma^*$ is a minimizer, we obtain $\cE_\hbar(\bGamma')\geq\cE_\hbar(\bGamma^\alpha)=\sum_{n\geq0}\alpha_n\cE_\hbar(\hat\Gamma_n)$. Taking one of the $\alpha_n$'s equal to $1$ gives $\cE_\hbar(\hat\Gamma_n)=F^\hbar(\rho_n)=F^\hbar_n(\rho_n)$, and the formula follows. Finally, if $F^\hbar(\rho)=F^\hbar_N(\rho)$, the compactness argument above at fixed particle number gives a canonical minimizer, which is then also grand-canonical.
\end{proof}

\subsection{Proof of the quantum exchange monotonicity (\texorpdfstring{\cref{thm:qmonot}}{Theorem \ref{thm:qmonot}})}\label{sec:proof_qmonot}
We start with a consequence of the optimality of $\bGamma^*$, which will also be used in \cref{sec:proof_transfer}.

\begin{lemma}[Optimality of the pair of components]\label{lem:optimality_AB}
Let $\bGamma^*$ be a minimizer for $F^\hbar(\rho)<\ii$ and let $N,K\in\supp(\bGamma^*)$. Let $\bGamma^A$ and $\bGamma^B$ be two GC quantum states of finite kinetic energy, such that
\begin{equation}
\rho_{\bGamma^A}+\rho_{\bGamma^B}=\rho_N+\rho_K.
\label{eq:constraint_AB}
\end{equation}
Then we have
\begin{equation}
\cE_\hbar(\bGamma^A)+\cE_\hbar(\bGamma^B)\geq \cE_\hbar(\hat\Gamma_N)+\cE_\hbar(\hat\Gamma_K).
\label{eq:optimality_AB}
\end{equation}
\end{lemma}

\begin{proof}
We apply \cref{prop:str_face} with $\alpha_N=\alpha_K=1/2$ if $N\neq K$ and with $\alpha_N=1$ if $N=K$. In both cases we obtain that $(\hat\Gamma_N+\hat\Gamma_K)/2$ is a minimizer for $F^\hbar\big((\rho_N+\rho_K)/2\big)$. On the other hand, $(\bGamma^A+\bGamma^B)/2$ is a GC quantum state of finite kinetic energy, as a convex combination of two such states. Since the density is linear in the state, its density is
$$\frac{\rho_{\bGamma^A}+\rho_{\bGamma^B}}2=\frac{\rho_N+\rho_K}2$$
by~\eqref{eq:constraint_AB}. The state $(\bGamma^A+\bGamma^B)/2$ can therefore be used as a trial state for $F^\hbar\big((\rho_N+\rho_K)/2\big)$. Since the energy $\cE_\hbar$ is also linear in the state, we find
\begin{align*}
\frac{\cE_\hbar(\bGamma^A)+\cE_\hbar(\bGamma^B)}2=\cE_\hbar\bigg(\frac{\bGamma^A+\bGamma^B}2\bigg)&\geq F^\hbar\bigg(\frac{\rho_N+\rho_K}2\bigg)\\
&=\cE_\hbar\bigg(\frac{\hat\Gamma_N+\hat\Gamma_K}2\bigg)=\frac{\cE_\hbar(\hat\Gamma_N)+\cE_\hbar(\hat\Gamma_K)}2.
\end{align*}
Multiplying by two gives~\eqref{eq:optimality_AB}.
\end{proof}

We now prove \cref{thm:qmonot}. For the translation-invariant pairwise cost, the right side of~\eqref{eq:optimality_AB} is
\begin{multline*}
\cE_\hbar(\hat\Gamma_N)+\cE_\hbar(\hat\Gamma_K)=\hbar^2\tr\big[(-\lapl)(\gamma_N+\gamma_K)\big]\\
+\frac12\iint_{\R^3\times\R^3}w(x-y)\,\big(\rho^{(2)}_N(x,y)+\rho^{(2)}_K(x,y)\big)\,\rd x\,\rd y.
\end{multline*}
We construct $\bGamma^A$ and $\bGamma^B$ for the exchange, first for bosons and then for fermions. In the last step we study the exchange term.

\medskip

\noindent\textbf{Step 1. (Bosons)} Let $\bQ:=\bP_{\hat\Gamma_N}\otimes\bP_{\hat\Gamma_K}$, a probability density over $(\R^3)^N\times(\R^3)^K$ whose variables are denoted by $X=(x_1,...,x_N)$ and $Y=(y_1,...,y_K)$. For $I\subset\{1,...,N\}$ and $J\subset\{1,...,K\}$ we let
$$\chi_{I,J}(X,Y):=\prod_{i\in I}\chi_+(x_i)\prod_{i\in I^c}\chi_-(x_i)\prod_{k\in J}\chi_-(y_k)\prod_{k\in J^c}\chi_+(y_k).$$
Since $\chi_+^2+\chi_-^2=1$, we have
$$\sum_{\substack{I\subset\{1,...,N\}\\ J\subset\{1,...,K\}}}\chi_{I,J}(X,Y)^2=1.$$
With $X_I=(x_i)_{i\in I}$ and $Y_J=(y_k)_{k\in J}$, the marginals of $\chi_{I,J}^2\bQ$ in the variables $(X_I,Y_J)$ and in the remaining variables $(X_{I^c},Y_{J^c})$ are respectively
\begin{align*}
\bQ^A_{I,J}(X_I,Y_J)&:=\int_{\R^{3(|I^c|+|J^c|)}}\chi_{I,J}(X,Y)^2\,\bQ(X,Y)\,\rd X_{I^c}\,\rd Y_{J^c},\\
\bQ^B_{I,J}(X_{I^c},Y_{J^c})&:=\int_{\R^{3(|I|+|J|)}}\chi_{I,J}(X,Y)^2\,\bQ(X,Y)\,\rd X_I\,\rd Y_J.
\end{align*}
Following~\cite{MarLewNen-25}, we then introduce the two classical GC probabilities $\bP^A$ and $\bP^B$ defined by
$$\bP^A_n:=\sum_{|I|+|J|=n}{\rm Sym}\big(\bQ^A_{I,J}\big),\qquad \bP^B_n:=\sum_{|I^c|+|J^c|=n}{\rm Sym}\big(\bQ^B_{I,J}\big),$$
where the symmetrization of a function $f$ of $n$ variables is
$${\rm Sym}(f)(x_1,...,x_n):=\frac1{n!}\sum_{\sigma\in\gS_n}f(x_{\sigma(1)},...,x_{\sigma(n)}).$$
As in \cref{prop:bosons}, the associated quantum states are
$$\Gamma^A_n:=\big|\sqrt{\bP^A_n}\big\rangle\big\langle\sqrt{\bP^A_n}\big|,\qquad \Gamma^B_n:=\big|\sqrt{\bP^B_n}\big\rangle\big\langle\sqrt{\bP^B_n}\big|.$$
We now check the constraint~\eqref{eq:constraint_AB}. Let $f:\R^3\to\R$ be a bounded function. Since $\sum_{j=1}^nf(x_j)$ is symmetric, its integral is not changed by the symmetrization and we obtain
\begin{align*}
\int_{\R^3}f\,\rho_{\bGamma^A}&=\sum_{\substack{I\subset\{1,...,N\}\\ J\subset\{1,...,K\}}}\int_{\R^{3(N+K)}}\chi_{I,J}^2\,\Big(\sum_{i\in I}f(x_i)+\sum_{k\in J}f(y_k)\Big)\rd\bQ,\\
\int_{\R^3}f\,\rho_{\bGamma^B}&=\sum_{\substack{I\subset\{1,...,N\}\\ J\subset\{1,...,K\}}}\int_{\R^{3(N+K)}}\chi_{I,J}^2\,\Big(\sum_{i\in I^c}f(x_i)+\sum_{k\in J^c}f(y_k)\Big)\rd\bQ.
\end{align*}
Adding the two equalities and using that the $\chi_{I,J}^2$ sum to one, we find
$$\int_{\R^3}f\,\big(\rho_{\bGamma^A}+\rho_{\bGamma^B}\big)=\int_{\R^{3(N+K)}}\Big(\sum_{i=1}^Nf(x_i)+\sum_{k=1}^Kf(y_k)\Big)\rd\bQ=\int_{\R^3}f\,\big(\rho_N+\rho_K\big),$$
which is~\eqref{eq:constraint_AB} since $f$ is arbitrary.

Using that the Fisher information is sub-additive, is not increased by symmetrization and that the Fisher information of a marginal is bounded by the corresponding part of the Fisher information as in~\eqref{eq:HO} of \cref{lem:HO}, we obtain
\begin{align}
\cT(\bGamma^A)+\cT(\bGamma^B)&\leq \sum_{\substack{I\subset\{1,...,N\}\\ J\subset\{1,...,K\}}}\int_{\R^{3(N+K)}}\big|\grad\big(\chi_{I,J}\sqrt{\bQ}\big)\big|^2\nn\\
&=\int_{\R^{3(N+K)}}\big|\grad\sqrt{\bQ}\big|^2+\int_{\R^{3(N+K)}}\sum_{\substack{I\subset\{1,...,N\}\\ J\subset\{1,...,K\}}}|\grad\chi_{I,J}|^2\,\bQ\nn\\
&\leq\tr\big[(-\lapl)(\gamma_N+\gamma_K)\big]+\int_{\R^3}|\grad\theta|^2(\rho_N+\rho_K).\label{eq:kinetic_AB}
\end{align}
In the second line we have used the IMS formula and in the third line $|\grad\chi_+|^2+|\grad\chi_-|^2=|\grad\theta|^2$ as well as~\eqref{eq:HO}. On the other hand, the cost is
\begin{multline*}
\bGamma^A(\bc)+\bGamma^B(\bc)\\
=\int_{\R^{3(N+K)}}\sum_{\substack{I\subset\{1,...,N\}\\ J\subset\{1,...,K\}}}\chi_{I,J}^2\,\Big(c_{|I|+|J|}(X_I,Y_J)+c_{|I^c|+|J^c|}(X_{I^c},Y_{J^c})\Big)\rd\bQ.
\end{multline*}
Two particles $x_i$ and $x_j$ of the first system interact in the new systems if and only if $i,j\in I$ or $i,j\in I^c$. After summing over $I,J$ this happens with the weight $\chi_+(x_i)^2\chi_+(x_j)^2+\chi_-(x_i)^2\chi_-(x_j)^2=1-m_\theta(x_i,x_j)$. The same holds for two particles of the second system. On the other hand, $x_i$ interacts with $y_k$ when $i\in I$ and $k\in J$, or when $i\in I^c$ and $k\in J^c$, which gives the weight $m_\theta(x_i,y_k)$. Therefore
\begin{multline}
\bGamma^A(\bc)+\bGamma^B(\bc)=\frac12\iint_{\R^3\times\R^3}w(x-y)\,\big(1-m_\theta(x,y)\big)\big(\rho^{(2)}_N(x,y)+\rho^{(2)}_K(x,y)\big)\,\rd x\,\rd y\\
+\iint_{\R^3\times\R^3}w(x-y)\,m_\theta(x,y)\,\rho_N(x)\rho_K(y)\,\rd x\,\rd y.
\label{eq:cost_AB}
\end{multline}
Inserting~\eqref{eq:kinetic_AB} and~\eqref{eq:cost_AB} in~\eqref{eq:optimality_AB} gives~\eqref{eq:qmonot} with $\gX_{N,K}(\theta)=0$.

\medskip

\noindent\textbf{Step 2. (Fermions)} If two particles from different systems occupy the same orbital, independent assignments can put them in the same system. Even if $\Psi_1$ and $\Psi_2$ are anti-symmetric, their product $\Psi_1(X_I)\Psi_2(Y_J)$ generally fails to be anti-symmetric under exchanges between $X_I$ and $Y_J$. Anti-symmetrizing this product can change its norm and its density, and may even give zero.

To preserve the total density we introduce a fictitious internal degree of freedom $s\in\{a,b\}$ (the \emph{species}) and work in the one-particle space $\fg:=\gh\otimes\C^2=L^2(\R^3,\C^2)$. Let $\fg^{N+K}$ be the space of the functions $\Psi(z_1,...,z_{N+K})$ which are anti-symmetric with respect to exchanges of the variables $z_j=(x_j,s_j)$. For $0\leq n\leq N+K$, we call $\Pi_n:\fg^{N+K}\to\fg^{N+K}$ the orthogonal projection onto the functions describing exactly $n$ particles of species $a$, that is, onto
$$\Pi_n\fg^{N+K}=\Big\{\Psi\in\fg^{N+K}\ :\ \Psi(z_1,...,z_{N+K})=0\ \text{ whenever }\ \#\{j\,:\,s_j=a\}\neq n\Big\}.$$
The map $\cJ_n:\Pi_n\fg^{N+K}\to\gh^n\otimes\gh^{N+K-n}$ defined by
$$(\cJ_n\Psi)(X;Y):=\sqrt{\binom{N+K}{n}}\,\Psi\big((x_1,a),...,(x_n,a),(y_1,b),...,(y_{N+K-n},b)\big)$$
is unitary. In other words, $\cJ_n$ lists the particles of species $a$ first and then forgets the species. The square root accounts for the $\binom{N+K}{n}$ possible choices of the particles of species $a$.

To any state $G$ on $\fg^{N+K}$ (a non-negative operator of trace one) we associate the two GC quantum states $G^a$ and $G^b$ which respectively describe the particles of species $a$ and $b$:
\begin{align*}
G^a_n&:=\tr_{\gh^{N+K-n}}\Big[\cJ_n\Pi_nG\Pi_n\cJ_n^*\Big],\\
G^b_n&:=\tr_{\gh^{N+K-n}}\Big[\cJ_{N+K-n}\Pi_{N+K-n}G\Pi_{N+K-n}\cJ_{N+K-n}^*\Big],
\end{align*}
where the partial trace is over the particles of the other species. These are legitimate fermionic states and, from the definition, we have
$$\rho_{G^a}+\rho_{G^b}=\rho_G,$$
where $\rho_G$ is the density of $G$ summed over the species. In fact, for every bounded function $f:\R^3\to\R$, the multiplication by $\sum_{j=1}^{N+K}f(x_j)$ commutes with the projections $\Pi_n$ and therefore
\begin{align*}
\int_{\R^3}f\,\rho_G&=\sum_{n=0}^{N+K}\tr\bigg[\Big(\sum_{i=1}^nf(x_i)+\sum_{k=1}^{N+K-n}f(y_k)\Big)\cJ_n\Pi_nG\Pi_n\cJ_n^*\bigg]\\
&=\int_{\R^3}f\,\big(\rho_{G^a}+\rho_{G^b}\big).
\end{align*}
Similarly, we have
\begin{equation}
\cE_\hbar(G^a)+\cE_\hbar(G^b)=\tr\bigg[\Big(-\hbar^2\sum_{j=1}^{N+K}\lapl_{x_j}+\sum_{1\leq i<j\leq N+K}w(x_i-x_j)\delta_{s_is_j}\Big)G\bigg].
\label{eq:energy_species}
\end{equation}
In the fictitious system, only the particles of the same species interact. This is the difference with a spin variable, on which the interaction does not depend.

Let now
$$G:=\cJ_N^*\big(\hat\Gamma_N\otimes\hat\Gamma_K\big)\cJ_N$$
be the state such that $G^a=\hat\Gamma_N$ and $G^b=\hat\Gamma_K$. This is the proper way of putting the two systems together without interaction. We then rotate the species by the angle $\theta(x)$, that is, we introduce the unitary operator $U_\theta:\fg\to\fg$ defined by
$$(U_\theta f)(x):=\begin{pmatrix}\cos\theta(x)&-\sin\theta(x)\\ \sin\theta(x)&\cos\theta(x)\end{pmatrix}f(x),$$
where the matrix acts on the species variable. Since $\cU_\theta:=(U_\theta)^{\otimes(N+K)}$ preserves the anti-symmetry, it is a unitary operator $\cU_\theta:\fg^{N+K}\to\fg^{N+K}$ and
$$\tilde G:=\cU_\theta\, G\,\cU_\theta^*$$
is a state on $\fg^{N+K}$. Our trial states are $\bGamma^A:=\tilde G^a$ and $\bGamma^B:=\tilde G^b$. Since $U_\theta$ acts on the internal variable by a unitary matrix at each $x$, we have $\rho_{\bGamma^A}+\rho_{\bGamma^B}=\rho_{\tilde G}=\rho_G=\rho_N+\rho_K$, which is~\eqref{eq:constraint_AB}.

We now compute the right side of~\eqref{eq:energy_species} for $\tilde G$. For the kinetic energy we use that
$$\grad_{x_j}\cU_\theta\Psi=\cU_\theta\big(\grad_{x_j}\Psi+\grad\theta(x_j)\,\mathsf{J}_j\Psi\big)$$
where $\mathsf{J}_j$ is the matrix $\left(\begin{smallmatrix}0&-1\\1&0\end{smallmatrix}\right)$ acting on $s_j$. Since $\mathsf{J}_j$ flips the species of the $j$th particle, the function $\mathsf{J}_j\Psi$ is orthogonal to $\grad_{x_j}\Psi$ whenever $\Psi$ is in the range of $\Pi_N$. Hence the cross term vanishes and we obtain the equality
\begin{equation}
\cT(\bGamma^A)+\cT(\bGamma^B)=\tr\big[(-\lapl)(\gamma_N+\gamma_K)\big]+\int_{\R^3}|\grad\theta|^2(\rho_N+\rho_K).
\label{eq:kinetic_AB_fermions}
\end{equation}
For the interaction we use that
$$\delta_{s_is_j}=\frac12\big(1+\mathsf{Z}_i\mathsf{Z}_j\big),$$
where $\mathsf{Z}_j$ is the matrix $\left(\begin{smallmatrix}1&0\\0&-1\end{smallmatrix}\right)$ acting on $s_j$, that is, the multiplication by $1$ for the species $a$ and by $-1$ for the species $b$. With $\theta_j:=\theta(x_j)$ we have
\begin{align*}
\cU_\theta^*\,\mathsf{Z}_j\,\cU_\theta&=\begin{pmatrix}\cos\theta_j&\sin\theta_j\\-\sin\theta_j&\cos\theta_j\end{pmatrix}\begin{pmatrix}1&0\\0&-1\end{pmatrix}\begin{pmatrix}\cos\theta_j&-\sin\theta_j\\\sin\theta_j&\cos\theta_j\end{pmatrix}\\
&=\begin{pmatrix}\cos2\theta_j&-\sin2\theta_j\\-\sin2\theta_j&-\cos2\theta_j\end{pmatrix}.
\end{align*}
We take the tensor product of these matrices for the particles $i$ and $j$ and use that $\cos2\theta_i\cos2\theta_j=1-2m_\theta$ with $m_\theta:=m_\theta(x_i,x_j)$. This shows that the operator $\cU_\theta^*\,\delta_{s_is_j}\,\cU_\theta$ acts on $(s_i,s_j)$ as the $4\times4$ matrix
$$\renewcommand{\arraystretch}{1.5}\left(\;\begin{array}{@{}cccc@{}}
\cline{1-1}
\multicolumn{1}{|c|}{1-m_\theta}&-\frac12\cos2\theta_i\sin2\theta_j&-\frac12\sin2\theta_i\cos2\theta_j&\frac12\sin2\theta_i\sin2\theta_j\\
\cline{1-3}
-\frac12\cos2\theta_i\sin2\theta_j&\multicolumn{1}{|c}{m_\theta}&\multicolumn{1}{c|}{\frac12\sin2\theta_i\sin2\theta_j}&\frac12\sin2\theta_i\cos2\theta_j\\
-\frac12\sin2\theta_i\cos2\theta_j&\multicolumn{1}{|c}{\frac12\sin2\theta_i\sin2\theta_j}&\multicolumn{1}{c|}{m_\theta}&\frac12\cos2\theta_i\sin2\theta_j\\
\cline{2-4}
\frac12\sin2\theta_i\sin2\theta_j&\frac12\sin2\theta_i\cos2\theta_j&\frac12\cos2\theta_i\sin2\theta_j&\multicolumn{1}{|c|}{1-m_\theta}\\
\cline{4-4}
\end{array}\;\right)$$
in the basis $(aa,ab,ba,bb)$. Since $G$ lives in the range of $\Pi_N$, only the entries which preserve the number of particles of each species contribute. These are the entries in the boxes.

\emph{Case I: diagonal entries}. Two particles of the same species belong to the same system, $\hat\Gamma_N$ or $\hat\Gamma_K$, and come with the entry $1-m_\theta$. A particle of $\hat\Gamma_N$ located at $x$ and a particle of $\hat\Gamma_K$ located at $y$ come with the entry $m_\theta$, multiplied by the product $\hat\Gamma_N(x,X';x,X')\,\hat\Gamma_K(y,Y';y,Y')$ of the kernels, where $X'$ and $Y'$ are the positions of the other particles. Integrating over $X'$ and $Y'$ and summing over the $NK$ pairs of particles gives $\rho_N(x)\rho_K(y)$. The contribution of the diagonal entries is thus the same as in~\eqref{eq:cost_AB}.

\emph{Case II: off-diagonal entries}. The two entries $\frac12\sin2\theta_i\sin2\theta_j$ between $ab$ and $ba$ exchange the species of the particles $i$ and $j$. By anti-symmetry we have
$$\Psi\big(...,(x_i,b),...,(x_j,a),...\big)=-\Psi\big(...,(x_j,a),...,(x_i,b),...\big)$$
where on the right side the positions of the two particles have been exchanged. For a particle of $\hat\Gamma_N$ located at $x$ and a particle of $\hat\Gamma_K$ located at $y$, the product of the kernels in Case I is thus replaced by
$$-\hat\Gamma_N(y,X';x,X')\,\hat\Gamma_K(x,Y';y,Y').$$
Integrating and summing as before, we obtain $-\gamma_N(y,x)\gamma_K(x,y)$, since
$$\gamma_N(y,x)=N\int_{\R^{3(N-1)}}\hat\Gamma_N(y,X';x,X')\,\rd X'$$
and similarly for $\gamma_K$. As $w$ is even, the contribution of the off-diagonal entries is therefore
$$-\frac12\iint_{\R^3\times\R^3}w(x-y)\sin2\theta(x)\sin2\theta(y)\,\gamma_N(y,x)\gamma_K(x,y)\,\rd x\,\rd y=-\gX_{N,K}(\theta)$$
with $\gX_{N,K}(\theta)$ as in~\eqref{eq:def_exchange}.

Adding the contributions of the two cases, we find
\begin{multline}
\bGamma^A(\bc)+\bGamma^B(\bc)=\frac12\iint_{\R^3\times\R^3}w(x-y)\,\big(1-m_\theta(x,y)\big)\big(\rho^{(2)}_N(x,y)+\rho^{(2)}_K(x,y)\big)\,\rd x\,\rd y\\
+\iint_{\R^3\times\R^3}w(x-y)\,m_\theta(x,y)\,\rho_N(x)\rho_K(y)\,\rd x\,\rd y-\gX_{N,K}(\theta).
\label{eq:cost_AB_fermions}
\end{multline}
Inserting~\eqref{eq:kinetic_AB_fermions} and~\eqref{eq:cost_AB_fermions} in~\eqref{eq:optimality_AB} gives~\eqref{eq:qmonot}, as wanted.

\medskip

\noindent\textbf{Step 3. (The exchange term)} We write
$$\gamma_N=\sum_{j\geq1}n_j|\phi_j\rangle\langle\phi_j|,\qquad \gamma_K=\sum_{k\geq1}m_k|\xi_k\rangle\langle\xi_k|$$
with $n_j,m_k\geq0$ and $\phi_j,\xi_k\in\gh$. Then, with $g_{jk}(x):=\phi_j(x)\overline{\xi_k(x)}$, we have
$$\gamma_N(x,y)\gamma_K(y,x)=\sum_{j,k\geq1}n_jm_k\,g_{jk}(x)\overline{g_{jk}(y)}.$$
By the Cauchy-Schwarz inequality we find
\begin{align*}
\sum_{j,k\geq1}n_jm_k|g_{jk}(x)||g_{jk}(y)|&\leq \sqrt{\rho_N(x)\rho_K(y)}\sqrt{\rho_K(x)\rho_N(y)}\\
&\leq\frac{\rho_N(x)\rho_K(y)+\rho_K(x)\rho_N(y)}{2}.
\end{align*}
Since $|\sin2\theta|\leq1$ and $w$ is even, this gives $|\gX_{N,K}(\theta)|\leq D_w(\rho_N,\rho_K)$ and justifies all our manipulations. Finally, with $f_{jk}:=\sin(2\theta)\,g_{jk}\in L^1(\R^3)$,
$$\gX_{N,K}(\theta)=\frac12\sum_{j,k\geq1}n_jm_k\iint_{\R^3\times\R^3} w(x-y)f_{jk}(x)\overline{f_{jk}(y)}\,\rd x\,\rd y$$
is non-negative when $w$ is of positive type.

\begin{remark}[Species rotation and localization]
When $K=0$, the two fermionic trial states $\bGamma^A$ and $\bGamma^B$ constructed in the proof are just the localized states $(\hat\Gamma_N)_{|\chi_+}$ and $(\hat\Gamma_N)_{|\chi_-}$ of \cref{sec:localization}. The equality~\eqref{eq:kinetic_AB_fermions} is then the IMS formula~\eqref{eq:IMS}. For $N,K\geq1$ and bosons, $\bP^A$ is the superposition of the localization of $\bP_{\hat\Gamma_N}$ to $\chi_+$ and that of $\bP_{\hat\Gamma_K}$ to $\chi_-$, considered as independent. For fermions the species rotation can give a different distribution. For instance, let $N=K=1$ and let both particles occupy the same spatial orbital $u$. Writing $e_a,e_b$ for the species basis vectors, we see that the constant rotation $\theta=\pi/4$ leaves the Slater determinant $(u\otimes e_a)\wedge(u\otimes e_b)$ invariant since the rotation matrix has determinant one. Thus each new system contains exactly one particle. Independent assignments would put the two particles together with probability $1/2$. The interference term in~\eqref{eq:cost_AB_fermions} accounts for this difference in the interaction energy. Its integrand vanishes unless both $x$ and $y$ lie in the transition region where $\sin2\theta\neq0$. It disappears for sharp localizations, in agreement with the fact that fermions living in disjoint regions of space can be considered as distinguishable.
\end{remark}

\subsection{Proofs for uniform exchanges and bounded costs}\label{sec:proof_bounded}

\begin{proof}[Proof of \cref{cor:indirect}]
The inequality~\eqref{eq:indirect} is~\eqref{eq:uniform_exchange} of \cref{cor:uniform} with $K=N$. For $(ii)$ we can apply~\eqref{eq:uniform_exchange} to all $N,K\in\supp(\bGamma^*)$, since
$$\tr(\Gamma_N^*)\,\tr(\Gamma_K^*)\,D_w(\rho_N,\rho_K)\leq D_w(\rho)<\ii.$$
We multiply~\eqref{eq:uniform_exchange} by $\tr(\Gamma_N^*)\,\tr(\Gamma_K^*)$ and sum over all $N,K\in\supp(\bGamma^*)$. Since $\sum_{n\geq0}\tr(\Gamma_n^*)=1$, the left side becomes
\begin{align*}
&\sum_{N,K\in\supp(\bGamma^*)}\tr(\Gamma_N^*)\,\tr(\Gamma_K^*)\,\frac12\iint_{\R^3\times\R^3}w(x-y)\big(\rho^{(2)}_N(x,y)+\rho^{(2)}_K(x,y)\big)\,\rd x\,\rd y\\
&\qquad=\sum_{N\in\supp(\bGamma^*)}\tr(\Gamma_N^*)\iint_{\R^3\times\R^3}w(x-y)\rho^{(2)}_N(x,y)\,\rd x\,\rd y=2\,\bGamma^*(\bc).
\end{align*}
Since $\sum_{n\geq1}\tr(\Gamma_n^*)\,\rho_n=\rho$ and $\sum_{n\geq1}\tr(\Gamma_n^*)\,\gamma_n=\gamma$, the right side becomes
$$\sum_{N,K\in\supp(\bGamma^*)}\tr(\Gamma_N^*)\,\tr(\Gamma_K^*)\Big(2D_w(\rho_N,\rho_K)-2X_w(\gamma_N,\gamma_K)\Big)=2D_w(\rho)-2X_w(\gamma).$$
Dividing by two gives~\eqref{eq:indirect_total}. The sum of the exchange terms converges absolutely because $|X_w(\gamma_N,\gamma_K)|\leq D_w(\rho_N,\rho_K)$. For fermions we have
$$X_w(\gamma)=\frac12\iint_{\R^3\times\R^3}w(x-y)|\gamma(x,y)|^2\,\rd x\,\rd y\geq0,$$
even when $w$ is not of positive type, and similarly for $\gamma_N$.
\end{proof}

\begin{proof}[Proof of \cref{cor:vacuum}]
Since $\rho_0=0$ and $\gamma_0=0$, taking $K=0$ in~\eqref{eq:uniform_exchange} of \cref{cor:uniform} gives
$$\iint_{\R^3\times\R^3} w(x-y)\rho_N^{(2)}(x,y)\,\rd x\,\rd y=0$$
for every $N\in\supp(\bGamma^*)$. As $w>0$ almost everywhere, this implies $\rho_N^{(2)}=0$ and hence $N(N-1)=0$. Thus $\supp(\bGamma^*)\subset\{0,1\}$ and $\rho(\R^3)=\tr(\Gamma^*_1)=1-\Gamma^*_0<1$.
\end{proof}

\begin{proof}[Proof of \cref{thm:support_bounded_quantum}]
Let $N,K\in{\rm Supp}(\bGamma^*)$. From \cref{cor:uniform} and the bounds stated after it, we obtain
$$\frac{m}{2}\big(N(N-1)+K(K-1)\big)\leq \frac{r\,m}{M}\,D_w(\rho_N,\rho_K)\leq \frac{r\,m}{2}\,NK,$$
that is, $N(N-1)+K(K-1)\leq rNK$. This implies $N\leq rK+1$, since otherwise we would have $N(N-1)-rNK=N(N-1-rK)>0$. The rest of the argument is the same as in~\cite{MarLewNen-25}. If ${\rm Supp}(\bGamma^*)$ is reduced to one point, this point is $\rho(\R^3)$ and it belongs to the interval in~\eqref{eq:support_bounded_cost} since $r\geq2$. Otherwise, let $K$ and $N$ be the smallest and the largest elements of the support. Then we have $1\leq K\leq \lceil\rho(\R^3)\rceil-1$ by \cref{cor:vacuum} and $N\geq\lfloor\rho(\R^3)\rfloor+1$, so that
$$N\leq 1+rK\leq 1+r\big(\lceil\rho(\R^3)\rceil-1\big),\qquad K\geq \frac{N-1}{r}\geq\frac{\lfloor\rho(\R^3)\rfloor}{r}.$$
This is~\eqref{eq:support_bounded_cost}.
\end{proof}

\subsection{Proof for the Coulomb cost (\texorpdfstring{\cref{thm:support_Coulomb_quantum}}{Theorem \ref{thm:support_Coulomb_quantum}})}\label{sec:proof_Coulomb}
We follow the method of~\cite{FraKilNam-16,FraNamBos-18} as in~\cite{MarLewNen-25}, replacing the $\bc$-monotonicity by \cref{thm:qmonot}. Recall the Hardy-type inequality
\begin{equation}
\sup_{y\in\R^3}\int_{\R^3}\frac{|u(x)|^2}{|x-y|}\,\rd x\leq \norm{u}_{L^2(\R^3)}\norm{\grad u}_{L^2(\R^3)},
\label{eq:Hardy}
\end{equation}
which follows from integrating $|u|^2$ against ${\rm div}\big((x-y)/|x-y|\big)=2/|x-y|$. It implies that the Coulomb potential $f\ast|\cdot|^{-1}$ is bounded for every $f\geq0$ with $\sqrt f\in H^1(\R^3)$ and thus $D(f,g)<\ii$ for all such $f,g$.

Let $N,K\in{\rm Supp}(\bGamma^*)$. We have $D(\rho_N,\rho_K)<\ii$ by~\eqref{eq:Hardy} and the Coulomb potential is of positive type, hence $\gX_{N,K}(\theta)\geq0$ in~\eqref{eq:qmonot} of \cref{thm:qmonot}. For $\nu\in\bS^2$, $t\in\R$ and $s>0$ we take
$$\theta(x):=\theta_0\left(\frac{x\cdot\nu-t}{s}\right),\qquad \theta_0(u):=\arctan\big(e^{-u}\big).$$
The corresponding localization functions are
$$\chi_+(x)^2=g\left(\frac{x\cdot\nu-t}{s}\right),\qquad \chi_-(x)^2=1-\chi_+(x)^2,\qquad g(u):=\frac{1}{1+e^{-2u}}.$$
In other words, we replace the two half spaces $\{x\cdot\nu\geq t\}$ and $\{x\cdot\nu<t\}$ used in~\cite{MarLewNen-25} by a smooth transition over a layer of width proportional to $s$. \cref{thm:qmonot} provides
\begin{multline}
\frac12\iint_{\R^3\times\R^3}\frac{m_\theta(x,y)}{|x-y|}\big(\rho_N^{(2)}(x,y)+\rho_K^{(2)}(x,y)\big)\,\rd x\,\rd y\\
\leq \iint_{\R^3\times\R^3}\frac{m_\theta(x,y)}{|x-y|}\rho_N(x)\rho_K(y)\,\rd x\,\rd y+\hbar^2\int_{\R^3}|\grad\theta|^2(\rho_N+\rho_K).
\label{eq:qmonot_Coulomb}
\end{multline}
Next we integrate this inequality with respect to $t\in\R$. Let $\varphi(r):=r\coth(r)$ for $r\neq0$ and $\varphi(0):=1$.

\begin{claim}
For all $x,y\in\R^3$ we have
$$\int_\R m_\theta(x,y)\,\rd t=s\,\varphi\!\left(\frac{(x-y)\cdot\nu}{s}\right).$$
\end{claim}

\begin{proof}[Proof of the claim]
Let $r:=(x-y)\cdot\nu/s$. Since $1-g(u)=g(-u)$, the definition~\eqref{eq:def_m_theta} of $m_\theta$ and the change of variables $u=(y\cdot\nu-t)/s$ give
$$\int_\R m_\theta(x,y)\,\rd t=s\int_\R\Big(g(u+r)g(-u)+g(-u-r)g(u)\Big)\rd u.$$
Inserting $g(u)=\frac12(1+\tanh u)$, we find
$$g(u+r)g(-u)+g(-u-r)g(u)=\frac{1-\tanh(u+r)\tanh(u)}{2}.$$
For $r=0$ the right side equals $1/(2\cosh^2u)$, whose integral is $1=\varphi(0)$. For $r\neq0$ we use the formula
$$\tanh(r)=\frac{\tanh(u+r)-\tanh(u)}{1-\tanh(u+r)\tanh(u)}$$
and obtain
$$\frac{1-\tanh(u+r)\tanh(u)}{2}=\coth(r)\big(g(u+r)-g(u)\big).$$
Since $g$ increases from $0$ to $1$, we have
$$\int_\R\big(g(u+r)-g(u)\big)\rd u=\int_0^r\int_\R g'(u+v)\,\rd u\,\rd v=r,$$
and the claim follows.
\end{proof}

For the kinetic energy term we have
$$\int_\R|\grad\theta(x)|^2\,\rd t=\frac1s\int_\R\theta_0'(u)^2\,\rd u=\frac1s\int_\R\frac{\rd u}{4\cosh^2u}=\frac{1}{2s}.$$
We then average over $\nu\in\bS^2$ and obtain
\begin{multline}
\frac12\iint_{\R^3\times\R^3}\Phi_s(x-y)\big(\rho_N^{(2)}(x,y)+\rho_K^{(2)}(x,y)\big)\,\rd x\,\rd y\\
\leq \iint_{\R^3\times\R^3}\Phi_s(x-y)\rho_N(x)\rho_K(y)\,\rd x\,\rd y+\frac{\hbar^2(N+K)}{2s}
\label{eq:after_average}
\end{multline}
where, for $z\neq0$,
$$\Phi_s(z):=\frac{s}{4\pi|z|}\int_{\bS^2}\varphi\!\left(\frac{z\cdot\nu}{s}\right)\rd\nu
 =\frac{s^2}{|z|^2}\int_0^{|z|/s}r\coth(r)\,\rd r.$$
Indeed, for $\nu$ uniform on $\bS^2$ the projection $z\cdot\nu/|z|$ is uniform on $[-1,1]$. The classical profile $\varphi(r)=|r|$ gives $\Phi_s\equiv1/2$. For our smooth profile we obtain
\begin{equation}
 0\leq\Phi_s(z)-\frac12
 =\frac{s^2}{|z|^2}\int_0^{|z|/s}\frac{2r}{e^{2r}-1}\,\rd r
 \leq\min\left\{\frac{s}{|z|},\frac{\pi^2s^2}{12|z|^2}\right\}.
 \label{eq:estim_Phi_s}
\end{equation}
The first bound follows from $e^{2r}-1\geq2r$. For the second we integrate up to infinity and use
$$\int_0^\ii\frac{2r}{e^{2r}-1}\,\rd r=\sum_{k\geq1}\int_0^\ii 2r e^{-2kr}\,\rd r
=\frac12\sum_{k\geq1}\frac1{k^2}=\frac{\pi^2}{12}.$$
Using the lower bound on the left of~\eqref{eq:after_average} and the first upper bound on the right, we obtain
\begin{equation}
\frac14\big(N(N-1)+K(K-1)\big)\leq \frac12 NK+2s\,D(\rho_N,\rho_K)+\frac{\hbar^2(N+K)}{2s},
\label{eq:before_optim_s}
\end{equation}
for every $s>0$. If $D(\rho_N,\rho_K)=0$ (that is, $N=0$ or $K=0$) we take $s\to\ii$. Otherwise we choose $s=\frac\hbar2\sqrt{(N+K)/D(\rho_N,\rho_K)}$ and obtain~\eqref{eq:quantum_NK}. This concludes the proof of $(i)$.

To prove $(ii)$ we fix $K\in{\rm Supp}(\bGamma^*)$. By~\eqref{eq:Hardy} and \cref{lem:HO} the potential $\rho_K\ast|\cdot|^{-1}$ is bounded, hence $a_K<\ii$. We estimate
$$2D(\rho_N,\rho_K)\leq N\norm{\rho_K\ast|\cdot|^{-1}}_{L^\ii(\R^3)}\leq (N+K)\norm{\rho_K\ast|\cdot|^{-1}}_{L^\ii(\R^3)}$$
and then~\eqref{eq:quantum_NK} gives
$$(N-K)^2\leq a_K(N+K),\qquad \forall N\in{\rm Supp}(\bGamma^*).$$
Solving this quadratic inequality gives~\eqref{eq:support_Coulomb_quantum}, so the support is finite.

Now fix $N\in{\rm Supp}(\bGamma^*)$ and average~\eqref{eq:quantum_NK} over $K$ in the support with the weights $\tr(\Gamma_K^*)$. Since $\sum_{K\in\supp(\bGamma^*)}K\,\tr(\Gamma_K^*)=\rho(\R^3)$ and $\sum_{K\in\supp(\bGamma^*)}\tr(\Gamma_K^*)\,\rho_K=\rho$, the Cauchy-Schwarz inequality gives
\begin{align*}
 \big(N-\rho(\R^3)\big)^2
 &\leq\sum_{K\in\supp(\bGamma^*)}\tr(\Gamma_K^*)(N-K)^2\\
 &\leq N+\rho(\R^3)+8\hbar\sqrt{\big(N+\rho(\R^3)\big)D(\rho_N,\rho)}.
\end{align*}
Using $2D(\rho_N,\rho)\leq N\norm{\rho\ast|\cdot|^{-1}}_{L^\ii}$ yields~\eqref{eq:support_rho}.

For $(iii)$, multiply~\eqref{eq:after_average} by $\tr(\Gamma_N^*)\,\tr(\Gamma_K^*)$ and sum over $N,K\in{\rm Supp}(\bGamma^*)$. Since
$$\sum_{n\geq0}n(n-1)\,\tr(\Gamma_n^*)=\sum_{n\geq0}\tr(\Gamma_n^*)\big(n-\rho(\R^3)\big)^2+\rho(\R^3)^2-\rho(\R^3),$$
the bound $\Phi_s\geq1/2$ on the left gives
\begin{multline*}
\sum_{n\geq0}\tr(\Gamma_n^*)\big(n-\rho(\R^3)\big)^2-\rho(\R^3)\\
\leq 2\iint_{\R^3\times\R^3}\left(\Phi_s(x-y)-\frac12\right)\rho(x)\rho(y)\,\rd x\,\rd y+\frac{2\hbar^2\rho(\R^3)}{s}.
\end{multline*}
By the two upper bounds in~\eqref{eq:estim_Phi_s}, the right side is at most
$$4sD(\rho)+\frac{2\hbar^2\rho(\R^3)}{s}\quad\text{and}\quad\frac{\pi^2s^2}{6}\iint_{\R^3\times\R^3}\frac{\rho(x)\rho(y)}{|x-y|^2}\,\rd x\,\rd y+\frac{2\hbar^2\rho(\R^3)}{s}.$$
Minimizing each expression over $s>0$ gives~\eqref{eq:variance} and~\eqref{eq:variance_3D}, respectively.

\begin{remark}[Optimality of the transition profile]
For a general decreasing profile $\theta_0$ going from $\pi/2$ to $0$, the same proof gives~\eqref{eq:before_optim_s} with $s$ replaced by $\kappa s$ and $1/(2s)$ replaced by $\alpha/s$, where
$$\alpha:=\int_\R\theta_0'(u)^2\,\rd u,\qquad \kappa:=\frac12\int_\R\sin^2\big(2\theta_0(u)\big)\,\rd u.$$
The constants in~\eqref{eq:quantum_NK} and~\eqref{eq:variance} of \cref{thm:support_Coulomb_quantum} are then $8\sqrt{2\alpha\kappa}$ and $8\sqrt{\alpha\kappa}$, respectively. They depend on the product $\alpha\kappa$ which satisfies
$$\sqrt{\alpha\kappa}\geq\frac1{\sqrt2}\int_\R|\theta_0'(u)|\sin\big(2\theta_0(u)\big)\,\rd u=\frac{1}{\sqrt2}\int_0^{\pi/2}\sin(2v)\,\rd v=\frac{1}{\sqrt2}$$
by the Cauchy-Schwarz inequality, with equality if and only if $\theta_0'$ is proportional to $\sin2\theta_0$. This is the case of the function $\theta_0(u)=\arctan(e^{-u})$ that we have chosen, for which $\theta_0'=-\frac12\sin2\theta_0$. Hence changing the profile in this argument cannot improve these two constants. The linear profile $\theta_0(u)=\frac\pi2(\frac12-u)$ on $[-\frac12,\frac12]$ would give $2\sqrt2\,\pi$ in place of $8$ in~\eqref{eq:quantum_NK}.
\end{remark}

\subsection{Proofs for the one-particle transfer}\label{sec:proof_transfer}

\begin{proof}[Proof of \cref{thm:transfer}]
We call $\hat\Gamma_N$ the first system and $\hat\Gamma_K$ the second system, with particles at $X=(x_1,\ldots,x_N)$ and $Y=(y_1,\ldots,y_K)$, respectively. The idea is to let each particle of the first system join the second one with a small probability, which depends on the positions of all the particles, and to change nothing otherwise. The inequality then follows from \cref{lem:optimality_AB}, at first order in this probability.

We write $X=(x_1,X')$ with $X'=(x_2,...,x_N)$ and denote by $\mathbb E_{N,K}$ the expectation under $\bP_N\otimes\bP_K$, that is, over both $X$ and $Y$. Let $\alpha$ be as in the statement. If ${\mathbb E_{N,K}[\alpha^2\sum_{k=1}^K w(x_1-y_k)]}=\ii$ then the left side of~\eqref{eq:transfer} equals $-\ii$ and there is nothing to prove. We therefore assume that this expectation is finite.

\medskip

\noindent\textbf{Step 1. (Transfer of one particle)} For $1\leq i\leq N$ let $\tau_i:(\R^3)^N\to(\R^3)^N$ be the map which exchanges the first and $i$th particles, and set
$$\alpha_i(X,Y):=\alpha(\tau_iX,Y),\qquad G_0:=\Big(1-t\sum_{i=1}^N \alpha_i^2\Big)^{1/2},$$
with $t>0$ small enough that $G_0\geq1/2$. We transfer the particle $x_i$ with probability $t\alpha_i^2$, which gives the two new groups $(x_j)_{j\neq i}$ and $(x_i,Y)$. With the remaining probability $G_0^2$ we keep the original groups $X$ and $Y$. By the symmetry of $\hat\Gamma_N$, all the $i$ give the same contribution. It is therefore enough to consider $i=1$, for which $\tau_1$ is the identity and $\alpha_1=\alpha$, and to multiply by $N$. This leads us to the two GC states $\bGamma^A$ and $\bGamma^B$ with the components
\begin{align*}
\Gamma^A_N&:=\tr_Y\big[G_0\,(\hat\Gamma_N\otimes\hat\Gamma_K)\,G_0\big],&\Gamma^A_{N-1}&:=tN\,\tr_{(x_1,Y)}\big[\alpha\,(\hat\Gamma_N\otimes\hat\Gamma_K)\,\alpha\big],\\
\Gamma^B_K&:=\tr_X\big[G_0\,(\hat\Gamma_N\otimes\hat\Gamma_K)\,G_0\big],&\Gamma^B_{K+1}&:=tN\,\Gamma'',
\end{align*}
where the index of the trace indicates the variables which are traced out. The other components vanish. For $N=1$, $\Gamma^A_{N-1}$ is the vacuum component. The operator $\Gamma''$ is obtained in Step~2 by symmetrizing
$$\Gamma':=\tr_{X'}\big[\alpha\,(\hat\Gamma_N\otimes\hat\Gamma_K)\,\alpha\big],$$
which describes the group $(x_1,Y)$ and is only symmetric in $Y$. The three other components $\Gamma^A_N$, $\Gamma^A_{N-1}$ and $\Gamma^B_K$ already have the right symmetry. Indeed, a permutation of $x_1,\ldots,x_N$ only permutes the functions $\alpha_i^2$, hence $G_0$ is symmetric in $X$. It is also symmetric in $Y$, and $\alpha$ is symmetric in $X'$.

\medskip

\noindent\textbf{Step 2. (Symmetrization of the group $(x_1,Y)$)} Let
$$\bP_{\Gamma'}(x_1,Y)=\int_{\R^{3(N-1)}}\alpha(X,Y)^2\,\bP_N(X)\,\bP_K(Y)\,\rd X'$$
be the diagonal of the kernel of $\Gamma'$ and let $\cT(\Gamma')$ be the kinetic energy of $\Gamma'$. We take
$$\Gamma'':=|\sqrt{\bP}\rangle\langle\sqrt{\bP}|,\qquad \bP:={\rm Sym}\big(\bP_{\Gamma'}\big),$$
where ${\rm Sym}$ is the symmetrization over the $K+1$ variables, as in \cref{sec:proof_qmonot}. By convexity, the Fisher information is not increased by the symmetrization. Using then the Cauchy-Schwarz inequality as in~\eqref{eq:HO} of \cref{lem:HO}, we obtain
$$\cT(\Gamma'')=\int_{\R^{3(K+1)}}\big|\grad\sqrt{\bP}\big|^2\leq\int_{\R^{3(K+1)}}\big|\grad\sqrt{\bP_{\Gamma'}}\big|^2\leq\cT(\Gamma').$$
In summary, the operator $\Gamma''$ satisfies
\begin{equation}
\bP_{\Gamma''}={\rm Sym}\big(\bP_{\Gamma'}\big),\qquad \cT(\Gamma'')\leq\cT(\Gamma').
\label{eq:transfer_symmetrization}
\end{equation}

\medskip

\noindent\textbf{Step 3. (Comparison of the energies)} Let $h(X,Y)$ be a function which is symmetric in $X$. Since $\bP_N$ is symmetric, we have $N\,\mathbb E_{N,K}[\alpha^2h]=\sum_{i=1}^N\mathbb E_{N,K}[\alpha_i^2h]$ and thus, by definition of $G_0$,
\begin{equation}
\mathbb E_{N,K}\big[G_0^2\,h\big]+tN\,\mathbb E_{N,K}\big[\alpha^2h\big]=\mathbb E_{N,K}[h].
\label{eq:transfer_average}
\end{equation}
For $h=1$ this says that $\bGamma^A$ and $\bGamma^B$ have trace one.

Next we check the constraint~\eqref{eq:constraint_AB} of \cref{lem:optimality_AB}. Let $f:\R^3\to\R$ be a bounded function. In the terms with $\alpha^2$, the particle $x_1$ belongs to the second system. By~\eqref{eq:transfer_symmetrization} and since the symmetrization does not change the integral against a symmetric function, we have
\begin{align*}
\int_{\R^3}f\,\rho_{\bGamma^A}&=\mathbb E_{N,K}\bigg[G_0^2\sum_{i=1}^Nf(x_i)\bigg]+tN\,\mathbb E_{N,K}\bigg[\alpha^2\sum_{i=2}^Nf(x_i)\bigg],\\
\int_{\R^3}f\,\rho_{\bGamma^B}&=\mathbb E_{N,K}\bigg[G_0^2\sum_{k=1}^Kf(y_k)\bigg]+tN\,\mathbb E_{N,K}\bigg[\alpha^2\bigg(f(x_1)+\sum_{k=1}^Kf(y_k)\bigg)\bigg].
\end{align*}
Adding the two equalities and using~\eqref{eq:transfer_average} for $h=\sum_{i=1}^Nf(x_i)+\sum_{k=1}^Kf(y_k)$, we find
$$\int_{\R^3}f\,\big(\rho_{\bGamma^A}+\rho_{\bGamma^B}\big)=\mathbb E_{N,K}\bigg[\sum_{i=1}^Nf(x_i)+\sum_{k=1}^Kf(y_k)\bigg]=\int_{\R^3}f\,\big(\rho_N+\rho_K\big),$$
which is~\eqref{eq:constraint_AB} since $f$ is arbitrary.

After the transfer of $x_1$, the interactions of this particle with $x_2,\ldots,x_N$ are replaced by those with $y_1,\ldots,y_K$, that is,
$$c_{N-1}(X')+c_{K+1}(x_1,Y)=c_N(X)+c_K(Y)+\sum_{k=1}^Kw(x_1-y_k)-\sum_{j=2}^Nw(x_1-x_j).$$
Using~\eqref{eq:transfer_average} for $h=c_N(X)+c_K(Y)$, we find that the interaction energy is
\begin{multline}
\bGamma^A(\bc)+\bGamma^B(\bc)=\hat\Gamma_N(\bc)+\hat\Gamma_K(\bc)\\
+tN\,\mathbb E_{N,K}\bigg[\alpha^2\bigg(\sum_{k=1}^K w(x_1-y_k)-\sum_{j=2}^N w(x_1-x_j)\bigg)\bigg].
\label{eq:transfer_cost}
\end{multline}

For the kinetic energy, we use that $-\lapl_{X,Y}$ is the sum of the Laplacians of all the particles and that each particle belongs to exactly one of the two groups. The kinetic energies of the two groups therefore add up to the total one, that is,
\begin{align*}
\cT(\Gamma^A_N)+\cT(\Gamma^B_K)&=\tr\big[(-\lapl_{X,Y})\,G_0(\hat\Gamma_N\otimes\hat\Gamma_K)G_0\big],\\
\cT(\Gamma^A_{N-1})+tN\,\cT(\Gamma')&=tN\,\tr\big[(-\lapl_{X,Y})\,\alpha(\hat\Gamma_N\otimes\hat\Gamma_K)\alpha\big].
\end{align*}
Moreover, $\cT(\Gamma^B_{K+1})=tN\,\cT(\Gamma'')\leq tN\,\cT(\Gamma')$ by~\eqref{eq:transfer_symmetrization}. By the symmetry of $\hat\Gamma_N$, the factor $N$ in the second line can be replaced by a sum over $i$, with $\alpha_i$ in place of $\alpha$. Since $G_0^2+\sum_{i=1}^Nt\alpha_i^2=1$, the IMS formula then gives
\begin{align*}
\cT(\bGamma^A)+\cT(\bGamma^B)&\leq\tr\Big[(-\lapl_{X,Y})\Big(G_0(\hat\Gamma_N\otimes\hat\Gamma_K)G_0+tN\,\alpha(\hat\Gamma_N\otimes\hat\Gamma_K)\alpha\Big)\Big]\\
&=\cT(\hat\Gamma_N)+\cT(\hat\Gamma_K)+\mathbb E_{N,K}\big[|\grad_{X,Y}G_0|^2\big]+tN\,\mathbb E_{N,K}\big[|\grad_{X,Y}\alpha|^2\big].
\end{align*}
Since $G_0\geq1/2$ and $\alpha$ is bounded and Lipschitz, we have
$$|\grad_{X,Y}G_0(X,Y)|=\frac{t}{G_0(X,Y)}\Big|\sum_{i=1}^N\alpha_i(X,Y)\grad_{X,Y}\alpha_i(X,Y)\Big|=O(t)$$
uniformly in $X$ and $Y$, so that the term involving $G_0$ is $O(t^2)$.

We insert this bound and~\eqref{eq:transfer_cost} in~\eqref{eq:optimality_AB}. The energies of $\hat\Gamma_N$ and $\hat\Gamma_K$ cancel and we are left with
\begin{multline*}
0\leq\hbar^2\,tN\,\mathbb E_{N,K}\big[|\grad_{X,Y}\alpha|^2\big]\\
+tN\,\mathbb E_{N,K}\bigg[\alpha^2\bigg(\sum_{k=1}^K w(x_1-y_k)-\sum_{j=2}^N w(x_1-x_j)\bigg)\bigg]+O(t^2).
\end{multline*}
Dividing by $tN$ and letting $t\to0$ gives~\eqref{eq:transfer}. The argument also applies when $K=0$ or $K=N$.
\end{proof}

\begin{proof}[Proof of \cref{thm:transfer_fermions}]
For fermions, the transferred particle has to be anti-symmetrized with those of the second system. This does not change the energy when it is localized in a region containing none of them. We first treat this situation and then reduce the general case to it. We use the same notation as in the previous proof.

\medskip

\noindent\textbf{Step 1. (Localized transfer)} Let $\alpha:(\R^3)^N\times(\R^3)^K\to\R$ be a bounded Lipschitz function which is symmetric separately in $x_2,\ldots,x_N$ and in $y_1,\ldots,y_K$. In this step we make the additional assumption that there is a set $U\subset\R^3$ such that
\begin{equation}
\alpha(X,Y)\neq0\quad\Longrightarrow\quad x_1\in U\ \text{ and }\ y_1,\ldots,y_K\notin U.
\label{eq:transfer_U}
\end{equation}
This does not hold for a general $\alpha$, but in Step~2 we will reduce the general case to this one by localizing $x_1$ in small balls. Under this assumption, we prove that the bosonic inequality~\eqref{eq:transfer} of \cref{thm:transfer} holds for fermions as well. We take the same trial states $\bGamma^A$ and $\bGamma^B$ as for bosons, except for the operator $\Gamma''$, which must now be anti-symmetric. The three other components are anti-symmetric, by the symmetry of $G_0$ and $\alpha$.

Recall that the operator
$$\Gamma'=\tr_{X'}\big[\alpha\,(\hat\Gamma_N\otimes\hat\Gamma_K)\,\alpha\big]$$
describes the transferred particle $x_1$ together with the second system $Y$. We write $\Gamma'=\sum_{j\geq1}\mu_j|f_j\rangle\langle f_j|$ with $\mu_j>0$ and orthonormal functions $f_j(x_1,Y)$, which are anti-symmetric in $Y$. We take $\Gamma'':=\sum_{j\geq1}\mu_j|\Xi_j\rangle\langle\Xi_j|$ with
\begin{align*}
\Xi_j&:=\frac1{\sqrt{K+1}}\sum_{k=0}^K(-1)^kf_{j,k},\\
f_{j,k}(y_0,...,y_K)&:=f_j\big(y_k;y_0,...,y_{k-1},y_{k+1},...,y_K\big).
\end{align*}
The function $\Xi_j$ is the anti-symmetrization of $f_j$, multiplied by $\sqrt{K+1}$. By~\eqref{eq:transfer_U} and since $\sum_{j\geq1}\mu_j|f_j|^2=\bP_{\Gamma'}$, the function $f_{j,k}$ vanishes unless $y_k$ is in $U$ and all the other variables are outside of $U$. For $k\neq l$ the functions $f_{j,k}$ and $f_{j,l}$ are never both non-zero, since the first requires $y_k\in U$ and the second $y_k\notin U$. Therefore
$$f_{j,k}\,\overline{f_{j,l}}=0,\qquad \grad f_{j,k}\cdot\overline{\grad f_{j,l}}=0\qquad\text{for $k\neq l$.}$$
For the gradients we have used that the gradient of a Sobolev function vanishes almost everywhere on its zero set. When we expand the squares, only the terms with $k=l$ remain and the signs disappear:
\begin{align*}
|\Xi_j|^2&=\frac1{K+1}\sum_{k,l=0}^K(-1)^{k+l}f_{j,k}\,\overline{f_{j,l}}=\frac1{K+1}\sum_{k=0}^K|f_{j,k}|^2={\rm Sym}\big(|f_j|^2\big),\\
|\grad\Xi_j|^2&=\frac1{K+1}\sum_{k=0}^K|\grad f_{j,k}|^2={\rm Sym}\big(|\grad f_j|^2\big).
\end{align*}
The last equalities hold because $|f_j|^2$ and $|\grad f_j|^2$ are symmetric in $Y$.
We multiply by $\mu_j$ and sum over $j$. Since the symmetrization is linear and does not change the integral, we obtain
\begin{align*}
\bP_{\Gamma''}&=\sum_{j\geq1}\mu_j|\Xi_j|^2={\rm Sym}\bigg(\sum_{j\geq1}\mu_j|f_j|^2\bigg)={\rm Sym}\big(\bP_{\Gamma'}\big),\\
\cT(\Gamma'')&=\sum_{j\geq1}\mu_j\int_{\R^{3(K+1)}}|\grad\Xi_j|^2=\sum_{j\geq1}\mu_j\int_{\R^{3(K+1)}}|\grad f_j|^2=\cT(\Gamma').
\end{align*}
This is~\eqref{eq:transfer_symmetrization}, with equality for the kinetic energy.

Step~3 of the previous proof only uses~\eqref{eq:transfer_symmetrization} and the symmetry of $\bP_N$. It applies without any change and gives~\eqref{eq:transfer} for every $\alpha$ satisfying~\eqref{eq:transfer_U}. It remains to remove this assumption, and this will produce the additional term in~\eqref{eq:fermion_transfer_error}.

\medskip

\noindent\textbf{Step 2. (Localization of the transferred particle)} Let now $\ell:\R^3\to(0,\ii)$ be a Lipschitz function with $\inf\ell>0$ and let $\alpha:(\R^3)^N\times(\R^3)^K\to\R$ be a bounded Lipschitz function which is symmetric separately in $x_2,\ldots,x_N$ and in $y_1,\ldots,y_K$, and which vanishes whenever $|x_1-y_k|<\ell(x_1)$ for some $k$. We do not assume~\eqref{eq:transfer_U} anymore.

In order to have~\eqref{eq:transfer_U} we localize $x_1$ in a small ball and then average over the center $z$ of the ball. Let $\sigma:=\norm{\grad\ell}_{L^\ii(\R^3)}$ and $s(x):=\ell(x)/(2+\sigma)$. We fix a function $\chi:\R^3\to\R$ in $C_c^\infty(B_1)$ with $\int_{\R^3}\chi^2=1$ and set, for $z\in\R^3$,
$$\chi_z(x):=\frac{1}{s(x)^{3/2}}\,\chi\!\left(\frac{x-z}{s(x)}\right),\qquad
 U_z:=\big\{x\in\R^3\,:\,|x-z|<s(x)\big\}.$$
The function $\chi_z$ is supported in $U_z$, since $\chi$ is supported in $B_1$. As $s$ has the Lipschitz constant $\sigma/(2+\sigma)$, the set $U_z$ is contained in the ball $B_{\ell(z)/2}(z)$, with equality when $\ell$ is constant.

We claim that $\alpha_z(X,Y):=\chi_z(x_1)\alpha(X,Y)$ satisfies~\eqref{eq:transfer_U} with $U=U_z$. Let $\alpha_z(X,Y)\neq0$. Then $x_1\in U_z$. If we had $y_k\in U_z$ for some $k$, then we would have
$$|x_1-y_k|<s(x_1)+s(y_k)\leq2s(x_1)+\frac{\sigma}{2+\sigma}|x_1-y_k|,$$
that is, $|x_1-y_k|<\ell(x_1)$. This is impossible since $\alpha(X,Y)\neq0$.

By Step~1, \eqref{eq:transfer} holds for $\alpha_z$ and we integrate it over $z\in\R^3$. Since $\int_{\R^3}\chi_z(x)^2\,\rd z=1$ for every $x$, the left side of~\eqref{eq:transfer} becomes the left side of~\eqref{eq:fermion_transfer_error}. On the right side of~\eqref{eq:transfer} we have to integrate $|\grad_{X,Y}\alpha_z|^2$ over $z$. Taking the gradient of the identity $\int_{\R^3}\chi_z(x)^2\,\rd z=1$ gives $\int_{\R^3}\chi_z(x)\grad\chi_z(x)\,\rd z=0$. Hence the cross term vanishes when we expand the square and we find
$$\int_{\R^3}|\grad_{X,Y}\alpha_z(X,Y)|^2\,\rd z
 =|\grad_{X,Y}\alpha(X,Y)|^2+\alpha(X,Y)^2\int_{\R^3}|\grad\chi_z(x_1)|^2\,\rd z.$$

It remains to estimate the last integral. With $v=(x-z)/s(x)$ we have
$$\int_{\R^3}|\grad\chi_z(x)|^2\,\rd z=\frac{1}{s(x)^2}\int_{\R^3}\left|\grad\chi(v)-
 \left(\frac32\chi(v)+v\cdot\grad\chi(v)\right)\grad s(x)\right|^2\,\rd v.$$
Since $\chi\grad\chi=\frac12\grad(\chi^2)$ and ${\rm div}(v)=3$, an integration by parts gives
$$\int_{\R^3}\chi(v)\,v\cdot\grad\chi(v)\,\rd v=\frac12\int_{\R^3}v\cdot\grad(\chi^2)(v)\,\rd v=-\frac32\int_{\R^3}\chi(v)^2\,\rd v.$$
Expanding the square, we therefore find
\begin{align*}
\norm{\tfrac32\chi+v\cdot\grad\chi}_{L^2(\R^3)}^2
&=\tfrac94\norm{\chi}_{L^2(\R^3)}^2+3\int_{\R^3}\chi(v)\,v\cdot\grad\chi(v)\,\rd v+\norm{v\cdot\grad\chi}_{L^2(\R^3)}^2\\
&=\norm{v\cdot\grad\chi}_{L^2(\R^3)}^2-\tfrac94\norm{\chi}_{L^2(\R^3)}^2\leq\norm{\grad\chi}_{L^2(\R^3)}^2,
\end{align*}
since $|v|\leq1$ on the support of $\chi$. For fixed $x$, the triangle inequality in $L^2(\R^3)$ then gives
\begin{align*}
\norm{\grad\chi-\big(\tfrac32\chi+v\cdot\grad\chi\big)\grad s(x)}_{L^2(\R^3)}
&\leq\norm{\grad\chi}_{L^2(\R^3)}+|\grad s(x)|\,\norm{\tfrac32\chi+v\cdot\grad\chi}_{L^2(\R^3)}\\
&\leq\big(1+|\grad s(x)|\big)\norm{\grad\chi}_{L^2(\R^3)}.
\end{align*}
Moreover, since $s=\ell/(2+\sigma)$ and $|\grad s|\leq\sigma/(2+\sigma)$, we have
$$\frac{1+|\grad s(x)|}{s(x)}\leq\frac{2+2\sigma}{2+\sigma}\cdot\frac{2+\sigma}{\ell(x)}=\frac{2(1+\sigma)}{\ell(x)}.$$
We obtain
$$\int_{\R^3}|\grad\chi_z(x)|^2\,\rd z\leq\frac{(1+|\grad s(x)|)^2}{s(x)^2}\norm{\grad\chi}_{L^2(\R^3)}^2\leq\frac{4(1+\sigma)^2}{\ell(x)^2}\norm{\grad\chi}_{L^2(\R^3)}^2.$$
Finally, we minimize over $\chi$. The infimum of $\norm{\grad\chi}_{L^2(\R^3)}^2$ is the first Dirichlet eigenvalue $\lambda_1(B_1)=\pi^2$ of $-\lapl$ on the unit ball, with an eigenfunction proportional to $\sin(\pi|x|)/|x|$. This gives~\eqref{eq:fermion_transfer_error} with $C_{\rm loc}=4\pi^2(1+\sigma)^2$.
\end{proof}

In the proofs of the one-particle interaction bounds we use transfer rates of the following form.

\begin{lemma}[Normalization of the transfer rate]\label{lem:normalization}
Let $Y=(y_1,\ldots,y_K)$ be a random configuration, where the number $K\geq0$ of points can also be random, whose law has a density on each $(\R^3)^K$. We denote by $\mathbb E_Y$ the corresponding expectation. Let $n\geq1$ and let $\beta(X,Y)$ be a bounded real-valued function of $X\in(\R^3)^n$ and $Y$, which is Lipschitz with a constant independent of $K$. Assume that there is a $z_0>0$ such that
$$Z(X):=\mathbb E_Y\big[\beta(X,Y)^2\big]\geq z_0\qquad\text{for all $X\in(\R^3)^n$.}$$
Let $G:(\R^3)^n\to\R$ be a bounded Lipschitz function. Then the function
$$\alpha(X,Y):=G(X)\,\frac{\beta(X,Y)}{\sqrt{Z(X)}}$$
is bounded and Lipschitz with a constant independent of $K$, and it satisfies
\begin{equation}
\mathbb E_Y\big[\alpha^2\big]=G^2,\qquad
\mathbb E_Y\big[|\grad_{X,Y}\alpha|^2\big]\leq|\grad G|^2+\frac{G^2}{z_0}\,\mathbb E_Y\big[|\grad_{X,Y}\beta|^2\big]
\label{eq:normalization}
\end{equation}
for almost every $X\in(\R^3)^n$.
\end{lemma}

\begin{proof}
Since $\beta$ is bounded and Lipschitz, $Z$ is Lipschitz. As $Z\geq z_0$, the function $\widetilde\beta:=\beta/\sqrt Z$ is also bounded and Lipschitz, and so is $\alpha=G\widetilde\beta$. By definition of $Z$ we have $\mathbb E_Y[\widetilde\beta^2]=1$ for all $X$, which gives $\mathbb E_Y[\alpha^2]=G^2$. Differentiating the equality $\mathbb E_Y[\widetilde\beta^2]=1$ under the expectation, we obtain
\begin{equation}
\mathbb E_Y\big[\widetilde\beta\,\grad_X\widetilde\beta\big]=0
\label{eq:beta_orthogonality}
\end{equation}
for almost every $X$. By the product rule we have
$$\grad_X\alpha=\widetilde\beta\,\grad G+G\,\grad_X\widetilde\beta,\qquad \grad_Y\alpha=G\,\grad_Y\widetilde\beta.$$
We take the squares, add them and take the expectation over $Y$ at fixed $X$. This gives
\begin{align*}
\mathbb E_Y\big[|\grad_{X,Y}\alpha|^2\big]&=|\grad G|^2\,\mathbb E_Y\big[\widetilde\beta^2\big]+2G\,\grad G\cdot\mathbb E_Y\big[\widetilde\beta\,\grad_X\widetilde\beta\big]+G^2\,\mathbb E_Y\big[|\grad_{X,Y}\widetilde\beta|^2\big]\\
&=|\grad G|^2+G^2\,\mathbb E_Y\big[|\grad_{X,Y}\widetilde\beta|^2\big],
\end{align*}
since the cross term vanishes by~\eqref{eq:beta_orthogonality}. To estimate the last term, we write $\beta=\sqrt Z\,\widetilde\beta$, where $Z$ does not depend on $Y$. Then
$$\grad_X\beta=\sqrt Z\,\grad_X\widetilde\beta+\frac{\grad Z}{2\sqrt Z}\,\widetilde\beta,\qquad\grad_Y\beta=\sqrt Z\,\grad_Y\widetilde\beta.$$
The cross term vanishes again by~\eqref{eq:beta_orthogonality} and we find
$$\mathbb E_Y\big[|\grad_{X,Y}\beta|^2\big]=Z\,\mathbb E_Y\big[|\grad_{X,Y}\widetilde\beta|^2\big]+\frac{|\grad Z|^2}{4Z}\geq z_0\,\mathbb E_Y\big[|\grad_{X,Y}\widetilde\beta|^2\big].$$
Inserting this bound in the previous formula gives~\eqref{eq:normalization}.
\end{proof}

\begin{proof}[Proof of \cref{thm:support_asymp_doubling}]
We fix $N\in{\rm Supp}(\bGamma^*)$ with $N\geq2$.

\medskip

\noindent\textbf{Step 1. (Averaging over the second system)} For $x\in\R^3$ and a configuration $Y=(y_1,...,y_K)$ we call
$$d(x,Y):=\min_{1\leq k\leq K}|x-y_k|$$
the distance of $x$ to $Y$, with the convention that $d(x,Y)=+\ii$ if $K=0$. Let $\eta:\R^3\to\R$ be a bounded Lipschitz function and $\ell:\R^3\to(0,\ii)$ be a Lipschitz function such that $\ell\geq r$ and $|\grad\ell|\leq1/16$. We apply \cref{thm:transfer} for bosons and \cref{thm:transfer_fermions} for fermions with
$$\alpha(x,Y):=\eta(x)\,\zeta\!\left(\frac{d(x,Y)}{\ell(x)}\right),\qquad \zeta(s):=\min\big(1,(s-1)_+\big),$$
where $\alpha$ depends on $X$ only through $x=x_1$.
This function vanishes when $Y$ has a point at a distance $\leq\ell(x)$ to $x$ and it equals $\eta(x)$ when all the points of $Y$ are at a distance $\geq2\ell(x)$.

For every $K\in{\rm Supp}(\bGamma^*)$ the transfer inequality, which is~\eqref{eq:transfer} of \cref{thm:transfer} for bosons and~\eqref{eq:fermion_transfer_error} of \cref{thm:transfer_fermions} for fermions, reads
\begin{multline*}
\mathbb E_N\bigg[\int_{\R^{3K}}\alpha(x_1,Y)^2\bigg(\sum_{j=2}^Nw(x_1-x_j)-\sum_{k=1}^Kw(x_1-y_k)\bigg)\rd\bP_K(Y)\bigg]\\
\leq\hbar^2\,\mathbb E_N\bigg[\int_{\R^{3K}}\bigg(\big|\grad\alpha(x_1,Y)\big|^2+C_{\rm loc}\frac{\alpha(x_1,Y)^2}{\ell(x_1)^2}\bigg)\rd\bP_K(Y)\bigg],
\end{multline*}
where the last term is absent for bosons. We multiply this inequality by $\tr(\Gamma^*_K)$ and sum over all $K\in{\rm Supp}(\bGamma^*)$. Recall that $\bP_K$ is the classical probability of $\hat\Gamma_K$, so that $\tr(\Gamma_K^*)\,\bP_K=\bP_{\Gamma^*_K}$. For every function $h\geq0$ of the configuration $Y$ we thus have
$$\sum_{K\in\supp(\bGamma^*)}\tr(\Gamma_K^*)\int_{\R^{3K}}h(Y)\,\rd\bP_K(Y)=\sum_{K\geq0}\int_{\R^{3K}}h(Y)\,\rd\bP_{\Gamma^*_K}(Y)=:\mathbb E_Y\big[h(Y)\big],$$
which is the expectation of $h$ when $Y$ is distributed according to the GC probability $\bP_{\bGamma^*}$. We obtain
\begin{multline*}
\mathbb E_N\bigg[\mathbb E_Y\big[\alpha(x_1,Y)^2\big]\sum_{j=2}^Nw(x_1-x_j)\bigg]\leq\mathbb E_N\bigg[\mathbb E_Y\Big[\alpha(x_1,Y)^2\sum_{k=1}^Kw(x_1-y_k)\Big]\bigg]\\
+\hbar^2\,\mathbb E_N\bigg[\mathbb E_Y\Big[\big|\grad\alpha(x_1,Y)\big|^2+C_{\rm loc}\frac{\alpha(x_1,Y)^2}{\ell(x_1)^2}\Big]\bigg].
\end{multline*}
Since $\bP_N$ is symmetric, the same inequality holds with $x_1$ replaced by any $x_i$ and with the sum over $j\neq i$. Summing over $i$ we find
\begin{equation}
\mathbb{E}_N\bigg[\sum_{i=1}^N\eta(x_i)^2Z(x_i)\sum_{\substack{1\leq j\leq N\\ j\neq i}}w(x_i-x_j)\bigg]\leq \mathbb{E}_N\bigg[\sum_{i=1}^N\Big(V(x_i)+\hbar^2\,T(x_i)\Big)\bigg]
\label{eq:averaged_transfer}
\end{equation}
where
\begin{align*}
Z(x)&:=\mathbb{E}_Y\Big[\zeta\big(d(x,Y)/\ell(x)\big)^2\Big]\geq 1-\rho\big(B_{2\ell(x)}(x)\big),\\
V(x)&:=\mathbb{E}_Y\Big[\alpha(x,Y)^2\sum_{k=1}^Kw(x-y_k)\Big]\leq \eta(x)^2\int_{|x-y|\geq\ell(x)}w(x-y)\,\rho(y)\,\rd y\\
&\ \leq \rho(\R^3)\,\eta(x)^2M\big(\ell(x)\big),\\
T_0(x)&:=\mathbb{E}_Y\Big[\big|\grad\alpha(x,Y)\big|^2\Big]\leq 2|\grad\eta(x)|^2+\frac{4\,\eta(x)^2}{\ell(x)^2}\rho\big(B_{2\ell(x)}(x)\big).
\end{align*}
For bosons $T=T_0$. For fermions $T=T_0+C_{\rm loc}\eta^2 Z/\ell^2$, where $C_{\rm loc}\leq4\pi^2(17/16)^2\leq5\pi^2$, and $C_{\rm loc}=4\pi^2=b$ when $\ell$ is constant.

Since $\rho_{\bP_{\bGamma^*}}=\rho$, the average number of points of $Y$ in a Borel set $B$ is
$$\mathbb E_Y\bigg[\sum_{k=1}^K\1_B(y_k)\bigg]=\rho(B).$$
This is our replacement for~\cite[Lemmas~3.12 and~3.13]{MarLewNen-25}. To bound $Z$ from below we use that $\zeta(s)=1$ for $s\geq2$, which gives
$$Z(x)\geq\mathbb E_Y\big[\1_{\{d(x,Y)\geq2\ell(x)\}}\big]=1-\mathbb E_Y\big[\1_{\{d(x,Y)<2\ell(x)\}}\big].$$
If $d(x,Y)<2\ell(x)$, then at least one of the points $y_k$ is in the ball $B_{2\ell(x)}(x)$. Therefore
$$\mathbb E_Y\big[\1_{\{d(x,Y)<2\ell(x)\}}\big]\leq\mathbb E_Y\bigg[\sum_{k=1}^K\1_{B_{2\ell(x)}(x)}(y_k)\bigg]=\rho\big(B_{2\ell(x)}(x)\big)$$
and the bound on $Z$ follows.

For $V$ we use that $\alpha(x,Y)^2\leq\eta(x)^2$ and that $\alpha(x,Y)=0$ as soon as one of the points $y_k$ is at a distance less than $\ell(x)$ to $x$. Hence
$$\alpha(x,Y)^2\sum_{k=1}^Kw(x-y_k)\leq\eta(x)^2\sum_{k=1}^Kw(x-y_k)\1_{\{|x-y_k|\geq\ell(x)\}}.$$
Taking the expectation gives the first bound on $V$, since $\rho_{\bP_{\bGamma^*}}=\rho$. The second bound follows from $w(x-y)\leq M(\ell(x))$ for $|x-y|\geq\ell(x)$.

Finally, we estimate $T_0$. The derivative $\zeta'(s)$ equals $1$ for $1<s<2$ and vanishes for $s<1$ and $s>2$. We thus only need the gradient of $d(x,Y)/\ell(x)$ when $\ell(x)<d(x,Y)<2\ell(x)$. The function $d(x,Y)$ is $1$--Lipschitz in $x$ and it is also $1$--Lipschitz in $Y$, since only the closest point contributes to the gradient in $Y$. Using $|\grad\ell|\leq1/16$ we obtain
$$\left|\grad_x\frac{d(x,Y)}{\ell(x)}\right|\leq\frac1{\ell(x)}+\frac{d(x,Y)|\grad\ell(x)|}{\ell(x)^2}\leq\frac{9}{8\,\ell(x)},\qquad \left|\grad_Y\frac{d(x,Y)}{\ell(x)}\right|\leq\frac1{\ell(x)}.$$
Since $0\leq\zeta\leq1$, this gives
\begin{align*}
|\grad_x\alpha(x,Y)|^2&\leq2|\grad\eta(x)|^2+\frac{81}{32}\,\frac{\eta(x)^2}{\ell(x)^2}\1_{\{\ell(x)<d(x,Y)<2\ell(x)\}},\\
|\grad_Y\alpha(x,Y)|^2&\leq\frac{\eta(x)^2}{\ell(x)^2}\1_{\{\ell(x)<d(x,Y)<2\ell(x)\}}.
\end{align*}
We add the two inequalities, use $\frac{81}{32}+1\leq4$ and take the expectation. As we have seen, the expectation of the characteristic function is at most $\rho(B_{2\ell(x)}(x))$, and we obtain the bound on $T_0$.

\medskip

\noindent\textbf{Step 2. (Proof of $(i)$)} We may assume that $G$ is symmetric in $x_2,\ldots,x_N$. Otherwise we replace it by
$$\widetilde G:=\bigg(\frac1{(N-1)!}\sum_\sigma G_\sigma^2\bigg)^{1/2},\qquad G_\sigma(X):=G(x_1,x_{\sigma(2)},\ldots,x_{\sigma(N)}),$$
where the sum is over the permutations $\sigma$ of $\{2,\ldots,N\}$. This does not change the left side of~\eqref{eq:weighted_diagonal_estimate} since $\bP_N$ and $W_1$ are symmetric in $x_2,\ldots,x_N$. The right side does not increase, since $|\grad\widetilde G|^2\leq\frac1{(N-1)!}\sum_\sigma|\grad G_\sigma|^2$ by the Cauchy-Schwarz inequality.

Take $\ell\equiv r$ and write $\beta(x,Y)=\zeta(d(x,Y)/r)$. Now $Z(x)=\mathbb E_Y[\beta(x,Y)^2]\geq1-\kappa$. We apply \cref{thm:transfer} for bosons and \cref{thm:transfer_fermions} for fermions with
$$\alpha(X,Y)=G(X)\frac{\beta(x_1,Y)}{\sqrt{Z(x_1)}}$$
and average over $K$ as in Step~1. By \cref{lem:normalization} with $n=N$ and $z_0=1-\kappa$, the function $\alpha$ is bounded and Lipschitz, and we have $\mathbb E_Y[\alpha^2]=G^2$ at fixed $X$. The interaction lost by the first system thus contributes $G^2W_1$. The expected interaction gained by the second system is at most $G^2\rho(\R^3)M(r)/(1-\kappa)$, since $\beta$ vanishes when $d(x_1,Y)\leq r$. For fermions the additional term in~\eqref{eq:fermion_transfer_error} averages to $bG^2/r^2$, since $C_{\rm loc}=b$ for a constant $\ell$. In total, we obtain
\begin{equation}
\mathbb E_N\big[W_1G^2\big]\leq\mathbb E_N\bigg[\frac{\rho(\R^3)M(r)}{1-\kappa}\,G^2+\hbar^2\,\mathbb E_Y\big[|\grad_{X,Y}\alpha|^2\big]+\frac{b\,\hbar^2}{r^2}\,G^2\bigg],
\label{eq:averaged_transfer_G}
\end{equation}
with $b=0$ for bosons.

It remains to estimate the gradient of $\alpha$. The functions $|\grad_x\beta|^2$ and $|\grad_Y\beta|^2$ are both at most $1/r^2$ and they vanish almost everywhere outside of the set $\{r<d(x,Y)<2r\}$. As in Step~1, the probability of this set is at most $\rho(B_{2r}(x))\leq\kappa$, hence $\mathbb E_Y[|\grad_{x,Y}\beta|^2]\leq2\kappa/r^2$. By~\eqref{eq:normalization} of \cref{lem:normalization} we obtain
$$\mathbb E_Y\big[|\grad_{X,Y}\alpha|^2\big]\leq|\grad_XG|^2+\frac{2\kappa}{(1-\kappa)r^2}\,G^2.$$
Inserting this bound in~\eqref{eq:averaged_transfer_G} gives~\eqref{eq:weighted_diagonal_estimate}, by definition~\eqref{eq:def_diag_constant} of the constant $C_{\rho,r}$.

\medskip

\noindent\textbf{Step 3. (Choice of $\ell$ and $\eta$)} In the classical case, the support is controlled by looking at the particle which is the farthest away from the origin~\cite{MarLewNen-25}. In the quantum case a sharp selection of this particle would have an infinite kinetic energy, and the cost of a smooth selection could depend on the number of particles. We therefore do not select any particle but give more weight to all those which are far away. The weight of a particle only depends on its own position, so that its gradient can be controlled independently of $N$. We take
$$\ell(x):=r+\frac{(|x|-R_0)_+}{16}$$
and, for the weight,
$$\eta_L(x):=\sqrt{\min\big(e(|x|),e(L)\big)},$$
where $L>R_0$ will tend to infinity and $e$ is a regularization of $1/m(2\,\cdot)$, defined by
\begin{equation}
e(t):=\begin{cases}
\displaystyle\frac{1}{t}\int_t^{2t}\frac{\rd s}{m(2s)}&\text{for $t\geq R_0$,}\\[0.3cm]
e(R_0)&\text{for $0\leq t<R_0$.}
\end{cases}
\label{eq:def_e}
\end{equation}
The function $e$ is finite, non-decreasing and locally Lipschitz. From~\eqref{eq:asymp_doubling} and $M\geq m$ we have $m(4t)\geq Cm(2t)$ for $t\geq R_0$, hence
\begin{equation}
\frac{1}{m(2t)}\leq e(t)\leq \frac{1}{m(4t)}\leq\frac{1}{C\,m(2t)}\qquad\text{and}\qquad 0\leq e'(t)\leq \frac{2}{t\,m(4t)}\leq \frac{2\,e(t)}{C\,t}
\label{eq:prop_e}
\end{equation}
for all $t\geq R_0$ (almost all $t$ for the derivative).
In particular, $e(t)m(2t)\geq1$ for all $t\geq0$, since $m$ is non-increasing. The function $\eta_L$ is bounded, Lipschitz, radial non-decreasing and it satisfies $|\grad\eta_L|^2\leq e(|x|)/(C|x|)^2$ for $|x|\geq R_0$, whereas $\grad\eta_L=0$ for $|x|<R_0$.

\medskip

\noindent\textbf{Step 4. (Proof of $(ii)$)} We estimate all the terms in~\eqref{eq:averaged_transfer}. Let $z_0:=\min(1-\kappa,1/2)$. If $|x|\leq R_0$ we have $\ell(x)=r$ and thus $\rho(B_{2\ell(x)}(x))\leq\kappa$. If $|x|> R_0$ we use that
$$|x|-2\ell(x)=\frac{7|x|+R_0}{8}-2r\geq R_0-2r\geq \frac{R_0}2,$$
hence $B_{2\ell(x)}(x)\subset \R^3\setminus B_{R_0/2}$ has a $\rho$--measure at most $1/2$. Therefore $Z\geq z_0$ everywhere. Next we use that $|x_i-x_j|\leq 2\max(|x_i|,|x_j|)$ and that $\eta_L$ is radial non-decreasing to get
\begin{align*}
\sum_{i=1}^N\eta_L(x_i)^2\sum_{\substack{1\leq j\leq N\\ j\neq i}}w(x_i-x_j)&=\sum_{1\leq i<j\leq N}\big(\eta_L(x_i)^2+\eta_L(x_j)^2\big)w(x_i-x_j)\\
&\geq \sum_{\substack{1\leq i<j\leq N\\ |x_i|,|x_j|\leq L}}e(t_{ij})\,m(2t_{ij})\geq\frac{n_L(X)\big(n_L(X)-1\big)}{2},
\end{align*}
where $t_{ij}:=\max(|x_i|,|x_j|)$ and $n_L(X)$ is the number of the $x_j$'s in the ball $B_L$. Thus the left side of~\eqref{eq:averaged_transfer} is bounded from below by $z_0\,\mathbb{E}_N[n_L(n_L-1)]/2$.

We turn to the right side of~\eqref{eq:averaged_transfer}. Set $H=2|\grad\eta_L|^2+4\eta_L^2/\ell^2$. Since $\rho(B_{2\ell(x)}(x))\leq1$ and $Z\leq1$, we have $T\leq H$ for bosons and $T\leq(1+C_{\rm loc}/4)H\leq(1+5\pi^2/4)H$ for fermions. For $|x|\leq 2R_0$ we use $\ell\geq r$ and $e(|x|)\leq e(2R_0)\leq 1/m(8R_0)$ by~\eqref{eq:prop_e}, which gives
\begin{align*}
V(x)&\leq \rho(\R^3)\frac{M(r)}{m(8R_0)},\\
H(x)&\leq \left(\frac{2}{C^2R_0^2}+\frac{4}{r^2}\right)\frac{1}{m(8R_0)}\leq \frac{5}{C^2r^2\,m(8R_0)}.
\end{align*}
For $|x|=t>2R_0$ we have $\ell(x)\geq (t-R_0)/16\geq t/32$, hence $M(\ell(x))\leq M(t/32)$. To compare $M(t/32)$ with $m(2t)$, we use that~\eqref{eq:asymp_doubling} and $M\geq m$ give
$$m(2s)\geq C\,M(s)\geq C\,m(s)\qquad\text{for all $s\geq R$.}$$
We apply this successively to $s=t,t/2,t/4,t/8,t/16,t/32$, which is allowed since $t/32\geq R_0/16\geq R$. In the last step we keep $M$. We find
$$m(2t)\geq C\,m(t)\geq C^2\,m(t/2)\geq\cdots\geq C^5\,m(t/16)\geq C^6M(t/32).$$
Together with~\eqref{eq:prop_e} this gives
\begin{align*}
V(x)&\leq \rho(\R^3)\,e(t)M(t/32)\leq \frac{\rho(\R^3)}{C^7},\\
H(x)&\leq \left(\frac{2}{C^2}+4096\right)\frac{e(t)}{t^2}\leq \frac{4098}{C^3\,t^2m(2t)}\leq \frac{4098}{C^3\Lambda}.
\end{align*}
This is where the assumption~\eqref{eq:long_range} is used. As a conclusion, we have proved that
$$\frac{z_0}{2}\,\mathbb{E}_N\big[n_L(n_L-1)\big]\leq N\big(\rho(\R^3)A_1+\hbar^2A_2\big).$$
Since $n_L(X)\to N$ for every $X$ when $L\to\ii$, we obtain $z_0(N-1)\leq 2\rho(\R^3)A_1+2\hbar^2A_2$ by monotone convergence, which is~\eqref{eq:support_asymp_doubling}.
\end{proof}

\begin{proof}[Proof of \cref{ex:coulomb_diagonal}]
For $\hbar=1/2$ we multiply the internal energy by four and add a harmonic trap. This gives the fermionic Hamiltonians
$$H_n=\sum_{j=1}^n\big(-\lapl_{x_j}+|x_j|^2\big)+4W_n,\qquad
W_n=\sum_{1\leq i<j\leq n}\frac1{|x_i-x_j|},$$
with ground energies $E_n$ and $E_0=0$. We show that $E_n-7n$ takes its minimum $-4$ precisely at $n=1,2$. Clearly $E_1=3$. For $n=2$ the change of variables $Z=(x+y)/\sqrt2$ and $d=x-y$ separates $H_2$ into an oscillator in $Z$ with ground energy $3$ and the relative operator
$$-2\lapl_d+\frac{|d|^2}2+\frac4{|d|}.$$
Anti-symmetry requires odd angular momentum. In the lowest channel $\ell=1$, the function $R(r)=r(1+r/2)e^{-r^2/4}$ satisfies
$$-2\left(R''+\frac2rR'-\frac2{r^2}R\right)+\left(\frac{r^2}2+\frac4r\right)R=7R.$$
Since $R>0$ for $r>0$, the ground state substitution gives the lowest radial energy $7$. In the channel $\ell$ the operator $-2\lapl_d$ contains the centrifugal term $2\ell(\ell+1)/r^2$, which is the term $4/r^2$ in the equation above for $\ell=1$. It increases with $\ell$, so that the other odd channels have a larger energy. Thus $E_2=3+7=10$, and combining $R$ with the spherical harmonic $(d^1+\mathrm i d^2)/|d|$ and the ground state in $Z$ gives~\eqref{eq:fer_oscillator}.

For $n\geq3$ put $V=\sum_{j=1}^n|x_j|^2$. Applying Jensen's inequality to $t^{-1/2}$ and using $\sum_{1\leq i<j\leq n}|x_i-x_j|^2\leq nV$, we find $W_n\geq\binom n2^{3/2}/\sqrt{nV}$. Minimization in $V$ gives
$$\frac29V+4W_n\geq 3^{1/3}n^{2/3}(n-1)\geq3(n-1).$$
The remaining one-particle operator $-\lapl+7|x|^2/9$ is an oscillator of frequency $\sqrt7/3$. Its lowest eigenvalue $\sqrt7$ is simple and the next one is $5\sqrt7/3$. By the Pauli principle, at most one of the $n$ fermions can have the energy $\sqrt7$, and the $n-1$ others contribute at least $5\sqrt7/3$ each. Therefore
$$E_n\geq\sqrt7+(n-1)\frac{5\sqrt7}3+3(n-1)=\frac{\sqrt7}{3}(5n-2)+3(n-1)>7n-4.$$

Let $\rho$ be the density of $\Psi$ in~\eqref{eq:fer_oscillator}. At fixed density $\rho$, the expectation of the Hamiltonian with components $H_n-7n$ equals
$$4\cE_{1/2}(\bGamma)+\int_{\R^3}(|x|^2-7)\rho(x)\,\rd x.$$
This quantity is bounded below by $-4$, with equality for $\Psi$. Since the last integral is fixed by the density, this proves the claim.
\end{proof}

\begin{proof}[Proof of \cref{cor:exponential_diagonal}]
Fix an occupied sector $N\geq2$ and set
$$d_i(X):=\min_{\substack{1\leq j\leq N\\ j\neq i}}|x_i-x_j|\qquad\text{for $1\leq i\leq N$.}$$
Each pair distance is $\sqrt2$--Lipschitz in $X$, hence so is $d_i$. In~\eqref{eq:weighted_diagonal_estimate} of \cref{thm:support_asymp_doubling} take
$$G(X)=\exp\left(\frac{\sqrt\delta}{2\hbar}(2a-d_1(X))_+\right).$$
On $\{d_1<2a\}$ we have $W_1-C_{\rho,r}\geq\delta$ and $\hbar^2|\grad_X G|^2\leq\delta G^2/2$. On $\{d_1\geq2a\}$ we have $G=1$, $\grad_X G=0$ almost everywhere and $W_1\geq0$. It follows that
$$\frac{\delta}{2}\,\mathbb E_N\big[G^2\1_{\{d_1<2a\}}\big]
 \leq C_{\rho,r}\,\bP_N(d_1\geq2a).$$
On $\{d_1\leq a\}$ we have $G^2\geq e^{a\sqrt\delta/\hbar}$ and thus
$$\bP_N(d_1\leq a)\leq e^{-a\sqrt\delta/\hbar}\,\mathbb E_N\big[G^2\1_{\{d_1<2a\}}\big]\leq\frac{2\,C_{\rho,r}}{\delta}\,e^{-a\sqrt\delta/\hbar}.$$
If $X\in D_a$, then $|x_i-x_j|\leq a$ for some $i\neq j$, so that $d_i(X)\leq a$ and $d_j(X)\leq a$. Therefore $2\1_{D_a}\leq\sum_{i=1}^N\1_{\{d_i\leq a\}}$. We take the expectation of this inequality. Since $\bP_N$ is symmetric, $\bP_N(d_i\leq a)$ does not depend on $i$ and we find
$$\bP_N(D_a)\leq\frac12\sum_{i=1}^N\bP_N(d_i\leq a)=\frac N2\,\bP_N(d_1\leq a)\leq\frac{N\,C_{\rho,r}}{\delta}\,e^{-a\sqrt\delta/\hbar},$$
which is the first bound of the corollary.

For the second bound, recall that $D_a$ contains no configuration with fewer than two particles. We multiply the first bound by $\tr(\Gamma_N^*)$ and sum over all the occupied sectors $N\geq2$. This gives
\begin{align*}
\bP_{\bGamma^*}(D_a)=\sum_{\substack{N\in\supp(\bGamma^*)\\ N\geq2}}\tr(\Gamma_N^*)\,\bP_N(D_a)
&\leq\frac{C_{\rho,r}}{\delta}\,e^{-a\sqrt\delta/\hbar}\sum_{N\geq2}N\,\tr(\Gamma_N^*)\\
&\leq\frac{\rho(\R^3)\,C_{\rho,r}}{\delta}\,e^{-a\sqrt\delta/\hbar},
\end{align*}
since $\sum_{N\geq1}N\,\tr(\Gamma_N^*)=\rho(\R^3)$. This is~\eqref{eq:exponential_diagonal}.

Finally, $C_{\rho,r}\to\rho(\R^3)M(r)/(1-\kappa)$ by~\eqref{eq:def_diag_constant}, so a fixed $\delta>0$ works for all sufficiently small $\hbar$ under the stated strict inequality.
\end{proof}

\begin{proof}[Proof of \cref{thm:canonical_diagonal}]
We exchange the first particles of two copies of $\Gamma_N$, with a small probability which depends on the positions of all the particles. We write $X=(x_1,X')$ and $Y=(y_1,Y')$ for the configurations of the two copies and denote by $\mathbb E_{N,N}$ the expectation under $\bP_N\otimes\bP_N$. After the exchange, the two groups are $(x_1,Y')$ and $(y_1,X')$. The smallest distance between an exchanged particle and its new companions is
$$d(X,Y):=\min_{2\leq j\leq N}\min\big(|x_1-y_j|,|y_1-x_j|\big).$$

\medskip

\noindent\textbf{Step 1. (Exchange of two particles)} Let $u:(\R^3)^N\times(\R^3)^N\to\R$ be a bounded Lipschitz function which is symmetric separately in $X'$ and in $Y'$, and which vanishes when $d(X,Y)<r$. For fermions we assume in addition that there are two sets $U,V\subset\R^3$ such that
\begin{equation}
u(X,Y)\neq0\quad\Longrightarrow\quad
\left\{\begin{aligned}
&x_1\in U\ \text{ and }\ y_2,\ldots,y_N\notin U,\\
&y_1\in V\ \text{ and }\ x_2,\ldots,x_N\notin V.
\end{aligned}\right.
\label{eq:canonical_UV}
\end{equation}
We claim that, for bosons and fermions,
\begin{multline}
 \mathbb E_{N,N}\Big[u^2\big(W_1(X)+W_1(Y)-W_1(x_1,Y')-W_1(y_1,X')\big)\Big]\\
\leq\hbar^2\,\mathbb E_{N,N}\big[|\grad_{X,Y}u|^2\big].
\label{eq:canonical_exchange}
\end{multline}

We argue as in the proof of \cref{thm:transfer}. With the same maps $\tau_i$ we set
$$u_{ij}(X,Y):=u(\tau_iX,\tau_jY),\qquad G_0:=\Big(1-t\sum_{i,j=1}^Nu_{ij}^2\Big)^{1/2},$$
with $t>0$ small enough that $G_0\geq1/2$. We exchange the particles $x_i$ and $y_j$ with probability $tu_{ij}^2$ and we keep the original groups $X$ and $Y$ with the remaining probability $G_0^2$. By symmetry all the pairs $(i,j)$ give the same contribution, so that we can consider $i=j=1$ and multiply by $N^2$. This leads us to the two $N$-particle states
\begin{align*}
\Gamma^A&:=\tr_Y\big[G_0\,(\Gamma_N\otimes\Gamma_N)\,G_0\big]+tN^2\,\Gamma''_A,\\
\Gamma^B&:=\tr_X\big[G_0\,(\Gamma_N\otimes\Gamma_N)\,G_0\big]+tN^2\,\Gamma''_B,
\end{align*}
where $\Gamma''_A$ and $\Gamma''_B$ are obtained by symmetrizing
$$\Gamma'_A:=\tr_{(y_1,X')}\big[u\,(\Gamma_N\otimes\Gamma_N)\,u\big],\qquad \Gamma'_B:=\tr_{(x_1,Y')}\big[u\,(\Gamma_N\otimes\Gamma_N)\,u\big].$$
These two operators describe the groups $(x_1,Y')$ and $(y_1,X')$. For bosons we symmetrize each of them as in Step~2 of the proof of \cref{thm:transfer}. For fermions we anti-symmetrize each of them as in Step~1 of the proof of \cref{thm:transfer_fermions}, using~\eqref{eq:canonical_UV} in place of~\eqref{eq:transfer_U}. By~\eqref{eq:transfer_symmetrization} the diagonals of the kernels are symmetrized and the kinetic energies do not increase.

As in Step~3 of the proof of \cref{thm:transfer}, the states $\Gamma^A$ and $\Gamma^B$ have trace one and the sum of their densities is $2\rho$, since the exchange only regroups the particles. Their average is therefore admissible for $F_N^\hbar(\rho)$ and we obtain
\begin{equation}
\cE_\hbar(\Gamma^A)+\cE_\hbar(\Gamma^B)\geq2\,\cE_\hbar(\Gamma_N).
\label{eq:canonical_optimality}
\end{equation}
The exchange replaces the interactions of $x_1$ with $X'$ and of $y_1$ with $Y'$ by those of $x_1$ with $Y'$ and of $y_1$ with $X'$. The total interaction energy is thus
\begin{multline*}
\Gamma^A(\bc)+\Gamma^B(\bc)=2\,\Gamma_N(\bc)\\
+tN^2\,\mathbb E_{N,N}\Big[u^2\big(W_1(x_1,Y')+W_1(y_1,X')-W_1(X)-W_1(Y)\big)\Big].
\end{multline*}
All the terms are finite, since the new interactions are at most $(N-1)M(r)$ when $u\neq0$. For the kinetic energy, the IMS formula gives
$$\cT(\Gamma^A)+\cT(\Gamma^B)\leq2\,\cT(\Gamma_N)+\mathbb E_{N,N}\big[|\grad_{X,Y}G_0|^2\big]+tN^2\,\mathbb E_{N,N}\big[|\grad_{X,Y}u|^2\big],$$
where the term involving $G_0$ is $O(t^2)$. Inserting these two relations in~\eqref{eq:canonical_optimality}, dividing by $tN^2$ and letting $t\to0$ we obtain~\eqref{eq:canonical_exchange}.

\medskip

\noindent\textbf{Step 2. (Localization for fermions)} Let $u$ be as in Step~1, but without the assumption~\eqref{eq:canonical_UV} for fermions. We claim that
\begin{multline}
 \mathbb E_{N,N}\Big[u^2\big(W_1(X)+W_1(Y)-W_1(x_1,Y')-W_1(y_1,X')\big)\Big]\\
 \leq\hbar^2\,\mathbb E_{N,N}\Big[|\grad_{X,Y}u|^2+\frac{2b}{r^2}\,u^2\Big],
\label{eq:canonical_exchange_b}
\end{multline}
with $b=0$ for bosons and $b=4\pi^2$ for fermions. For bosons this is~\eqref{eq:canonical_exchange}. For fermions we localize $x_1$ and $y_1$ in two small balls. Let $\chi:\R^3\to\R$ be a function in $C^\infty_c(B_{r/2})$ with $\int_{\R^3}\chi^2=1$ and let $\chi_z(x):=\chi(x-z)$. For $z,z'\in\R^3$ we set
$$u_{z,z'}(X,Y):=\chi_z(x_1)\,\chi_{z'}(y_1)\,u(X,Y).$$
If $u_{z,z'}(X,Y)\neq0$, then $x_1\in B_{r/2}(z)$ and $y_1\in B_{r/2}(z')$. Since $d(X,Y)\geq r$, none of the points $y_2,\ldots,y_N$ is in the first ball and none of the points $x_2,\ldots,x_N$ is in the second ball. Therefore $u_{z,z'}$ satisfies~\eqref{eq:canonical_UV} with $U=B_{r/2}(z)$ and $V=B_{r/2}(z')$. We apply~\eqref{eq:canonical_exchange} to $u_{z,z'}$ and integrate over $z$ and $z'$. As in Step~2 of the proof of \cref{thm:transfer_fermions}, the cross terms vanish and we find
\begin{multline*}
\iint_{\R^3\times\R^3}|\grad_{X,Y}u_{z,z'}(X,Y)|^2\,\rd z\,\rd z'\\
=|\grad_{X,Y}u(X,Y)|^2+2\,u(X,Y)^2\int_{\R^3}|\grad\chi(v)|^2\,\rd v.
\end{multline*}
The infimum of the last integral over $\chi$ is the first Dirichlet eigenvalue $4\pi^2/r^2=b/r^2$ of $-\lapl$ on the ball $B_{r/2}$. This proves~\eqref{eq:canonical_exchange_b}.

\medskip

\noindent\textbf{Step 3. (Choice of $u$)} As in Step~2 of the proof of \cref{thm:support_asymp_doubling}, we may assume that $G$ is symmetric in $x_2,\ldots,x_N$. We take
$$u(X,Y):=G(X)\,\frac{\beta(X,Y)}{\sqrt{Z(X)}},\qquad \beta(X,Y):=\min\bigg\{1,\frac{\big(d(X,Y)-r\big)_+}{R-r}\bigg\},$$
where $Z(X):=\mathbb E_Y[\beta(X,Y)^2]$ and $\mathbb E_Y$ is the expectation over $Y$ at fixed $X$. If $d(X,Y)<R$, then we have $|x_1-y_j|<R$ or $|y_1-x_j|<R$ for some $2\leq j\leq N$. These are $2(N-1)$ events. Each particle of $Y$ has the law $\rho/N$, hence each event has a probability at most $p/(N-1)$, by definition of $p$. At fixed $X$, the probability that $d(X,Y)<R$ is thus at most $2p$. Since $\beta=1$ when $d(X,Y)\geq R$, we obtain
$$Z(X)\geq1-2p>0.$$
The gradient of $d(X,Y)$ only involves the closest pair and satisfies $|\grad_{X,Y}d|^2=2$ almost everywhere. Hence $|\grad_{X,Y}\beta|^2$ is at most $2/(R-r)^2$ and vanishes almost everywhere outside of the set $\{r<d(X,Y)<R\}$. This gives
$$\mathbb E_Y\big[|\grad_{X,Y}\beta|^2\big]\leq\frac{4p}{(R-r)^2}.$$
By \cref{lem:normalization} with $n=N$ and $z_0=1-2p$, the function $u$ is bounded and Lipschitz. It has the symmetry required in Step~1, vanishes when $d(X,Y)<r$ and satisfies
$$\mathbb E_Y\big[u^2\big]=G^2,\qquad \mathbb E_Y\big[|\grad_{X,Y}u|^2\big]\leq|\grad_XG|^2+\frac{4p}{(1-2p)(R-r)^2}\,G^2.$$

We insert this function in~\eqref{eq:canonical_exchange_b}. The terms $W_1(x_1,Y')$ and $W_1(y_1,X')$ are at most $(N-1)M(r)$ when $u\neq0$, and we can drop $W_1(Y)\geq0$. We find
$$\mathbb E_N\big[W_1G^2\big]\leq\mathbb E_N\bigg[2(N-1)M(r)\,G^2+\hbar^2|\grad_XG|^2+\hbar^2\bigg(\frac{4p}{(1-2p)(R-r)^2}+\frac{2b}{r^2}\bigg)G^2\bigg],$$
which is~\eqref{eq:canonical_diagonal}, by definition~\eqref{eq:canonical_constant} of the constant $C_{\rm can}$.
\end{proof}

\begin{proof}[Proof of~\eqref{eq:canonical_exponential}]
We take $G=\exp\big(\sqrt\delta\,(s-d_1)_+/(2\hbar)\big)$ in~\eqref{eq:canonical_diagonal} of \cref{thm:canonical_diagonal} and argue as in the proof of \cref{cor:exponential_diagonal}, replacing $2a$ by $s$ there.
\end{proof}

\subsection{Proofs for the structure of the optimizers}\label{sec:proof_structure}

We now consider bosons and the translation-invariant pairwise cost~\eqref{eq:pairwise} with interaction potential $w\geq0$, and we assume~\eqref{eq:str_H}. For $\bP\in\PiGC(\rho)$ we use the notation
$$\cE_\hbar(\bP):=\bP(\bc)+\hbar^2\sum_{n\geq1}\int_{\R^{3n}}\big|\grad\sqrt{\bP_n}\big|^2,$$
so that $F^\hbar(\rho)$ is the infimum of $\cE_\hbar(\bP)$ by \cref{prop:bosons}. The Poisson state $\bG_\rho=(\bG_{\rho,n})_{n\geq0}$ with the components
$$\bG_{\rho,n}=e^{-\rho(\R^3)}\,\frac{\rho^{\otimes n}}{n!},\qquad n\geq0,$$
has the finite energy
\begin{equation}
\cE_\hbar(\bG_\rho)=\hbar^2\int_{\R^3}\big|\grad\sqrt\rho\big|^2+D_w(\rho).
\label{eq:str_energy_Poisson}
\end{equation}

The following stability inequality is the main ingredient in the proof of \cref{thm:str_unique}. It follows by comparing the Fisher information of a mixture with the average of the Fisher informations of its components. For probability densities the resulting convexity defect is, up to normalization, the Jensen--Fisher divergence~\cite[Section~II]{SanZarDeh-12}. Here we mix a minimizer with a competitor at the same density and let the weight of the competitor tend to zero.

\begin{lemma}[Stability for bosons]\label{thm:str_stability}
Let $\bP^*=\bP_{\bGamma^*}$ be the classical probability of a bosonic minimizer $\bGamma^*$ for $F^\hbar(\rho)$. Then, for every bosonic state $\bGamma\in\SGC(\rho)$,
\begin{equation}
\hbar^2\cT(\bGamma)+\bGamma(\bc)-F^\hbar(\rho)\geq\frac{\hbar^2}4\,\cI(\bP_{\bGamma}|\bP^*).
\label{eq:str_stability}
\end{equation}
In particular,
\begin{equation}
\frac{\hbar^2}4\Big(\cI(\bP^*|\bG_\rho)+\cI(\bG_\rho|\bP^*)\Big)\leq D_w(\rho)-\bP^*(\bc).
\label{eq:str_Poisson}
\end{equation}
\end{lemma}

The right side of~\eqref{eq:str_Poisson} is minus the indirect energy of the optimizer. It thus controls, in both directions, how far the components of an optimal state are from those of the coherent state.

\begin{remark}[Optimality of the constant]\label{rmk:str_constant}
The constant $\hbar^2/4$ in~\eqref{eq:str_stability} is optimal. To obtain equality with positive relative Fisher information, take $w=0$ and let $u\in H^1(\R^3)$ be smooth, strictly positive and normalized in $L^2$. The two-particle state $u\otimes u$ minimizes the energy at density $\rho=2u^2$ by \cref{lem:HO}. Choose a non-zero real $h\in C^\ii_c(\R^3)$ with $\int_{\R^3} h u^2=0$ and set
$$f_2(x,y)=\sqrt{1+\eps h(x)h(y)},\qquad 0<|\eps|\norm{h}_{L^\ii}^2<1.$$
The wave function $f_2(u\otimes u)$ is normalized and has the same density, since $\int_{\R^3} f_2(x,y)^2u(y)^2\,\rd y=1$. By \cref{thm:fer_multipliers} its energy excess equals
$$\hbar^2\iint_{\R^3\times\R^3}|\grad f_2(x,y)|^2u(x)^2u(y)^2\,\rd x\,\rd y
=\frac{\hbar^2}4\,\cI\big(f_2^2\,\bP^*_2\big|\bP^*_2\big)>0,$$
where $\bP^*_2=u^2\otimes u^2$.
\end{remark}

\begin{proof}[Proof of \cref{thm:str_stability}]
By~\eqref{eq:HO} of \cref{lem:HO} we have $\cE_\hbar(\bGamma)\geq\cE_\hbar(\bQ)$ with $\bQ=\bP_{\bGamma}$, and we may assume that $\cE_\hbar(\bQ)<\ii$. For $u,v\geq0$ in $H^1$ and $s\in(0,1)$, the Lagrange identity gives
$$\Big|\grad\sqrt{(1-s)u^2+sv^2}\Big|^2=(1-s)|\grad u|^2+s|\grad v|^2-s(1-s)\frac{|u\grad v-v\grad u|^2}{(1-s)u^2+sv^2}.$$
We apply this to $u=\sqrt{\bP^*_n}$ and $v=\sqrt{\bQ_n}$. Since $(1-s)\bP^*+s\bQ\in\PiGC(\rho)$, the minimality of $\bP^*$ gives, after division by $s$,
\begin{equation}
\cE_\hbar(\bQ)-\cE_\hbar(\bP^*)\geq\hbar^2(1-s)\sum_{n\geq1}\int_{\R^{3n}}\frac{\big|\sqrt{\bP^*_n}\grad\sqrt{\bQ_n}-\sqrt{\bQ_n}\grad\sqrt{\bP^*_n}\big|^2}{(1-s)\bP^*_n+s\bQ_n}.
\label{eq:str_defect}
\end{equation}
We let $s\to0$ and use Fatou's lemma on $\{\bP^*_n>0\}$.

For the second bound we apply~\eqref{eq:str_stability} to the coherent state. By~\eqref{eq:str_energy_Poisson} and~\eqref{eq:str_identity} of \cref{thm:str_Poisson} we have
\begin{align*}
\frac{\hbar^2}4\,\cI(\bG_\rho|\bP^*)&\leq\hbar^2\int_{\R^3}\big|\grad\sqrt\rho\big|^2+D_w(\rho)-\cE_\hbar(\bP^*)\\
&=D_w(\rho)-\bP^*(\bc)-\frac{\hbar^2}4\,\cI(\bP^*|\bG_\rho),
\end{align*}
which is~\eqref{eq:str_Poisson}.
\end{proof}

\begin{proof}[Proof of \cref{thm:str_unique}]
\emph{Proof of $(i)$.} Let $\bP^*=\bP_{\bGamma^*}$ with $\bP^*_n\neq0$ and put
$$f:U^n\to[0,\ii),\qquad f:=\sqrt{\frac{\bP^*_n}{\bG_{\rho,n}}}.$$
The function $\sqrt{\bG_{\rho,n}}\in H^1(\R^{3n})$ is continuous and positive on $U^n$, hence $1/\sqrt{\bG_{\rho,n}}$ is in $H^1_{\rm loc}(U^n)$. Since $\sqrt{\bP^*_n}\in H^1(\R^{3n})$, we obtain $f\in W^{1,1}_{\rm loc}(U^n)$. We apply~\eqref{eq:str_defect} to $\bQ=\bG_\rho$, which has a finite energy by~\eqref{eq:str_energy_Poisson}, and we only keep the sector $n$. Inserting $\sqrt{\bP^*_n}=f\sqrt{\bG_{\rho,n}}$, we have on $U^n$
\begin{align*}
\sqrt{\bP^*_n}\,\grad\sqrt{\bG_{\rho,n}}-\sqrt{\bG_{\rho,n}}\,\grad\sqrt{\bP^*_n}&=-\bG_{\rho,n}\grad f,\\
(1-s)\bP^*_n+s\,\bG_{\rho,n}&=\bG_{\rho,n}\big((1-s)f^2+s\big).
\end{align*}
For $0<s\leq1/2$ we therefore find
$$\int_{U^n}\bG_{\rho,n}\frac{|\grad f|^2}{(1-s)f^2+s}\leq\frac{2}{\hbar^2}\big(\cE_\hbar(\bG_\rho)-F^\hbar(\rho)\big),$$
where the right side is independent of $s$. The function $g_s:=\frac12\log(f^2+s)$ satisfies
$$|\grad g_s|^2=\frac{f^2|\grad f|^2}{(f^2+s)^2}\leq\frac{|\grad f|^2}{(1-s)f^2+s}.$$
On every compact set $K\subset U^n$ the function $\bG_{\rho,n}$ is bounded from below by a positive constant. Hence $\grad g_s$ is bounded in $L^2(K)$ uniformly in $s$.

It remains to bound $g_s$ itself. As $U^n$ is connected, we may take for $K$ a finite union of closed balls with a connected interior, as large as we want. Since $\bP^*_n$ vanishes almost everywhere outside of $U^n$, we have $f\neq0$. For $K$ large enough and $\eps>0$ small enough, the set
$$A:=\big\{X\in K\ :\ \eps\leq f(X)\leq\eps^{-1}\big\}$$
has therefore a positive measure. On $A$ the function $g_s$ is bounded uniformly in $s$, and the Poincar\'e inequality
$$\norm{g_s}_{L^2(K)}\leq C_{K,A}\big(\norm{\grad g_s}_{L^2(K)}+\norm{g_s}_{L^2(A)}\big)$$
shows that $g_s$ is bounded in $H^1(K)$ uniformly in $s$. When $s\to0$, $g_s$ decreases to $\log f$, with $\log0=-\ii$. By Fatou's lemma $\log f\in L^2(K)$, thus $f>0$ almost everywhere on $K$, and the uniform bound gives $\log f\in H^1(K)$. Since $K$ is as large as we want, we conclude that $\bP^*_n>0$ almost everywhere on $U^n$ and that
$$\log\frac{\bP^*_n}{\rho^{\otimes n}}=2\log f-\rho(\R^3)-\log(n!)\in H^1_{\rm loc}(U^n).$$
Integrating $\bP^*_n$ over all the variables but one, we also find $\rho_n>0$ almost everywhere on $U$.

\smallskip

\emph{Proof of $(ii)$.} Let $\bGamma,\bGamma'$ be two minimizers having $n$ in their supports. We first show that $\bP_{\Gamma'_n}$ and $\bP_{\Gamma_n}$ are proportional. We apply~\eqref{eq:str_stability} to the minimizer $\bGamma$ and to the state $\bGamma'$. The left side vanishes since both states have the energy $F^\hbar(\rho)$. Hence $\cI(\bP_{\bGamma'}|\bP_{\bGamma})=0$ and in particular
$$\int_{U^n}\bP_{\Gamma'_n}\left|\grad\log\frac{\bP_{\Gamma'_n}}{\bP_{\Gamma_n}}\right|^2=0.$$
By $(i)$, applied to both minimizers, $\bP_{\Gamma'_n}$ is positive almost everywhere on $U^n$ and the logarithm is in $H^1_{\rm loc}(U^n)$. Its gradient therefore vanishes and, since $U^n$ is connected, the logarithm is constant.

It remains to show that $\Gamma_n$ has rank one. We write $\Gamma_n=\sum_{j=1}^J\mu_j|\Phi_j\rangle\langle\Phi_j|$ with $1\leq J\leq\ii$, $\mu_j>0$ and orthonormal functions $\Phi_j$, so that $\bP_{\Gamma_n}=\sum_{j=1}^J\mu_j|\Phi_j|^2$. Since $\bGamma$ is a minimizer, there is equality in the first inequality of~\eqref{eq:HO} in \cref{lem:HO}. Otherwise we would have $\cE_\hbar(\bP_{\bGamma})<\cE_\hbar(\bGamma)=F^\hbar(\rho)$, which contradicts \cref{prop:bosons}. As the inequality holds in each sector, there is equality in each sector. Using
$$\sum_{j=1}^J\mu_j\Re\big(\overline{\Phi_j}\,\grad\Phi_j\big)=\frac12\grad\bP_{\Gamma_n}=\sqrt{\bP_{\Gamma_n}}\,\grad\sqrt{\bP_{\Gamma_n}}$$
to complete the square, we obtain
\begin{align*}
0&=\sum_{j=1}^J\mu_j\int_{\R^{3n}}|\grad\Phi_j|^2-\int_{\R^{3n}}\big|\grad\sqrt{\bP_{\Gamma_n}}\big|^2\\
&=\sum_{j=1}^J\mu_j\int_{U^n}\bigg|\grad\Phi_j-\frac{\Phi_j}{\sqrt{\bP_{\Gamma_n}}}\grad\sqrt{\bP_{\Gamma_n}}\bigg|^2.
\end{align*}
Hence $\grad\Phi_j=\Phi_j\grad\log\sqrt{\bP_{\Gamma_n}}$ on $U^n$ for every $j$. Formally, this means that the gradient of $\Phi_j/\sqrt{\bP_{\Gamma_n}}$ vanishes. Since $1/\sqrt{\bP_{\Gamma_n}}$ is not necessarily locally bounded, we regularize this quotient. Let $f=\sqrt{\bP_{\Gamma_n}/\bG_{\rho,n}}$ as in $(i)$ and, for $\delta>0$, let
$$\phi_\delta:=\frac{\Phi_j}{\sqrt{\bP_{\Gamma_n}+\delta\,\bG_{\rho,n}}}=\frac{\Phi_j}{\sqrt{\bP_{\Gamma_n}}}\,\frac{f}{\sqrt{f^2+\delta}}.$$
This function is bounded by $\mu_j^{-1/2}$, since $\mu_j|\Phi_j|^2\leq\bP_{\Gamma_n}$, and it belongs to $W^{1,1}_{\rm loc}(U^n)$, since $\bP_{\Gamma_n}+\delta\,\bG_{\rho,n}$ is locally bounded from below by a positive constant. We find
$$|\grad\phi_\delta|=|\phi_\delta|\,\Big|\grad\log\frac{f}{\sqrt{f^2+\delta}}\Big|=|\phi_\delta|\,\frac{\delta}{f^2+\delta}\,|\grad\log f|\leq\frac{|\grad\log f|}{\sqrt{\mu_j}}.$$
By $(i)$ the right side is in $L^2_{\rm loc}(U^n)$ and $f>0$ almost everywhere on $U^n$. When $\delta\to0$, dominated convergence therefore gives $\grad\phi_\delta\to0$ and $\phi_\delta\to\Phi_j/\sqrt{\bP_{\Gamma_n}}$ in $L^2_{\rm loc}(U^n)$. We conclude that $\grad(\Phi_j/\sqrt{\bP_{\Gamma_n}})=0$, that is, $\Phi_j=a_j\sqrt{\bP_{\Gamma_n}}$ on $U^n$ for a constant $a_j\in\C\setminus\{0\}$. Two functions of this form are not orthogonal, hence $J=1$ and
$$\Gamma_n=\tr(\Gamma_n)\,|\Psi_n\rangle\langle\Psi_n|,\qquad \Psi_n:=\sqrt{\frac{\bP_{\Gamma_n}}{\tr(\Gamma_n)}}.$$
By the first part of the proof, the normalized function $\Psi_n$ is the same for all the minimizers having $n$ in their supports.
\end{proof}

\begin{proof}[Proof of \cref{thm:fer_multipliers}]
We write $\Gamma_n^*=\sum_{j\geq1}\mu_{n,j}|\Psi_{n,j}\rangle\langle\Psi_{n,j}|$ and let $g_n:=\sum_{a=1}^J|f_{n,a}|^2$, so that $\bP_{\Gamma_n}=g_n\,\bP_{\Gamma_n^*}$. The functions $g_n$ are bounded and Lipschitz, uniformly in $n$. We use that, for every bounded Lipschitz function $f:\R^{3n}\to\C$ and every $\Psi\in H^1(\R^{3n})$,
\begin{multline}
|\grad(f\Psi)|^2=|f|^2|\grad\Psi|^2+\frac12\grad|f|^2\cdot\grad|\Psi|^2+|\grad f|^2|\Psi|^2\\
+2\Im\big(\overline f\,\grad f\big)\cdot\Im\big(\overline\Psi\,\grad\Psi\big),
\label{eq:fer_product}
\end{multline}
which follows by expanding $|f\grad\Psi+\Psi\grad f|^2$.

We first use the minimality of $\bGamma^*$. For $t\in\R$ small enough we have $1+t(g_n-1)\geq1/2$ for all $n$. We consider the state $\bGamma^t$ with the components
$$\Gamma^t_n:=\big(1+t(g_n-1)\big)^{\frac12}\,\Gamma_n^*\,\big(1+t(g_n-1)\big)^{\frac12}.$$
Its classical probability is
$$\bP_{\Gamma_n^t}=\big(1+t(g_n-1)\big)\bP_{\Gamma_n^*}=(1-t)\bP_{\Gamma_n^*}+t\,\bP_{\Gamma_n},$$
hence $\bGamma^t$ has trace one and the density $\rho$. To compute its kinetic energy, we apply~\eqref{eq:fer_product} to $f=(1+t(g_n-1))^{1/2}$ and $\Psi=\Psi_{n,j}$. The last term vanishes since $f$ is real, and
$$\grad|f|^2=t\,\grad g_n,\qquad |\grad f|^2=\frac{\big|\grad|f|^2\big|^2}{4|f|^2}=\frac{t^2|\grad g_n|^2}{4(1+t(g_n-1))}.$$
We multiply by $\mu_{n,j}$ and sum over $j$ and $n$. Adding the interaction energy we find
$$\cE_\hbar(\bGamma^t)=F^\hbar(\rho)+t\,e_1+\hbar^2\sum_{n\geq1}\int_{\R^{3n}}\frac{t^2|\grad g_n|^2}{4(1+t(g_n-1))}\,\rd\bP_{\Gamma_n^*}$$
where
\begin{multline*}
e_1:=\sum_{n\geq1}\bigg\{\hbar^2\sum_{j\geq1}\mu_{n,j}\int_{\R^{3n}}(g_n-1)|\grad\Psi_{n,j}|^2+\frac{\hbar^2}2\int_{\R^{3n}}\grad g_n\cdot\grad\bP_{\Gamma_n^*}\\
+\int_{\R^{3n}}(g_n-1)\,c_n\,\rd\bP_{\Gamma_n^*}\bigg\}.
\end{multline*}
The sum is finite since $g_n$ and $\grad g_n$ are bounded uniformly in $n$, and the last term in $\cE_\hbar(\bGamma^t)$ is $O(t^2)$. Since $\cE_\hbar(\bGamma^t)\geq F^\hbar(\rho)$ and $t$ can have both signs, we conclude that $e_1=0$.

We now compute the energy of $\bGamma$, whose components are
$$\Gamma_n=\sum_{a=1}^J\sum_{j\geq1}\mu_{n,j}\,|f_{n,a}\Psi_{n,j}\rangle\langle f_{n,a}\Psi_{n,j}|.$$
We apply~\eqref{eq:fer_product} to $f=f_{n,a}$ and $\Psi=\Psi_{n,j}$. The last term vanishes if $f_{n,a}$ is real. If $\bGamma^*$ is real we may take all the $\Psi_{n,j}$'s real, and it vanishes as well. Multiplying by $\mu_{n,j}$ and summing over $a$ and $j$, we obtain
\begin{multline*}
\sum_{a=1}^J\sum_{j\geq1}\mu_{n,j}\int_{\R^{3n}}|\grad(f_{n,a}\Psi_{n,j})|^2=\sum_{j\geq1}\mu_{n,j}\int_{\R^{3n}}g_n|\grad\Psi_{n,j}|^2\\
+\frac12\int_{\R^{3n}}\grad g_n\cdot\grad\bP_{\Gamma_n^*}+\sum_{a=1}^J\int_{\R^{3n}}|\grad f_{n,a}|^2\,\rd\bP_{\Gamma_n^*}.
\end{multline*}
The interaction energy of $\bGamma$ is $\sum_{n\geq1}\int_{\R^{3n}}g_n\,c_n\,\rd\bP_{\Gamma_n^*}$. Summing over $n$ and subtracting $\cE_\hbar(\bGamma^*)=F^\hbar(\rho)$, we recognize the three terms of $e_1$ and find
$$\cE_\hbar(\bGamma)=F^\hbar(\rho)+e_1+\hbar^2\sum_{n\geq1}\sum_{a=1}^J\int_{\R^{3n}}|\grad f_{n,a}|^2\,\rd\bP_{\Gamma_n^*}.$$
Since $e_1=0$, this is~\eqref{eq:fer_multipliers}.
\end{proof}

\begin{proof}[Proof of \cref{thm:fer_stability}]
If $\cE_\hbar(\bGamma)=\ii$ there is nothing to prove, hence we assume that $\cE_\hbar(\bGamma)<\ii$. Choose a finite set $S$ of sectors $n\geq1$ with $\cO_n\neq\emptyset$ and, for each $n\in S$, fix $\Phi\in\cO_n$ and $R>0$. By definition of $\cO_n$ there is, for each $n\in S$, a minimizer whose component in the sector $n$ is bounded from below by a positive multiple of $|\Phi\rangle\langle\Phi|$. The average of these minimizers is a single minimizer $\bGamma^*$ such that $\Gamma_n^*\geq\eps|\Phi\rangle\langle\Phi|$ for all $n\in S$ and some $\eps>0$. We consider the mixture
$$(1-t)\bGamma^*+t\bGamma,\qquad 0<t<1,$$
which has the density $\rho$ and the energy $F^\hbar(\rho)+t(\cE_\hbar(\bGamma)-F^\hbar(\rho))$. We modify it in the sectors $n\in S$ without changing its classical probability. The density and the interaction energy are then also unchanged. By the minimality of $\bGamma^*$, the decrease of the kinetic energy under this modification gives a lower bound on $\cE_\hbar(\bGamma)-F^\hbar(\rho)$.

\medskip

\noindent\textbf{Step 1. (The modified state)} We describe the modification in one sector $n\in S$. We write $\Gamma_n=\sum_{j\geq1}|v_j\rangle\langle v_j|$, including the square roots of the weights in the $v_j$'s, so that
$$(1-t)\Gamma_n^*+t\Gamma_n=(1-t)\big(\Gamma_n^*-\eps|\Phi\rangle\langle\Phi|\big)+(1-t)\eps|\Phi\rangle\langle\Phi|+t\sum_{j\geq1}|v_j\rangle\langle v_j|.$$
The first operator is non-negative and we do not change it. We only modify the wave functions $\sqrt{(1-t)\eps}\,\Phi$ and $\sqrt t\,v_j$ in the two other terms. Put
$$V:=(v_j)_{j\geq1},\qquad |V|=\Big(\sum_{j\geq1}|v_j|^2\Big)^{\frac12}=\sqrt{\bP_{\Gamma_n}}.$$
Let $h$ be a continuous piecewise linear function on $[0,\ii)$ with finitely many pieces, $0\leq h(s)\leq s$ and $h(s)=s$ for $s\geq2R$. Set $D_t(s):=(1-t)\eps+t(s^2-h(s)^2)$. We replace
\begin{equation}
\begin{aligned}
\sqrt{(1-t)\eps}\,\Phi\quad&\text{by}\quad\sqrt{D_t(|V|/|\Phi|)}\,\Phi,\\
\sqrt t\,v_j\quad&\text{by}\quad\sqrt t\,\frac{|\Phi|\,h(|V|/|\Phi|)}{|V|}\,v_j\qquad\text{for all }j\geq1.
\end{aligned}
\label{eq:fer_replace}
\end{equation}
We keep the original wave functions when $\Phi=0$ or $V=0$. The functions multiplying $\Phi$ and the $v_j$'s are symmetric, hence the new wave functions have the same symmetry as the original ones. The sum of the squared moduli is unchanged since
$$|\Phi|^2D_t(|V|/|\Phi|)+t\,|\Phi|^2h(|V|/|\Phi|)^2=(1-t)\eps\,|\Phi|^2+t\,|V|^2.$$

The new wave functions belong to $H^1$. Indeed, they are obtained by composing $(\Phi,V)$, which is in $H^1$, with a map which is homogeneous of degree one. It is therefore enough to show that this map is Lipschitz on the unit sphere $\{|\Phi|^2+|V|^2=1\}$. On $|V|\leq2R|\Phi|$ the denominator $|\Phi|$ is bounded away from zero on this sphere, $D_t\geq(1-t)\eps$, and $h(s)/s$ is constant near zero since $h$ is piecewise linear with $h(0)=0$. On $|V|\geq2R|\Phi|$ we have $h(|V|/|\Phi|)=|V|/|\Phi|$ and $D_t(|V|/|\Phi|)=(1-t)\eps$, so that~\eqref{eq:fer_replace} does not change the wave functions and the map is linear.

\medskip

\noindent\textbf{Step 2. (The decrease of the kinetic energy)} In this step the functions $h$, $D_t$ and their derivatives are evaluated at $|V|/|\Phi|$, unless another argument is given. On $\{\Phi\neq0,V\neq0\}$ the function $V/|V|$ has norm one, hence
$$|\grad V|^2=\big|\grad|V|\big|^2+A,\qquad A:=|V|^2\left|\grad\frac{V}{|V|}\right|^2\geq0.$$
In the same way, the kinetic energy density of the new wave functions is
$$\big|\grad(|\Phi|\sqrt{D_t})\big|^2+t\big|\grad(|\Phi|h)\big|^2+t\,\frac{|\Phi|^2h^2}{|V|^2}\,A.$$
We compare it with the density $(1-t)\eps\big|\grad|\Phi|\big|^2+t\big|\grad|V|\big|^2+tA$ of the original ones. We have
\begin{align*}
\big|\grad|V|\big|^2&=\frac{|V|^2}{|\Phi|^2}\big|\grad|\Phi|\big|^2+2|V|\,\grad|\Phi|\cdot\grad\frac{|V|}{|\Phi|}+|\Phi|^2\left|\grad\frac{|V|}{|\Phi|}\right|^2,\\
\big|\grad(|\Phi|h)\big|^2&=h^2\big|\grad|\Phi|\big|^2+2|\Phi|\,hh'\,\grad|\Phi|\cdot\grad\frac{|V|}{|\Phi|}+|\Phi|^2(h')^2\left|\grad\frac{|V|}{|\Phi|}\right|^2,\\
\big|\grad(|\Phi|\sqrt{D_t})\big|^2&=D_t\big|\grad|\Phi|\big|^2+|\Phi|\,D_t'\,\grad|\Phi|\cdot\grad\frac{|V|}{|\Phi|}+|\Phi|^2\frac{(D_t')^2}{4D_t}\left|\grad\frac{|V|}{|\Phi|}\right|^2.
\end{align*}
Since $D_t(s)+th(s)^2=(1-t)\eps+ts^2$ and $D_t'(s)=2t(s-h(s)h'(s))$, all the terms containing $\grad|\Phi|$ cancel in the difference of the two densities. On the set where $\Phi=0$ or $V=0$ the original and the new wave functions coincide, hence their gradients agree almost everywhere on this set. The values assigned to $h'$ at the breakpoints are immaterial, since $\grad(|V|/|\Phi|)=0$ almost everywhere on $\{|V|/|\Phi|=s\}$ for each fixed $s$. In the sector $n$, the kinetic energy of the mixture minus that of the modified state, divided by $t$, is therefore
\begin{multline}
\int_{\{\Phi\neq0,V\neq0\}}|\Phi|^2\left(1-(h')^2-\frac{(D_t')^2}{4tD_t}\right)\left|\grad\frac{|V|}{|\Phi|}\right|^2\\
+\int_{\{\Phi\neq0,V\neq0\}}\left(1-\frac{|\Phi|^2h^2}{|V|^2}\right)A.
\label{eq:fer_saved}
\end{multline}
The last integral is non-negative since $h(s)\leq s$. For the first one we note that $|\Phi|\,\grad(|V|/|\Phi|)=\grad|V|-(|V|/|\Phi|)\grad|\Phi|$ and $|V|^2=\bP_{\Gamma_n}$, so that the definition~\eqref{eq:fer_truncated} reads
\begin{equation}
\cI_R(\bP_{\Gamma_n}|\Phi^2)=4\int_{\{|V|<R|\Phi|\}}|\Phi|^2\left|\grad\frac{|V|}{|\Phi|}\right|^2<\ii,
\label{eq:fer_IR}
\end{equation}
and similarly for $2R$. If $|V|>2R|\Phi|$, then $h'=1$ and $D_t'=0$, and the integrand in the first integral of~\eqref{eq:fer_saved} vanishes. If $|V|<2R|\Phi|$, then
$$\frac{(D_t')^2}{4tD_t}\leq\frac{t}{(1-t)\eps}\sup_{0\leq s\leq2R}\big(s-h(s)h'(s)\big)^2,$$
which tends to zero uniformly as $t\to0$. By~\eqref{eq:fer_IR} for $2R$, the term involving $D_t'$ in~\eqref{eq:fer_saved} thus tends to zero.

The modified state has the density $\rho$, hence its energy is at least $F^\hbar(\rho)$. The decrease of the kinetic energy, multiplied by $\hbar^2$, is therefore at most $t(\cE_\hbar(\bGamma)-F^\hbar(\rho))$. We divide by $\hbar^2t$, sum~\eqref{eq:fer_saved} over $n\in S$ and let $t\to0$. This gives
\begin{equation}
\frac{\cE_\hbar(\bGamma)-F^\hbar(\rho)}{\hbar^2}
\geq\sum_{n\in S}\int_{\{\Phi\neq0\}}|\Phi|^2\big(1-(h')^2\big)\left|\grad\frac{|V|}{|\Phi|}\right|^2.
\label{eq:fer_sectors}
\end{equation}

\medskip

\noindent\textbf{Step 3. (Choice of $h$)} We may choose $h$ independently in each sector. Take
$$h(s)=s-a\min\{s,(2R-s)_+\},\qquad 0\leq a\leq1,$$
for which
$$1-h'(s)^2=\begin{cases}
2a-a^2&\text{for }0<s<R,\\
-2a-a^2&\text{for }R<s<2R,\\
0&\text{for }s>2R.
\end{cases}$$
By~\eqref{eq:fer_IR} the integral in~\eqref{eq:fer_sectors} equals
\begin{multline*}
\frac{2a-a^2}4\,\cI_R(\bP_{\Gamma_n}|\Phi^2)-\frac{2a+a^2}4\big(\cI_{2R}(\bP_{\Gamma_n}|\Phi^2)-\cI_R(\bP_{\Gamma_n}|\Phi^2)\big)\\
=\frac14\Big(2a\big(2\cI_R(\bP_{\Gamma_n}|\Phi^2)-\cI_{2R}(\bP_{\Gamma_n}|\Phi^2)\big)-a^2\cI_{2R}(\bP_{\Gamma_n}|\Phi^2)\Big).
\end{multline*}
If $\cI_{2R}(\bP_{\Gamma_n}|\Phi^2)>0$, this is maximal at
$$a=\frac{\big(2\cI_R(\bP_{\Gamma_n}|\Phi^2)-\cI_{2R}(\bP_{\Gamma_n}|\Phi^2)\big)_+}{\cI_{2R}(\bP_{\Gamma_n}|\Phi^2)},$$
which is in $[0,1]$ since $\cI_R(\bP_{\Gamma_n}|\Phi^2)\leq\cI_{2R}(\bP_{\Gamma_n}|\Phi^2)$. The maximal value is
$$\frac14\,\frac{\big(2\cI_R(\bP_{\Gamma_n}|\Phi^2)-\cI_{2R}(\bP_{\Gamma_n}|\Phi^2)\big)_+^2}{\cI_{2R}(\bP_{\Gamma_n}|\Phi^2)}.$$
If $\cI_{2R}(\bP_{\Gamma_n}|\Phi^2)=0$, the integral vanishes for all $a$, in accordance with the convention $0/0=0$. We insert these values in~\eqref{eq:fer_sectors} and take the supremum over $\Phi\in\cO_n$ and $R>0$ in each sector $n\in S$. Since the finite set $S$ is arbitrary, this proves~\eqref{eq:fer_stability}.
\end{proof}

\begin{proof}[Proof of \cref{thm:fer_nodes}]
\emph{Proof of $(i)$.} The average $\frac12(\bGamma+\bGamma')$ is a minimizer, and its component in the sector $n$ is bounded from below by
$$\frac\eps2\,|\Phi\rangle\langle\Phi|+\frac\eps2\,|\Phi'\rangle\langle\Phi'|.$$
We only modify these two terms. Let $s:=\Phi'/\Phi$ be the signed ratio on $\{\Phi\neq0\}$. Given $\eta\in C_c^\ii(\R,\R)$ and $t\in\R$ we replace
$$\begin{aligned}
\Phi\quad&\text{by}\quad\Phi\cos\theta+\Phi'\sin\theta,\\
\Phi'\quad&\text{by}\quad{-\Phi}\sin\theta+\Phi'\cos\theta,
\end{aligned}
\qquad\text{where}\quad\theta:=t\,\eta(s),$$
with $\theta=0$ on $\{\Phi=0\}$. Since $\Phi$ and $\Phi'$ have the same symmetry, $s$ and $\theta$ are symmetric, and the new functions have the same symmetry as $\Phi$ and $\Phi'$. The sum of their squares is $\Phi^2+(\Phi')^2$, hence the classical probability is unchanged. As in the proof of \cref{thm:fer_stability}, the new functions are obtained by composing $(\Phi,\Phi')$ with a map which is homogeneous of degree one. This map is Lipschitz on the unit sphere, since it is smooth where $|\Phi'/\Phi|$ is bounded and equal to the identity where $|\Phi'/\Phi|$ is large. The new functions are therefore in $H^1(\R^{3n})$.

On $\{\Phi=0\}$ the functions are not modified, hence their gradients are unchanged almost everywhere on this set. On $\{\Phi\neq0\}$ the change in the sum of the squared gradients is
$$\big(\Phi^2+(\Phi')^2\big)|\grad\theta|^2-2\grad\theta\cdot(\Phi\grad\Phi'-\Phi'\grad\Phi)
=\Phi^2\Big(t^2(1+s^2)\eta'(s)^2-2t\eta'(s)\Big)|\grad s|^2,$$
where we have used $\grad\theta=t\eta'(s)\grad s$ and $\Phi\grad\Phi'-\Phi'\grad\Phi=\Phi^2\grad s$. Both terms on the right side are integrable. Indeed, $\eta'$ has compact support, and $\Phi\grad s=\grad\Phi'-s\grad\Phi$ gives
\begin{equation}
\Phi^2|\grad s|^2\leq2|\grad\Phi'|^2+2s^2|\grad\Phi|^2.
\label{eq:fer_ratio_bound}
\end{equation}
The density and the interaction energy are unchanged. By optimality, the integral of the change is therefore non-negative for every $t\in\R$. Dividing by $t$ and letting $t\to0$ with both signs, we obtain
$$\int_{\{\Phi\neq0\}}\eta'(s)\,\Phi^2|\grad s|^2=0\qquad\text{for all }\eta\in C^\ii_c(\R,\R).$$

Let $\nu$ be the image of the measure $\Phi^2|\grad s|^2\,\rd X$ on $\{\Phi\neq0\}$ by $s$, that is,
$$\nu(I):=\int_{\{\Phi\neq0,\,s\in I\}}\Phi^2|\grad s|^2\qquad\text{for every Borel set }I\subset\R.$$
By~\eqref{eq:fer_ratio_bound} this measure is finite on bounded sets. We have shown that $\int_\R\eta'\,\rd\nu=0$ for every $\eta$, which means that the distributional derivative of $\nu$ vanishes. Hence $\nu$ is a multiple of the Lebesgue measure, which we write in the form $\frac c8\,\rd s$ with $c\geq0$. In other words, for all $a<b$,
\begin{equation}
\int_{\{\Phi\neq0,\,a<\Phi'/\Phi<b\}}\Phi^2\left|\grad\frac{\Phi'}{\Phi}\right|^2=\frac c8(b-a).
\label{eq:fer_ratio}
\end{equation}
Since $|\Phi'|=|s|\,|\Phi|$ and $\big|\grad|s|\big|=|\grad s|$ almost everywhere, the definition~\eqref{eq:fer_truncated} and~\eqref{eq:fer_ratio} with $a=-R$ and $b=R$ give
$$\cI_R\big((\Phi')^2|\Phi^2\big)=4\int_{\{\Phi\neq0,\,|s|<R\}}\Phi^2|\grad s|^2=4\cdot\frac c8\cdot2R=cR,$$
which is~\eqref{eq:fer_linear}.

Assume now that $\Phi\Phi'\geq0$ almost everywhere. Then $s\geq0$, hence $\nu$ vanishes on $(-\ii,0)$ and $c=0$. Thus $\nu=0$, that is, $\grad s=0$ almost everywhere on $\{\Phi\neq0\}$, and $\Phi\grad\Phi'-\Phi'\grad\Phi=\Phi^2\grad s$ vanishes there. It also vanishes almost everywhere on $\{\Phi=0\}$, since $\grad\Phi=0$ almost everywhere on this set. Finally, on a connected open set where $\Phi$ is continuous and does not vanish, $1/\Phi$ is locally bounded and $\Phi'/\Phi\in W^{1,1}_{\rm loc}$. The gradient of this quotient is zero, hence $\Phi'/\Phi$ is constant.

\smallskip

\emph{Proof of $(ii)$.} We first show that $\Phi_1\in H^1(\R^{3n})$. This is the only step where we use that $\Phi$ is continuous. The set $E$ is open and $\Phi$ vanishes on its boundary. Indeed, a point where $\Phi\neq0$ is contained in an open nodal domain, which is either contained in $E$ or disjoint from $E$, hence this point is not on the boundary. For $\delta>0$ let
$$\Phi^\delta:={\rm sgn}(\Phi)\,(|\Phi|-\delta)_+,$$
which is in $H^1(\R^{3n})$ with $\grad\Phi^\delta=\1_{\{|\Phi|>\delta\}}\grad\Phi$. This function vanishes on the open set $\{|\Phi|<\delta\}$, which contains the boundary of $E$. In the neighborhood of every point, either $\1_E$ is constant or $\Phi^\delta=0$. Hence $\1_E\Phi^\delta\in H^1(\R^{3n})$ with
$$\grad(\1_E\Phi^\delta)=\1_E\grad\Phi^\delta=\1_E\1_{\{|\Phi|>\delta\}}\grad\Phi.$$
When $\delta\to0$, dominated convergence gives $\1_E\Phi^\delta\to\Phi_1$ and $\grad(\1_E\Phi^\delta)\to\1_E\grad\Phi$ in $L^2(\R^{3n})$, since $\grad\Phi=0$ almost everywhere on $\{\Phi=0\}$. Hence $\Phi_1\in H^1(\R^{3n})$ with $\grad\Phi_1=\1_E\grad\Phi$. By difference, $\Phi_2=\Phi-\Phi_1\in H^1(\R^{3n})$ with $\grad\Phi_2=\1_{E^c}\grad\Phi$.

Since $E$ is invariant under the permutations of the particles, $\Phi_1$ and $\Phi_2$ have the same symmetry as $\Phi$. Moreover, $\Phi_1$ and $\Phi_2$ live on disjoint sets, and so do their gradients. Hence
$$|\Phi|^2=|\Phi_1|^2+|\Phi_2|^2,\qquad |\grad\Phi|^2=|\grad\Phi_1|^2+|\grad\Phi_2|^2.$$
By the first relation, replacing $|\Phi\rangle\langle\Phi|$ by $|\Phi_1\rangle\langle\Phi_1|+|\Phi_2\rangle\langle\Phi_2|$ does not change the classical probability, hence neither the density nor the interaction energy. By the second relation, the kinetic energy does not change. The new state has therefore the same energy as $\bGamma$ and is a minimizer.

It remains to prove the last assertion. Let $\Phi_j\neq0$. The new minimizer is the sum of the pure state given by $\Phi_j/\norm{\Phi_j}$, with the weight $\eps\norm{\Phi_j}^2$, and of a non-negative remainder. If another state had the same density as this pure state and a lower energy, we could insert it in place of the pure state, with the same weight. This would not change the total density $\rho$ but lower the total energy, since the energy is linear. This is impossible for a minimizer. Hence the pure state is a minimizer for its own density, as in \cref{prop:str_face}.
\end{proof}

\subsection{Proofs for the kinetic excess}\label{sec:proof_excess}

Let $\bGamma$ be a GC quantum state with density $\rho$ and $\cT(\bGamma)<\ii$, and write $\Gamma_n=\sum_{j\geq1}\mu_{n,j}|\Psi_{n,j}\rangle\langle\Psi_{n,j}|$ as in \cref{sec:excess}. For almost every $x$ with $\rho(x)>0$ we define the \emph{conditional vector}
$$\Upsilon(x):=\frac{1}{\sqrt{\rho(x)}}\Big(\sqrt{n\mu_{n,j}}\,\Psi_{n,j}(x,\cdot)\Big)_{n,j\geq1},$$
which has norm one in $\cH:=\bigoplus_{n,j\geq1}\gh^{\otimes(n-1)}$. We denote by $\grad\Upsilon$ the function $\rho^{-1/2}(\grad v-\Upsilon\grad\sqrt\rho)$ on $\{\rho>0\}$, with $v:=\sqrt\rho\,\Upsilon$ extended by zero elsewhere. It is the usual weak gradient when $\rho$ is continuous, in which case $\Upsilon\in H^1_{\rm loc}(\{\rho>0\},\cH)$.

\begin{proposition}[Properties of the kinetic excess]\label{prop:exc_theta}
Let $\bGamma$ and $\Upsilon$ be as above.
\begin{itemize}
\item[(i)] We have $\Theta_{\bGamma}=0$ almost everywhere on $\{\rho=0\}$ and, almost everywhere on $\{\rho>0\}$,
\begin{equation}
\Theta_{\bGamma}=\rho\,\|\grad \Upsilon\|^2_\cH\geq0.
\label{eq:exc_Upsilon}
\end{equation}
\item[(ii)] If $\bGamma^*$ is a bosonic minimizer for $F^\hbar(\rho)$ and $\bP=\bP_{\bGamma^*}$, then
\begin{equation}
\Theta_{\bGamma^*}(x)=\frac14\sum_{n\geq1}n\int_{\R^{3(n-1)}}\bP_n(x,X')\left|\grad_x\log\frac{\bP_n(x,X')}{\rho(x)}\right|^2\rd X'
\label{eq:exc_bosons}
\end{equation}
and $\int_{\R^3}\Theta_{\bGamma^*}=\frac14\,\cI(\bP|\bG_\rho)$.
\end{itemize}
\end{proposition}

For a pure $N$-particle state, $\Upsilon$ is the conditional wave function in the gauge with positive marginal amplitude. For a real wave function, the kinetic potential of Gritsenko and Baerends~\cite{GriBae-96} is $\Theta_{\bGamma}/(2\rho)$ in atomic units. For a complex wave function, $\Theta_{\bGamma}/\rho=2v^{\rm G}+|A|^2$, with the geometric and vector potentials of Koc\'ak, Kraisler and Schild~\cite{KocKraSch-23}.

For mixed GC states the direct sum in~\eqref{eq:exc_Upsilon} retains both indices $n,j$ and the phases of the wave functions. The gradient of $\Upsilon$ can be non-zero even when the conditional density matrix of the remaining particles is constant. For instance, consider a single particle with wave function $u\,e^{i\phi}$, where $u\geq0$ and $\phi$ is smooth and real. The remaining state is always the vacuum, yet $\Theta_{\bGamma}=u^2|\grad\phi|^2$.

In $(ii)$ the logarithmic derivatives are understood as in \cref{sec:classical}. For bosonic minimizers, $\Theta_{\bGamma^*}/\rho$ is a quarter of the Fisher information of the conditional law of the other particles, and~\eqref{eq:exc_bosons} localizes~\eqref{eq:str_identity} of \cref{thm:str_Poisson}.

\begin{proof}[Proof of \cref{prop:exc_theta}]
Let $v=\sqrt\rho\,\Upsilon$ as above. The components of this function are the $\sqrt{n\mu_{n,j}}\,\Psi_{n,j}(x,\cdot)$. Since $\rho(\R^3)<\ii$ and $\cT(\bGamma)<\ii$, we have $v\in H^1(\R^3,\cH)$ and
$$\|v\|^2=\rho,\qquad \|\grad v\|^2=\tau_{\bGamma},\qquad \grad\rho=2\Re\langle v,\grad v\rangle.$$
The last identity gives $\grad\sqrt\rho=\Re\langle \Upsilon,\grad v\rangle$ on $\{\rho>0\}$, hence
$$\rho\,\|\grad \Upsilon\|^2=\big\|\grad v-\Upsilon\grad\sqrt\rho\big\|^2=\tau_{\bGamma}-\big|\grad\sqrt\rho\big|^2.$$
On $\{\rho=0\}$ we have $v=0$, hence $\grad v=0$ and $\grad\sqrt\rho=0$ almost everywhere. This proves $(i)$.

For a bosonic minimizer there is equality in the first inequality of~\eqref{eq:HO} in \cref{lem:HO}, by \cref{prop:bosons}. Since the corresponding inequality holds pointwise, we have
$$\tau_{\bGamma^*}(x)=\sum_{n\geq1}n\int_{\R^{3(n-1)}}\Big|\grad_x\sqrt{\bP_n(x,X')}\Big|^2\rd X'$$
almost everywhere. The computation made in $(i)$, now for $v=(\sqrt{n\bP_n(x,\cdot)})_{n\geq1}$, gives~\eqref{eq:exc_bosons}. Integrating, we find the definition of $\cI(\bP|\bG_\rho)/4$ by symmetry.
\end{proof}

The proof of \cref{thm:exc_diagonal} is based on a variant of the one-particle transfer. In \cref{thm:transfer,thm:transfer_fermions}, a particle is moved from one component to another and keeps its kinetic energy. Here we instead \emph{remove} a particle, and insert a new one which has the same density but is not correlated with the system it left. This costs only the von Weizs\"acker energy of the moved density, and the gain is exactly the kinetic excess. For a finite set $S\subset{\rm Supp}(\bGamma^*)$ we let
\begin{gather*}
\rho_S:=\sum_{n\in S}\tr(\Gamma_n^*)\,\rho_n,\qquad \rho_S^{(2)}:=\sum_{n\in S}\tr(\Gamma_n^*)\,\rho_n^{(2)},\\
\Theta_S:=\sum_{n\in S}\tr(\Gamma_n^*)\,\tau_{\hat\Gamma_n}-\big|\grad\sqrt{\rho_S}\big|^2.
\end{gather*}
We set $\tau_{\hat\Gamma_0}=\Theta_0=0$ for the vacuum. By the proof of \cref{prop:exc_theta}, which does not use the normalization of $\bGamma$, we have $\Theta_S\geq0$. For $S=\{N\}$ these functions are $\tr(\Gamma_N^*)$ times $\rho_N$, $\rho_N^{(2)}$ and $\Theta_N$.

\begin{lemma}[Removal and insertion of a particle]\label{lem:exc_transfer}
Let $S\subset{\rm Supp}(\bGamma^*)$ be finite and $K\in{\rm Supp}(\bGamma^*)$. Let $\alpha:\R^3\times(\R^3)^K\to\R$ be a bounded Lipschitz function, symmetric in $Y=(y_1,...,y_K)$. For fermions, assume in addition that
$$\alpha(x,Y)=0\qquad\text{whenever}\quad |x-y_k|\leq r\quad\text{for some $k\in\{1,...,K\}$,}$$
where $r>0$ is fixed. Let $\bP_K:=\bP_{\hat\Gamma_K}$ and $a(x)^2:=\int_{\R^{3K}}\alpha(x,Y)^2\,\rd\bP_K(Y)$. Then
\begin{multline}
\hbar^2\int_{\R^3} a^2\Theta_S+\iint_{\R^3\times\R^3} a(x)^2w(x-y)\rho_S^{(2)}(x,y)\,\rd x\,\rd y\\
\leq\int_{\R^3}\rho_S(x)\int_{\R^{3K}}\bigg(\hbar^2\big|\grad_{x,Y}\alpha(x,Y)\big|^2+\frac{b\hbar^2}{r^2}\alpha(x,Y)^2\\
+\alpha(x,Y)^2\sum_{k=1}^Kw(x-y_k)\bigg)\rd\bP_K(Y)\,\rd x
\label{eq:exc_master}
\end{multline}
with $b=0$ for bosons and $b=4\pi^2$ for fermions.
\end{lemma}

\begin{proof}
The idea is to remove a particle at $x$ from the components with $n\in S$, at the rate $ta(x)^2$ with $t>0$ small, and to insert a new particle at $x$ into a configuration $Y$ of the $K$-particle component, at the rate $t\alpha(x,Y)^2\rho_S(x)$. By the definition of $a$, the removed and the inserted particles both have the density $ta^2\rho_S$. The total density is therefore unchanged, and the inequality follows from the minimality of $\bGamma^*$ at first order in $t$.

We may assume that the right side of~\eqref{eq:exc_master} is finite. We write
$$\Gamma_n^*=\sum_{j\geq1}\mu_{n,j}|\Psi_{n,j}\rangle\langle\Psi_{n,j}|,\qquad \hat\Gamma_K=\sum_{j\geq1}\mu_j|\Phi_j\rangle\langle\Phi_j|,$$
with $\Phi_j:=\Psi_{K,j}$ and $\mu_j:=\mu_{K,j}/\tr(\Gamma_K^*)$. For $K=0$ there is only $\mu_1=\Phi_1=1$, and $\bP_0$ is the unit mass on the empty configuration. Note that $a$ is bounded and Lipschitz like $\alpha$, since $a(x)$ is the norm of $\alpha(x,\cdot)$ in $L^2(\bP_K)$.

For fermions, we assume in Steps~1 and~2 that $\alpha$ satisfies~\eqref{eq:transfer_U} in the proof of \cref{thm:transfer_fermions} for some set $U\subset\R^3$. That is, $\alpha(x,Y)\neq0$ implies $x\in U$ and $y_1,...,y_K\notin U$. We then prove~\eqref{eq:exc_master} with $b=0$, as for bosons. The general case follows in Step~3 by localizing $x$ in small balls.

\medskip

\noindent\textbf{Step 1. (The trial state)} We start with the inserted particle. We take a particle with the wave function $\sqrt{\rho_S}$, which is independent of the configuration $Y$, and multiply by $\alpha$. This gives the operator
$$\Gamma':=\alpha\,\big(|\sqrt{\rho_S}\rangle\langle\sqrt{\rho_S}|\otimes\hat\Gamma_K\big)\,\alpha,\qquad \bP_{\Gamma'}(x,Y)=\alpha(x,Y)^2\rho_S(x)\bP_K(Y).$$
It has the right symmetry in $Y$ but not in all the $K+1$ variables. As in Step~2 of the proof of \cref{thm:transfer} for bosons and in Step~1 of the proof of \cref{thm:transfer_fermions} for fermions, there is a $(K+1)$-particle operator $\Gamma''\geq0$ with the right symmetry which satisfies~\eqref{eq:transfer_symmetrization}, that is,
$$\bP_{\Gamma''}={\rm Sym}\big(\bP_{\Gamma'}\big),\qquad \cT(\Gamma'')\leq\cT(\Gamma').$$

The total rate at which a configuration $X\in(\R^3)^n$ is modified is
$$\omega_n(X):=\1_S(n)\sum_{i=1}^na(x_i)^2+\frac{\1_{\{K\}}(n)}{\tr(\Gamma_K^*)}\int_{\R^3}\alpha(x,X)^2\rho_S(x)\,\rd x,$$
where the first term is due to the removal and the second to the insertion. The functions $\omega_n$ are symmetric, bounded and Lipschitz, and only finitely many of them are non-zero. For $t>0$ small enough we can thus consider the state $\bGamma^t$ with the components
\begin{multline}
\Gamma_n^t:=(1-t\omega_n)^{\frac12}\,\Gamma_n^*\,(1-t\omega_n)^{\frac12}\\
+t\,\1_S(n+1)\,(n+1)\tr_1\big[a(x_1)\,\Gamma_{n+1}^*\,a(x_1)\big]+t\,\1_{\{K+1\}}(n)\,\Gamma''.
\label{eq:exc_trial}
\end{multline}
The first term is what remains of $\Gamma_n^*$. The second is what we obtain from $\Gamma^*_{n+1}$ by removing one of its $n+1$ particles, where $\tr_1$ is the partial trace over the first particle. The third contains the inserted particle. The classical probability of $\bGamma^t$ is therefore
\begin{multline*}
\bP_{\Gamma_n^t}=(1-t\omega_n)\,\bP_{\Gamma_n^*}+t\,\1_S(n+1)\,(n+1)\int_{\R^3}a(x_1)^2\,\bP_{\Gamma_{n+1}^*}(x_1,\cdot)\,\rd x_1\\
+t\,\1_{\{K+1\}}(n)\,{\rm Sym}\big(\bP_{\Gamma'}\big).
\end{multline*}

Let now $h=(h_n)_{n\geq0}$ be a family of symmetric functions $h_n:(\R^3)^n\to\R$. We integrate $h_n$ against this probability and sum over $n$. When we pass from $\bGamma^*$ to $\bGamma^t$, the expectation of $h$ thus changes by
\begin{multline}
\sum_{n\geq0}\int_{\R^{3n}}h_n\,\rd\bP_{\Gamma_n^t}-\sum_{n\geq0}\int_{\R^{3n}}h_n\,\rd\bP_{\Gamma_n^*}\\
=-t\sum_{n\in S}\sum_{i=1}^n\int_{\R^{3n}}a(x_i)^2\Big(h_n(X)-h_{n-1}\big((x_j)_{j\neq i}\big)\Big)\rd\bP_{\Gamma_n^*}(X)\\
+t\int_{\R^3}\rho_S(x)\int_{\R^{3K}}\alpha(x,Y)^2\Big(h_{K+1}(x,Y)-h_K(Y)\Big)\rd\bP_K(Y)\,\rd x,
\label{eq:exc_expect}
\end{multline}
whenever these integrals are finite. The second line comes from the first term of $\omega_n$ and from the partial trace, where the particle $x_i$ is removed from $X$. We have used the symmetry of $\bP_{\Gamma_n^*}$ to replace $n\,a(x_1)^2$ by a sum over $i$. The third line comes from the second term of $\omega_K$ and from $\Gamma''$, where the particle $x$ is added to $Y$. We have used that $\bP_{\Gamma_K^*}=\tr(\Gamma_K^*)\,\bP_K$, and that the symmetrization does not change the integral of the symmetric function $h_{K+1}$. We apply~\eqref{eq:exc_expect} three times.
\begin{itemize}
\item \emph{(Trace)} For $h_n=1$ the two differences vanish. Hence $\bGamma^t$ has trace one.
\item \emph{(Density)} For $h_n(X)=\sum_{i=1}^nf(x_i)$ with a bounded function $f:\R^3\to\R$, the two differences are $f(x_i)$ and $f(x)$. By the definitions of $\rho_S$ and $a$, the second and third lines are equal to $-t\int_{\R^3}a^2f\rho_S$ and $t\int_{\R^3}a^2f\rho_S$, and they cancel. Hence $\bGamma^t$ has the density $\rho$.
\item \emph{(Interaction)} For $h_n(X)=\sum_{1\leq j<k\leq n}w(x_j-x_k)$ the two differences are the interactions of the particle $x_i$ with the rest of $X$ and of the particle $x$ with $Y$. By the definition of $\rho_S^{(2)}$, the interaction energy changes by
\begin{multline}
-t\iint_{\R^3\times\R^3} a(x)^2w(x-y)\rho_S^{(2)}(x,y)\,\rd x\,\rd y\\
+t\int_{\R^3}\rho_S(x)\int_{\R^{3K}}\alpha(x,Y)^2\sum_{k=1}^Kw(x-y_k)\,\rd\bP_K(Y)\,\rd x.
\label{eq:exc_cost}
\end{multline}
\end{itemize}

\medskip

\noindent\textbf{Step 2. (The kinetic energy)} We first compute the kinetic energy of the first term in~\eqref{eq:exc_trial}. We apply~\eqref{eq:fer_product} to $f=(1-t\omega_n)^{1/2}$ and $\Psi=\Psi_{n,j}$. The last term vanishes since $f$ is real, and $|\grad f|^2=O(t^2)$. Multiplying by $\mu_{n,j}$ and summing over $j$, we find
\begin{multline}
\cT\Big((1-t\omega_n)^{\frac12}\,\Gamma_n^*\,(1-t\omega_n)^{\frac12}\Big)=\cT(\Gamma_n^*)\\
-t\sum_{j\geq1}\mu_{n,j}\int_{\R^{3n}}\omega_n|\grad\Psi_{n,j}|^2-\frac t2\int_{\R^{3n}}\grad\omega_n\cdot\grad\bP_{\Gamma_n^*}+O(t^2).
\label{eq:exc_remain}
\end{multline}
The terms of order $t$ are linear in $\omega_n$. We can therefore consider the two terms of $\omega_n$ separately, even when $K\in S$.

\emph{Removal}. Let $n\in S$ and consider the first term $\sum_{i=1}^na(x_i)^2$ of $\omega_n$. The operator obtained from $\Gamma_n^*$ by removing a particle has the kinetic energy
$$t\,n\sum_{j\geq1}\mu_{n,j}\int_{\R^{3n}}a(x_1)^2\sum_{l=2}^n|\grad_l\Psi_{n,j}|^2=t\sum_{j\geq1}\mu_{n,j}\sum_{i=1}^n\int_{\R^{3n}}a(x_i)^2\sum_{\substack{1\leq l\leq n\\ l\neq i}}|\grad_l\Psi_{n,j}|^2,$$
by symmetry. This is exactly what the particles $l\neq i$ have lost in~\eqref{eq:exc_remain}. Only the loss of the removed particle $l=i$ remains. By symmetry and by the definition of the kinetic energy density, it equals $t\,\tr(\Gamma_n^*)\int_{\R^3}a^2\,\tau_{\hat\Gamma_n}$. Similarly, the last integral in~\eqref{eq:exc_remain} equals $\tr(\Gamma_n^*)\int_{\R^3}\grad(a^2)\cdot\grad\rho_n$. Summing over $n\in S$, we find that the removal changes the kinetic energy by
\begin{equation}
-t\int_{\R^3} a^2\sum_{n\in S}\tr(\Gamma_n^*)\,\tau_{\hat\Gamma_n}-\frac t2\int_{\R^3}\grad(a^2)\cdot\grad\rho_S+O(t^2).
\label{eq:exc_var_remove}
\end{equation}

\emph{Insertion}. Consider now the second term of $\omega_K$. By~\eqref{eq:exc_remain} it decreases the kinetic energy, up to an error $O(t^2)$, by
\begin{multline}
t\int_{\R^3}\rho_S(x)\int_{\R^{3K}}\bigg(\alpha(x,Y)^2\sum_{j\geq1}\mu_j|\grad\Phi_j(Y)|^2\\
+\frac12\grad_Y\big(\alpha(x,Y)^2\big)\cdot\grad\bP_K(Y)\bigg)\rd Y\,\rd x.
\label{eq:exc_Y_lost}
\end{multline}
On the other hand, $\Gamma''$ adds at most
$$t\,\cT(\Gamma')=t\sum_{j\geq1}\mu_j\iint_{\R^3\times\R^{3K}}\Big|\grad_{x,Y}\Big(\alpha(x,Y)\sqrt{\rho_S(x)}\,\Phi_j(Y)\Big)\Big|^2\rd x\,\rd Y.$$
For the gradient in $Y$ we apply~\eqref{eq:fer_product} to $f=\alpha(x,\cdot)$ and $\Psi=\Phi_j$. After summation over $j$, the first two terms are exactly~\eqref{eq:exc_Y_lost}. The particles of $Y$ thus recover what they have lost, and only the third term remains, which is
$$t\int_{\R^3}\rho_S(x)\int_{\R^{3K}}\big|\grad_Y\alpha(x,Y)\big|^2\,\rd\bP_K(Y)\,\rd x.$$
For the gradient in $x$ we apply~\eqref{eq:fer_product} to $f=\alpha(\cdot,Y)$ and $\Psi=\sqrt{\rho_S}$. By the definition of $a$, the kinetic energy of the inserted particle is
$$t\int_{\R^3} a^2\big|\grad\sqrt{\rho_S}\big|^2+\frac t2\int_{\R^3}\grad(a^2)\cdot\grad\rho_S+t\int_{\R^3}\rho_S(x)\int_{\R^{3K}}\big|\grad_x\alpha(x,Y)\big|^2\,\rd\bP_K(Y)\,\rd x.$$
In total, the insertion changes the kinetic energy by at most
\begin{multline}
t\int_{\R^3} a^2\big|\grad\sqrt{\rho_S}\big|^2+\frac t2\int_{\R^3}\grad(a^2)\cdot\grad\rho_S\\
+t\int_{\R^3}\rho_S(x)\int_{\R^{3K}}\big|\grad_{x,Y}\alpha(x,Y)\big|^2\,\rd\bP_K(Y)\,\rd x+O(t^2).
\label{eq:exc_var_insert}
\end{multline}

\emph{Conclusion}. We add~\eqref{eq:exc_var_remove} and~\eqref{eq:exc_var_insert}. The terms involving $\grad(a^2)\cdot\grad\rho_S$ cancel and, by the definition of $\Theta_S$, we obtain
\begin{multline*}
\cT(\bGamma^t)-\cT(\bGamma^*)\leq-t\int_{\R^3} a^2\Theta_S\\
+t\int_{\R^3}\rho_S(x)\int_{\R^{3K}}\big|\grad_{x,Y}\alpha(x,Y)\big|^2\,\rd\bP_K(Y)\,\rd x+O(t^2).
\end{multline*}
Since $\bGamma^*$ is a minimizer, the sum of~\eqref{eq:exc_cost} and of $\hbar^2$ times the right side is non-negative. Dividing by $t$ and letting $t\to0$ we obtain~\eqref{eq:exc_master} with $b=0$. This concludes the proof for bosons.

\medskip

\noindent\textbf{Step 3. (Localization for fermions)} Let now $\alpha$ be as in the statement for fermions. We fix a function $\phi:\R^3\to\R$ in $C^\ii_c(B_1)$ with $\int_{\R^3}\phi^2=1$ and set, for $z\in\R^3$,
$$\phi_z(x):=\Big(\frac2r\Big)^{\frac32}\phi\bigg(\frac{2(x-z)}r\bigg),\qquad \alpha_z(x,Y):=\phi_z(x)\,\alpha(x,Y).$$
The function $\phi_z$ is supported in the ball $U_z:=B_{r/2}(z)$. If $\alpha_z(x,Y)\neq0$, then $x\in U_z$ and $|x-y_k|>r$ for all $k$. Since two points of $U_z$ are at a distance less than $r$, no $y_k$ is in $U_z$. Hence $\alpha_z$ satisfies~\eqref{eq:transfer_U} with $U=U_z$ and, by the previous steps, \eqref{eq:exc_master} holds with $b=0$ for $\alpha_z$, with $a^2$ replaced by $\phi_z^2a^2$.

We integrate this inequality over $z\in\R^3$. Since $\int_{\R^3}\phi_z(x)^2\,\rd z=1$ for every $x$, the integrals of $\phi_z^2a^2$ and $\alpha_z^2$ over $z$ are $a^2$ and $\alpha^2$. Taking the gradient of the same identity gives $\int_{\R^3}\phi_z(x)\grad\phi_z(x)\,\rd z=0$. Hence the cross term vanishes when we expand the square and
$$\int_{\R^3}|\grad_{x,Y}\alpha_z(x,Y)|^2\,\rd z=|\grad_{x,Y}\alpha(x,Y)|^2+\frac{4}{r^2}\,\alpha(x,Y)^2\int_{\R^3}|\grad\phi(v)|^2\,\rd v.$$
The infimum of the last integral over $\phi$ is the first Dirichlet eigenvalue $\lambda_1(B_1)=\pi^2$ of $-\lapl$ on the unit ball. This gives~\eqref{eq:exc_master} with $b=4\pi^2$ and concludes the proof.
\end{proof}

\begin{proof}[Proof of \cref{thm:exc_diagonal}]
Let $\beta$ and $Z\geq1-\kappa$ be as in Step~2 of the proof of \cref{thm:support_asymp_doubling}. For each occupied $K$ we use~\eqref{eq:exc_master} of \cref{lem:exc_transfer} with $\alpha(x,Y)=\chi(x)\beta(x,Y)Z(x)^{-1/2}$, which vanishes when $Y$ has a point within distance $r$ of $x$. We multiply by $\tr(\Gamma_K^*)$ and sum over $K$. Then $a^2$ is replaced by $\mathbb E_Y[\alpha^2]=\chi^2$. As in that step and by \cref{lem:normalization} with $n=1$ and $G=\chi$, we have
\begin{gather*}
\mathbb E_Y\Big[\alpha(x,Y)^2\sum_{k=1}^Kw(x-y_k)\Big]\leq\frac{\chi(x)^2\rho(\R^3)M(r)}{1-\kappa},\\
\mathbb E_Y\big|\grad_{x,Y}\alpha(x,Y)\big|^2\leq|\grad\chi(x)|^2+\frac{2\kappa\,\chi(x)^2}{(1-\kappa)r^2}.
\end{gather*}
We obtain~\eqref{eq:exc_diagonal} with $(\Theta_S,\rho_S^{(2)},\rho_S)$ in place of $(\Theta_N,\rho_N^{(2)},\rho_N)$. For $S=\{N\}$ we divide by $\tr(\Gamma_N^*)$. To get the result for $\bGamma^*$, we let $S$ increase to ${\rm Supp}(\bGamma^*)$. Then $\sum_{n\in S}\tr(\Gamma_n^*)\,\tau_{\hat\Gamma_n}\to\tau_{\bGamma^*}$ and $\grad\sqrt{\rho_S}\to\grad\sqrt\rho$ almost everywhere, hence $\Theta_S\to\Theta_{\bGamma^*}$. We use Fatou's lemma for the first term and monotone convergence for the others.
\end{proof}

\begin{proof}[Proof of \cref{thm:exc_vanishing}]
By~\eqref{eq:exc_Upsilon} of \cref{prop:exc_theta} the function $\Upsilon\in H^1_{\rm loc}(B,\cH)$ of $\bGamma^*$ has a vanishing gradient, hence it is constant on $B$. We fix $n\geq2$ in the support and denote by $\Psi_j$ the eigenfunctions of $\hat\Gamma_n$, with the eigenvalues $\mu_j$. We have $\Psi_j(x,X')=\sqrt{\rho(x)}\,g_j(X')$ for $x\in B$ and, by symmetry or anti-symmetry, the same property holds in each variable. Thus
\begin{equation}
\Psi_j(x_1,x_2,X'')=\sqrt{\rho(x_1)\rho(x_2)}\,h_j(X''),\qquad x_1,x_2\in B.
\label{eq:exc_product}
\end{equation}
For fermions, anti-symmetry in $x_1,x_2$ immediately gives $h_j=0$. For bosons we have to show that $H:=\sum_{j\geq1}\mu_j\int_{\R^{3(n-2)}}|h_j|^2$ vanishes. We assume on the contrary that $H>0$. Since $\hat\Gamma_n$ has a finite cost, $w(x-y)\rho(x)\rho(y)$ is then integrable on $B\times B$.

Let $\psi\in C^\ii_c(B,\R)$ satisfy $\int_B\psi\rho=0$ and put
$$\Phi(X):=\sum_{1\leq i<k\leq n}\psi(x_i)\psi(x_k),\qquad f_t(X):=\sqrt{1+t\Phi(X)}.$$
Choose $t>0$ with $t\norm{\Phi}_{L^\ii}<1/2$, so that $f_t$ is real, symmetric, bounded and Lipschitz. Write $\bP_n:=\bP_{\hat\Gamma_n}$. As a function of $x_i\in B$, $\bP_n$ is proportional to $\rho(x_i)$, hence
\begin{equation}
\int_B\psi(x_i)\,\bP_n(X)\,\rd x_i=0\qquad\text{for almost all $(x_l)_{l\neq i}$.}
\label{eq:exc_zero}
\end{equation}
The classical probability of $f_t\hat\Gamma_n f_t$ is $(1+t\Phi)\bP_n$. In each summand of $\Phi$, at least one of the two variables $x_i,x_k$ is integrated out when computing the trace or the density. Hence~\eqref{eq:exc_zero} shows that both are preserved.

By \cref{prop:str_face}, $\hat\Gamma_n$ minimizes $F^\hbar(\rho_n)$. Applying \cref{thm:fer_multipliers} to this state gives
$$\cE_\hbar(f_t\hat\Gamma_n f_t)-\cE_\hbar(\hat\Gamma_n)
=\hbar^2\int_{\R^{3n}}|\grad f_t|^2\,\rd\bP_n.$$
We expand the left side by the product rule and cancel the term on the right. Since $f_t^2=1+t\Phi$, division by $t$ gives
$$0=\hbar^2\bigg(\sum_{j\geq1}\mu_j\int_{\R^{3n}}\Phi\,|\grad\Psi_j|^2
+\frac12\int_{\R^{3n}}\grad\Phi\cdot\grad\bP_n\bigg)+\int_{\R^{3n}} c_n\Phi\,\rd\bP_n.$$
Both terms in parentheses vanish. Indeed, consider the summand $\psi(x_1)\psi(x_2)$ of $\Phi$ and the gradient with respect to $x_l$. If $l\neq2$, by~\eqref{eq:exc_product} the dependence on $x_2$ in both integrands is through the factor $\psi(x_2)\rho(x_2)$, whose integral is zero. If $l=2$ we argue in the same way with $x_1$.

In the interaction term, the integral of $\psi(x_1)\psi(x_2)w(x_l-x_m)\bP_n$ vanishes by~\eqref{eq:exc_zero} unless $\{l,m\}=\{1,2\}$. Thus by symmetry and~\eqref{eq:exc_product},
$$0=\int_{\R^{3n}} c_n\Phi\,\rd\bP_n=n(n-1)\,H\,D_w(\psi\rho).$$
Since $H>0$, we obtain $D_w(\psi\rho)=0$ for every such $\psi$ and, by polarization, $D_w(\psi\rho,\tilde\psi\rho)=0$ for all $\psi,\tilde\psi\in C^\ii_c(B,\R)$ with $\int_B\psi\rho=\int_B\tilde\psi\rho=0$. Fix $\eta\in C^\ii_c(B,\R)$ with $\int_B\eta\rho=1$. Applying this identity to $f-\eta\int_Bf\rho$ and $g-\eta\int_Bg\rho$ for arbitrary $f,g\in C^\ii_c(B,\R)$ and using $\rho>0$ on $B$, we find
$$w(x-y)=(w*(\eta\rho))(x)+(w*(\eta\rho))(y)-2D_w(\eta\rho)$$
for almost all $(x,y)\in B\times B$. Hence $\partial_{x_a}\partial_{y_b}\big(w(x-y)\big)=0$ in the sense of distributions on $B\times B$ for all $a,b$. This means that $D^2w=0$ on the connected open set $B-B$. There $w$ is affine, and it is constant because it is even. This contradicts the assumption on $w$. We have shown that $\bP_n(x_1,x_2\in B)=\rho(B)^2H=0$ for every $n\geq2$ in the support, so that $n_B\leq1$ almost surely and $\rho(B)=\mathbb E_{\bGamma^*}[n_B]\leq1$.
\end{proof}

\begin{proof}[Proof of \cref{thm:exc_exclusion}]
With $q$ spin states, each component of $\Upsilon(x)$ belongs to $\C^q\otimes\gh^{\otimes(n-1)}$ and~\eqref{eq:exc_Upsilon} of \cref{prop:exc_theta} still holds. Let $\bar\Upsilon:=\rho(B)^{-1}\int_B\rho\,\Upsilon$. Applying the weighted Poincar\'e inequality componentwise in~\eqref{eq:exc_Upsilon} gives
$$\int_B\Theta_{\bGamma}\geq\gamma_B(\rho)\int_B\rho\,\|\Upsilon-\bar\Upsilon\|^2
=\gamma_B(\rho)\big(\rho(B)-\rho(B)\|\bar\Upsilon\|^2\big).$$
By definition of $\Upsilon$, $\rho(B)\|\bar\Upsilon\|^2=\tr(\bGamma\cN_u)$, where $\cN_u$ counts particles in the spatial orbital $u=\1_B\sqrt{\rho/\rho(B)}$ with any of the $q$ spins. Since $u$ is supported in $B$, $\cN_u$ commutes with $n_B$ and is bounded by $n_B$. The Pauli principle gives $\cN_u\leq q$, hence $n_B-\cN_u\geq(n_B-q)_+$. Taking expectations and applying Jensen's inequality proves~\eqref{eq:exc_exclusion}.
\end{proof}

We turn to \cref{thm:exc_linear}. So far we have used one-particle transfers (\cref{thm:transfer,thm:transfer_fermions}, \cref{lem:exc_transfer}) and the multiplication by symmetric functions (\cref{thm:fer_multipliers}). The proof of \cref{thm:exc_linear} is instead based on unitary perturbations which change the nodes of the wave functions. They lead to the Euler-Lagrange equations of \cref{lem:exc_swaps}, which are derived in Appendix~\ref{sec:swaps}. As there, we denote by $(x,X')$ and $(y,Y')$ the variables of two components of $\bGamma^*$, and a sum over $z\in X'$ is a sum over the $n-1$ positions in $X'$.

\begin{proof}[Proof of \cref{thm:exc_linear}]
We fix $\psi,\chi$ as in \cref{rmk:exc_constant} and prove the bound with the constant $c_B$ given there. Since rescaling $\psi$ leaves $c_B$ unchanged, we can assume that $\norm{\psi}_{L^\ii}=1$. Let $\gamma_B:=\gamma_B(\rho)>0$, $\cD:=2D_w(\psi\rho)\neq0$, $c_\chi:=\int_B\chi\rho\leq\rho(B)$ and
$$\vartheta:=\int_B\Theta_{\bGamma^*},\qquad\cP:=\iint_{B\times B}\rho^{(2)}(x,y)\,\rd x\,\rd y.$$
We choose $\alpha$ in \cref{lem:exc_swaps} so that the interaction term is a non-zero multiple of $\cP$ up to an error of order $\sqrt{\cP\,\vartheta}$. The gradient term is at most of the same order.

\medskip

\noindent\textbf{Step 1. (Consequences of the Poincar\'e inequality)} For a family of functions $f=(f_{n,j})_{n,j\geq1}$ of $x\in B$ and $X'\in(\R^3)^{n-1}$, we write
$$\langle f\rangle_B:=\sum_{n,j\geq1}n\mu_{n,j}\int_B\int_{\R^{3(n-1)}}f_{n,j}(x,X')\,\rd X'\,\rd x.$$
We denote by $\Psi$ the family of the $\Psi_{n,j}$'s and by $n_B':=\sum_{z\in X'}\1_B(z)\leq N-1$ the number of the other particles in $B$. Then
$$\langle|\Psi|^2\rangle_B=\rho(B),\qquad\langle n_B'\,|\Psi|^2\rangle_B=\cP\leq(N-1)\,\rho(B).$$
For a function $f$ on $B$ let
$$\grad^\rho f:=\sqrt\rho\,\grad\frac{f}{\sqrt\rho}=\grad f-\frac{\grad\rho}{2\rho}f,\qquad Qf:=f-\frac{\sqrt\rho}{\rho(B)}\int_B\sqrt\rho\,f,$$
where $Q$ is the orthogonal projection onto the complement of $\sqrt\rho$ in $L^2(B)$. By the definition of the spectral gap for $f/\sqrt\rho$,
\begin{equation}
\int_B|Qf|^2\leq\frac1{\gamma_B}\int_B|\grad^\rho f|^2.
\label{eq:exc_lin_gap}
\end{equation}
An index indicates the variable on which $\grad^\rho$ and $Q$ act. The components of $\sqrt\rho\,\grad\Upsilon$ are the functions $\sqrt{n\mu_{n,j}}\,\grad^\rho_x\Psi_{n,j}$. By~\eqref{eq:exc_Upsilon} of \cref{prop:exc_theta} we thus have $\langle|\grad^\rho_x\Psi|^2\rangle_B=\vartheta$. By the symmetry or anti-symmetry of the wave functions, we can exchange the roles of $x$ and of $z\in X'$, which gives
\begin{equation}
\Big\langle\sum_{z\in X'}\1_B(z)|\grad^\rho_z\Psi|^2\Big\rangle_B=\langle n_B'\,|\grad^\rho_x\Psi|^2\rangle_B\leq(N-1)\,\vartheta.
\label{eq:exc_lin_others}
\end{equation}
By~\eqref{eq:exc_lin_gap} and since $Q$ is an orthogonal projection,
\begin{equation}
\begin{gathered}
A:=\langle|Q_x\Psi|^2\rangle_B\leq\min\left\{\rho(B),\frac{\vartheta}{\gamma_B}\right\},\\
\Big\langle\sum_{z\in X'}\1_B(z)|Q_z\Psi|^2\Big\rangle_B=\langle n_B'\,|Q_x\Psi|^2\rangle_B\leq(N-1)A.
\end{gathered}
\label{eq:exc_lin_Q}
\end{equation}

\medskip

\noindent\textbf{Step 2. (The gradient term)} We apply~\eqref{eq:exc_swaps} of \cref{lem:exc_swaps} to all $n,m\geq1$ in ${\rm Supp}(\bGamma^*)$ with
$$\alpha:=\xi(x,y)\sum_{z\in X'}\psi(z),\qquad \xi(x,y):=\psi(x)\chi(y)-\chi(x)\psi(y),$$
which vanishes unless $x,y\in B$. We multiply by $nm$ and sum over $n$ and $m$. As before, we write
$$\langle f\rangle_{B\times B}:=\sum_{n,m\geq1}nm\sum_{j,k\geq1}\mu_{n,j}\mu_{m,k}\iint_{B\times B}\iint_{\R^{3(n-1)}\times\R^{3(m-1)}}f\,\rd X'\,\rd Y'\,\rd x\,\rd y$$
for functions $f$ of $(x,X')$ and $(y,Y')$ which can depend on $n,m,j,k$. With $u=u_{jk}$ and $\tilde u=\tilde u_{jk}$ as in \cref{lem:exc_swaps}, we obtain
\begin{equation}
\begin{gathered}
L+\hbar^2R=0,\qquad L:=\big\langle \alpha\,\Re(\overline{\tilde u}u)\,\delta w\big\rangle_{B\times B},\\
R:=\big\langle\grad \alpha\cdot\Re(\overline{\tilde u}\grad u-\overline u\grad\tilde u)\big\rangle_{B\times B}.
\end{gathered}
\label{eq:exc_lin_LR}
\end{equation}
In $R$ we can replace $\grad$ by $\grad^\rho$ for each particle in $B$. Indeed, the additional terms cancel since $\Re(\overline{\tilde u}u)=\Re(\overline u\tilde u)$. For the derivatives with respect to $x$ we use that
$$|\grad_x\xi|\leq\norm{\grad\psi}_{L^\ii}+\norm{\grad\chi}_{L^\ii},\qquad\Big|\sum_{z\in X'}\psi(z)\Big|^2\leq(n_B')^2\leq(N-1)\,n_B'.$$
Since $u$ and $\tilde u$ are products of two wave functions, the Cauchy-Schwarz inequality and Step~1 give
\begin{align*}
&\big\langle|\grad_x\alpha|\,|\tilde u|\,|\grad^\rho_xu|\big\rangle_{B\times B}\\
&\qquad\leq\big(\norm{\grad\psi}_{L^\ii}+\norm{\grad\chi}_{L^\ii}\big)\,\sqrt{N-1}\,\langle n_B'\,|\tilde u|^2\rangle_{B\times B}^{\frac12}\langle|\grad^\rho_xu|^2\rangle_{B\times B}^{\frac12}\\
&\qquad=\big(\norm{\grad\psi}_{L^\ii}+\norm{\grad\chi}_{L^\ii}\big)\,\sqrt{N-1}\,\rho(B)\sqrt{\cP\,\vartheta}.
\end{align*}
The same bound holds with $u$ and $\tilde u$ exchanged, and for the derivatives with respect to $y$. For $z\in X'$ we have $\grad_z\alpha=\xi\,\grad\psi(z)$ with $|\xi|\leq2$. By~\eqref{eq:exc_lin_others} we find similarly
$$\Big\langle\sum_{z\in X'}|\grad_z\alpha|\,|\tilde u|\,|\grad^\rho_zu|\Big\rangle_{B\times B}\leq2\norm{\grad\psi}_{L^\ii}\,\rho(B)\sqrt{(N-1)\,\cP\,\vartheta},$$
and the same with $u$ and $\tilde u$ exchanged. Finally, $\alpha$ does not depend on $Y'$. Adding these six terms, we obtain
\begin{equation}
|R|\leq4\,\rho(B)\sqrt{N-1}\,\big(2\norm{\grad\psi}_{L^\ii}+\norm{\grad\chi}_{L^\ii}\big)\sqrt{\cP\,\vartheta}.
\label{eq:exc_lin_R}
\end{equation}

\medskip

\noindent\textbf{Step 3. (The small interaction terms)} We turn to $L$. After exchanging the names of $x$ and $y$, the terms of $\delta w$ with $w(y-z)$ give the same contribution as those with $w(x-z)$, since $\xi$ is anti-symmetric and $\Re(\overline{\tilde u}u)$ is symmetric. Hence
$$L=2\,\bigg\langle\xi(x,y)\Re(\overline{\tilde u}u)\sum_{z'\in X'}\psi(z')\bigg(\sum_{z\in X'}w(x-z)-\sum_{z\in Y'}w(x-z)\bigg)\bigg\rangle_{B\times B}.$$
We separate the terms with $z=z'$ from those with $z\neq z'$ in the sum over $z\in X'$, and write $L=L_1+L_2-L_3$ with
\begin{align*}
L_1&:=2\,\bigg\langle\xi(x,y)\Re(\overline{\tilde u}u)\sum_{z\in X'}\psi(z)\,w(x-z)\bigg\rangle_{B\times B},\\
L_2&:=2\,\bigg\langle\xi(x,y)\Re(\overline{\tilde u}u)\sum_{\substack{z,z'\in X'\\ z\neq z'}}\psi(z')\,w(x-z)\bigg\rangle_{B\times B},\\
L_3&:=2\,\bigg\langle\xi(x,y)\Re(\overline{\tilde u}u)\sum_{z'\in X'}\sum_{z\in Y'}\psi(z')\,w(x-z)\bigg\rangle_{B\times B}.
\end{align*}
In this step we show that $L_2$ and $L_3$ are bounded by a multiple of
$$\eps:=\omega_\rho\sqrt{\rho(B)}\,\sqrt{\frac{(N-1)\,\cP\,\vartheta}{\gamma_B}}.$$
We use three simple bounds, where $\norm{\cdot}$ is the norm of $L^2(B)$. First, by the Cauchy-Schwarz inequality,
\begin{equation}
\sum_{m,k\geq1}m\mu_{m,k}\int_{\R^{3(m-1)}}\big|\Psi_{m,k}(x,Y')\,\Psi_{m,k}(y,Y')\big|\,\rd Y'\leq\sqrt{\rho(x)\rho(y)}.
\label{eq:exc_lin_gamma}
\end{equation}
Second, for all $z\in\R^3$ and $f,g\in L^2(B)$, the Cauchy-Schwarz inequalities in $x$ and in $y$ give
\begin{equation}
\iint_{B\times B}\sqrt{\rho(x)\rho(y)}\,w(x-z)\,|f(x)|\,|g(y)|\,\rd x\,\rd y\leq\omega_\rho\sqrt{\rho(B)}\,\norm{f}\norm{g}.
\label{eq:exc_lin_w}
\end{equation}
In particular, all the integrals in $L$ converge absolutely. Third, since $\int_B\psi\rho=0$, we have $\int_B\psi\,\overline{(f-Qf)}(g-Qg)=0$ and therefore
\begin{equation}
\bigg|\int_B\psi\,\overline f\,g\bigg|\leq\norm{Qf}\norm{g}+\norm{f}\norm{Qg}.
\label{eq:exc_lin_psi}
\end{equation}

In $L_2$ the function $\psi(z')$ is integrated against $\overline{\Psi_{n,j}(y,X')}\,\Psi_{n,j}(x,X')$ only. We use~\eqref{eq:exc_lin_gamma} for the integral over $Y'$, \eqref{eq:exc_lin_psi} for the integral over $z'$, \eqref{eq:exc_lin_w} for the integrals over $x$ and $y$, and the Cauchy-Schwarz inequality for the remaining integrals and sums. There are at most $N-2$ particles $z\in X'$ with $z\neq z'$. With $|\xi|\leq2$ and~\eqref{eq:exc_lin_Q} we obtain
$$|L_2|\leq8\,\omega_\rho\sqrt{\rho(B)}\,(N-2)\,\Big\langle\sum_{z'\in X'}\1_B(z')|Q_{z'}\Psi|^2\Big\rangle_B^{\frac12}\langle n_B'\,|\Psi|^2\rangle_B^{\frac12}\leq8(N-2)\,\eps.$$

In $L_3$ we first integrate over $X'$. By~\eqref{eq:exc_lin_psi} and the Cauchy-Schwarz inequality,
\begin{multline*}
\bigg|\sum_{n,j\geq1}n\mu_{n,j}\int_{\R^{3(n-1)}}\sum_{z'\in X'}\psi(z')\,\overline{\Psi_{n,j}(y,X')}\,\Psi_{n,j}(x,X')\,\rd X'\bigg|\\
\leq q(y)g(x)+g(y)q(x)
\end{multline*}
for $x,y\in B$, where
\begin{align*}
g(x)^2&:=\sum_{n,j\geq1}n\mu_{n,j}\int_{\R^{3(n-1)}}n_B'\,|\Psi_{n,j}(x,X')|^2\,\rd X',\\
q(x)^2&:=\sum_{n,j\geq1}n\mu_{n,j}\int_{\R^{3(n-1)}}\sum_{z'\in X'}\1_B(z')\,|Q_{z'}\Psi_{n,j}(x,X')|^2\,\rd X'.
\end{align*}
For each of the at most $N-1$ particles $z\in Y'$ we then apply~\eqref{eq:exc_lin_w} to the functions $g\,|\Psi_{m,k}(\cdot,Y')|/\sqrt\rho$ and $q\,|\Psi_{m,k}(\cdot,Y')|/\sqrt\rho$. After summation over $m$ and $k$ and integration over $Y'$, their squared norms become $\int_Bg^2=\cP$ and ${\int_Bq^2\leq(N-1)\,\vartheta/\gamma_B}$. Hence $|L_3|\leq8(N-1)\,\eps$.

\medskip

\noindent\textbf{Step 4. (The main term)} In $L_1$ the same particle $z\in X'$ appears in $\psi(z)$ and in $w(x-z)$. By symmetry we can take $z=x_2$ and multiply by $n-1$. We write $X''=(x_3,...,x_n)$ and $F(x,z):=\Psi_{n,j}(x,z,X'')$, which is in ${L^2(B\times B)}$ for almost every $X''$. The sum over $m,k$ and the integral over $Y'$ give the factor $\sqrt{\rho(x)\rho(y)}\,\pscal{\Upsilon(x),\Upsilon(y)}$. Hence $L_1$ is obtained from $\Re\mathcal M(F,F)$ by summing over $n,j$ with the weights $n(n-1)\mu_{n,j}$ and integrating over $X''$, where $\mathcal M$ is the sesquilinear form
\begin{multline*}
\mathcal M(F,G):=2\iint_{B\times B}\xi(x,y)\sqrt{\rho(x)\rho(y)}\,\pscal{\Upsilon(x),\Upsilon(y)}\\
\times\int_B\psi(z)\,w(x-z)\,\overline{F(y,z)}\,G(x,z)\,\rd z\,\rd x\,\rd y.
\end{multline*}
By~\eqref{eq:exc_lin_w} and since $\norm{\Upsilon}=1$, we have $|\mathcal M(F,G)|\leq4\,\omega_\rho\sqrt{\rho(B)}\,\norm{F}\norm{G}$ with the norms of $L^2(B\times B)$.

Let $F_0$ be the orthogonal projection of $F$ onto the function $\sqrt{\rho(x)\rho(z)}$. We have $F-F_0=Q_xF+(1-Q_x)Q_zF$ and the two terms are orthogonal, hence $\norm{F-F_0}^2\leq\norm{Q_xF}^2+\norm{Q_zF}^2$. Let $\cP_0$ and $\cP_1$ be the results of the same summation and integration for $\norm{F_0}^2$ and $\norm{F-F_0}^2$. For $\norm{F}^2$ we obtain $\cP$. By~\eqref{eq:exc_lin_Q} we thus have
\begin{equation}
\cP_0+\cP_1=\cP\leq(N-1)\,\rho(B),\qquad\cP_1\leq2(N-1)A.
\label{eq:exc_lin_F}
\end{equation}
Let $L_1^0$ denote $L_1$ with $F_0$ in place of $F$. Expanding $\mathcal M(F,F)-\mathcal M(F_0,F_0)=\mathcal M(F-F_0,F)+\mathcal M(F_0,F-F_0)$ and using Cauchy-Schwarz gives
$$|L_1-L_1^0|\leq8\,\omega_\rho\sqrt{\rho(B)}\,\sqrt{\cP\,\cP_1}\leq8\sqrt2\,\eps.$$

It remains to compute $\mathcal M(F_0,F_0)$. We have $F_0=\kappa\sqrt{\rho(x)\rho(z)}$ with $|\kappa|\,\rho(B)=\norm{F_0}$. Since $\norm{\Upsilon}=1$ we can write $\Re\pscal{\Upsilon(x),\Upsilon(y)}=1-\frac12\norm{\Upsilon(x)-\Upsilon(y)}^2$, which gives
\begin{multline*}
\Re\mathcal M(F_0,F_0)=2|\kappa|^2\iint_{B\times B}\xi(x,y)\rho(x)\rho(y)\,\big(w\ast(\psi\rho)\big)(x)\\
\times\Big(1-\frac12\norm{\Upsilon(x)-\Upsilon(y)}^2\Big)\rd x\,\rd y.
\end{multline*}
The first term gives $2|\kappa|^2c_\chi\cD$ since $\int_B\xi(x,y)\rho(y)\,\rd y=c_\chi\psi(x)$. For the second we use $|w\ast(\psi\rho)|\leq\omega_\rho\sqrt{\rho(B)}$ and
$$\iint_{B\times B}\rho(x)\rho(y)\norm{\Upsilon(x)-\Upsilon(y)}^2\rd x\,\rd y=2\rho(B)A.$$
Summing with $|\kappa|^2=\norm{F_0}^2/\rho(B)^2$ and using $c_\chi\leq\rho(B)$ and $|\cD|\leq\omega_\rho\,\rho(B)^{3/2}$, we obtain
\begin{align*}
\bigg|L_1^0-\frac{2c_\chi\cD}{\rho(B)^2}\,\cP\bigg|
&\leq\omega_\rho\sqrt{\rho(B)}\left(2\cP_1+4\frac{A}{\rho(B)}\cP_0\right)\\
&\leq\omega_\rho\sqrt{\rho(B)}\min\left\{4\cP,8(N-1)A\right\}
\leq4\sqrt2\,\eps .
\end{align*}
The two bounds follow from~\eqref{eq:exc_lin_F} and $A\leq\rho(B)$. In the last step we took their geometric mean and used $A\leq\vartheta/\gamma_B$.

\medskip

\noindent\textbf{Step 5. (Conclusion)} Collecting the errors of Steps~3 and~4, we obtain
$$\bigg|L-\frac{2c_\chi\cD}{\rho(B)^2}\,\cP\bigg|\leq\Big(8(N-2)+8(N-1)+12\sqrt2\Big)\eps\leq25(N-1)\,\eps.$$
Since $|L|=\hbar^2|R|$ by~\eqref{eq:exc_lin_LR}, the bound~\eqref{eq:exc_lin_R} and the definition of $\eps$ give
$$\frac{2c_\chi|\cD|}{\rho(B)^2}\,\cP\leq C_{\psi,\chi}\,\sqrt{\cP\,\vartheta}.$$
For $\cP>0$ we square and divide by $\cP$. Since $\cD=2D_w(\psi\rho)$, this gives $\vartheta\geq c_B\,\cP$ as claimed. For $\cP=0$ the bound is immediate.
\end{proof}


\appendix
\section{Necessity of the quantum correction}\label{sec:proof_necessity}

In this appendix $c,C,C_1,C_2$ denote positive numerical constants independent of the statistics. The value of $c$ and $C$ can change from line to line. We start with a one-dimensional inequality.

Let $\eta\in(0,1/4]$. We introduce a probability density $f_\eta$ on $[\eta^2,1]$ which has a mass of order one at distances of order one, a mass of order $\eta$ at distances of order $\eta^2$, and which is not too small in between. We choose once and for all some smooth functions
\begin{itemize}
\item $G:[1,\ii)\to[0,\ii)$ with $G(s)=s-1$ on $[1,\frac54]$, $G>0$ on $(1,\ii)$ and $G(s)=1/s$ for $s\geq2$,
\item $\zeta:[1,\ii)\to[0,1]$ with $\zeta=0$ on $[1,\frac54]$ and $\zeta=1$ on $[2,\ii)$,
\item $\xi_1:[0,1]\to[0,1]$ with $\xi_1=1$ on $[0,\frac12]$ and $\xi_1=0$ on $[\frac34,1]$,
\item $\xi_2:[0,1]\to[0,1]$ with $\xi_2=1$ on $[0,\frac34]$, $\xi_2>0$ on $[0,1)$ and $\xi_2(r)=1-r$ on $[\frac78,1]$,
\end{itemize}
and let
$$g(r):=\eta^{-1/2}\,G(r/\eta^2)\,\xi_1(r)+\zeta(r/\eta^2)\,\xi_2(r),\qquad f_\eta:=\frac{g^2}{\int_{\eta^2}^1g^2}.$$
The function $g$ is smooth, positive in $(\eta^2,1)$, vanishes at the two end points and is affine near each of them. In particular $g''/g$ is bounded. Since $G(s)\leq C/s$ and since $\int_{\eta^2}^1g^2$ is bounded from above and from below, we have
\begin{equation}
f_\eta(r)\leq C\big(1+\eta^3r^{-2}\big),\qquad \int_{\eta^2}^1\frac{f_\eta(r)}r\,\rd r\leq\frac C\eta.
\label{eq:nec_upper}
\end{equation}
Moreover
\begin{equation}
f_\eta\geq c\ \text{ on }[2\eta^2,\tfrac34],\qquad f_\eta\geq \frac c\eta\ \text{ on }[2\eta^2,3\eta^2],
\label{eq:nec_lower}
\end{equation}
and $f_\eta(r)$ is comparable to $\eta^{-5}(r-\eta^2)^2$ on $[\eta^2,2\eta^2]$ and to $(1-r)^2$ on $[\frac34,1]$.

\begin{lemma}\label{lem:nec_1D}
Let $u$ be a locally absolutely continuous function on $(\eta^2,1)$ and let $X:=\int_{\eta^2}^1f_\eta|u'|^2$. Then
\begin{align}
\int_{\eta^2}^1f_\eta(r)|u(r)|^2\,\rd r&\leq C_1\left(X+\eta\int_{\eta^2}^1\frac{f_\eta(r)}{r}|u(r)|^2\,\rd r\right),\label{eq:nec_1D_a}\\
\int_{\eta^2}^1\frac{f_\eta(r)}r|u(r)|^2\,\rd r&\leq \frac {C_1}\eta\left(X+\int_{\eta^2}^1f_\eta(r)|u(r)|^2\,\rd r\right).\label{eq:nec_1D_b}
\end{align}
\end{lemma}

\begin{proof}
By~\eqref{eq:nec_lower} and the Cauchy-Schwarz inequality, $|u(r)-u(r_*)|^2\leq CX$ for all $r,r_*\in[2\eta^2,\frac34]$. For $r\in(\eta^2,2\eta^2)$ we have
$$f_\eta(r)|u(r)-u(2\eta^2)|^2\leq X\,f_\eta(r)\int_r^{2\eta^2}\frac{\rd s}{f_\eta(s)}\leq CX(r-\eta^2)$$
and, similarly, $f_\eta(r)|u(r)-u(\frac34)|^2\leq CX$ for $r\in(\frac34,1)$. Using $\int_{\eta^2}^1f_\eta=1$ and~\eqref{eq:nec_upper} we obtain, for every $r_*\in[2\eta^2,\frac34]$,
$$\int_{\eta^2}^1f_\eta|u-u(r_*)|^2\leq CX,\qquad \int_{\eta^2}^1\frac {f_\eta(r)}r|u(r)-u(r_*)|^2\,\rd r\leq \frac C\eta X .$$
For~\eqref{eq:nec_1D_a} we choose $r_*\in I:=[2\eta^2,3\eta^2]$ such that $|u(r_*)|^2\leq\eta^{-2}\int_I|u|^2$. On $I$ we have $f_\eta(r)/r\geq c\,\eta^{-3}$, hence $|u(r_*)|^2\leq C\eta\int_{\eta^2}^1f_\eta(r)|u(r)|^2r^{-1}\rd r$. For~\eqref{eq:nec_1D_b} we choose $r_*\in[\frac14,\frac34]$ such that $|u(r_*)|^2\leq2\int_{1/4}^{3/4}|u|^2\leq C\int_{\eta^2}^1f_\eta|u|^2$ and use~\eqref{eq:nec_upper} again.
\end{proof}

\begin{proof}[Proof of \cref{thm:necessity}]
We first remark that it is enough to prove the theorem, for each $N_0$, for one value of $\hbar$ depending on $N_0$. Indeed, if $\bGamma^\kappa$ is the dilation of $\bGamma$ with density $\kappa^3\rho_{\bGamma}(\kappa\,\cdot)$, then $\cE_\hbar(\bGamma^\kappa)=\kappa\,\cE_{\sqrt\kappa\hbar}(\bGamma)$. The minimizers for $\hbar$ are thus dilations of minimizers for $\sqrt\kappa\,\hbar$, and the quantity $\hbar^2D(\rho_N,\rho_1)$ is the same for both.

\medskip

\noindent\textbf{Step 1. (The domains)} Let $L:=2N_0$. There are $L$ open geodesic balls $S_1,...,S_L$ of the same radius $\theta\leq\pi/4$ in $\bS^2$, with disjoint closures and with area $|S_i|\geq c/L$. Let $Y_i>0$ be the first Dirichlet eigenfunction of the Laplace-Beltrami operator $\lapl_{S_i}$ on $S_i$, normalized in $L^2(S_i)$, and let $\beta_\theta$ be the corresponding eigenvalue of $-\lapl_{S_i}$. Then
\begin{equation}
Y_i^2\leq C|S_i|^{-1}\leq CL,
\label{eq:nec_Y}
\end{equation}
since $\beta_\theta\leq C\theta^{-2}$ and $\|Y_i\|_{L^\ii}\leq e^{\beta_\theta s}\|e^{s\lapl_{S_i}}\|_{L^2\to L^\ii}\leq C\theta^{-1}$ for $s=\theta^2$. For $1\leq i\leq L$ we set
$$\Omega_i:=\big\{r\omega\ :\ \eta^2<r<1,\ \omega\in S_i\big\},\qquad \phi_i(r\omega):=r^{-1}\sqrt{f_\eta(r)}\,Y_i(\omega).$$
Then $\phi_i\in H^1_0(\Omega_i)$, $\int_{\Omega_i} \phi_i^2=1$, and
$$V_i:=\frac{\lapl \phi_i}{\phi_i}=\frac{g''}{g}-\frac{\beta_\theta}{r^2}$$
is bounded on $\Omega_i$. We also let $\Omega_0:=B_\delta(0)$ with $0<\delta\leq\eta^2/2$, denote by $\phi_0$ its first normalized Dirichlet eigenfunction and set $V_0:=\lapl \phi_0/\phi_0$, which is a constant. The sets $\Omega_0,...,\Omega_L$ are Lipschitz with disjoint closures (see \cref{fig:construction}). Let $\Omega$ be their union. The functions of $H^1(\R^3)$ vanishing almost everywhere outside $\Omega$ form the space $\bigoplus_iH^1_0(\Omega_i)$. For $u\in H^1_0(\Omega_i)$ we have
\begin{equation}
\cD_i[u]:=\int_{\Omega_i}\big(|\grad u|^2+V_i|u|^2\big)\geq\int_{\Omega_i}\phi_i^2\,\big|\grad(u/\phi_i)\big|^2\geq0,\qquad \cD_i[\phi_i]=0.
\label{eq:nec_substitution}
\end{equation}
There is equality for $u\in C^\ii_c(\Omega_i)$ and the inequality follows by density and Fatou's lemma. For $i\geq1$ we bound $|\grad(u/\phi_i)|$ from below by the radial derivative and apply \cref{lem:nec_1D} on almost every ray. This gives
\begin{align}
\int_{\Omega_i}|u|^2&\leq C_1\bigg(\cD_i[u]+\eta\int_{\Omega_i}\frac{|u(x)|^2}{|x|}\,\rd x\bigg),\label{eq:nec_cone_a}\\
\int_{\Omega_i}\frac{|u(x)|^2}{|x|}\,\rd x&\leq\frac{C_1}\eta\bigg(\cD_i[u]+\int_{\Omega_i}|u|^2\bigg).\label{eq:nec_cone_b}
\end{align}

\medskip

\noindent\textbf{Step 2. (Mutual interaction of the $\phi_i$'s)} We claim that there is a constant $C_2$, independent of $\eta$, such that
\begin{equation}
2\sum_{1\leq i\neq j\leq L}D(\phi_i^2,\phi_j^2)\leq C_2L^2 .
\label{eq:nec_mutual}
\end{equation}
By~\eqref{eq:nec_Y} and the disjointness of the $S_i$, we have $\sum_{i\geq1}\phi_i(r\omega)^2\leq CL\,r^{-2}f_\eta(r)$. Newton's theorem gives
$$\iint_{\bS^2\times\bS^2}\frac{\rd\omega\,\rd\omega'}{|r\omega-s\omega'|}=\frac{(4\pi)^2}{\max(r,s)}.$$
Thus the left side of~\eqref{eq:nec_mutual} is at most
$$CL^2\int_{\eta^2}^1\frac{f_\eta(r)}{r}\bigg(\int_{\eta^2}^r f_\eta(s)\,\rd s\bigg)\rd r
\leq CL^2\int_{\eta^2}^1f_\eta(r)\Big(1+\frac\eta r\Big)\,\rd r\leq CL^2,$$
where we used~\eqref{eq:nec_upper} twice.

\medskip

\noindent\textbf{Step 3. (Energies)} We may assume $C_1,C_2\geq1$. We set
\begin{equation}
\mu:=C_2L,\qquad \hbar^2:=2C_1C_2L,\qquad \eta:=\frac1{4C_1C_2L}\leq\frac14,
\label{eq:nec_param}
\end{equation}
so that $\hbar^2=1/(2\eta)=2C_1\mu$. For $n\geq1$ let $\cH_n$ be the space of the functions $\Psi\in\gh^n\cap H^1$ vanishing almost everywhere outside $\Omega^n$, and let
$$\cQ_n(\Psi):=\hbar^2\int_{\Omega^n}|\grad\Psi|^2+\int_{\Omega^n}\bigg(\sum_{j=1}^nv(x_j)+\sum_{1\leq j<k\leq n}\frac1{|x_j-x_k|}\bigg)|\Psi|^2,$$
$$v:=\hbar^2V_i-\mu\ \text{ on }\Omega_i\text{ for } i\geq1,\qquad v:=\hbar^2V_0-\mu_0\ \text{ on }\Omega_0,$$
where $\mu_0$ and then $\delta$ are fixed below. Let $E_n$ be the infimum of $\cQ_n$ over the normalized functions in $\cH_n$ and let $E_0:=0$ for the vacuum. Since the $\Omega_i$ are at a positive distance from each other, $\cQ_n(\Psi)$ is the sum of its values on the components $\Psi_\nu$ of $\Psi$ with prescribed numbers $\nu=(n_0,...,n_L)$ of particles in $\Omega_0,...,\Omega_L$. We denote by $E(\nu)$ the corresponding infimum, so that $E_n=\min_{|\nu|=n}E(\nu)$.

\smallskip

\emph{Configurations with $n_0=0$}. Let $E_n'$ be the minimum of $E(\nu)$ over $|\nu|=n$ with $n_0=0$. It depends neither on $\mu_0$ nor on $\delta$. We consider the (anti-)symmetrization of $\phi_1\otimes\cdots\otimes \phi_L$. There is no exchange term because the supports are disjoint. By~\eqref{eq:nec_substitution} and~\eqref{eq:nec_mutual} we find
$$E'_L\leq-L\mu+2\sum_{1\leq i<j\leq L}D(\phi_i^2,\phi_j^2)\leq-\frac{C_2L^2}2 .$$
On the other hand all the particles are in the unit ball, hence $E'_n\geq-n\mu+n(n-1)/4$. Thus $E'_n\to+\ii$ and $\min_nE'_n$ is attained at some $n=N$ by some $\Psi_N$, because $\Omega$ is bounded. We fix
$$\mu_0:=-E'_N=-\min_{n\geq0}E'_n\geq\frac{C_2L^2}2 .$$
From $-N\mu\leq E'_N\leq-C_2L^2/2$ we get $N\geq L/2=N_0$. From $-N\mu+N(N-1)/4\leq E'_N<0$ we get $N\leq1+4\mu\leq CN_0$. We also note that $\mu_0>\mu$, since $L\geq4$. We can now choose $\delta$ such that
$$0<\delta\leq\frac{\eta^2}2\qquad\text{and}\qquad\frac1{2\delta}>\mu_0 .$$

\smallskip

\emph{Configurations with $n_0\geq1$}. Two particles in $\Omega_0$ repel each other by at least $1/(2\delta)$. A particle at $x\in\Omega_i$ with $i\geq1$ is repelled by the particles in $\Omega_0$ by at least $1/(|x|+\delta)\geq1/(2|x|)$. We drop the other interactions. By~\eqref{eq:nec_cone_a} and~\eqref{eq:nec_param} we have
$$\hbar^2\cD_i[u]+\frac12\int_{\Omega_i}\frac{|u(x)|^2}{|x|}\,\rd x=\frac{1}{2\eta}\bigg(\cD_i[u]+\eta\int_{\Omega_i}\frac{|u(x)|^2}{|x|}\,\rd x\bigg)\geq2\mu\int_{\Omega_i}|u|^2 .$$
Applying this in each variable we obtain, with $n=|\nu|$,
$$E(\nu)\geq-n_0\mu_0+\frac{n_0(n_0-1)}{4\delta}+(n-n_0)\mu.$$
For $n_0\geq2$ the second term is larger than $(n_0-1)\mu_0$. Hence $E(\nu)>-\mu_0$ unless $n_0=n=1$, in which case $E(\nu)=-\mu_0$ is attained by $\phi_0$.

\smallskip

\emph{Conclusion}. We have $E_n\geq-\mu_0$ for all $n\geq0$, with equality for $n=1$ and $n=N$, and $E_0=0>-\mu_0$. A ground state with $E_n=-\mu_0$ is supported in $\Omega_0$ for $n=1$, since the one-particle configurations with $n_0=0$ have an energy at least equal to $-\mu>-\mu_0$. For $n\geq2$ it has no particle in $\Omega_0$.

\medskip

\noindent\textbf{Step 4. (Proof of $(i)$ and $(ii)$)} Let $\hat\Gamma_1$ and $\hat\Gamma_N$ be the projections onto $\phi_0$ and $\Psi_N$, and let $\bGamma^t$ be the state with components $t\hat\Gamma_1$ and $(1-t)\hat\Gamma_N$. Its density is $\rho_t$ and its kinetic energy is finite, hence $\sqrt{\rho_t}\in H^1(\R^3)$ by \cref{lem:HO}. Let $\bGamma\in\SGC(\rho_t)$ have a finite cost. Since $\rho_t$ vanishes outside $\Omega$, the eigenfunctions of $\Gamma_n$ with a positive eigenvalue belong to $\cH_n$, so that by Step~3
$$\cE_\hbar(\bGamma)+\int_\Omega v\,\rho_t\geq\sum_{n\geq0}E_n\tr(\Gamma_n)\geq-\mu_0 .$$
There is equality for $\bGamma^t$. As $v$ is bounded on $\Omega$, the integral is finite and it is the same for all $\bGamma\in\SGC(\rho_t)$. Thus $\bGamma^t$ is a minimizer, which proves~$(i)$.

If $\bGamma^*$ is another minimizer, there is equality everywhere and all the eigenfunctions are ground states with $E_n=-\mu_0$. By Step~3, only $\Gamma^*_1$ has particles in $\Omega_0$, and it has no particle elsewhere. Therefore $\tr(\Gamma^*_1)=\int_{\Omega_0}\rho_t=t$. Conditionally on $n\neq1$, which has the probability $1-t$, the average of $n$ is $(\rho_t(\R^3)-t)/(1-t)=N$. Hence some $n\geq N$ belongs to the support, and the variance is at least that of a random variable equal to $1$ with probability $t$ and to $N$ with probability $1-t$, which is $t(1-t)(N-1)^2$. This proves~$(ii)$.

\medskip

\noindent\textbf{Step 5. (Proof of $(iii)$)} The density $\rho_1=\phi_0^2$ is supported in $B_\delta(0)$ and $\rho_N$ is supported in $\{|x|\geq\eta^2\}$ with $\eta^2\geq2\delta$. Thus $D(\rho_N,\rho_1)\leq\int_{\R^3}\rho_N(x)|x|^{-1}\rd x$. Let $T$ be the sum over the $N$ variables of the forms $\cD_i$ evaluated on $\Psi_N$. Since $E'_N<0$ and the interaction is non-negative we have $\hbar^2T\leq N\mu$, that is, $T\leq N/(2C_1)$ by~\eqref{eq:nec_param}. Then~\eqref{eq:nec_cone_b} gives
$$D(\rho_N,\rho_1)\leq\frac{C_1}{\eta}\,(T+N)\leq CN_0N\leq CN^2 .$$
With $\hbar^2\leq CN_0\leq CN$ we conclude that $\hbar\sqrt{(N+1)D(\rho_N,\rho_1)}\leq CN^2\leq 4C(N-1)^2$, since $N\geq2$.
\end{proof}

\begin{proof}[Proof of \cref{cor:necessity}]
For $(a)$ we take $K=1$ and $N\to\ii$ in \cref{thm:necessity}. For $(b)$ we take $t=1/2$, so that $\rho_t(\R^3)=(N+1)/2$ and $(N-1)^2/4=(\rho_t(\R^3)-1)^2$. For $(c)$ we take $N_0\geq \max(3,n_0)$ and $t=(N-2)/(N-1)$, so that $t+(1-t)N=2$.
\end{proof}

\section{Optimizers with an unbounded number of particles}\label{sec:unbounded}

For densities $\rho$ of bounded support, the one-particle interaction bound~\eqref{eq:diagonal_estimate} controls the number of particles whenever the cost is bounded below by a positive constant near the origin. We recall that $m(a)=\inf_{|x|\leq a}w(x)$.

\begin{proposition}[Costs which are positive close to the origin]\label{prop:unb_positive}
Under the assumptions of \cref{thm:support_asymp_doubling}$(i)$, let $C_{\rho,r}$ be as in~\eqref{eq:def_diag_constant}. Suppose that $\rho$ has a bounded support, which is covered by $J$ Borel sets of diameter at most $a$, for some $a>0$ with $m(a)>0$. Then, for bosons and fermions,
$$\supp(\bGamma^*)\subset\left[0\,,\,J\Big(1+\frac{C_{\rho,r}}{m(a)}\Big)\right].$$
\end{proposition}

\begin{proof}
We may assume that the sets $Q_1,...,Q_J$ which cover the support of $\rho$ are disjoint. Let $N\geq2$ be in the support of $\bGamma^*$. In the state $\hat\Gamma_N$ all the particles are almost surely in $\bigcup_jQ_j$. For any $0<\mu<m(a)$, the Cauchy-Schwarz inequality gives
$$\iint_{\R^3\times\R^3} w(x-y)\rho_N^{(2)}(x,y)\,\rd x\,\rd y\geq\mu\,\mathbb E_{\hat\Gamma_N}\bigg[\sum_{j=1}^Jn_{Q_j}(n_{Q_j}-1)\bigg]\geq\mu\Big(\frac{N^2}J-N\Big).$$
The left side is at most $NC_{\rho,r}$ by~\eqref{eq:diagonal_estimate}. Hence $N\leq J(1+C_{\rho,r}/\mu)$, and we let $\mu\uparrow m(a)$.
\end{proof}

For $w(x)=|x|^{-s}$ with $s>0$ and $\rho$ supported in a set of diameter $L>0$, take $J=1$ and $a=L$. Since $m(L)=L^{-s}$, every occupied sector satisfies $N\leq1+C_{\rho,r}L^s$. Thus the truncated problem~\eqref{pb:truncated} satisfies
$$F^\hbar_{\leq K}(\rho)=F^\hbar(\rho),\qquad K=\big\lfloor1+C_{\rho,r}L^s\big\rfloor.$$

If $w\geq0$ and $w(0)=0$, the classical problem admits a simple family of minimizers~\cite[Example~2.6]{MarLewNen-25}. For $\rho\neq0$, choose any particle-number distribution of mean $\rho(\R^3)$ and place all the particles at a single point sampled from $\rho/\rho(\R^3)$. The cost vanishes, so this gives minimizers with either finite or infinite support in $n$. In a quantum state the probability of a coincidence in any sector $n\geq2$ is zero. In the following example the density and the interaction force every quantum minimizer to have the same particle-number distribution, with unbounded support.

\begin{theorem}[Optimizers with an unbounded number of particles]\label{thm:unb_example}
There exist
\begin{itemize}
\item an even, continuous and bounded function $w\geq0$,
\item a density $\rho\geq0$ such that $\sqrt\rho\in C^\ii_c(\R^3)$,
\item numbers $t_n>0$ with $\sum_{n\geq1}t_n=1$,
\end{itemize}
such that, for every $\hbar>0$, for both bosons and fermions, $F^\hbar(\rho)$ admits a minimizer for the translation-invariant pairwise cost~\eqref{eq:pairwise} with interaction potential $w$, and every minimizer $\bGamma^*$ satisfies
$$\tr(\Gamma_n^*)=t_n\qquad\text{for all $n\geq1$.}$$
In particular, no minimizer has a compact support.
\end{theorem}

Therefore, the compactness of the support in \cref{thm:support_Coulomb_quantum} is not a general property of repulsive costs. It can be wrong for a bounded $w\geq0$ and a smooth density of compact support, and the Pauli principle does not help. In \cref{thm:support_bounded_quantum} it is thus important that $w$ is bounded from below by a positive constant. The mechanism is the one of \cref{thm:necessity}, used infinitely many times. The density is a sum of small bumps, which are divided into groups. The $n$th group contains $n$ bumps. If $x$ and $y$ belong to distinct bumps, then $w(x-y)$ vanishes precisely when the two bumps belong to the same group. In particular $w$ vanishes at points arbitrarily close to the origin, in agreement with \cref{prop:unb_positive}.

\begin{figure}[ht]
\centering
\begin{tikzpicture}[
  lab/.style={font=\footnotesize},
  ball/.style={fill=black!15,draw=black!70,line width=0.4pt},
  zero/.style={fill=blue!75!black,fill opacity=0.35,draw=blue!75!black,draw opacity=1,line width=0.4pt},
  positive/.style={fill=red!80!black,fill opacity=0.18,draw=red!80!black,draw opacity=1,line width=0.4pt},
  same/.style={blue!75!black,line width=0.9pt},
  other/.style={red!80!black,densely dashed,line width=0.9pt}]
\draw[->] (0,0) -- (5.3,0) node[lab,right] {$x^1$};
\draw[->] (0,0) -- (0,4.6) node[lab,above] {$x^2$};
\draw[same] (2.2,1.6) -- node[lab,right,pos=0.5,inner xsep=2pt] {$w=0$} (2.2,3.2);
\draw[other] (2.2,3.2) -- node[lab,above left,inner sep=1pt] {$w>0$} (4.4,3.8);
\draw[other] (1.1,0.72) -- (2.2,1.6);
\draw[ball] (4.4,3.8) circle (0.45) node[font=\scriptsize] {$B_{1,1}$};
\draw[ball] (2.2,3.2) circle (0.3) node[font=\scriptsize] {$B_{2,2}$};
\draw[ball] (2.2,1.6) circle (0.3) node[font=\scriptsize] {$B_{2,1}$};
\foreach \j in {1,2,3} \draw[ball] (1.1,0.24*\j) circle (0.05);
\node[lab,right,inner xsep=5pt] at (1.1,0.4) {$B_{3,1},B_{3,2},B_{3,3}$};
\foreach \x in {0.2,0.38,0.56} \fill (\x,0.13) circle (0.5pt);
\foreach \x/\t/\k in {1.1/{\frac18}/3,2.2/{\frac14}/2,4.4/{\frac12}/1}{
  \draw (\x,0) -- (\x,-0.08) node[lab,below,inner ysep=2pt] {$\t$};
  \node[lab] at (\x,-0.85) {$t_\k$};
}
\node[lab,right] at (4.75,-0.85) {probability};
\begin{scope}[shift={(8.45,2.0)}]
  \draw[->] (-0.9,0) -- (3.2,0) node[lab,right] {$x^1$};
  \draw[->] (0,-2.5) -- (0,2.6) node[lab,above] {$x^2$};
  \foreach \s in {-1,1}{
    \draw[zero] (0,\s*1.6) circle (0.6);
    \foreach \i in {1,2} \draw[zero] (0,\s*0.24*\i) circle (0.1);
  }
  \fill[blue!75!black] (0,0) circle (1pt);
  \draw[dashed,line width=0.6pt] (0,0) circle (0.6);
  \draw[positive] (1.1,1.36) circle (0.35);
  \draw[positive] (2.2,2.2) circle (0.75);
  \node[font=\scriptsize] at (2.2,2.2) {$B_{1,1}\!-\!B_{2,1}$};
  \draw[line width=0.4pt] (1.35,1.1) -- (1.6,0.85) node[lab,right,inner xsep=1pt] {$B_{2,1}-B_{3,1}$};
  \draw[line width=0.4pt] (-0.4,1.75) -- (-0.8,2.1) node[lab,left,inner xsep=1pt] {$B_{2,2}-B_{2,1}$};
  \draw[line width=0.4pt] (0.45,-0.4) -- (0.95,-0.65) node[lab,right,inner xsep=1pt] {$B_{2,1}-B_{2,1}$};
  \node[lab,blue!75!black,right] at (0.65,-1.6) {$Z=\{w=0\}$};
\end{scope}
\end{tikzpicture}
\caption{The construction in the proof of \cref{thm:unb_example}, in the plane $x^3=0$ (not to scale). Left: the first three groups of balls. In every minimizer, there is with probability $t_k$ exactly one particle in each of the $k$ balls of the $k$th group. Right: the set $Z$ on which $w$ vanishes (blue, only the largest balls are shown). If $x$ and $y$ are in two balls of the same group, then $x-y\in Z$. If they are in balls of distinct groups, then $x-y\notin Z$ (red). If they are in the same ball, then $x-y$ is in a ball centered at $0$ (dashed), which is not contained in $Z$.}
\label{fig:unbounded}
\end{figure}
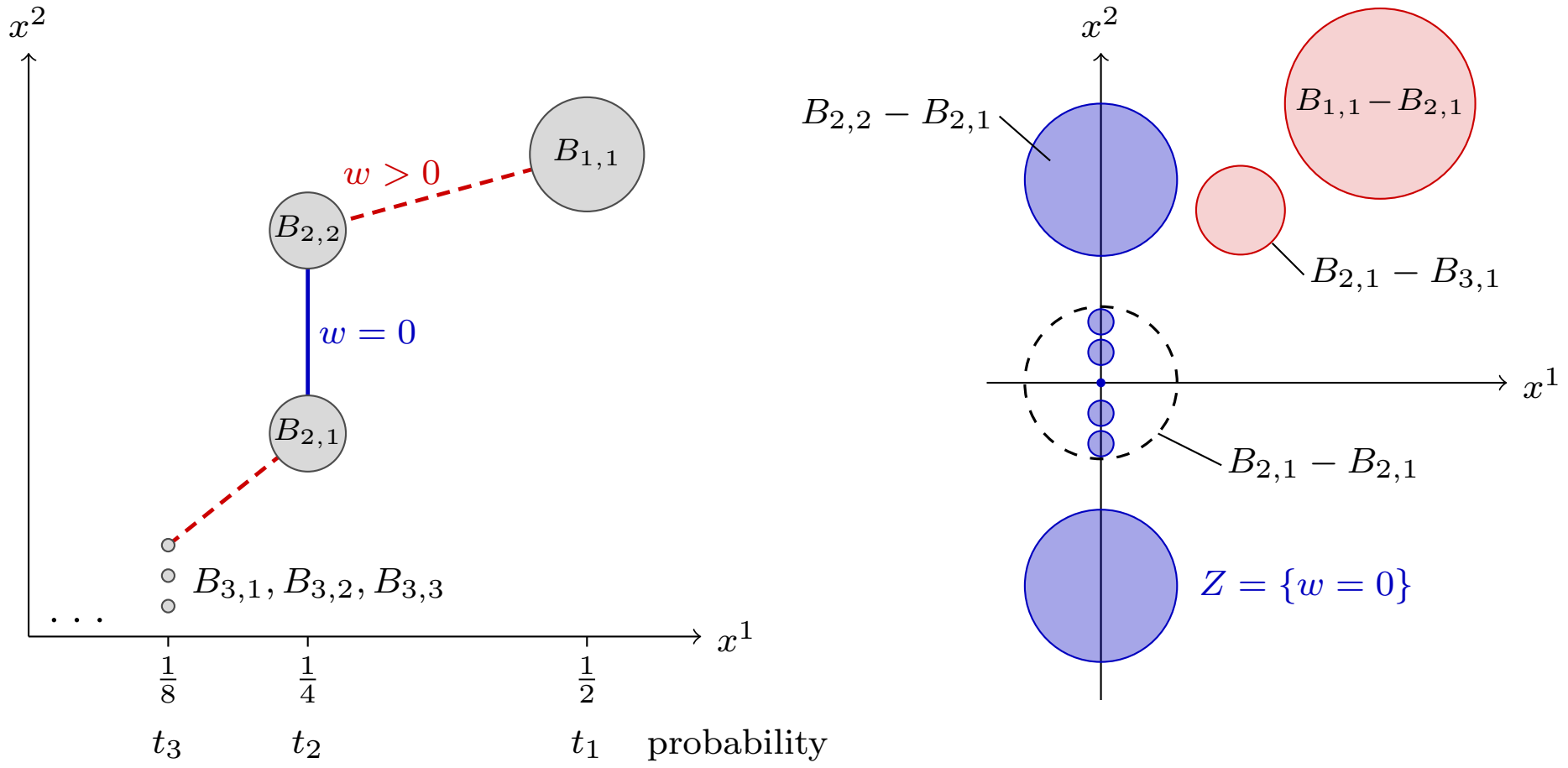

\begin{proof}[Proof of \cref{thm:unb_example}]
We construct $w$ in Step~1 and $\rho$ in Step~2. In Step~3 we give a minimizer, and in Step~4 we show that all the minimizers have the same particle-number distribution.

\medskip

\noindent\textbf{Step 1. (The interaction potential)} For $k\geq1$ let $\ell_k:=(16^k\,k!)^{-1}$ and $r_k:=\ell_k/16$. With $\ell_0:=1$ we have $k\,\ell_k=\ell_{k-1}/16$. In the coordinates $x=(x^1,x^2,x^3)\in\R^3$ we consider the balls
$$B_{k,j}:=B_{r_k}(z_{k,j}),\qquad z_{k,j}:=(2^{-k},j\ell_k,0),\qquad 1\leq j\leq k.$$
The balls with the same $k$ form the $k$th group. All these balls are disjoint. In a group this is because $2r_k<\ell_k$, and for $k<k'$ because $2^{-k}-2^{-k'}\geq2^{-k-1}>r_k+r_{k'}$. Let
$$Z:=\{0\}\cup\bigcup_{l\geq2}\ \bigcup_{1\leq|i|\leq l-1}\overline B_{2r_l}\big((0,i\ell_l,0)\big)$$
and
$$w(x):=\min\big(1,{\rm dist}(x,Z)\big)\qquad\text{for all $x\in\R^3$.}$$
The points in the balls of $Z$ with a given $l$ are at a distance at most $l\,\ell_l$ from the origin. Since $l\,\ell_l\to0$, these balls only accumulate at $0\in Z$, hence $Z$ is closed. It is also symmetric, that is, $-Z=Z$. Therefore $w$ is even, continuous, bounded, and it vanishes exactly on $Z$. We will use the following three properties (see \cref{fig:unbounded}).

\smallskip

\noindent$(a)$ \emph{Two particles in different balls of the same group do not interact:} for $j\neq j'$ we have $B_{k,j}-B_{k,j'}=B_{2r_k}((0,(j-j')\ell_k,0))\subset Z$, since $1\leq|j-j'|\leq k-1$.

\smallskip

\noindent$(b)$ \emph{Two particles in balls of different groups interact:} $w>0$ on $B_{k,j}-B_{k',j'}$ for $k<k'$. Indeed, let $x$ be in this set. Its first coordinate satisfies
$$x^1\geq2^{-k}-2^{-k'}-(r_k+r_{k'})\geq2^{-k-1}-2r_k>2r_k.$$
The first coordinate of the points in the balls of $Z$ with $l\geq k$ is at most $2r_l\leq2r_k$. Hence $x$ is neither $0$ nor in one of these balls. For the balls of $Z$ with $l<k$ we use the second coordinate. The absolute value of the second coordinate of their points is at least $\ell_l-2r_l=\frac78\ell_l\geq\frac78\ell_{k-1}$, whereas
$$|x^2|\leq\max(k\ell_k,k'\ell_{k'})+2r_k\leq\frac{\ell_{k-1}}{16}+\frac{\ell_k}8<\frac78\ell_{k-1}.$$

\smallskip

\noindent$(c)$ \emph{Two particles in the same ball can interact:} we have $B_{k,j}-B_{k,j}=B_{2r_k}(0)$ and $w>0$ on the open set $\{x\in B_{2r_k}(0)\,:\,|x^1|>2r_{k+1}\}$, which is non-empty since $r_{k+1}<r_k$. Indeed, the balls of $Z$ with $l\leq k$ do not meet $B_{2r_k}(0)$, since their points are at a distance at least $\ell_l-2r_l=14r_l>2r_k$ from the origin. The balls of $Z$ with $l\geq k+1$ are contained in $\{|x^1|\leq2r_{k+1}\}$.

\medskip

\noindent\textbf{Step 2. (The density)} Let $\phi\in C^\ii_c(\R^3)$ be positive on the unit ball and zero outside, with $\int_{\R^3}\phi^2=1$, and let $\phi_{k,j}(x):=r_k^{-3/2}\phi((x-z_{k,j})/r_k)$. These functions are normalized and have disjoint supports. We set $t_k:=c\,r_k^k$, where $c>0$ is such that $\sum_{k\geq1}t_k=1$, and
$$\sqrt\rho:=\sum_{k\geq1}\sqrt{t_k}\sum_{j=1}^k\phi_{k,j}.$$
For every multi-index $\beta$ we have
$$\norm{\partial^\beta\big(\sqrt{t_k}\,\phi_{k,j}\big)}_{L^\ii}=\sqrt{t_k}\,r_k^{-\frac32-|\beta|}\norm{\partial^\beta\phi}_{L^\ii}=\sqrt c\;r_k^{\frac{k-3}2-|\beta|}\norm{\partial^\beta\phi}_{L^\ii}\underset{k\to\ii}\longrightarrow0.$$
As the supports are disjoint and contained in a fixed ball, the series converges uniformly together with all its derivatives, and $\sqrt\rho$ belongs to $C^\ii_c(\R^3)$. For the same reason
$$\rho=\sum_{k\geq1}t_k\sum_{j=1}^k\phi_{k,j}^2,\qquad\int_{\R^3}|\grad\sqrt\rho|^2=\sum_{k\geq1}t_k\sum_{j=1}^k\int_{\R^3}|\grad\phi_{k,j}|^2.$$
In particular, $\{\rho>0\}$ is the union of all the balls $B_{k,j}$, and $\rho(B_{k,j})=t_k$.

\medskip

\noindent\textbf{Step 3. (A minimizer)} Let $\Phi_k$ be the normalized $k$-particle wave function obtained from $\phi_{k,1}\otimes\cdots\otimes\phi_{k,k}$ by symmetrization for bosons or anti-symmetrization for fermions. Since $\phi_{k,1},...,\phi_{k,k}$ are orthonormal, $\Phi_k$ has the density $\sum_{j=1}^k\phi_{k,j}^2$ and the kinetic energy $\sum_{j=1}^k\int_{\R^3}|\grad\phi_{k,j}|^2$. Let $\bGamma$ be the GC quantum state with $\Gamma_0:=0$ and $\Gamma_k:=t_k|\Phi_k\rangle\langle\Phi_k|$ for $k\geq1$. By Step~2 it has the density $\rho$ and the kinetic energy $\cT(\bGamma)=\int_{\R^3}|\grad\sqrt\rho|^2$. In the state $\Phi_k$ the $k$ particles are in the $k$ different balls of the $k$th group. By $(a)$ they do not interact, hence $\bGamma(\bc)=0$ and
$$\cE_\hbar(\bGamma)=\hbar^2\int_{\R^3}|\grad\sqrt\rho|^2.$$
By~\eqref{eq:HO} of \cref{lem:HO} and since $w\geq0$, no state of density $\rho$ has a lower energy. Hence $\bGamma$ is a minimizer and $F^\hbar(\rho)=\hbar^2\int_{\R^3}|\grad\sqrt\rho|^2$.

\medskip

\noindent\textbf{Step 4. (All the minimizers)} Let now $\bGamma^*$ be any minimizer. Then
$$\hbar^2\,\cT(\bGamma^*)+\bGamma^*(\bc)=\hbar^2\int_{\R^3}|\grad\sqrt\rho|^2,\qquad\cT(\bGamma^*)\geq\int_{\R^3}|\grad\sqrt\rho|^2,\qquad\bGamma^*(\bc)\geq0.$$
Hence $\bGamma^*(\bc)=0$ and $\int_{\R^3}\Theta_{\bGamma^*}=\cT(\bGamma^*)-\int_{\R^3}|\grad\sqrt\rho|^2=0$. Since $\Theta_{\bGamma^*}\geq0$ by \cref{prop:exc_theta}, we have $\Theta_{\bGamma^*}=0$ almost everywhere. The following properties hold almost surely under $\bP_{\bGamma^*}$.
\begin{itemize}
\item \emph{All the particles are in the balls $B_{k,j}$}, since $\rho=0$ outside of these balls.
\item \emph{There is at most one particle in each ball.} This is \cref{thm:exc_vanishing} applied to $B=B_{k,j}$. The function $w$ is not almost everywhere constant on $B-B$, since it is continuous with $w(0)=0$ and it is positive on a non-empty open set by $(c)$.
\item \emph{The particles are all in the same group.} Indeed, two particles in different groups have a positive interaction by $(b)$, whereas $\bGamma^*(\bc)=0$.
\end{itemize}

Let $E_{k,j}$ be the event that there is a particle in $B_{k,j}$ and let $E_k:=\bigcup_{j=1}^kE_{k,j}$ be the event that the $k$th group is occupied. By the second property $n_{B_{k,j}}=\1_{E_{k,j}}$, which gives
$$\bP_{\bGamma^*}(E_k)\geq\bP_{\bGamma^*}(E_{k,j})=\mathbb E_{\bGamma^*}\big[n_{B_{k,j}}\big]=\rho(B_{k,j})=t_k\qquad\text{for all $1\leq j\leq k$.}$$
By the third property the events $E_k$ are almost surely disjoint, so that
$$1\geq\sum_{k\geq1}\bP_{\bGamma^*}(E_k)\geq\sum_{k\geq1}t_k=1.$$
Hence $\bP_{\bGamma^*}(E_k)=t_k=\bP_{\bGamma^*}(E_{k,j})$. Since $E_{k,j}\subset E_k$, the events $E_{k,1},...,E_{k,k}$ all coincide with $E_k$ almost surely. In other words, if one ball of a group is occupied, then all the balls of this group are occupied. Thus, with probability $t_k$, there is exactly one particle in each of the $k$ balls of the $k$th group, and no other particle. This proves that $\tr(\Gamma_k^*)=t_k$ for all $k\geq1$.
\end{proof}

\section{Euler-Lagrange equations without a potential}\label{sec:swaps}

In this appendix we derive Euler-Lagrange equations for the minimizers of $F^\hbar(\rho)$ which do not involve any external potential. They are used in the proof of \cref{thm:exc_linear} and are also of independent interest.

We consider bosons or fermions, the translation-invariant pairwise cost~\eqref{eq:pairwise} with interaction potential $w\geq0$, and a minimizer $\bGamma^*$ for $F^\hbar(\rho)<\ii$ with the eigenvalues $\mu_{n,j}$ and the wave functions $\Psi_{n,j}$ as in \cref{sec:excess}. Formally, let $v:\R^3\to\R$ and $E_v\in\R$ be the Lagrange multipliers of the constraints $\sum_{n\geq1}\rho_{\Gamma^*_n}=\rho$ and $\sum_{n\geq0}\tr(\Gamma^*_n)=1$. Then $v$ plays the role of an external potential and the wave functions solve the Schr\"odinger equations
$$\bigg(-\hbar^2\sum_{i=1}^n\lapl_{x_i}+c_n(x_1,...,x_n)+\sum_{i=1}^nv(x_i)\bigg)\Psi_{n,j}=E_v\,\Psi_{n,j}$$
for all $n,j\geq1$ with $\mu_{n,j}>0$. Here $v$ and $E_v$ are unknown, but they are the same for all the components. For two components with $n$ and $m$ particles, the total potential $\sum_{i=1}^nv(x_i)+\sum_{l=1}^mv(y_l)$ does not change when two particles are exchanged. This is why $v$ disappears from the equations below. We derive them directly from the constrained optimality, without assuming that $v$ exists.

Consider two components of $\bGamma^*$, with $n$ and $m$ particles. We write the variables of the first as $(x,X')$ with $X'=(x_2,...,x_n)$ and those of the second as $(y,Y')$ with $Y'=(y_2,...,y_m)$. Let $\mathsf S$ be the unitary operator which exchanges $x$ and $y$,
$$(\mathsf Su)(x,X';y,Y'):=u(y,X';x,Y').$$
Let $\alpha(x,y;X',Y')$ be a real function which is \emph{anti-symmetric} in $(x,y)$. Then $\mathsf S\,\alpha=-\alpha\,\mathsf S$, hence $\alpha\,\mathsf S$ is anti-Hermitian and $e^{t\,\alpha\mathsf S}=\cos(t\alpha)+\sin(t\alpha)\,\mathsf S$ is unitary. It commutes with the total density of the two systems and it preserves the number of particles of each of them. This is a unitary version of the exchange of two particles used in the proof of \cref{thm:canonical_diagonal}. In the following statement, a sum over $z\in X'$ is a sum over the $n-1$ positions $x_2,...,x_n$.

\begin{theorem}[Euler-Lagrange equations without a potential]\label{lem:exc_swaps}
Let $\bGamma^*$ be a minimizer for $F^\hbar(\rho)<\ii$, with the spectral decompositions
$$\Gamma^*_n=\sum_{j\geq1}\mu_{n,j}|\Psi_{n,j}\rangle\langle\Psi_{n,j}|\qquad\text{for all $n\geq1$.}$$
Assume that $D_w(\rho)<\ii$. Let $n,m\geq1$ be in ${\rm Supp}(\bGamma^*)$ and
$$u_{jk}:=\Psi_{n,j}(x,X')\Psi_{m,k}(y,Y'),\qquad \tilde u_{jk}:=\mathsf Su_{jk}=\Psi_{n,j}(y,X')\Psi_{m,k}(x,Y').$$
Let $\alpha:(\R^3)^2\times(\R^3)^{n-1}\times(\R^3)^{m-1}\to\R$ be a bounded Lipschitz function, symmetric in the $n-1$ variables $X'$ and in the $m-1$ variables $Y'$, such that $\alpha(y,x;X',Y')=-\alpha(x,y;X',Y')$. Then
\begin{equation}
\sum_{j,k\geq1}\mu_{n,j}\mu_{m,k}\Re\int_{\R^{3(n+m)}}\Big\{\alpha\,\overline{\tilde u_{jk}}u_{jk}\,\delta w+\hbar^2\grad \alpha\cdot\big(\overline{\tilde u_{jk}}\grad u_{jk}-\overline{u_{jk}}\grad\tilde u_{jk}\big)\Big\}=0
\label{eq:exc_swaps}
\end{equation}
where the gradients are with respect to all the positions and
$$\delta w:=\sum_{z\in X'}\big(w(x-z)-w(y-z)\big)-\sum_{z\in Y'}\big(w(x-z)-w(y-z)\big).$$
\end{theorem}

\begin{proof}
We write $X=(x,X')=(x_1,...,x_n)$ and $Y=(y,Y')=(y_1,...,y_m)$. The idea is to perturb $\hat\Gamma_n\otimes\hat\Gamma_m$ by a unitary operator $e^{t\mathsf K_{n,m}}$ which exchanges particles between the two systems without changing the total density, and to use the minimality of $\bGamma^*$ at first order in $t$. Since $t$ can have both signs, we obtain an equality.

\medskip

\noindent\textbf{Step 1. (The perturbed states)} Let $\mathsf S_{il}$ be the unitary operator which exchanges the positions $x_i$ and $y_l$, so that $\mathsf S_{11}=\mathsf S$, and set
$$\alpha_{il}(X,Y):=\alpha\big(x_i,y_l;(x_j)_{j\neq i},(y_k)_{k\neq l}\big),\qquad \mathsf K_{n,m}:=\sum_{i=1}^n\sum_{l=1}^m\alpha_{il}\,\mathsf S_{il}.$$
Each $\alpha_{il}\,\mathsf S_{il}$ is bounded and anti-Hermitian, like $\alpha\,\mathsf S$. Hence so is $\mathsf K_{n,m}$, and $e^{t\mathsf K_{n,m}}$ is unitary for every $t\in\R$. We use two properties of $\mathsf K_{n,m}$.
\begin{itemize}
\item \emph{(Symmetry)} Since $\alpha$ is symmetric in $X'$ and in $Y'$, a permutation of $x_1,...,x_n$ or of $y_1,...,y_m$ only permutes the terms of $\mathsf K_{n,m}$. Hence $e^{t\mathsf K_{n,m}}$ commutes with these permutations and preserves the statistics of each system.
\item \emph{(Density)} Let $f:\R^3\to\R$ be a bounded function. Then $\sum_{i=1}^nf(x_i)+\sum_{l=1}^mf(y_l)$ is invariant under all the exchanges $\mathsf S_{il}$. The multiplication by this function thus commutes with $\mathsf K_{n,m}$ and $e^{t\mathsf K_{n,m}}$.
\end{itemize}
Let now
$$A_t:=\tr_Y\big[e^{t\mathsf K_{n,m}}(\hat\Gamma_n\otimes\hat\Gamma_m)e^{-t\mathsf K_{n,m}}\big],\qquad B_t:=\tr_X\big[e^{t\mathsf K_{n,m}}(\hat\Gamma_n\otimes\hat\Gamma_m)e^{-t\mathsf K_{n,m}}\big].$$
By the first property, these are an $n$-particle state and an $m$-particle state with the right symmetry. By the second property,
\begin{align*}
\int_{\R^3}f\,\big(\rho_{A_t}+\rho_{B_t}\big)&=\tr\bigg[\bigg(\sum_{i=1}^nf(x_i)+\sum_{l=1}^mf(y_l)\bigg)e^{t\mathsf K_{n,m}}(\hat\Gamma_n\otimes\hat\Gamma_m)e^{-t\mathsf K_{n,m}}\bigg]\\
&=\tr\bigg[\bigg(\sum_{i=1}^nf(x_i)+\sum_{l=1}^mf(y_l)\bigg)(\hat\Gamma_n\otimes\hat\Gamma_m)\bigg]=\int_{\R^3}f\,\big(\rho_n+\rho_m\big).
\end{align*}
Since $f$ is arbitrary, $\rho_{A_t}+\rho_{B_t}=\rho_n+\rho_m$, which is the constraint~\eqref{eq:constraint_AB} of \cref{lem:optimality_AB} with $(N,K)=(n,m)$. We will see in Step~2 that $A_t$ and $B_t$ have a finite kinetic energy for $|t|\leq1$. By~\eqref{eq:optimality_AB} of \cref{lem:optimality_AB} we then have
$$E_{n,m}(t):=\cE_\hbar(A_t)+\cE_\hbar(B_t)\geq\cE_\hbar(\hat\Gamma_n)+\cE_\hbar(\hat\Gamma_m)=E_{n,m}(0)\qquad\text{for all $|t|\leq1$.}$$

\medskip

\noindent\textbf{Step 2. (Expansion of the energy)} Let
$$\cQ_{n,m}(g,u):=\int_{\R^{3(n+m)}}\Big(\hbar^2\,\overline{\grad g}\cdot\grad u+\big(c_n(X)+c_m(Y)\big)\overline g\,u\Big)$$
and $\cQ_{n,m}(u):=\cQ_{n,m}(u,u)$. The partial traces change neither the kinetic energy nor the interaction inside each of the two systems. Hence
$$\tr(\Gamma_n^*)\,\tr(\Gamma_m^*)\,E_{n,m}(t)=\sum_{j,k\geq1}\mu_{n,j}\mu_{m,k}\,\cQ_{n,m}\big(e^{t\mathsf K_{n,m}}u_{jk}\big).$$
The interaction $c_n(X)+c_m(Y)$ is not invariant under the exchanges $\mathsf S_{il}$. To control $e^{t\mathsf K_{n,m}}u_{jk}$ we therefore use the interaction $c_{n+m}(X,Y)$ between all the $n+m$ particles, which is invariant. Let $\cV_{n,m}$ be the space of the functions $u$ of the $n+m$ particles such that
$$\norm{u}_{\cV_{n,m}}^2:=\int_{\R^{3(n+m)}}\Big(|u|^2+\hbar^2|\grad u|^2+c_{n+m}|u|^2\Big)<\ii.$$
The operators $\mathsf S_{il}$ are isometries of $\cV_{n,m}$. The multiplication by $\alpha_{il}$ is bounded on $\cV_{n,m}$, since $\alpha$ is bounded and Lipschitz and
$$|\grad(\alpha_{il}u)|^2\leq2\norm{\alpha}_{L^\ii}^2|\grad u|^2+2\norm{\grad \alpha}_{L^\ii}^2|u|^2.$$
Hence $\mathsf K_{n,m}$ is bounded on $\cV_{n,m}$ and, by the exponential series,
$$\norm{e^{t\mathsf K_{n,m}}u-u-t\,\mathsf K_{n,m}u}_{\cV_{n,m}}\leq Ct^2\norm{u}_{\cV_{n,m}}\qquad\text{for all $|t|\leq1$.}$$
Moreover, $|\cQ_{n,m}(g,u)|\leq\norm{g}_{\cV_{n,m}}\norm{u}_{\cV_{n,m}}$ since $c_n(X)+c_m(Y)\leq c_{n+m}(X,Y)$ for $w\geq0$. We obtain, for all $|t|\leq1$ and with another constant $C$,
$$\Big|\cQ_{n,m}\big(e^{t\mathsf K_{n,m}}u\big)-\cQ_{n,m}(u)-2t\Re\cQ_{n,m}(\mathsf K_{n,m}u,u)\Big|\leq Ct^2\norm{u}_{\cV_{n,m}}^2.$$
We apply this to $u=u_{jk}$, multiply by $\mu_{n,j}\mu_{m,k}$ and sum over $j$ and $k$. The errors are summable. Indeed, $c_{n+m}(X,Y)$ is the sum of $c_n(X)+c_m(Y)$ and of the interaction $\sum_{i=1}^n\sum_{l=1}^mw(x_i-y_l)$ between the two systems, which gives
$$\sum_{j,k\geq1}\mu_{n,j}\mu_{m,k}\norm{u_{jk}}_{\cV_{n,m}}^2=\tr(\Gamma_n^*)\,\tr(\Gamma_m^*)\big(1+\cE_\hbar(\hat\Gamma_n)+\cE_\hbar(\hat\Gamma_m)+2D_w(\rho_n,\rho_m)\big).$$
This is finite since $\tr(\Gamma_n^*)\,\tr(\Gamma_m^*)\,D_w(\rho_n,\rho_m)\leq D_w(\rho)<\ii$. Therefore $E_{n,m}(t)$ is finite for $|t|\leq1$, as claimed in Step~1, and
$$E_{n,m}(t)=E_{n,m}(0)+\frac{2t}{\tr(\Gamma_n^*)\,\tr(\Gamma_m^*)}\sum_{j,k\geq1}\mu_{n,j}\mu_{m,k}\Re\cQ_{n,m}\big(\mathsf K_{n,m}u_{jk},u_{jk}\big)+O(t^2).$$
Since $E_{n,m}(t)\geq E_{n,m}(0)$ for both signs of $t$, the term of order $t$ vanishes, that is,
\begin{equation}
\sum_{j,k\geq1}\mu_{n,j}\mu_{m,k}\Re\cQ_{n,m}\big(\mathsf K_{n,m}u_{jk},u_{jk}\big)=0.
\label{eq:exc_swaps_first}
\end{equation}

\medskip

\noindent\textbf{Step 3. (Computation of the first order term)} The $nm$ terms of $\mathsf K_{n,m}$ give the same contribution to~\eqref{eq:exc_swaps_first}. Indeed, the permutation which exchanges $x_1$ with $x_i$ and $y_1$ with $y_l$ transforms $\alpha\,\mathsf S$ into $\alpha_{il}\,\mathsf S_{il}$ and leaves $\cQ_{n,m}$ invariant. It multiplies $u_{jk}$ by a sign, which appears twice and disappears. Since $\mathsf Su_{jk}=\tilde u_{jk}$, we find
$$\cQ_{n,m}\big(\mathsf K_{n,m}u_{jk},u_{jk}\big)=nm\,\cQ_{n,m}\big(\alpha\,\tilde u_{jk},u_{jk}\big).$$
By the product rule, we have
\begin{multline*}
\Re\cQ_{n,m}\big(\alpha\,\tilde u_{jk},u_{jk}\big)=\Re\int_{\R^{3(n+m)}}\Big\{\hbar^2\alpha(x,y;X',Y')\,\overline{\grad\tilde u_{jk}(X,Y)}\cdot\grad u_{jk}(X,Y)\\
+\hbar^2\grad\alpha(x,y;X',Y')\cdot\overline{\tilde u_{jk}(X,Y)}\,\grad u_{jk}(X,Y)\\
+\alpha(x,y;X',Y')\,\overline{\tilde u_{jk}(X,Y)}\,u_{jk}(X,Y)\big(c_n(x,X')+c_m(y,Y')\big)\Big\}\,\rd X\,\rd Y.
\end{multline*}
We now exchange the names of the positions $x$ and $y$ in the integral. Then $\alpha$ changes its sign while $u_{jk}$ and $\tilde u_{jk}$ are exchanged. Since $\Re(\overline{\grad\tilde u_{jk}}\cdot\grad u_{jk})$ does not change, the first term is equal to its opposite and therefore vanishes. The second and third terms are equal to
$$-\Re\int_{\R^{3(n+m)}}\hbar^2\grad \alpha\cdot\overline{u_{jk}}\grad\tilde u_{jk}\quad\text{and}\quad-\Re\int_{\R^{3(n+m)}}\alpha\,\overline{\tilde u_{jk}}u_{jk}\big(c_n(y,X')+c_m(x,Y')\big),$$
respectively. All these integrals converge and are bounded by $C\norm{u_{jk}}_{\cV_{n,m}}^2$, since $\norm{\tilde u_{jk}}_{\cV_{n,m}}=\norm{u_{jk}}_{\cV_{n,m}}$. We replace the second and third terms by the half sums of their two expressions. In the difference
$$c_n(x,X')+c_m(y,Y')-c_n(y,X')-c_m(x,Y')=\delta w$$
the interactions inside $X'$ and inside $Y'$ cancel, and only those of $x$ and $y$ with $X'$ and $Y'$ remain. We obtain
$$\Re\cQ_{n,m}\big(\alpha\,\tilde u_{jk},u_{jk}\big)=\frac12\Re\int_{\R^{3(n+m)}}\Big\{\alpha\,\overline{\tilde u_{jk}}u_{jk}\,\delta w+\hbar^2\grad \alpha\cdot\big(\overline{\tilde u_{jk}}\grad u_{jk}-\overline{u_{jk}}\grad\tilde u_{jk}\big)\Big\}.$$
Multiplying by $\mu_{n,j}\mu_{m,k}$ and summing over $j$ and $k$, \eqref{eq:exc_swaps} follows from~\eqref{eq:exc_swaps_first}.
\end{proof}

\begin{remark}[Canonical minimizers]\label{rmk:exc_swaps_canonical}
Let $\Gamma_N=\sum_{j\geq1}\mu_j|\Psi_j\rangle\langle\Psi_j|$ be a minimizer for the canonical problem $F_N^\hbar(\rho)$, with $D_w(\rho)<\ii$. Then~\eqref{eq:exc_swaps} holds with $n=m=N$ and with $\mu_{N,j}$ and $\Psi_{N,j}$ replaced by $\mu_j$ and $\Psi_j$. Indeed, we can apply the previous proof to two copies of $\Gamma_N$. Then $A_t$ and $B_t$ are $N$-particle states with $\rho_{A_t}+\rho_{B_t}=2\rho$. Hence $\frac12(A_t+B_t)$ is a trial state for $F_N^\hbar(\rho)$ and, by the minimality of $\Gamma_N$, we obtain $E_{N,N}(t)\geq2F_N^\hbar(\rho)=E_{N,N}(0)$. The rest of the proof is unchanged. Since the proof of \cref{thm:exc_linear} only uses~\eqref{eq:exc_swaps}, the bound~\eqref{eq:exc_linear} of this theorem also holds for $\Gamma_N$ in place of $\bGamma^*$, if $N\geq2$.
\end{remark}


\end{document}